%% file: main.tex
\RequirePackage[l2tabu,orthodox]{nag}
\documentclass[11pt,letterpaper]{article}

\input{header}
\usepackage{abstract}
\newcommand{\FormatAuthor}[3]{
    \begin{tabular}{c}
        #1 \\ {\small\texttt{#2}} \\ {\small #3}
    \end{tabular}
}

\begin{document}
\pagenumbering{gobble}
\hypersetup{pageanchor=false}

\title{ Tensor Decomposition Beyond the Spectral Threshold}

\author{
    \begin{tabular}[h!]{ccc}
        \FormatAuthor{Agastya Vibhuti Jha}{agastyajha@uchicago.edu}{University of Chicago}&\FormatAuthor{Davide Mazzali}{davide.mazzali@epfl.ch}{EPFL}&\FormatAuthor{Jeff Xu}{jeffxusichao@ttic.edu}{TTIC}
    \end{tabular}
}
\date{}
\maketitle

\vspace{1.5em}
\input{abstract}
\clearpage
\setcounter{tocdepth}{2}
\tableofcontents
\makeatother
\clearpage
\pagenumbering{arabic}
\hypersetup{pageanchor=true}

\input{intro}
\input{overview_poly_max}
\input{overview_spiders}

\input{prelims}
\input{framework}
\input{even}

\input{odd}

\section*{AI Statement}
In producing this paper, we used OpenAI's GPT models.
Our methodology can be summarized as follows.

\begin{center}
    \renewcommand{\arraystretch}{1.2}
    \begin{tabular}{@{}lc@{}}
        \hline
        \textbf{Activity} & \textbf{AI used} \\
        \hline
        Asking the research question & [No] \\
        Coming up with the approach  & [No] \\
        Proof development           & [No] \\
        Writing and exposition      & [Yes] \\
        Checking for bugs           & [Yes] \\
        Other supporting tasks      & [Yes] \\
        \hline
    \end{tabular}
\end{center}

In preparing our proof for \smash{$k=4$}, after discussing a sketch of the argument for bounding the norm of \smash{$2\mS_4-\mS_8$} (including the crucial cancellation component), one of the authors prompted AI to formalize the sketch using the \emph{locally-collision-piece} wrapper from~\cite{dlcptx26}, to facilitate discussion among the authors.
The resulting write-up was not incorporated into our final argument, but we believe it was helpful for our discussions.
We also used AI to assist with further mechanical calculations and proof details, which we also verified.
We are responsible for the correctness and originality of all content regarding our technical results.

The improvement on the low-degree polynomial hardness result of~\cite{wei23}, mentioned in \Cref{rmk:low-degree-lower-bound}, was obtained with a small number of prompts to Astra, which one of the authors issued after we already had a written draft of our work.
We do not claim credit for this discovery, nor did we independently verify the natural language proof or the Lean code.
We only inspected the Lean challenge file and ran comparator on the Lean project.

\bibliographystyle{alphaurl}
\bibliography{refs}

\appendix
\input{even_appendix}
\input{odd_appendix}

\end{document}

%% file: header.tex
\PassOptionsToPackage{pagebackref}{hyperref}
\usepackage[notes=true,later=false,camera=false]{dtrt}
\usepackage[utf8]{inputenc}
\usepackage[T1]{fontenc}
\usepackage[full]{textcomp}
\usepackage[american]{babel}
\usepackage{csquotes}

\usepackage{stmaryrd}
\usepackage{amsmath}
\usepackage{amssymb}
\usepackage{mathtools}
\usepackage{turnstile}
\usepackage{amsthm}
\usepackage{empheq}
\usepackage{xfrac}
\usepackage{bbm}

\usepackage{xspace,enumerate}
\usepackage{enumitem}
\usepackage{tocloft}
\usepackage{mdframed}
\usepackage{lipsum}
\usepackage{comment}
\usepackage{multicol}

\usepackage[ruled]{algorithm}
\usepackage[capitalise,nameinlink]{cleveref}
\usepackage{aliascnt}
\usepackage{thmtools, thm-restate}

\usepackage{xcolor}
\usepackage{graphicx}
\usepackage{subcaption}
\usepackage{tikz}
\usetikzlibrary{fit,shapes.geometric}
\newcommand{\diagramlabel}[1]{\vphantom{#1}\smash{#1}}

\usepackage[letterpaper,top=1in,bottom=1in,left=1in,right=1in]{geometry}

\usepackage{newpxtext}
\usepackage[varg,bigdelims]{newpxmath}
\usepackage[scr=rsfso]{mathalfa}
\usepackage{bm}
\let\mathbb\varmathbb
\usepackage{microtype}
\usepackage{fancyhdr}

\allowdisplaybreaks
\definecolor{lColor}{HTML}{CA054D}
\definecolor{cColor}{HTML}{28965A}
\hypersetup{
    colorlinks=true,
    linkcolor=lColor,   %
    citecolor=cColor,   %
    urlcolor=blue,     %
    linktoc=page
}
\crefname{algocf}{Algorithm}{Algorithms}
\Crefname{algocf}{Algorithm}{Algorithms}
\crefname{algorithm}{Algorithm}{Algorithms}
\Crefname{algorithm}{Algorithm}{Algorithms}

\numberwithin{equation}{section}

\newtheorem{theorem}{Theorem}[section]
\newtheorem{definition}[theorem]{Definition}

\newtheorem{lemma}[theorem]{Lemma}

\newtheorem{claim}[theorem]{Claim}
\theoremstyle{definition}
\newtheorem{remark}[theorem]{Remark}
\theoremstyle{plain}
\newtheorem{fact}[theorem]{Fact}

\NewCommandCopy{\amsText}{\text}
\DeclareRobustCommand{\text}[1]{%
    \ifmmode
        \amsText{\upshape #1}%
    \else
        \amsText{#1}%
    \fi
}

\newcommand{\vc}{\mathbf{c}}

\newcommand{\vu}{\mathbf{u}}
\renewcommand{\vv}{\mathbf{v}}
\newcommand{\vw}{\mathbf{w}}
\newcommand{\vx}{\mathbf{x}}
\newcommand{\vy}{\mathbf{y}}

\newcommand{\uu}{\underline{u}}

\newcommand{\mG}{\mathbf{G}}

\newcommand{\mI}{\mathbf{I}}

\newcommand{\mK}{\mathbf{K}}

\newcommand{\mM}{\mathbf{M}}

\newcommand{\mP}{\mathbf{P}}

\newcommand{\mS}{\mathbf{S}}
\newcommand{\mT}{\mathbf{T}}

\newcommand{\mV}{\mathbf{V}}

\newcommand{\cm}{\mathbf{M}}

\newcommand{\cD}{\mathcal{D}}

\newcommand{\cM}{\mathcal{M}}

\newcommand{\cP}{\mathcal{P}}

\newcommand{\cR}{\mathcal{R}}

\newcommand{\N}{\mathbb{N}}
\newcommand{\R}{\mathbb{R}}

\newcommand{\ind}{\mathbbm{1}}
\newcommand{\e}{\ensuremath{\mathrm{e}}}

\newcommand{\wtilde}[1]{\widetilde{#1}}
\DeclareMathOperator*{\E}{\ensuremath{\mathbb{E}}}
\DeclareMathOperator*{\pE}{\ensuremath{\wtilde{\mathbb{E}}}}

\newcommand{\tr}{\ensuremath{\mathrm{Tr}}}

\newcommand{\sign}{\ensuremath{\mathrm{sign}}}

\newcommand{\aut}{\ensuremath{\mathrm{aut}}}

\newcommand{\val}{\ensuremath{\mathrm{val}}}
\newcommand{\cost}{\ensuremath{\mathrm{cost}}}

\newcommand{\poly}{\ensuremath{\mathrm{poly}}}
\newcommand{\polylog}{\ensuremath{\mathrm{polylog}}}
\def \poly {\mathrm{poly}}
\def \polylog {\mathrm{polylog}}
\newcommand{\otil}{\tilde{o}}

\newcommand{\rev}{\ensuremath{\mathrm{rev}}}
\newcommand{\TR}{\ensuremath{\mathrm{TR}}}
\newcommand{\BL}{\ensuremath{\mathrm{BL}}}
\newcommand{\dr}[1]{\ensuremath{\mathsf{d}_{#1}}}
\newcommand{\MatrixDimension}{\ensuremath{\mathsf{MatrixDimension}}}
\newcommand{\Ctype}{\mathord{\circ}}
\newcommand{\Stype}{\mathord{\square}}

\newcommand{\Fstatus}{\ensuremath{\mathsf{F}}\xspace}
\newcommand{\Mstatus}{\ensuremath{\mathsf{M}}\xspace}
\newcommand{\Lstatus}{\ensuremath{\mathsf{L}}\xspace}

%% file: abstract.tex
\begin{abstract}
    Overcomplete tensor decomposition is a canonical problem in statistical inference where one is given an order-\smash{$k$}  rank-\smash{$m$} tensor \smash{$\mT=\sum_{i=1}^m \vv_i^{\otimes k}$} with independent components \smash{$\vv_i\sim \{\pm1\}^n$}, and the goal is to recover \smash{$\vv_1,\dots,\vv_m$}.
    As in previous related work, we focus on the case of \smash{$k=3$} and \smash{$k=4$}.
    The best known polynomial-time algorithms succeed up to the ``spectral threshold'' of \smash{$m\asymp n^{k/2}$}, with matching hardness evidence.
    Although subexponential-time algorithms are known to surpass analogous thresholds in random CSP refutation~(Raghavendra, Rao, Schramm, 2017)  and  tensor PCA~(Wein, El Alaoui, Moore, 2019), it has remained unclear whether the same phenomenon occurs for tensor decomposition.
    We answer this question affirmatively, establishing a smooth time-rank tradeoff between the polynomial-time threshold of \smash{$n^{k/2}$} and the information-theoretic threshold of \smash{$n^{k-1}$}: for any \smash{$\ell \ll n$}, there is an \smash{$n^{\tilde{O}(\ell)}$}-time decomposition algorithm that succeeds as long as \smash{$m \ll n^{k/2}\ell^{k/2-1}$}.

    Our algorithm is based on polynomial maximization via the sum-of-squares hierarchy.
    Surprisingly, our analysis turns out to be substantially more intricate in the even case \smash{$k=4$}, where the noise asymptotically dominates the signal term once the rank \smash{$m$} exceeds the spectral threshold \smash{$n^{k/2}$}.
    We develop two novel techniques to address this challenge: (1) a joint analysis of signal and noise terms, showing that an additive advantage of only \smash{$1$} in the polynomial maximization objective -- a vanishing fraction of the noise \smash{$m/n^2 \gg 1$} -- can be amplified into strong correlation with a planted component; (2) norm bounds with sharp leading constants for polynomial random matrices and their linear combination, crucially exploiting the non-trivial overlap of their top eigenspaces.

\end{abstract}

%% file: intro.tex
\section{Introduction}
\label{sec:intro}

Tensor decomposition is a fundamental problem in statistics, machine learning, and theoretical computer science~\cite{hk13,ana-etal15,bks15,mss16,rsg17,sid-etal17,bm20}.
Given all the entries of an order-\smash{$k$} tensor

\begin{equation*}
    \mT=\sum_{i=1}^{m}\vv_i^{\otimes k},
    \qquad \text{ where } \vv_1,\ldots,\vv_m\in\mathbb R^n \, ,
\end{equation*}

the goal is to recover the rank-one components \smash{$\vv_i$}, up to the natural symmetries of the problem.
Tensor-decomposition methods also underlie algorithms for dictionary learning, topic modeling, and learning mixtures of spherical Gaussians.
Without assumptions on the components, tensor decomposition faces fundamental computational obstacles: computing the rank of a general third-order tensor is NP-hard~\cite{has90,hl13}.
These limitations motivate studying decomposition under smoothed or random input models.

For third-order tensors satisfying certain algebraic non-degeneracy conditions, recent work gives polynomial-time decomposition algorithms for \smash{$m \le (2-\varepsilon)n$}~\cite{koi25,kmw25}.
A complementary line of work studies the problem through the lens of smoothed analysis, where the seminal work of~\cite{bcmv14} shows that suitable tensor products of the perturbed components are robustly linearly independent, yielding efficient decomposition algorithms for \smash{$m\lesssim n^{\lfloor (k-1)/2\rfloor}$}.
For fourth-order tensors, subsequent work raises this threshold to \smash{$m\lesssim n^2$}~\cite{mss16}.

Better results are known when the components themselves are random.
For \smash{$k=3$}, a sequence of sum-of-squares and spectral algorithms recovers the decomposition in polynomial time up to \smash{$m\ll n^{3/2}$} when each component is an independent standard Gaussian vector~\cite{bks15,agj15,gm15,mss16,hsss16,agj17,ss17,hss19,kp20,din-etal22,mw23}.
Although this threshold has been formally established in the literature primarily for third- and fourth-order tensors, it is folklore that polynomial-time algorithms succeed up to the threshold \smash{$m\asymp n^{k/2}$}, for any fixed order \smash{$k \ge 3$}.
On the other hand, lower bounds in the low-degree polynomial framework suggest that going beyond \smash{$ n^{k/2}$} would require super-polynomial time~\cite{wei23}.
This barrier recurs across closely related problems, such as tensor PCA and random CSP refutation~\cite{mr14,hss15,aow15,hop-etal17,rrs17,agk21,hkm23,gkm24,wem25,kx26,cdx26}, and is often referred to as the \emph{spectral threshold}.
This connection is not merely coincidental: at a high level, the spectral algorithms underlying these results revolve around certifying bounds on the injective norm of random tensors.

In the setting of random CSP refutation, Raghavendra, Rao, and Schramm~\cite{rrs17} address the question of going beyond the spectral threshold in subexponential time by establishing a smooth tradeoff between the running time and the clause density.
Recent advances based on the Kikuchi hierarchy have led to a cleaner proof strategy to obtain smooth time-threshold tradeoffs for random CSP refutation and tensor PCA~\cite{hkm23,gkm24,wem25,kx26}.

Even though random CSP refutation, tensor PCA, and tensor decomposition are closely related, we are not aware of any work that gives an algorithmic understanding of tensor decomposition beyond the spectral threshold.
Motivated by this, we ask the following question.
\begin{center}
    \fbox{\parbox{0.9\linewidth}{%
        \vspace*{8pt}
        \centering\itshape
        Can subexponential running time overcome \\ the spectral threshold of \smash{$n^{k/2}$} for tensor decomposition?
        \par\vspace*{8pt}
    }}
\end{center}
In particular, we are interested in understanding how far beyond this threshold additional computation can take us.
Results in algebraic geometry establish the identifiability of the components for generic symmetric tensors of rank \smash{$m \lesssim n^{k-1}$}~\cite{cov17}, although these are not algorithmic arguments.
A simple degree-counting argument suggests that \smash{$m\asymp n^{k-1}$} is in fact the best upper bound one can hope to achieve, information theoretically.
This motivates the following more nuanced question.
\begin{center}
    \fbox{\parbox{0.9\linewidth}{%
        \vspace*{6pt}
        \centering\itshape
        Is there a smooth tradeoff in the running time, from polynomial to exponential, \\interpolating between the spectral and information-theoretic thresholds?
        \par\vspace*{6pt}
    }}
\end{center}

In this work, we answer the questions above in the affirmative.
To state our main result, we write \smash{$f=\otil(g)$} to mean \smash{$f \le g/\log^C n$} for a sufficiently large constant \smash{$C>0$}, and use \smash{$\tilde{O}(\cdot)$} to suppress logarithmic factors in \smash{$n$}.
We adopt the convention that \smash{$\langle\cdot,\cdot\rangle$} denotes the normalized inner product, defined for \smash{$\vx,\vy\in\R^{\dim}$} by \smash{$\langle\vx,\vy\rangle \coloneqq \frac{1}{\dim }\vx^\top\vy$}.

\begin{theorem}[Main result]
    \label{thm:tensor-decomposition-tradeoff}
    For any \smash{$k \in \{3,4\}$} and any \smash{$n,m,\ell$} such that \smash{$\ell= \otil(n)$} and \smash{$m=\otil(n^{k/2}\ell^{k/2-1})$}, there is an \smash{$n^{\tilde{O}(\ell)}$}-time algorithm that, given as input the entries of a tensor \smash{$\mT = \sum_{i=1}^m \vv_i^{\otimes k}$} where each \smash{$\vv_i$} is sampled independently and uniformly from \smash{$\{\pm 1\}^n$}, outputs vectors \smash{$\hat{\vv}_1,\dots, \hat{\vv}_m \in \{\pm 1\}^n$} such that with high probability one has \smash{$\langle \hat{\vv}_i,\vv_{i}\rangle \ge 1-\otil(1)$} for all \smash{$i \in [m]$}\footnote{Technically, the guarantee is that there is a permutation \smash{$\pi:[m]\to[m]$} such that \smash{$\langle \hat{\vv}_{\pi(i)},\vv_{i}\rangle \ge 1-\otil(1)$} for all \smash{$i \in [m]$}. If \smash{$k$} is even, we relax the guarantee to \smash{$|\langle \hat{\vv}_{\pi(i)},\vv_{i}\rangle| \ge 1-\otil(1)$}, since  flipping the sign of \smash{$\vv_i$} would yield the same tensor.}.
\end{theorem}

Our algorithm is based on polynomial maximization within the sum-of-squares hierarchy, inspired by~\cite{gm15,bks15,mss16}.
Our analysis relies on certifiable bounds for certain random polynomials.
Although this strategy has been used successfully for related problems~\cite{hkm23,gkm24,kx26}, our setting gives rise to an entirely new set of challenges, which we elaborate on in the next sections.

Interestingly, the tradeoff between \smash{$\ell$} and \smash{$m$} that we achieve follows the exact same form, with an appropriate reparametrization, as in random CSP refutation~\cite{hkm23,gkm24} and tensor PCA~\cite{wem25,kx26}.
In light of the low-degree polynomial hardness result~\cite{wei23}, our result, sitting well within the low-degree polynomial framework, highlights the fine-grained interplay between degree lower bounds and the signal-to-noise ratio, an aspect that may be easily overlooked.
\begin{remark}\label{rmk:low-degree-lower-bound}
    Existing low-degree polynomial lower bounds for (an appropriately suited variant of) tensor decomposition with Rademacher components establish that degree-\smash{$\ell$} polynomials fail once \smash{$m \gtrsim n^{k/2} \ell^{k+4}$}~\cite{wei23} for all \smash{$k \ge 3$}.
    In the limited regime of \smash{$\ell \le n^{1/3}$}, a commercial AI model managed to improve this lower bound\footnote{The natural language proof along with its Lean certificate, both AI-generated, can be found at \url{https://github.com/davidemazzali/tensor-decomp-lowdeg-lb}. We do not claim credit for this result. For more details, see the AI statement at the end of this paper.} to essentially match \Cref{thm:tensor-decomposition-tradeoff}: for \smash{$k=3,4$}, degree-\smash{$\ell$} polynomials fail once \smash{$m \gtrsim n^{k/2} \ell^{k/2-1}$}.
\end{remark}

For simplicity of presentation, we make the following three choices in our work: (1) we focus on third- and fourth-order tensors rather than general order \smash{$k$}, (2) we consider Rademacher components rather than Gaussian components, and (3) in the rounding scheme, instead of~\cite{mss16} we use~\cite{gm15}, which, due to its quasi-polynomial running time, introduces logarithmic factors in the exponent.
We believe that each of these choices can be generalized appropriately.

\paragraph{Organization.}
In \Cref{sec:overview-approach}, we give an overview of our overall approach based on polynomial maximization, and discuss the different challenges we encounter in controlling signal and noise terms for odd- and even-order tensors.
In \Cref{sec:overview-spiders}, we describe, in a simplified setting, the main ideas behind our norm bounds with sharp leading constants, which are needed in the analysis for fourth-order tensors.
In \Cref{sec:prelims}, we introduce useful notation and background.
In \Cref{sec:framework}, we outline our algorithm and common meta-analysis for both third- and fourth-order tensors.
In \Cref{sec:analysis-fourth-order} and \Cref{sec:analysis-third-order}, we prove \Cref{thm:tensor-decomposition-tradeoff} for \smash{$k=4$} and \smash{$k=3$}, respectively.

%% file: overview_poly_max.tex
\section{Overview of the Polynomial Maximization Approach: Signal vs Noise}
\label{sec:overview-approach}

We begin this overview by taking a brief detour through tensor PCA, which heuristically suggests a smooth time-rank tradeoff for tensor decomposition via the polynomial maximization perspective.
In tensor PCA, one is given a tensor of the form \smash{$\mT=\lambda \vv^{\otimes k}+\mG$}, where \smash{$\|\vv\|_{L_2}^2=1$} and \smash{$\mG\sim\N(0,\mI_n)$}.
Returning to tensor decomposition, fix a component \smash{$\vv_i$} and formally single it out as \smash{$\mT=\vv_i^{\otimes k}+\sum_{j\neq i}\vv_j^{\otimes k}$}.
After rescaling by \smash{$m^{-1/2}$}, so that the noise term \smash{$\sum_{j\neq i}\vv_j^{\otimes k}$} has variance comparable to that of \smash{$\mG$} in a tensor PCA instance, we obtain
\begin{equation*}
    \frac{1}{\sqrt m}\mT= {\frac{1}{\sqrt m}\vv_i^{\otimes k}} +{\frac{1}{\sqrt m} \sum_{j\neq i}\vv_j^{\otimes k}} \, .
\end{equation*}
Thus, temporarily setting aside the fact that our noise  \smash{$\sum_{j\neq i}\vv_j^{\otimes k}$} is not distributed as \smash{$\mG\sim\N(0,\mI_n)$}, if we regard \smash{$\vv_i$} as the planted spike, the effective tensor PCA signal strength is \smash{$\lambda=m^{-1/2}$}.
It is known, in the setting of tensor PCA, that additional running time allows one to prove stronger certifiable bounds on the noise, leading to a better threshold.
More specifically, the level-\smash{$\ell$} tensor PCA threshold from~\cite{bha-etal17,wem25} is \smash{$ \lambda_\ell \asymp n^{-k/4}\ell^{1/2-k/4} $}.
Solving for \smash{$m$} therefore predicts a threshold of \smash{$ m \lesssim n^{k/2}\ell^{k/2-1} $}.
Equipped with an educated guess about what the right time-rank tradeoff should be, we delve into our approach.

\subsection{Warm-Up with Third-Order Tensors}
\label{subsec:third-order-warmup}
Among various prior approaches below the spectral threshold, we focus on the polynomial maximization framework within the sum-of-squares hierarchy initiated by Ge and Ma~\cite{gm15}, and made polynomial-time in~\cite{mss16}.
Our starting point is the tensor injective norm polynomial
\begin{equation*}
        p(\vx)\coloneqq\langle \mT,\vx^{\otimes k}\rangle
    =\sum_{i=1}^{m}\langle \vv_i,\vx\rangle^k \, .
\end{equation*}
The guiding idea of tensor decomposition via polynomial maximization is that the vectors attaining the tensor injective norm of \smash{$\mT$}, i.e., the maximizers of \smash{$p$}, are highly correlated with the planted components \smash{$\vv_1,\dots,\vv_m$}.
As a thought experiment, let us consider \smash{$k=3$}.
Evaluating \smash{$p$} at \smash{$\vx=\vv_i$}, we have \smash{$p(\vv_i)={\langle \vv_i,\vv_i\rangle^3} +{\sum_{j\neq i}\langle \vv_j,\vv_i\rangle^3}$}, where we treat the first term as \emph{signal} and the other as \emph{noise}.
For \smash{$\vv_i$} to be a maximizer of \smash{$p$}, it would appear necessary to have the signal dominate the noise.
The signal term is simply \smash{$1$} when we work with Boolean vectors normalized to have unit norm.
On the other hand, for \smash{$j\neq i$}, we have \smash{$ |\langle \vv_i, \vv_j\rangle^3| \lesssim 1/n^{3/2}, $} so the triangle inequality shows that the noise term has magnitude \smash{$m/n^{3/2}$}.
Comparing this term with the signal gives \smash{$ m/n^{3/2}\ll 1, $} recovering the familiar spectral threshold of \smash{$m\ll n^{3/2}$}.

Intriguingly, a closer look at the above calculation already suggests a possible route for improvement.
The triangle-inequality estimate is quite loose: the cross term is a sum of \smash{$O(m)$} mean-zero random variables and should therefore exhibit substantial cancellation.
At a fixed planted component \smash{$\vv_i$}, this suggests a noise scale of only \smash{$ \sqrt{m/n^3}\ll 1, $} which naively predicts a scale of \smash{$m\asymp n^3$}, far beyond the spectral threshold.

Although this heuristic is overly optimistic, it does suggest that polynomial maximization does not fundamentally break down at \smash{$m\asymp n^{3/2}$}.
Even above the spectral threshold, the signal from a planted component may continue to dominate the noise from the cross terms.
We make this discussion more concrete by briefly outlining the strategy of~\cite{gm15}.

\paragraph{The Ge-Ma algorithm.}
At its core, the approach of~\cite{gm15} solves the sum-of-squares relaxation of the following system of polynomial inequalities in variables \smash{$\vx = (x_u)_{u \in [n]}$}.

\begin{equation}
    \label{eq:program-odd}
    \cP = \begin{cases}
        \langle \mT, \vx^{\otimes k} \rangle \ge 1-o(1) \, , \\
        x_u^2 = 1\,, \forall \, u \in [n]\,.
    \end{cases}
\end{equation}
The idea is to have a sum-of-squares proof that \smash{$\cP$} implies bounds on higher moments of \smash{$\mT$}.
Concretely, define the polynomial
\begin{equation*}
    R_{t}(\vx) =\sum_{i \in [m]} \langle \vv_i,\vx\rangle^{t} \, .
\end{equation*}
If we could prove, via a sum-of-squares derivation, that \smash{$\cP$} implies
\begin{equation}
    \label{eq:rounding-moment-bounds}
    R_{2k}(\vx)\ge 1-o(1) \quad \text{ and } \quad   R_{2k-2}(\vx)\le 1+o(1) \, ,
\end{equation}
then H\"{o}lder's inequality gives
\begin{equation*}
    \max_{i \in [m]} \langle \vv_i,\vx\rangle^2 \ge \frac{R_{2k}(\vx)}{R_{2k-2}(\vx)} \ge 1-o(1) \, .
\end{equation*}
Using the rounding algorithm of~\cite{bks15}, we can make the above H\"{o}lder step algorithmic: given any degree-\smash{$\tilde{O}(1)$} pseudoexpectation \smash{$\pE[\cdot]$} satisfying Eq.~\eqref{eq:rounding-moment-bounds}, we can sample a vector \smash{$\hat{\vv}$} that has inner product at least \smash{$1-o(1)$} with one of the \smash{$\vv_i$}'s.
Both in the setting of Ge and Ma and in ours, the challenge then reduces to proving Eq.~\eqref{eq:rounding-moment-bounds}, which we discuss next.

\paragraph{Bounds on \smash{$R_{t}(\vx)$}.}
We again turn our focus to \smash{$k=3$}, as in~\cite{gm15}.
Their idea is to use two simple applications of Cauchy-Schwarz, for \smash{$t=3,4$}:
\begin{equation}
    \label{eq:moment-signal-noise-bound}
    \begin{aligned}
        \Bigl(\sum_{i}\langle \vv_{i},\vx\rangle^{t}\Bigr)^{2} &\leq \underbrace{\sum_{i}\,\langle \vv_{i},\vx\rangle^{2t-2}}_{\text{Signal: }R_{2t-2}(\vx)}  + \underbrace{\sum_{i\neq j} \langle \vv_{i},\vv_{j}\rangle\langle \vv_{i},\vx\rangle^{t-1} \langle \vv_{j},\vx\rangle^{t-1}}_{\text{Noise: }h_{2t-2}(\vx)} \, .
    \end{aligned}
\end{equation}
Their analysis then relies on two key ingredients: (1) the value of the left-hand side for \smash{$t=3$} is large under the sum-of-squares program \smash{$\cP$} (see Eq.~\eqref{eq:program-odd}), thanks to the first constraint; (2) the noise term \smash{$h_{2t-2}(\vx)$} can be \emph{certifiably} upper-bounded by a lower-order term.
Then, combining (1) and (2) with Eq.~\eqref{eq:moment-signal-noise-bound} for both \smash{$t=3,4$} gives \smash{$R_6(\vx) \ge 1-o(1)$} and \smash{$R_4(\vx) \le 1+o(1)$}.
It is in the bounds on \smash{$h_{4}(\vx)$} that there is room for improvement: the certifiable bounds of~\cite{gm15} are only strong enough to handle $\smash{m \ll n^{k/2}}$ components.
This raises the following question: can additional running time yield sharper certifiable bounds on \smash{$h_{4}(\vx)$}?

\paragraph{Bounds via Kikuchi lifts.}
We prove sharp bounds on the value of \smash{$h_{4}(\vx)$} via spectral certificates from level-\smash{$\ell$} Kikuchi lifts.
Our key technical contribution for \smash{$k=3$} is to bound the spectral norm of the level-\smash{$\ell$} Kikuchi lift \smash{$K_{\ell}(h_{4}(\vx))$} via the trace method.
This requires combining techniques developed for proving sharp concentration bounds for polynomial random matrices~\cite{amp21,kpx24, px25} with ideas arising from the Kikuchi hierarchy~\cite{hkm23,gkm24, km24}.
Even though a simpler version of this idea appears in~\cite{px25}, the complex structure of \smash{$h_{4}(\vx)$} makes the analysis significantly more involved than for the i.i.d. Gaussian noise tensor in PCA.
The language of graph matrices~\cite{amp21} allows us to productively understand the dependency patterns in the Kikuchi lifts of \smash{$h_{4}(\vx)$}.
We refer the reader to \Cref{sec:analysis-third-order} for more details.
As suggested by the example of tensor PCA, it is not too surprising that one can employ the level-\smash{$\ell$} Kikuchi hierarchy to certify bounds on \smash{$p(\vx)$} for polynomial maximization at \smash{$k=3$}.
We next discuss how this general paradigm faces challenges in the case \smash{$k=4$}.

\subsection{Challenges for Fourth-Order Tensors}
\label{subsec:fourth-order-challenges}

In retrospect, the case of even-order tensors better exposes the folklore barrier to beating the spectral threshold for overcomplete tensor decomposition.
This is particularly striking because even-order tensors are typically viewed as more tractable than odd-order tensors.

\paragraph{Noise strikes back beyond the spectral threshold.}
For \smash{$k=4$}, the strategy outlined in~\Cref{subsec:third-order-warmup} appears to break down completely.
Indeed, if we define \smash{$\mu \coloneqq \E\langle \vv_i , \vv_j\rangle^4 =\frac{3}{n^2}(1+o(1))$}, then evaluating the polynomial at \smash{$\vv_i$} gives
\begin{equation*}
    p(\vv_i)
    =
    \langle \vv_i,\vv_i\rangle^4 +
    \sum_{j\neq i}\langle \vv_j,\vv_i\rangle^4 \approx 1 +  (m-1)\mu \, .
\end{equation*}
The crucial difference with the case of \smash{$k=3$} is that the cross terms \smash{$\langle \vv_j,\vv_i\rangle^3$} have zero mean, while the cross terms \smash{$\langle \vv_i , \vv_j\rangle^4$} have expectation \smash{$\mu \approx {3}/{n^2} >0$} and one can no longer exploit cancellations.
In particular, the noise term has an aggregate scale \smash{$\approx (m-1)/n^2$}.
Hence, in our regime of interest where \smash{$m\gg n^2$}, we have \smash{$m/n^2\gg 1$}: the noise dominates the signal term.%

\paragraph{A new hope: amplifying the needle in a haystack.}
Although the preceding signal term no longer dominates, this barrier does not rule out the polynomial maximization approach.
In particular, we show that despite the potential blow-up of \smash{$p(\vv_i)$}, the maximizers of \smash{$p(\vx)$} are again approximately the underlying components \smash{$\vv_1,\dots,\vv_m$}, analogously to what we expect of \smash{$p(\vx)$} below the spectral threshold.

Our key observation is that the noise term concentrates at each planted component.
With high probability, simultaneously for all \smash{$i\in[m]$}, we have
\begin{equation*}
    \sum_{j\neq i}\langle \vv_j,\vv_i\rangle^4
    =(m-1)\mu
    +O\!\left(\frac{\sqrt{m\log n}}{n^2}\right) \, .
\end{equation*}
In our regime \smash{$n^2\ll m\ll n^3$}, the error is \smash{$o(1)$}, and hence \smash{$p(\vv_i)=1+m\mu+o(1)$}.
In this case, when \smash{$\vx$} aligns with one of the signal terms   \smash{$\vv_i$}, the extra term \smash{$\langle \vv_i, \vx\rangle^4$}  will pick up a bonus contribution of \smash{$1$}, thereby producing an ``approximate'' global maximizer provided \smash{$1 \gg \sqrt{m}/n^2 $}, which holds in our regime of interest \smash{$n^2 \ll m \ll n^3$}.
This observation allows us to tighten the constraint system \smash{$\cP$} defined in Eq.~\eqref{eq:program-odd} as follows.

\begin{equation}
    \label{eq:program-even}
    \cP = \begin{cases}
        \langle \mT, \vx^{\otimes k} \rangle \ge 1+m\mu-o(1) \, , \\
        x_u^2 = 1\,, \forall \, u \in [n]\,.
    \end{cases}
\end{equation}

Thus, each planted component achieves an additive advantage of value \smash{$1$}.
The challenge then rests in leveraging and ultimately amplifying this additive advantage, since \smash{$1-\mu \approx 1-1/n^2$} is a lower-order term of the objective \smash{$\langle \mT, \vx\rangle$}, which scales as \smash{$m\mu \approx m/n^2 \gg 1$} in both the planted and noisy cases.

\subsection{Toward a Non-Uniform Cross Term Bound}
With our newly found hope to make polynomial maximization work also for \smash{$k=4$}, we want to again pursue the strategy of~\cite{gm15} outlined in \Cref{subsec:third-order-warmup}.
In other words, we would like to have a sum-of-squares proof that the program \smash{$\cP$} implies \smash{$R_{2k}(\vx) \ge 1-o(1)$} and \smash{$R_{2k-2}(\vx) \le 1+o(1)$} (see Eq.~\eqref{eq:rounding-moment-bounds}).
The latter can actually be borrowed from our analysis in the case of \smash{$k=3$}, which as a by-product gives the upper bound \smash{$R_6(\vx) \le 1+o(1)$}.
Our focus is then on deriving
\begin{equation}
    \label{eq:eighth-moment-lower-bound}
    R_8(\vx) = \sum_{i} \langle \vv_i,\vx\rangle^8 \ge 1-o(1)
\end{equation}
from \smash{$\cP$}.
To do so, we first define the following polynomial, which should be thought of as the polynomial of dominant terms in our analysis.
\begin{definition}
    \label{def:spider-poly}
    Denoting \smash{$\vv_i[S]=\prod_{u\in S}\vv_i[u]$} and \smash{$\vx[S]=\prod_{u\in S}\vx[u]$}, we define the following polynomial for \smash{$r\in\{4,8\}$}:
    \begin{equation*}
        s_r(\vx)\coloneqq\frac{1}{\binom{n}{r}}
        \sum_{i\in[m]}\sum_{\substack{S\subseteq[n]\\|S|=r}}\vv_i[S]\vx[S] \, .
    \end{equation*}
\end{definition}
Note that this normalization ensures that the contribution of component \smash{$i$} to \smash{$s_d(\vv_i)$} is equal to \smash{$1$}.
In our regime, the lower-degree terms in the multilinear expansion of \smash{$p$} can be controlled to give
\begin{equation*}
    p_4(\vx)= s_4(\vx)+m\cdot\frac{3}{n^2}+o(1) \, .
\end{equation*}
Crucially, the \smash{${3}/{n^2}$} factor above matches, up to negligible terms, the value of \smash{$\mu = \E\langle v_i,v_j\rangle^4$} that we discussed in \Cref{subsec:fourth-order-challenges}.
Thus, the first constraint in the system \smash{$\cP$} as defined in Eq.~\eqref{eq:program-even}, i.e., \smash{$p(\vx)=\langle \mT, \vx^{\otimes k} \rangle \ge 1+m\mu-o(1)$}, implies
\begin{equation}
    \label{eq:lower-bound-s4}
    \pE s_4(\vx)\geq 1-o(1) \, .
\end{equation}
A separate moment comparison allows us to transfer a lower bound on \smash{$s_8$} to the ordinary eighth moment \smash{$R_8$}.

\begin{claim}
    \label{claim:r8-s8-comparison}
    If \smash{$m=o(n^3)$}, then for any pseudoexpectation of degree at least eight satisfying the Boolean constraints we have
    \begin{equation*}
        \pE R_8(\vx)\geq (1-o(1)) \pE s_8(\vx) +o(1)
        \,.
    \end{equation*}
\end{claim}
\begin{proof}[Proof sketch]
    The degree-eight multilinear component of \smash{$R_8$} consists precisely of the terms with eight distinct indices.
    Hence,
    \begin{equation*}
        R_8(\vx)=\frac{8!\binom{n}{8}}{n^8}s_8(\vx)+E_{\leq6}(\vx) \, ,
    \end{equation*}
    where \smash{$E_{\leq6}$} collects the remaining terms that can be shown to be of lower order.
    We complete the proof by observing \smash{$8!\binom{n}{8}/n^8=1-O(1/n)$} and verifying \smash{$\|E_{\leq 6}\|_{sp} =o(1)$}.
\end{proof}

A natural first attempt to lower bound \smash{$s_8(x)$} is to square \smash{$s_4(x)$}.
Its square contains the desired eighth-degree contribution, but also products involving distinct components.
In particular, consider the cross terms
\begin{equation*}
    \textsf{cross}(\vx)\coloneqq \sum_{i\neq j} \frac{1}{\binom{n}{4}\binom{n}{4}}  \sum_{\substack{S,T\subseteq [n] \\ |S|=|T|=4\\ S\cap T=\emptyset } } \vv_i[S] \vv_j[T] \vx[S\cup T] \, .
\end{equation*}

One can verify that
\begin{equation*}
    \refstepcounter{equation}\tag{\theequation}
    \label{eq:s4-squared-decomp}
    \begin{aligned}
        s_4^2(\vx) = s_8(\vx) + \textsf{cross}(\vx) +o(1)    \,.
    \end{aligned}
\end{equation*}

If we could certify \smash{$\textsf{cross}(\vx)\leq o(1)$} uniformly over \smash{$x$}, then
\begin{equation*}
    \pE s_8(\vx) \geq\pE s_4^2(\vx)-o(1)
    \geq\pE[s_4(\vx)]^2-o(1)\geq 1-o(1) \, .
\end{equation*}
However, this bound is too strong, especially for a vector that is partially aligned with multiple planted components.\footnote{Concretely, consider \smash{$\vx[u]=\operatorname{sign}(\vv_1[u]+\vv_2[u])$} coordinate-wise, with \smash{$\operatorname{sign}(0)=1$}. With high probability, this vector has normalized inner product \smash{$1/2+o(1)$} with each of \smash{$\vv_1$} and \smash{$\vv_2$}. The two ordered cross terms involving these components therefore contribute \smash{$1/128+o(1)$}, while the remaining cross terms contribute \smash{$o(1)$} in our parameter regime. Thus, \smash{$\textsf{cross}(\vx)=1/128+o(1)$}.} Our key observation here is that the squaring argument is lossy, and we may instead consider the expansion of \smash{$s_4(\vx)$} around the candidate maximum \smash{$1$}: we write
\begin{equation*}
    s_8(\vx) + \textsf{cross}(\vx)= s_4^2
    =2s_4(\vx)-1+ (s_4(\vx)-1)^2
    \geq1+(s_4(\vx)-1)^2\,,
\end{equation*}
up to \smash{$o(1)$} additive errors throughout.
Our crucial idea is that the additional term \smash{$(s_4(\vx)-1)^2$} provides extra slack to absorb the troublesome cross terms.
Concretely, it suffices to certify the non-uniform bound
\begin{equation*}
    \textsf{cross}(\vx)\leq(s_4(\vx)-1)^2+o(1)
\end{equation*}
on the Boolean cube.
This bound allows non-negligible cross terms when \smash{$s_4(\vx)$} is away from \smash{$1$}, capturing our observation that the cross terms can indeed be large, while still being sufficient to lower bound \smash{$s_8$}.
Substituting the definition of \smash{$\textsf{cross}(\vx)$} and expanding the square on the right-hand side with~Eq.~\eqref{eq:s4-squared-decomp} yields our final target: a certificate of
\begin{equation*}
    \refstepcounter{equation}\tag{\theequation}
    \label{eq:spider-polynomial-bound}
    \begin{aligned}
        2s_4(\vx) - s_8(\vx) \le 1+o(1)
        \qquad\text{for all }\vx\in\{\pm 1 \}^n   \,.
    \end{aligned}
\end{equation*}
Together with \smash{$\pE[s_4(\vx)]\geq1-o(1)$} from Eq.~\eqref{eq:lower-bound-s4}, this certificate gives \smash{$\pE[s_8(\vx)]\geq1-o(1)$}.
Together with \Cref{claim:r8-s8-comparison}, we then obtain the desired lower bound on \smash{$\pE[R_8(\vx)]$} (see Eq.~\eqref{eq:eighth-moment-lower-bound}).
In the next section we outline our approach for proving Eq.~\eqref{eq:spider-polynomial-bound}.

%% file: overview_spiders.tex
\section{Overview of Our Sharp Matrix Bound: a Fight of Two Spiders}
\label{sec:overview-spiders}

We now turn to the main spectral challenge: establishing the certificate in~Eq.~\eqref{eq:spider-polynomial-bound}.
Both \smash{$s_4$} and \smash{$s_8$} admit natural matrix representations \smash{$\mS_4, \mS_8$} through the Kikuchi hierarchy.
The difficulty is to obtain a bound with leading constant \smash{$1$} for the linear combination \smash{$2\mS_4-\mS_8$}.
Since each matrix has spectral norm \smash{$1+o(1)$}, this in turn requires understanding how the two matrices interact, beyond bounding their norms separately.

\subsection{Why a Sharp Spectral Bound Is Needed}\label{subsec:overview-sharp-bound}
For starters, it is fairly standard to note that \smash{$s_4(\vx), s_8(\vx)$} can both be encoded via a \smash{$\binom{n}{\ell }\times \binom{n}{\ell }$} matrix for any \smash{$\ell\geq 4$} from the Kikuchi hierarchy.

\begin{definition}[Normalized spider matrices]
    \label{def:k4-normalized-spider-matrices}
    For any \smash{$\ell\ge 4$} and \smash{$r \in \{4,8\}$}, let \smash{$\dr{r}$} be the degree of the generalized Johnson scheme \smash{$J(n,\ell,\ell-r/2)$}, i.e. \smash{$ \dr{r}\coloneqq\binom{\ell}{r/2}\binom{n-\ell}{r/2}$}.
    Then, we define \smash{$\mS_{r}$} to be the matrix with rows and columns indexed by \smash{$U,V\in\binom{[n]}\ell$} given by
    \begin{equation*}
        \mS_{r}[U,V]
               \coloneqq\frac{\mathbf1\{|U\mathbin\triangle V|=r\}}
                            {\dr{r}}
                            \sum_{i=1}^m\vv_i[U\triangle V]\,.
    \end{equation*}
\end{definition}
We refer to \smash{$\mS_4$} and \smash{$\mS_8$} as \emph{spider matrices}, inspired by their diagrammatic representations in the language of \emph{graph matrices}~\cite{amp21}.
Throughout this paper, we refer to elements \smash{$i \in [m]$} as square vertices and to elements \smash{$u \in [n]$} as circle vertices.
This distinction is represented pictorially in the figure below: the left and right sets of circles represent \smash{$U$} and \smash{$V$} from \Cref{def:k4-normalized-spider-matrices}, which are subsets of \smash{$[n]$}, while the middle square vertex represents the summation over \smash{$i \in [m]$}.
Similar matrices also arise in prior work~\cite{gho-etal20,dkpp24}, albeit in different contexts.

\tikzset{
    walk diagram/.style={x=1cm, y=1cm, font=\small, line width=0.7pt,
        walk vertex/.style={draw=black, fill=white, inner sep=1pt, minimum size=5.5mm},
        walk circle/.style={walk vertex, circle},
        walk square/.style={walk vertex, rectangle},
        shared circle/.style={walk circle, fill=black!5},
        walk boundary/.style={draw=black!35, line width=0.8pt},
        identification/.style={draw=black!55, densely dashed, line width=0.6pt}
    }
}

\begin{figure}[ht!]
    \phantomcaption\label{fig:normalized-spider-matrices}
    \centering
    \newcommand{\spiderpanel}[1]{%
        \begin{tikzpicture}[walk diagram,
            walk vertex/.append style={minimum size=3.3mm, inner sep=0pt}]
            \path[use as bounding box] (-0.48,-1.47) rectangle (6.68,1.95);
            \pgfmathsetmacro{\boundaryradius}{0.22*(#1-1)+0.32}
            \foreach \legs/\active/\offset in {4/2/0,8/4/3.9} {
                \begin{scope}[xshift=\offset cm]
                    \node at (1.15,1.75) {\diagramlabel{$\mS_{\legs}$}};
                    \foreach \x in {0,2.3}
                        \draw[walk boundary] (\x,0) ellipse[x radius=0.45cm, y radius=\boundaryradius cm];
                    \node[walk square] (hub) at (1.15,{0.22*(#1-\active)}) {};
                    \foreach \row in {1,...,#1} {
                        \pgfmathsetmacro{\rowheight}{0.22*(#1+1-2*\row)}
                        \ifnum\row>\active\relax
                            \node[shared circle] (left) at (0,\rowheight) {};
                            \node[shared circle] (right) at (2.3,\rowheight) {};
                            \draw[identification] (left) -- (right);
                        \else
                            \node[walk circle] (left) at (0,\rowheight) {};
                            \node[walk circle] (right) at (2.3,\rowheight) {};
                            \draw (left) -- (hub) -- (right);
                        \fi
                    }
                \end{scope}
            }
        \end{tikzpicture}%
    }
    \begin{subfigure}[b]{0.48\textwidth}
        \centering
        \spiderpanel{4}
        \caption{\smash{$\mS_4$} and \smash{$\mS_8$} with \smash{$\ell =4$}}
    \end{subfigure}\hfill
    \begin{subfigure}[b]{0.48\textwidth}
        \centering
        \spiderpanel{6}
        \caption{\smash{$\mS_4$} and \smash{$\mS_8$} with \smash{$\ell =6$}}
    \end{subfigure}
\end{figure}
\vspace{1em}

One can easily check that quadratic forms of \smash{$\mS_4$} and \smash{$\mS_8$} indeed correspond to the polynomials \smash{$s_4(\vx)$} and \smash{$s_8(\vx)$} in a precise sense.

\begin{fact}
    For any \smash{$\vx\in\{\pm1\}^n$}, define \smash{$\vx^{\circledcirc\ell}\in\R^{\binom{n}{\ell}}$} by \smash{$ \vx^{\circledcirc\ell}[U] \coloneqq {\vx[U]}$} for each \smash{$U\in\binom{[n]}{\ell}$}.
    Then, for \smash{$r \in\{4,8\}$} one has
    \begin{equation*}
        \langle \vx^{\circledcirc\ell},
        \mS_r\,\vx^{\circledcirc\ell} \rangle
        =s_r(\vx) \, .
    \end{equation*}
\end{fact}

For concreteness, consider the basic case \smash{$\ell=4$}, which already exhibits the main spectral challenges.
Using the matrix representation above, we seek the certificate
\begin{equation*}
    2\mS_4-\mS_8 \preceq (1+o(1))\mI \, ,
\end{equation*}
where \smash{$\preceq$} denotes the Loewner order on operators.
It therefore suffices to establish the spectral-norm bound
\begin{equation} \label{eq:spider-matrix-norm-bound}
    \|2\mS_4-\mS_8\|\leq 1+o(1) \, .
\end{equation}

Obtaining the correct leading constant is delicate, even for random matrices with independent entries.
One might therefore hope to work with a centered matrix and prove \smash{$ \|2\mS_4-\mS_8-\mI\|_{sp}=o(1)$}, allowing some constant or polylogarithmic loss in the norm estimates.
However, such a naive transfer approach does not apply in our setting: both \smash{$\mS_4$} and \smash{$\mS_8$} have zero diagonal, so \smash{$2\mS_4-\mS_8-\mI$} has diagonal entries \smash{$-1$} and hence operator norm at least \smash{$1$}.
We therefore opt to analyze the spectral bound for \smash{$2\mS_4-\mS_8$} directly.

\paragraph{Comparison with prior work.}
Readers familiar with the literature will recognize the matrices in~\Cref{def:k4-normalized-spider-matrices} as the standard Kikuchi matrices for the corresponding polynomials.
Their use here is natural in light of recent advances based on the Kikuchi hierarchy for tensor PCA and random CSP refutation.
Our setting nevertheless presents several new challenges.
\begin{enumerate}
    \item \emph{Sharp leading constants.} Obtaining sharp spectral bounds for Kikuchi matrices has become a research direction in its own right.
        Bounds that are sharp up to constant factors, without extraneous logarithmic losses, were obtained for tensor PCA in~\cite{kx26}, and more recently for random CSP in~\cite{sh26}.
        Results that also achieve the correct leading constant remain more limited; see, for example,~\cite{ban-etal26}.
    \item \emph{Sharp bounds for linear combinations.} Our target further requires a sharp bound for a linear combination of polynomial random matrices, capturing cancellations that are lost under the triangle inequality.
        Recent works on polynomial random matrices~\cite{px26, dlcptx26} have made progress in this direction.
        However, these results rely on structures specific to the problems considered, and do not directly apply to higher levels of the Kikuchi hierarchy.
    \item \emph{More intricate correlations.} Existing analyses of Kikuchi matrices have primarily focused on settings in which each matrix entry is a degree-\smash{$1$} or degree-\smash{$2$} polynomial in the underlying random variables.
        By contrast, although our matrices inherit the usual Johnson-graph structure of Kikuchi lifts, their entries have substantially richer algebraic structure and exhibit more intricate correlations: for example, \smash{$\mS_4$} and \smash{$\mS_8$} have entries that are degree-\smash{$4$} and \smash{$8$} polynomials in the underlying random vectors \smash{$\vv_i$}.
\end{enumerate}

\paragraph{Roadmap for our sharp norm bounds.}

At a high level, similar to the long line of work on random matrices in the context of average-case algorithms and lower bounds, we employ the \emph{trace-moment method} to bound the spectral norm of \smash{$2\mS_4 - \mS_8$}.
In particular, our techniques can be viewed as bridging two worlds:
\begin{enumerate}
    \item We first study the single matrix \smash{$\mS_4$}.
        This identifies what makes the trace of these matrices large.
        Specifically, when we see the trace as a sum over walks in a graph as we shall do in the next section, \smash{$\mS_4$} highlights which steps in the walk account for non-negligible contributions to the trace:
        \begin{displayquote}
            Each step should use the same square vertex as the previous step; otherwise, the step can be viewed as a slack step of negligible value.
            \footnote{This statement holds component-wise in a walk on the Kikuchi graph. Since the walk may involve disjoint connected components, the previous step of a component is not necessarily the previous step in the walk. }
        \end{displayquote}
    \item To upgrade to a sharp bound for the linear combination, our crucial observation is that the \smash{$\mS_4, \mS_8$} matrices restricted to a single fixed square-vertex label (without the summation) may be viewed equivalently as Johnson graphs.
        Their shared eigenbasis reveals the cancellation responsible for the leading constant \smash{$1$}.

        Concretely,   we employ the diagram language of \emph{graph matrices} to rediscover the cancellation from the Johnson spectrum.
        This ultimately enables us to go beyond the restriction to a single square vertex in black-box results for the Johnson spectrum, and to account for the summation over the square vertices.
    \item Finally, we use a strategy similar to that proposed in~\cite{px26, dlcptx26} for matrices with candidate orthogonal polynomial bases to bridge these two viewpoints and establish the final bound for \smash{$2\mS_4-\mS_8$}.
        Although we do not work with an explicit orthogonal polynomial basis, the cancellation pattern we exploit resembles the three-term recurrence for the Eberlein polynomials describing the spectrum of a Johnson graph.
\end{enumerate}

\subsection{A Sharp Bound for \smash{$\mS_4$} Alone}
As a warm-up, we establish a sharp bound for \smash{$\mS_4$}.
Readers familiar with the language of graph matrices can see that the spectral norm of \smash{$\mS_4$} with \smash{$\ell=4$} is approximately \smash{$ \sqrt{n^2\max\{n^2,m\}}/n^2$}, which is much larger than our target bound of \smash{$1+o(1)$} for \smash{$m \gg n^2$}.
Thus, this simpler case already highlights the benefit of increasing the Kikuchi level, and allows us to introduce the trace-moment framework.
Moreover, it will introduce and pinpoint the crucial structural property of an invariant square vertex in trace walks.
This is what will allow us to leverage cancellations in subsequent sections.

\paragraph{Norm bounds via factor-assignment schemes.}
To set the stage for our technical discussion, we briefly review the framework for obtaining trace-moment bounds developed through a sequence of works~\cite{jon-etal22,kpx24,xu25,kx26, px26,cdx26, dlcptx26}.
We refer to~\cite{kx26} for a self-contained, concrete introduction.
To bound the spectrum of a Kikuchi matrix \smash{$\cm_{\ell}$}, it suffices for us to bound
\begin{equation*}
    \|\mM_{\ell}\|^{2q} \leq \tr\left(\mM_{\ell}^{2q}\right) = \sum_{\substack{\omega\\ \text{closed length-}2q\text{ walk} \\ (U_0,U_1, U_2 ,\dots, U_{2q-1}, U_{2q} = U_0 ) }} \prod_{t=1}^{2q} \cm_{\ell}[U_{t-1}, U_{t}] \, ,
\end{equation*}
where \smash{$\omega$} is a length-\smash{$2q$} walk on size-\smash{$\ell$} subsets \smash{$(U_i)_i $}.
We call each step of a Kikuchi walk a \emph{block-step}, since it consists of a block of vertices.
Traditional trace-moment analyses often proceed by classifying the global combinatorial structure of the walks that contribute nontrivially to the expectation~\cite{tao12, rrs17, blm18, des-etal19, bor20}.
Instead, we use the framework developed in~\cite{jon-etal22,kpx24, kx26}, whose central idea is to break the correlations along a long walk through a \emph{factor-assignment scheme}.
Such a scheme distributes the global combinatorial contribution of a walk among its individual steps, allowing the analysis to proceed locally, one step at a time, without explicitly tracking all dependencies spanning the entire walk.
We give a brief definition for completeness below.

\begin{definition}[Factor assignment scheme]\label{def:factor-assignment-scheme}
    For an \smash{$N\times N$} matrix \smash{$\cm$} and an integer \smash{$q \geq 1$}, a factor-assignment scheme consists of a characterization of the possible step types in a walk corresponding to $\smash{(\cm\cm^\top)^{q}}$, together with a cost function \smash{$B_{q}(\cdot)$} that assigns a cost to each type.
    We use \smash{$B_{q}(\mM)$} to denote the sum of the costs over all types in this characterization.
\end{definition}

Designing a successful factor-assignment scheme is technically delicate, as it must simultaneously satisfy two competing requirements:
\begin{enumerate}
    \item \textit{Completeness}: the assigned local factors must collectively account for every global contribution to the trace moment;

    \item \textit{Sharpness}: the factor assigned to each individual step must be bounded by the desired spectral-norm scale, so that multiplying the local bounds reproduces the target global estimate.
\end{enumerate}

We now formalize the outcome of a factor-assignment scheme.

\begin{definition}[Consequence of a factor assignment scheme] \label{def:block-value-trace}
    For a matrix \smash{$\mM$} and an integer \smash{$q \ge 1$}, consider a fixed factor-assignment scheme.
    We call \smash{$B_q(\mM)$} a valid block value for the scheme if
    \begin{equation*}
        \mathbb{E}\!\left[\tr\!\left( (\mM\cdot \mM^\top)^{q}\right)\right]
        \;\le\;
        \MatrixDimension\cdot B_q(\mM)^{2q} \, ,
    \end{equation*}
    and moreover, the scheme assigns to each individual step of any contributing walk a factor of at most \smash{$B_q(\mM)$}.
    When the dependence on \smash{$q$} and \smash{$\mM$} is clear from context, it is omitted.
\end{definition}

Once such a factor-assignment scheme has been constructed, the spectral-norm bound becomes essentially local: it suffices to verify that every possible step of a contributing walk can be charged a factor at most \smash{$B_q(\mM)$}.
The quantity \smash{$B_q(\mM)$} is therefore precisely the candidate global spectral norm bound one seeks to establish.
This local viewpoint is particularly useful for complicated graph-matrix structures and has proven effective across a variety of average-case problems.
Moreover, when we choose \smash{$ q\gtrsim \log N, $} the corresponding trace-moment estimate upgrades the bound \smash{$B_q(\mM)$} to a high-probability spectral-norm bound.
Throughout this work, we consider \smash{$q \approx \log N \log \log N$}, where \smash{$N=\binom{n}{\ell}$} for level-\smash{$\ell$} Kikuchi matrices.

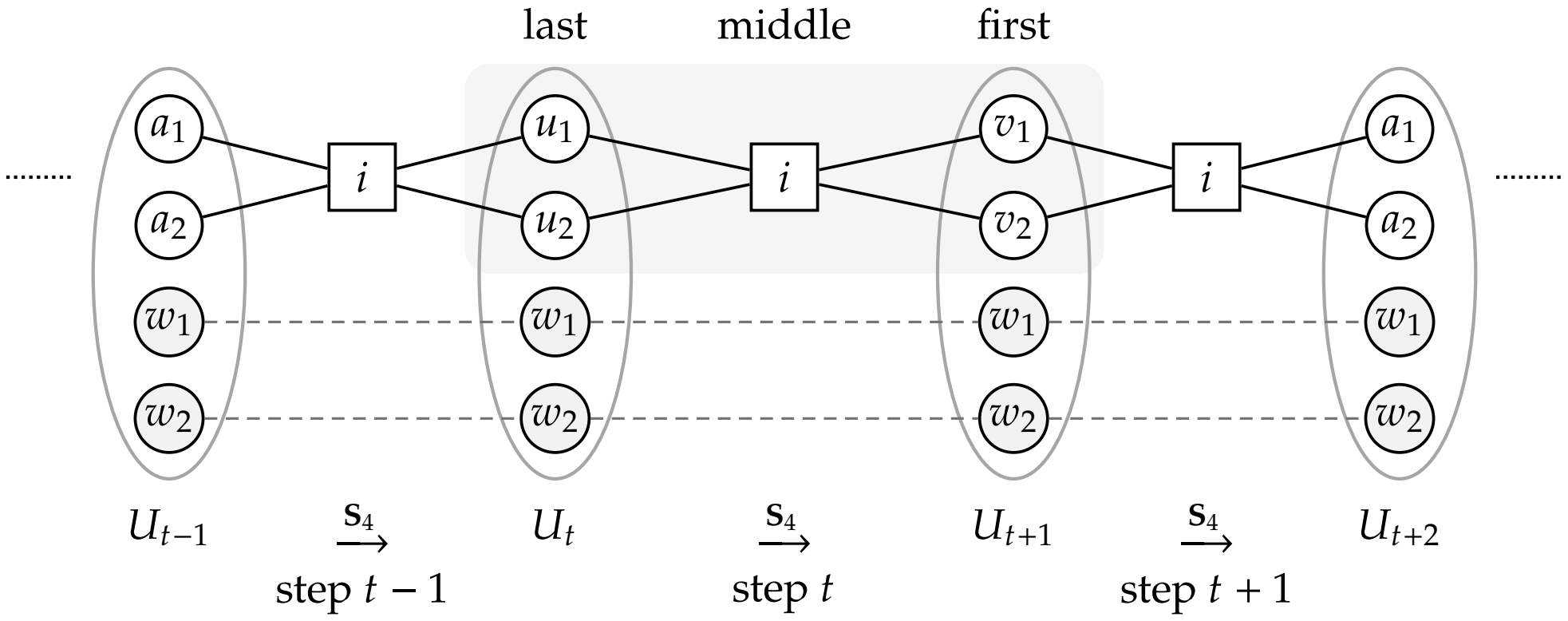
\begin{figure}[ht!]
    \centering
    \begin{tikzpicture}[walk diagram]
        \fill[black!4,rounded corners=6pt] (2.45,0) rectangle (7.75,1.74);
        \foreach \column/\x/\letter/\time in {prev/0/a/{t-1},out/3.2/u/t,in/7/v/{t+1},next/10.2/a/{t+2}} {
            \draw[walk boundary] (\x,0) ellipse[x radius=0.63cm, y radius=1.7cm];
            \foreach \row/\y in {1/1.2,2/0.4}
                \node[walk circle] (\column-\row) at (\x,\y) {\diagramlabel{$\letter_{\row}$}};
            \foreach \row/\y in {1/-0.4,2/-1.2}
                \node[shared circle] (\column-w\row) at (\x,\y) {\diagramlabel{$w_{\row}$}};
            \node at (\x,-2.1) {\diagramlabel{$U_{\time}$}};
        }
        \foreach \lhs/\rhs/\x/\time in {prev/out/1.6/{t-1},out/in/5.1/t,in/next/8.6/{t+1}} {
            \node[walk square] (hub-\lhs) at (\x,0.8) {\diagramlabel{$i$}};
            \foreach \row in {1,2} {
                \draw (\lhs-\row) -- (hub-\lhs) -- (\rhs-\row);
                \draw[identification] (\lhs-w\row) -- (\rhs-w\row);
            }
            \node at (\x,-2.1) {\diagramlabel{$\xrightarrow{\mS_4}$}};
            \node at (\x,-2.65) {step \diagramlabel{$\time$}};
        }
        \foreach \x/\status in {3.2/last,5.1/middle,7/first}
            \node[above] at (\x,1.8) {\status};
        \draw[densely dotted, thick] (-1.35,0.8) -- (-0.8,0.8);
        \draw[densely dotted, thick] (11,0.8) -- (11.55,0.8);
    \end{tikzpicture}
    \caption{Vertex appearances in step \smash{$t$} of a trace walk.}
    \label{fig:walk}
\end{figure}

To enable a local analysis, we additionally use the following vertex-appearance status to partition the steps in a walk.
\begin{definition}[Vertex appearance status in a walk]
    Given a length-\smash{$2q$} walk \smash{$\omega$}, for any step \smash{$t\in[2q]$}, we say that a vertex \smash{$u$} appears in the \smash{$t$}-th step if \smash{$u$} appears in the shape corresponding to the \smash{$t$}-th step, i.e., some vertex receives label \smash{$u$} at the given step \smash{$t$}.
    A boundary vertex in \smash{$U_t$} appears in both steps \smash{$t$} and \smash{$t+1$}.

    Additionally, we say a vertex makes its first appearance at step \smash{$t$} if there is no \smash{$t'<t$} such that the vertex appears at step \smash{$t'$}; similarly, a vertex makes its last appearance at step \smash{$t$} if there is no \smash{$t'>t$} such that the vertex appears at step \smash{$t'$}.
    If neither applies, we say that the vertex is making a middle appearance.
\end{definition}
We extend this definition to the collection of vertices in a block-step.
See~\Cref{fig:walk} for an example.
\begin{definition}
    Given a length-\smash{$2q$} walk \smash{$\omega$} and a block-step at time \smash{$t\in[2q]$} with shape\footnote{When we look at the trace of a matrix \smash{$\mM$} as a sum over walks, every step follows the \emph{shape} prescribed by \smash{$\cM$}. More specifically, the shape of a matrix is the graph describing the step patterns. For more details we refer the reader to \Cref{subsec:graph-matrix-prelims}. In our case, the shape is given by \smash{$4$}-legged or \smash{$8$}-legged spiders, as shown in the figures.} \smash{$\alpha$}, its \emph{vertex status} is a map \smash{$V(\alpha)\rightarrow\{\Fstatus,\Mstatus,\Lstatus\} $} assigning each vertex its appearance status at step \smash{$t$}, where \smash{$\Fstatus$}, \smash{$\Mstatus$}, and \smash{$\Lstatus$} denote first, middle, and last appearances, respectively.
\end{definition}
We illustrate the notion of vertex appearance with the following example.
Consider step \smash{$t$}.
Vertices \smash{$u_1, u_2$} are making their last appearances and \smash{$v_1,v_2$} their first.
The square vertex \smash{$i$} is making a middle appearance, alongside dormant vertices in \smash{$U_t\cap U_{t+1} = \{w_1, w_2\}$}.
Before proving the sharp norm bound on \smash{$\mS_4$} in \Cref{lem:sharp-norm-s4}, we formalize the notion of incoming and outgoing vertices.

\begin{definition}[Incoming and outgoing vertices]
    Given a length-\smash{$2q$} walk \smash{$\omega$} and a block step at time \smash{$t\in[2q]$} with shape corresponding to \smash{$s_{r}(\vx)$}, we refer to the circle vertices that are swapped out when taking the step as the outgoing vertices, and the new circle vertices that are swapped in to complete the step as the incoming vertices.
\end{definition}

\begin{lemma}[Sharp norm bound for \smash{$\mS_4$}] \label{lem:sharp-norm-s4}
    For any \smash{$\ell=o(n)$} and \smash{$ m = o(n^2 \ell)$}, with high probability one has
    \begin{equation*}
        \|\mS_4\| \leq 1+o(1)  \,.
    \end{equation*}
\end{lemma}
\begin{proof}[Proof sketch]
    First, recall that \smash{$\mS_4$} (see~\Cref{def:k4-normalized-spider-matrices}) comes with a normalization of \smash{$1/ {\dr{4}} $}.
    Following \Cref{def:block-value-trace}, it then suffices for us to show a block-value bound of \smash{$(1+o(1)) \binom{n}{2}\binom{\ell}{2}$} for the remaining factors.
    We apply the block-value framework introduced above.
    Since the underlying randomness of our matrices comes from independent Rademachers, the only walks we have to consider are those in which each edge (or equivalently, each \smash{$\vv_i[u]$}) appears an even number of times.

    Our key observation is that there is a single step status (equivalently, vertex appearance status) that attains this particular bound, with the remaining step statuses achieving an \smash{$o(1)$} factor in comparison, provided \smash{$m<n^2 \ell$}.

    \paragraph{Dominant vertex status.}
    For traversal from left to right, the dominant step-status is given by the following:
    \begin{enumerate}
        \item  Outgoing-circle vertices from the current boundary making final appearances;
        \item Middle-square vertex making a middle appearance;
        \item Incoming-circle vertices making first appearances.
    \end{enumerate}

    \begingroup
        \definecolor{componentred}{RGB}{235,50,50}

        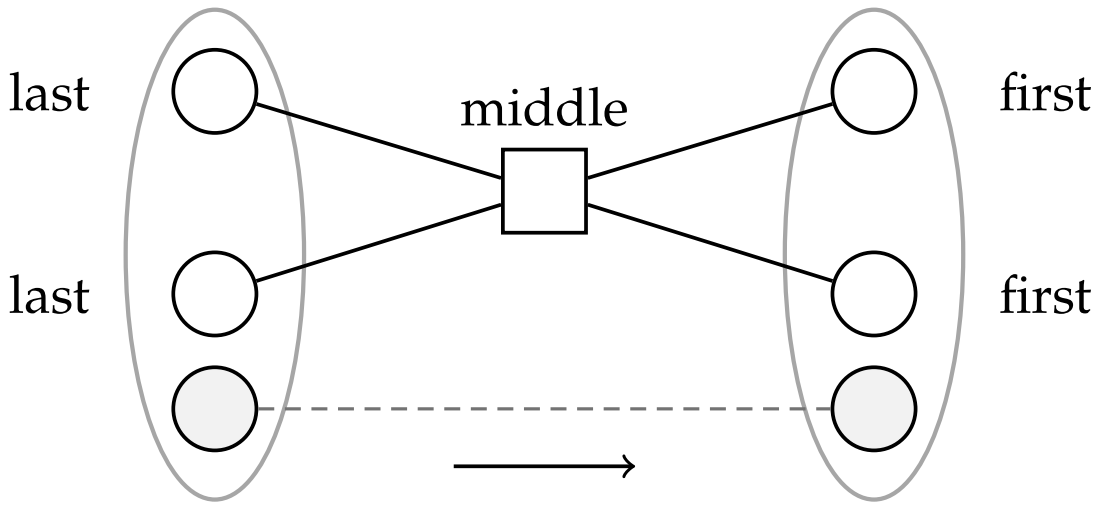
\begin{figure}[ht!]
            \centering
            \begin{tikzpicture}[walk diagram]
                \foreach \side/\x/\angle/\status in {left/-2.18/180/last,right/2.18/0/first} {
                    \draw[walk boundary] (\x,0) ellipse[x radius=0.59cm, y radius=1.62cm];
                    \foreach \row/\y in {top/1.08,middle/-0.26}
                        \node[walk circle, label={[label distance=4mm]\angle:\status}]
                            (\side-\row) at (\x,\y) {};
                    \node[shared circle] (\side-bottom) at (\x,-1.02) {};
                }
                \node[walk square, label=above:middle] (hub) at (0,0.42) {};
                \foreach \row in {top,middle} \draw (left-\row) -- (hub) -- (right-\row);
                \draw[identification] (left-bottom) -- (right-bottom);
                \draw[->] (-0.6,-1.4) -- (0.6,-1.4);
            \end{tikzpicture}
            \caption{Dominant status for \smash{$\mS_{4, \ell=3}$}.}
            \label{fig:dominant-status}
        \end{figure}

        \begin{figure}[ht!]
            \centering
            \begin{tikzpicture}[walk diagram]
                \draw[densely dotted, thick] (-1.65,0.7) -- (-0.75,0.7);
                \draw[densely dotted, thick] (11.55,0.7) -- (12.45,0.7);
                \foreach \j in {0,...,4} {
                    \draw[walk boundary] (2.7*\j,-0.1) ellipse[x radius=0.62cm,y radius=1.7cm];
                    \node[walk circle] (a\j) at (2.7*\j,1.2) {\diagramlabel{$u_{1,\j}$}};
                    \node[walk circle] (b\j) at (2.7*\j,0.2) {\diagramlabel{$u_{2,\j}$}};
                    \node[shared circle] (c\j) at (2.7*\j,-0.6) {\diagramlabel{$u_3$}};
                    \node[shared circle] (d\j) at (2.7*\j,-1.4) {\diagramlabel{$u_4$}};
                    \node[below] at (2.7*\j,-1.83) {\diagramlabel{$U_{\j}$}};
                }
                \foreach \j [evaluate=\j as \prev using int(\j-1)] in {1,...,4} {
                    \node[walk square] (s\j) at (2.7*\j-1.35,0.7) {\diagramlabel{$i$}};
                    \draw (a\prev) -- (s\j) -- (a\j);
                    \draw (b\prev) -- (s\j) -- (b\j);
                    \draw[identification] (c\prev) -- (c\j);
                    \draw[identification] (d\prev) -- (d\j);
                    \node at (2.7*\j-1.35,-2.04) {\diagramlabel{$\xrightarrow{\mS_4}$}};
                }
                \foreach \j [evaluate=\j as \next using int(\j+1)] in {1,2,3} {
                    \draw[componentred, line width=0.5pt, dash pattern=on 3pt off 2pt]
                        (s\j.north) to[out=70,in=110,looseness=1.35] (s\next.north);
                }
                \node[componentred] at (5.4,2.35) {same square vertex \diagramlabel{$i$}};
            \end{tikzpicture}
            \caption{A segment of a trace walk with \smash{$4$} dominant steps of \smash{$\mS_4$} with \smash{$\ell=4$}
            inside a longer walk. Here \smash{$U_j=\{u_{1,j},u_{2,j},u_3,u_4\}$}: at each step the
            outgoing vertices make their final appearances, the incoming vertices make their
            first appearances, and the square vertex \smash{$i$} makes a middle appearance.}
            \label{fig:consecutive-dominant-spider-steps}
        \end{figure}
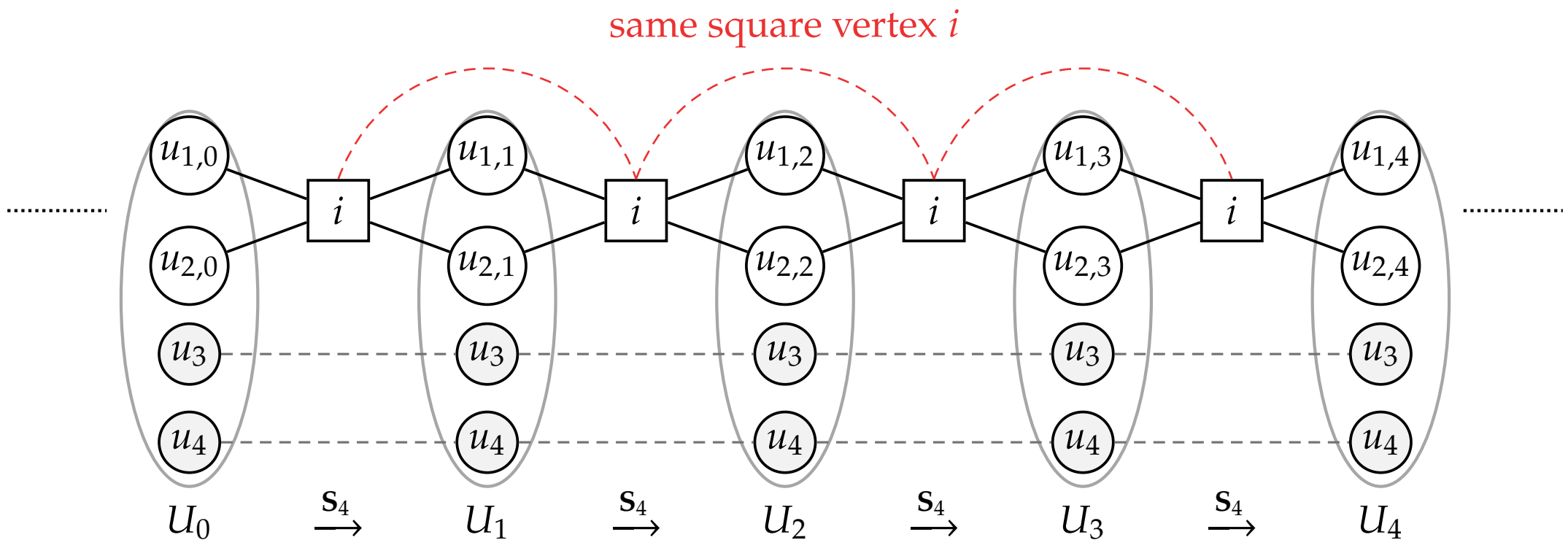

        \begin{figure}[ht!]
            \centering
            \begin{tikzpicture}[walk diagram, scale=1.21]
                \foreach \column/\x/\letter/\time in {left/0/a/{t-1},middle/3.4/u/t,right/6.8/b/{t+1}} {
                    \draw[walk boundary] (\x,0) ellipse[x radius=0.49cm, y radius=1.14cm];
                    \node[walk circle] (\column-1) at (\x,0.8) {\diagramlabel{$\letter_1$}};
                    \node[walk circle] (\column-2) at (\x,0) {\diagramlabel{$\letter_2$}};
                    \node[shared circle] (\column-w) at (\x,-0.8) {\diagramlabel{$w$}};
                    \node at (\x,-1.64) {\diagramlabel{$U_{\time}$}};
                }
                \node[walk square] (i) at (1.7,0.4) {\diagramlabel{$i$}};
                \node[walk square,draw=componentred,text=componentred] (j) at (5.1,0.4) {\diagramlabel{$j$}};
                \foreach \row in {1,2} {
                    \draw (left-\row) -- (i) -- (middle-\row);
                    \draw[componentred] (middle-\row) -- (j) -- (right-\row);
                }
                \draw[identification] (left-w) -- (middle-w) -- (right-w);
                \draw[densely dotted] (-1.35,0.4) -- (-0.8,0.4);
                \draw[densely dotted] (7.6,0.4) -- (8.15,0.4);
                \node[componentred] at (5.1,1.68) {new square \diagramlabel{$j\ne i$}};
                \draw[componentred,->] (5.1,1.35) -- (5.1,0.8);
                \node at (1.7,-1.64) {\diagramlabel{$\xrightarrow{\mS_4}$}};
                \node[componentred] at (5.1,-1.64) {\diagramlabel{$\xrightarrow{\mS_4}$}};
                \node at (1.7,-2.18) {step \diagramlabel{$t$}};
                \node[componentred] at (5.1,-2.18) {step \diagramlabel{$t+1$}: slack};
            \end{tikzpicture}
            \caption{Slack step at time \smash{$(t+1)$} due to switching the square vertex.}
            \label{fig:slack-square-switch}
        \end{figure}
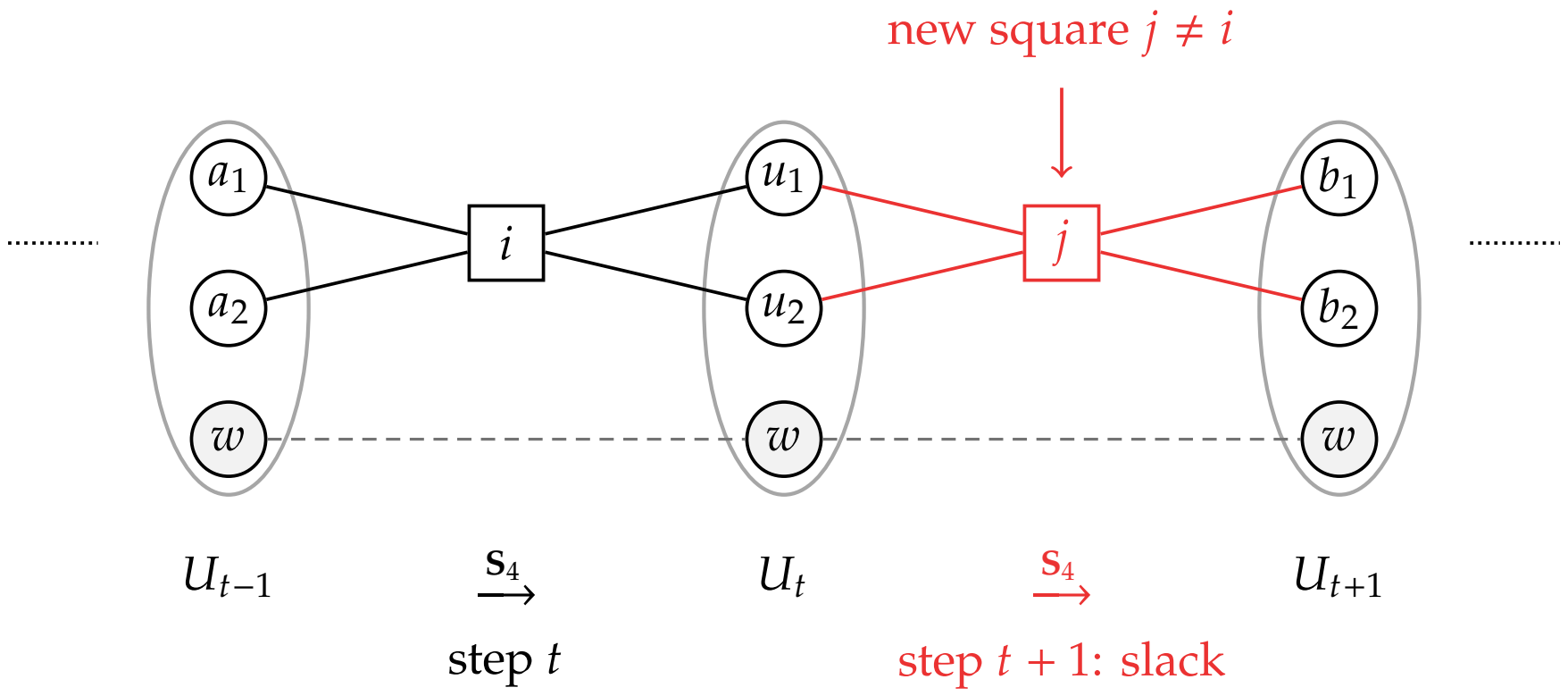
    \endgroup

    In classical graph matrix language, this can be equivalently viewed as adopting the middle square vertex as the separator vertex. We now consider the encoding cost:\begin{enumerate}
        \item The two outgoing vertices can be identified at a cost of \smash{$\binom{\ell}{2}$} where we crucially use the definition that it suffices for us to identify the symmetric difference as a set;
        \item Similarly, it suffices for us to identify the incoming circle vertices as a set at a cost of \smash{$\binom{n}{2}$};
        \item The middle square vertex is fixed once we identify the outgoing vertices that are making final appearances.
            To see this, observe that if the outgoing vertex is making its final appearance, then the edge incident on it must also be in its final appearance, which fixes the edge and hence the square.
    \end{enumerate}
    Since each underlying random variable contributes a factor of \smash{$1$} (recalling each is a \smash{$\pm 1$} random variable), this gives a block-value of \smash{$\binom{n}{2} \binom{\ell}{2}$} as desired.

    \textbf{Negligible status and a sharp constant of \smash{$1$}.}
    With this setup for the block-value function, it suffices for us to take
    \begin{equation*}
        B_q(\mS_4) = \sum_{\psi:\text{vertex status for \smash{$\mS_4$}}} B_q(\psi) \, ,
    \end{equation*}
    where a vertex status \smash{$\psi:V(\mS_4) \rightarrow \{\Fstatus,\Lstatus,\Mstatus\}$} assigns a vertex-appearance status to each vertex in the shape.
    It can be verified that the remaining \smash{$O(1)$} vertex statuses come with a block-value of \smash{$o(1) \cdot \binom{n}{2}\binom{\ell}{2}$} in our regime of interest, completing the proof of our norm bound.
\end{proof}

Before turning to the main analysis of the linear combination, we note that the benefit of additional runtime is already apparent above: increasing \smash{$\ell$} allows us to afford larger values of \smash{$m$}.
Moreover, crucially for our subsequent analysis, we also observe from~\Cref{fig:consecutive-dominant-spider-steps} that the label of the square vertex does not change in a dominant step -- the square vertex is making a middle appearance, and unless this is a slack step, we expect it to stay invariant for the corresponding connected component of the Kikuchi walk.

\subsection{Recovering Cancellation from the Johnson Spectrum}%

The preceding analysis extends readily to \smash{$\mS_8$}, giving \smash{$\|\mS_8\|\leq1+o(1)$}.
Together with the corresponding bound for \smash{$\mS_4$}, the triangle inequality yields only \smash{$\|2\mS_4-\mS_8\|\leq3+o(1)$}.
Achieving the desired leading constant of \smash{$1$} therefore requires exploiting the joint spectral structure of the two matrices.
Toward that end, the Johnson spectrum provides a useful model for understanding this cancellation.

\paragraph{Inspiration from the Johnson spectrum.}
As suggested by \Cref{fig:consecutive-dominant-spider-steps}, dominant steps in our walk can potentially never change the square vertex.
Thus, we try to understand this phenomenon in a simplified setting where the square vertex cannot change.
Specifically, we fix a square vertex \smash{$i\in[m]$}, and consider the corresponding induced spider matrices: let \smash{$\mP_t = \mP_{t,i}$} denote the matrix \smash{$\mS_t$} restricted to \smash{$i$}, i.e.
\begin{equation*}
    \mP_t[U,V]
    =\frac{\mathbf{1}\{|U\triangle V|=t\}}
           {\dr{t}} \cdot \vv_i[U\Delta V],
    \qquad U,V\in\binom{[n]}{\ell}  \,,
\end{equation*}
and we drop the dependence on \smash{$i$} throughout this discussion as \smash{$i$} can be chosen to be an arbitrary label from \smash{$[m]$}.
We restrict our attention to even \smash{$t$} throughout.

Crucially, \smash{$\mP_4$} and \smash{$\mP_8$} belong to the same Johnson association scheme (with \smash{$\pm 1$} on the edges that depend on \smash{$U \triangle V$}) and share a common eigenbasis.
When \smash{$\ell=o(n)$}, their eigenvalues on the \smash{$r$}-th Johnson eigenspace satisfy~\cite[Section~3]{bcim18}
\begin{equation*}
    \lambda_r(\mP_t)
    =\frac{\binom{\ell-r}{t/2}}{\binom{\ell}{t/2}}
    +O\!\left(\frac{\ell}{n}\right),
    \qquad t\in\{4,8\},\quad 0\leq r\leq\ell \, .
\end{equation*}
The leading terms obey
\begin{equation*}
    0\leq
    2\frac{\binom{\ell-r}{2}}{\binom{\ell}{2}}
    -\frac{\binom{\ell-r}{4}}{\binom{\ell}{4}}
    \leq1 \, .
\end{equation*}
At a high level, this calculation explains the cancellation for a single component, while it is not yet sufficient to establish~Eq.~\eqref{eq:spider-matrix-norm-bound} because we need to ultimately handle the summation over different square vertices.
That said, the connection to the Johnson spectrum prompts us to rediscover similar cancellation "robustly" via the usual trace method calculations.

\paragraph{Visualizing cancellation via graph matrices.}

To recover the Johnson spectrum and the cancellation therein within our usual trace method framework, we appeal to the graph matrix language.
Consider the Kikuchi level \smash{$\ell=4$} for clarity.
Our crucial observation is illustrated by the following graph-matrix diagram that is also at the heart of the spider-algebra in~\cite{dkpp24}.

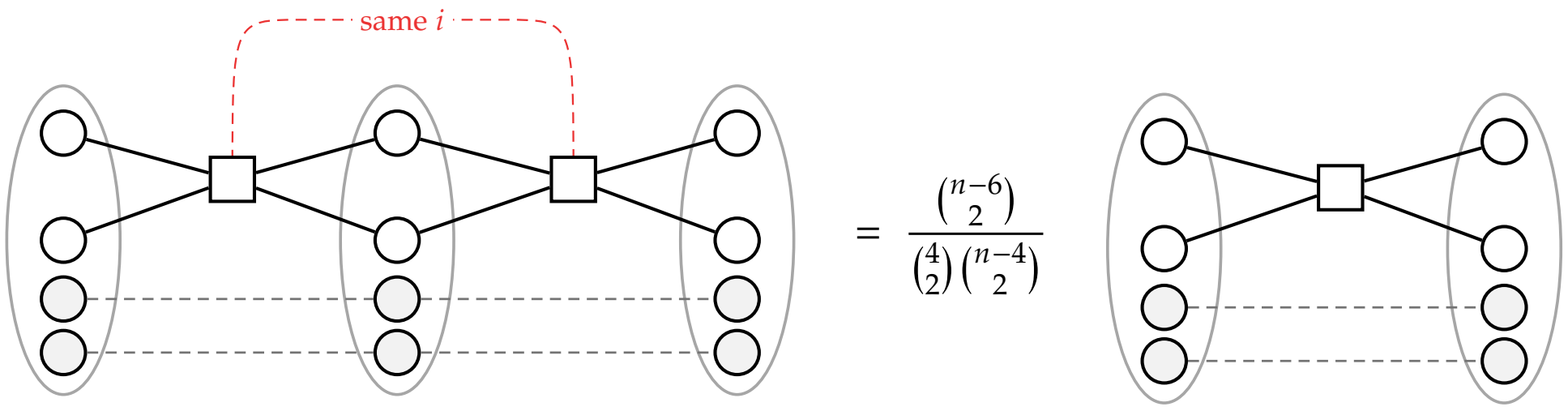
\begin{figure}[ht!]
    \centering
    \definecolor{componentred}{RGB}{235,50,50}
    \resizebox{0.8\linewidth}{!}{%
        \begin{tikzpicture}[x=1cm, y=1cm, line width=0.9pt,
            vertex/.style={draw=black, fill=white, minimum size=0.42cm, inner sep=0pt},
            boundary/.style={draw=black!35, line width=0.8pt},
            identification/.style={draw=black!55, densely dashed, line width=0.6pt}]
            \path[use as bounding box] (-0.94,-1.72) rectangle (14.48,2.83);
            \draw[draw=componentred, line width=0.5pt, dash pattern=on 3pt off 2pt]
                (1.61,0.58) .. controls (1.61,2.10) and (1.61,2.10) .. (2.26,2.10)
                -- node[midway,font=\scriptsize,text=componentred,fill=white,inner sep=2pt]
                    {same \diagramlabel{$i$}} (4.21,2.10)
                .. controls (4.86,2.10) and (4.86,2.10) .. (4.86,0.58);
            \foreach \column/\x/\offset in {u/0/0,w/3.18/0,v/6.42/0,r/10.49/-0.08,s/13.73/-0.08} {
                \draw[boundary] (\x,\offset) ellipse[x radius=0.54cm, y radius=1.47cm];
                \foreach \row/\y/\vertexfill in {1/1.02/white,2/0/white,3/-0.56/black!5,4/-1.07/black!5}
                    \node[vertex, circle, fill=\vertexfill] (\column\row) at (\x,{\y+\offset}) {};
            }
            \foreach \lhs/\rhs/\x/\y in {u/w/1.61/0.58,w/v/4.86/0.58,r/s/12.17/0.50} {
                \node[vertex, rectangle] (hub) at (\x,\y) {};
                \foreach \row in {1,2} \draw (\lhs\row) -- (hub) -- (\rhs\row);
                \foreach \row in {3,4} \draw[identification] (\lhs\row) -- (\rhs\row);
            }
            \node at (8.46,0.06)
                {\diagramlabel{$\displaystyle =\;\frac{\binom{n-6}{2}}{\binom{4}{2}\binom{n-4}{2}}$}};
        \end{tikzpicture}%
    }
    \caption{A restricted same-component multiplication of two four-legged spiders \smash{$\mP_{4,i}$}.}
    \label{fig:four-legged-spider-product}
\end{figure}

The left-hand side represents a restricted contribution to \smash{$\mP_{4,i}^2$}, with a shared component label \smash{$i\in[m]$}.
Fix \smash{$U,V\in\binom{[n]}4$} with \smash{$|U\cap V|=2$}, and let \smash{$A=U\cap V$}.
We sum over intermediate sets \smash{$W=A\cup\{u_3,u_4\}$}, where \smash{$\{u_3,u_4\}\subseteq[n]\setminus(U\cup V)$}.
Since the repeated edges cancel, we have
\begin{equation*}
    \begin{aligned}
        \sum_{\{u_3,u_4\}\in\binom{[n]\setminus(U\cup V)}2}
        \mP_{4,i}[U,A\cup\{u_3,u_4\}]\mP_{4,i}[A\cup\{u_3,u_4\},V]
        &=\frac{\binom{n-6}{2}}{\binom42\binom{n-4}{2}}\mP_{4,i}[U,V]\\
        &=\left(\frac16+O\!\left(\frac1n\right)\right)\mP_{4,i}[U,V] \, .
    \end{aligned}
\end{equation*}

\paragraph{Highlighting the cancellation.}

The same multiplication rule reveals the cancellation between four-legged and eight-legged spiders.
Continuing at level \smash{$\ell=4$}, consider multiplying an eight-legged spider by \smash{$2\mS_4-\mS_8$}, restricting to terms in which both spiders share the same component label \smash{$i$}.
Recall that \smash{$\mP_{4,i}$} and \smash{$\mP_{8,i}$} are the contributions of component \smash{$i$} to \smash{$\mS_4$} and \smash{$\mS_8$}, respectively.

The following calculation shows that both products produce the eight-legged spider with leading coefficient \smash{$1$}.

\begin{claim} \label{claim:eight-legged-spider-products}
    For disjoint sets \smash{$U,V\in\binom{[n]}4$} and \smash{$t\in\{4,8\}$},
    \begin{equation*}
        (\mP_{8,i}\mP_{t,i})[U,V]
        =
        \gamma_{8,t}\mP_{8,i}[U,V] \, ,
    \end{equation*}
    where
    \begin{equation*}
        \begin{aligned}
            \gamma_{8,4}
            &=
            \frac{\binom42\binom{n-8}{2}}
                 {\binom42\binom{n-4}{2}}
            =
            \frac{\binom{n-8}{2}}{\binom{n-4}{2}}
            =
            1+O\!\left(\frac1n\right),\\
            \gamma_{8,8}
            &=
            \frac{\binom44\binom{n-8}{4}}
                 {\binom44\binom{n-4}{4}}
            =
            \frac{\binom{n-8}{4}}{\binom{n-4}{4}}
            =
            1+O\!\left(\frac1n\right) \, .
        \end{aligned}
    \end{equation*}
\end{claim}

\begin{proof}
    An intermediate set \smash{$W$} contributes to \smash{$(\mP_{8,i}\mP_{t,i})[U,V]$} precisely when $ W=(V\setminus B)\cup C, B\in\binom V{t/2}, C\in\binom{[n]\setminus(U\cup V)}{t/2}. $ Thus, there are \smash{$\binom4{t/2}\binom{n-8}{t/2}$} admissible intermediate sets: we choose which \smash{$t/2$} vertices of \smash{$V$} enter in the second step, together with the \smash{$t/2$} fresh vertices they replace.
    Since \smash{$\vv_i[u]^2=1$}, the repeated edges cancel, and each summand satisfies
    \begin{equation*}
        \mP_{8,i}[U,W]\mP_{t,i}[W,V]
        =
        \frac{\mP_{8,i}[U,V]}
             {\binom4{t/2}\binom{n-4}{t/2}} \, .
    \end{equation*}
    Summing over all intermediate sets \smash{$W$} gives the stated coefficients.
\end{proof}

Therefore, on these disjoint boundary sets,
\begin{equation*}
    \begin{aligned}
        \bigl[\mP_{8,i}(2\mP_{4,i}-\mP_{8,i})\bigr][U,V]
        &=
        \bigl(2\gamma_{8,4}-\gamma_{8,8}\bigr)\mP_{8,i}[U,V]\\
        &=
        \left(1+O\!\left(\frac1n\right)\right)\mP_{8,i}[U,V] \, .
    \end{aligned}
\end{equation*}
This is the desired cancellation for the Johnson spectrum that we would like to recover locally: the four-legged and eight-legged multiplication patterns reduce to the same spider, so their leading coefficients combine as \smash{$2-1=1$}.
Bounding the two families separately would instead give \smash{$2\gamma_{8,4}+\gamma_{8,8}=3+O(1/n)$}, losing the sharp leading constant.

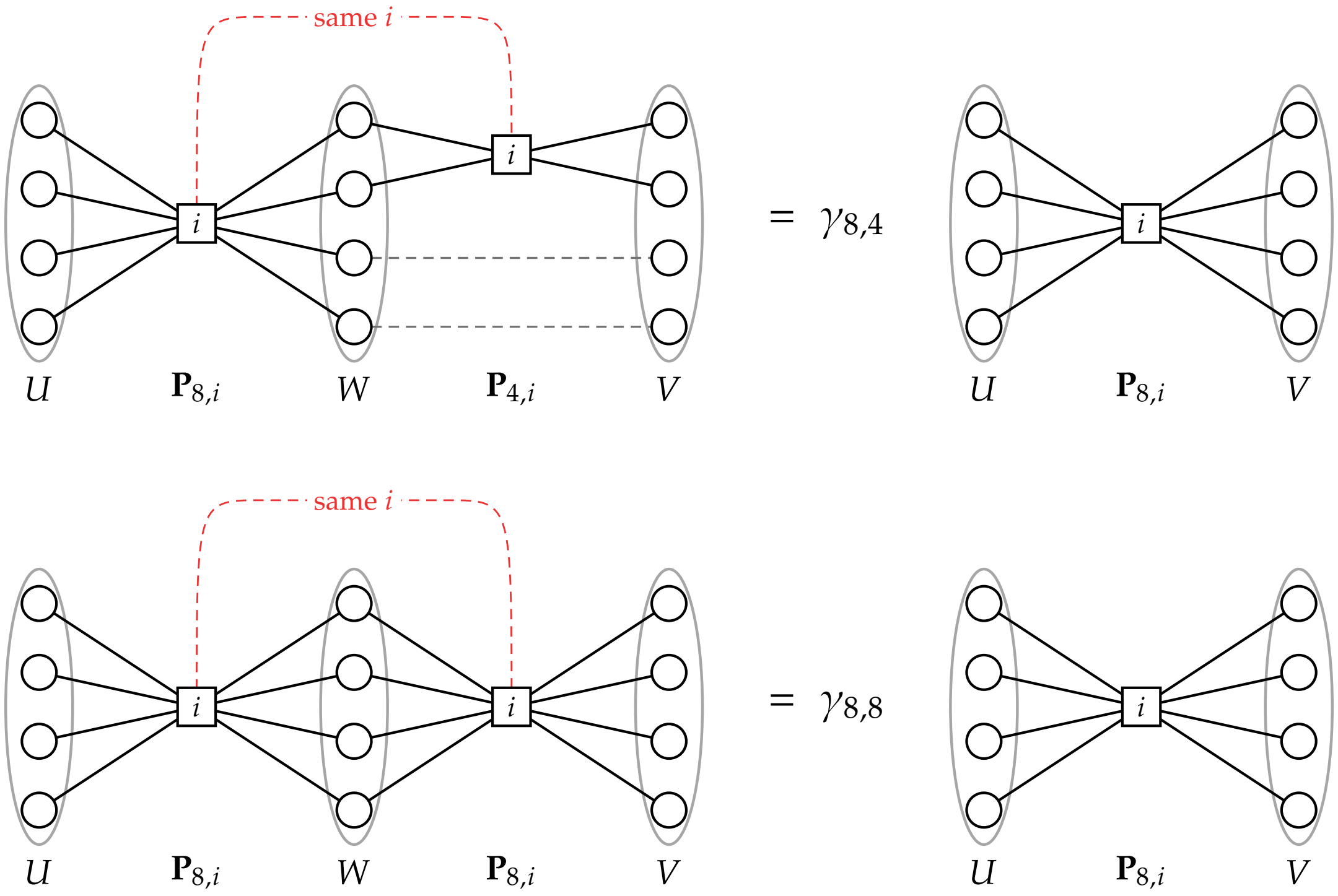
\begin{figure}[ht!]
    \centering
    \definecolor{componentred}{RGB}{235,50,50}
    \newcommand{\drawsamecomponentproduct}[1]{%
        \resizebox{0.9\linewidth}{!}{%
            \begin{tikzpicture}[x=1cm, y=1cm, line width=0.75pt, font=\small,
                leaf/.style={circle, draw=black, fill=white, minimum size=10pt, inner sep=0pt},
                hub/.style={rectangle, draw=black, fill=white, minimum size=11pt,
                    inner sep=0pt, font=\scriptsize},
                boundary/.style={draw=black!35, line width=0.8pt},
                identification/.style={draw=black!55, densely dashed, line width=0.6pt},
                component/.style={draw=componentred, line width=0.5pt, dash pattern=on 3pt off 2pt}]
                \path[use as bounding box] (-0.67,-2.13) rectangle (13.47,2.75);
                \foreach \column/\x/\boundaryname in {u/0/U,w/3.2/W,v/6.4/V,r/9.6/U,s/12.8/V} {
                    \draw[boundary] (\x,0) ellipse[x radius=0.34cm, y radius=1.40cm];
                    \node at (\x,-1.68) {\diagramlabel{$\boundaryname$}};
                    \foreach \row/\y in {1/1.05,2/0.35,3/-0.35,4/-1.05}
                        \coordinate (\column\row) at (\x,\y);
                }
                \coordinate (first) at (1.6,0);
                \coordinate (result) at (11.2,0);
                \foreach \row in {1,...,4} {
                    \draw (u\row) -- (first) -- (w\row);
                    \draw (r\row) -- (result) -- (s\row);
                }
                \ifnum#1=4\relax
                    \coordinate (second) at (4.8,0.7);
                    \foreach \row in {1,2} \draw (w\row) -- (second) -- (v\row);
                    \foreach \row in {3,4} \draw[identification] (w\row) -- (v\row);
                \else
                    \coordinate (second) at (4.8,0);
                    \foreach \row in {1,...,4} \draw (w\row) -- (second) -- (v\row);
                \fi
                \draw[component] (first) .. controls (1.6,2.10) and (1.6,2.10) .. (2.25,2.10)
                    -- (4.15,2.10) .. controls (4.8,2.10) and (4.8,2.10) .. (second);
                \node[font=\scriptsize,text=componentred,fill=white,inner sep=2pt]
                    at (3.2,2.10) {same \diagramlabel{$i$}};

                \foreach \column in {u,w,v,r,s}
                    \foreach \row in {1,...,4} \node[leaf] at (\column\row) {};
                \foreach \square in {first,second,result} \node[hub] at (\square) {\diagramlabel{$i$}};
                \node[font=\large] at (8,0) {\diagramlabel{$=\;\gamma_{8,#1}$}};
                \node at (1.6,-1.68) {\diagramlabel{$\mP_{8,i}$}};
                \node at (4.8,-1.68) {\diagramlabel{$\mP_{#1,i}$}};
                \node at (11.2,-1.68) {\diagramlabel{$\mP_{8,i}$}};
            \end{tikzpicture}%
        }%
    }
    \drawsamecomponentproduct{4}\par
    \drawsamecomponentproduct{8}
    \caption{Same-component spider multiplication for \smash{$\mP_{8,i}\mP_{4,i}$} and \smash{$\mP_{8,i}\mP_{8,i}$}.}
    \label{fig:eight-legged-spider-products}
\end{figure}

\subsection{Bridging the Two Worlds}
In this section, we are ready to combine the combinatorial argument for graph matrix norm bounds and the algebraic argument from the Johnson spectrum.
\paragraph{Invariant spider shapes through dominant steps.}
To start with, we first observe the following structural property for any single spider (regardless of its number of legs) when it is multiplied by either \smash{$\mS_4$} or \smash{$\mS_8$}.
In particular, a dominant step preserves the spider shape:
\begin{equation*}
    [\mP_{k,i} \cdot \mP_{t,i}]_{\mathrm{dom}} = \gamma_{k,t} \mP_{k,i}
\end{equation*}
for \smash{$k\geq t$} and some \smash{$\gamma_{k,t}$}.
For concreteness, we consider \smash{$t\in \{4,8\}$}, while \smash{$k$} may vary.
For intuition, we consider \smash{$k\notin \{4,8\}$} as the trace walk may give birth to a spider whose number of legs is not restricted to \smash{$4$} or \smash{$8$}, and in fact, we may have a disjoint union of spiders through the walk.
However, our observation is that the evolution of spiders cannot occur through dominant steps.
This may be equivalently viewed as a generalization of~\Cref{claim:eight-legged-spider-products}, and also extends readily to a disjoint union of spiders.

In particular, we may rule out the following changes in spider shapes through dominant steps.
Crucially, although both are consistent with patterns from the matrix multiplication, our observation is that when we consider them as gluings of steps in a trace walk, and view the first shape \smash{$\mP_{4,i}$} as the current edges revealed so far in the walk, the edges \smash{$(j,u_3), (j,u_4)$} and analogously \smash{$(i,u_3), (i,u_4)$} cannot be making their anticipated \emph{final} appearances in the second step, rendering the second step a slack step.

\begin{figure}[ht!]
    \centering
    \definecolor{componentred}{RGB}{235,50,50}
    \tikzset{
        spider product/.style={x=1cm, y=1cm, line width=0.8pt, font=\small},
        leaf/.style={circle, draw=black, fill=white, minimum size=19pt,
            inner sep=1pt, font=\scriptsize},
        hub/.style={rectangle, draw=black, fill=white, minimum size=15pt, inner sep=1pt},
        boundary/.style={draw=black!35, line width=0.8pt},
        identification/.style={draw=black!55, densely dashed, line width=0.6pt},
        component/.style={draw=componentred, line width=0.5pt, dash pattern=on 3pt off 2pt}
    }
    \newcommand{\drawspiderproduct}[2]{%
        \foreach \column/\x/\boundaryname in {u/0/U,w/3.5/W,v/7/V,r/10.5/U,s/14/V} {
            \draw[boundary] (\x,0) ellipse[x radius=0.6cm, y radius=1.77cm];
            \node at (\x,-2.02) {\diagramlabel{$\boundaryname$}};
            \foreach \row/\y in {1/1.2,2/0.4,3/-0.4,4/-1.2}
                \coordinate (\column\row) at (\x,\y);
        }
        \coordinate (first) at (1.75,0.8);
        \coordinate (second) at (5.25,-0.8);
        \foreach \row in {1,2} {
            \draw (u\row) -- (first) -- (w\row);
            \draw[identification] (w\row) -- (v\row);
        }
        \foreach \row in {3,4} {
            \draw[identification] (u\row) -- (w\row);
            \draw (w\row) -- (second) -- (v\row);
        }
        #2
        \foreach \row in {1,...,4} {
            \foreach \column in {u,r} \node[leaf] at (\column\row) {\diagramlabel{$u_{\row}$}};
            \foreach \column in {v,s} \node[leaf] at (\column\row) {\diagramlabel{$u'_{\row}$}};
        }
        \foreach \row in {1,2} \node[leaf] at (w\row) {\diagramlabel{$u'_{\row}$}};
        \foreach \row in {3,4} \node[leaf] at (w\row) {\diagramlabel{$u_{\row}$}};
        \node[hub] at (first) {\diagramlabel{$i$}};
        \node[hub] at (second) {\diagramlabel{$#1$}};
        \node[font=\large] at (8.75,0) {\diagramlabel{$\xrightarrow{\ \text{glue }W\ }$}};
        \node at (1.75,-2.02) {\diagramlabel{$\mP_{4,i}\text{ in }\mS_4$}};
        \node at (5.25,-2.02) {\diagramlabel{$\mP_{4,#1}\text{ in }\mS_4$}};
    }
    \resizebox{0.9\linewidth}{!}{%
        \begin{tikzpicture}[spider product]
            \path[use as bounding box] (-1.03,-2.73) rectangle (15.03,2.93);
            \node at (7,2.3)
                {\diagramlabel{$\ell=4$}, \diagramlabel{$i\ne j$}: a disjoint-spider contribution to \diagramlabel{$\mS_4\cdot\mS_4$}};
            \drawspiderproduct{j}{
                \foreach \hubname/\y/\rows in {i/0.8/{1,2},j/-0.8/{3,4}} {
                    \coordinate (result) at (12.25,\y);
                    \foreach \row in \rows \draw (r\row) -- (result) -- (s\row);
                    \node[hub] at (result) {\diagramlabel{$\hubname$}};
                }
                \node[align=center,font=\scriptsize] at (12.25,-2.03) {two \diagramlabel{$4$}-legged\\spiders};
            }
        \end{tikzpicture}%
    }\par
    \resizebox{0.9\linewidth}{!}{%
        \begin{tikzpicture}[spider product]
            \path[use as bounding box] (-1.03,-2.73) rectangle (15.03,3.43);
            \node at (7,2.85)
                {\diagramlabel{$\ell=4$}: a same-component contribution to \diagramlabel{$\mS_4\cdot\mS_4$}};
            \drawspiderproduct{i}{
                \draw[component] (first) .. controls (1.75,2.3) and (1.75,2.3) .. (2.35,2.3)
                    -- (4.65,2.3) .. controls (5.25,2.3) and (5.25,2.3) .. (second);
                \node[font=\scriptsize,text=componentred,fill=white,inner sep=2pt]
                    at (3.5,2.3) {same \diagramlabel{$i$}};
                \coordinate (result) at (12.25,0);
                \foreach \row in {1,...,4} \draw (r\row) -- (result) -- (s\row);
                \node[hub] at (result) {\diagramlabel{$i$}};
                \node at (12.25,-2.02) {\diagramlabel{$\mP_{8,i}\text{ in }\mS_8$}};
            }
        \end{tikzpicture}%
    }
    \caption{Spider evolution due to slack steps.}
    \label{fig:spider-evolution-slack}
\end{figure}
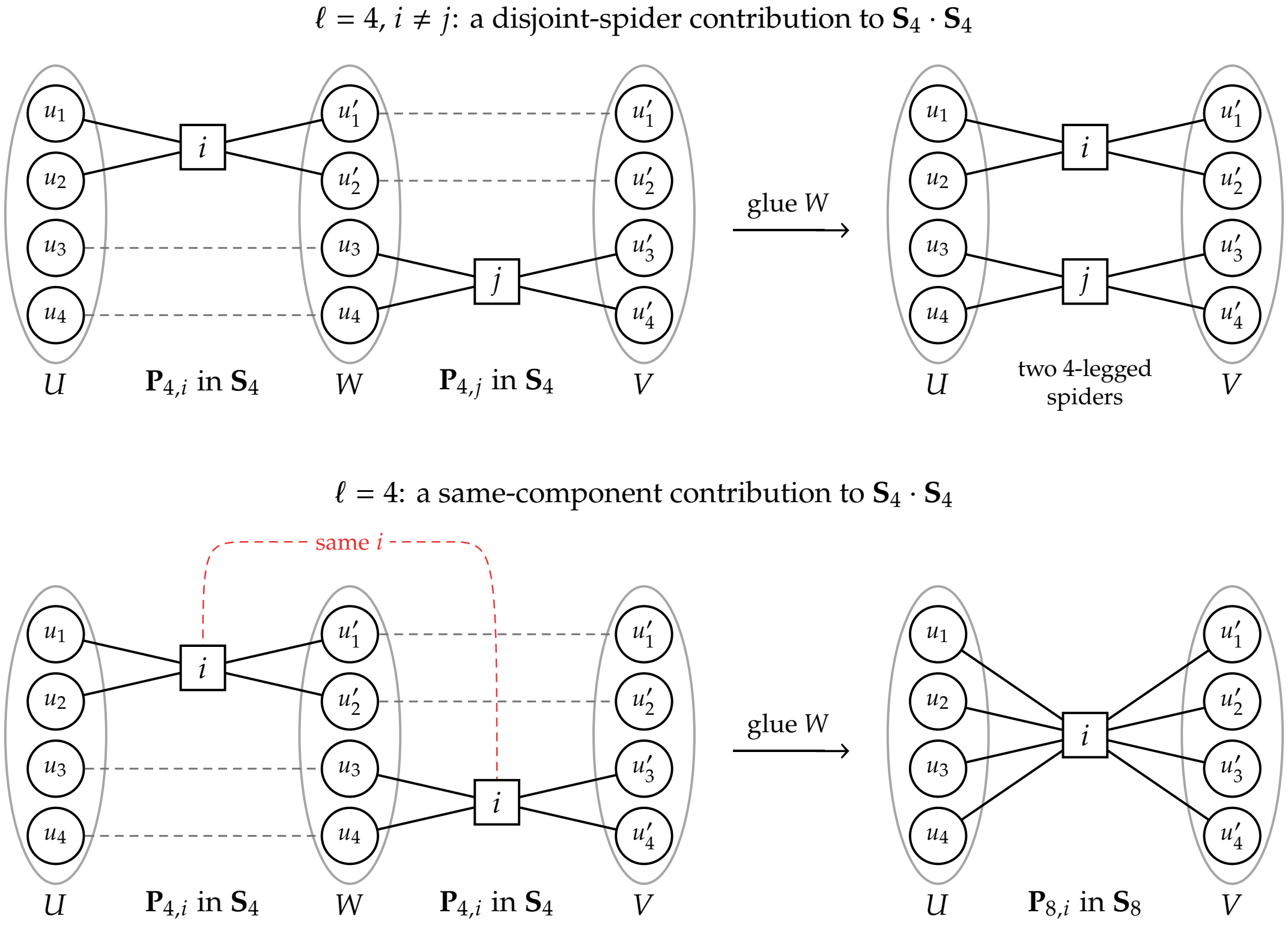

The upshot of the above invariance of spider shapes through dominant steps is the following handy grouping of walks in our trace calculation:
\begin{enumerate}
    \item At each step, we maintain an \emph{active} spider shape (which may be a disjoint union of spiders) that represents the square vertices incident to the current vertices on the walk boundary in the Kikuchi graph.
        This boundary is a vertex set in \smash{$\binom{n}{\ell}$}.
        For this discussion, we focus on the single-spider case.
    \item Let \smash{$\mP_{k,i}$} be the current active spider with \smash{$k\geq 4$}.
        We additionally maintain a coefficient \smash{$c(k)$} for the current active spider.
    \item If the subsequent step is dominant, we combine the effects of the two terms \smash{$2\mP_{4,i}$} and \smash{$-\mP_{8,i}$} on the current active spider.
        Their combined dominant effect is
        \begin{equation*}
            \bigl[c(k)\mP_{k,i}(2\mP_{4,i}-\mP_{8,i})\bigr]_{\mathrm{dom}}
                =
                c(k)\bigl(2\gamma_{k,4}-\gamma_{k,8}\bigr)\mP_{k,i} \, .
        \end{equation*}
        Thus a dominant step preserves the active spider shape and changes only its scalar coefficient.
        We may therefore suppress this step when tracking the evolution of the active shape, absorbing its contribution into the coefficient through the update
        \begin{equation*}
            c(k)\leftarrow c(k)\bigl(2\gamma_{k,4}-\gamma_{k,8}\bigr) \, .
        \end{equation*}
        More generally, a consecutive sequence of dominant steps can be collapsed into a single coefficient multiplying the same active spider matrix.

    \item We will additionally show that the change in the coefficient can be bounded in magnitude by \smash{$1$}; hence each dominant step does not increase the coefficient;
    \item For a slack-step either via \smash{$\mS_4$} or \smash{$\mS_8$}, the spider shape may change and we do not have perfect grouping of \smash{$\mP_{4,i}$} and \smash{$\mP_{8,i}$} as they do not necessarily produce the same active shape; however, we may use the inverse-polylogarithmic slack to offset this coefficient change.
        This allows us to again consider the subsequent step starting from a potentially updated \emph{active-spider}.

\end{enumerate}
\paragraph{Extension to disjoint spider components.}
The single-spider calculation extends component-wise to disjoint unions of balanced spiders.
A dominant step acts on one existing component and leaves all other components unchanged.
Summing over all existing square vertices therefore preserves the entire shape and adds the corresponding coefficients.

\begin{definition}[Parallel disjoint spider and its normalized matrix]
    \label{def:parallel-disjoint-spider}
    Fix \smash{$4\leq\ell\leq n/2$}.
    A \emph{parallel disjoint spider} \smash{$\alpha=((i_s,h_s))_{s=1}^w$} consists of vertex-disjoint balanced spiders with distinct square labels \smash{$i_1,\ldots,i_w\in[m]$}.
    Component \smash{$s$} has \smash{$h_s\geq1$} circle vertices on each of the left and right boundaries, with \smash{$K=\sum_{s=1}^w h_s\leq\ell$}.
    Each boundary has \smash{$\ell$} vertices; the remaining \smash{$\ell-K$} vertices are dormant in the intersection of both boundaries.

    Its normalized matrix, indexed by \smash{$U,V\in\binom{[n]}\ell$}, is
    \begin{equation*}
        \mP_\alpha[U,V]
            \coloneqq\frac{\mathbf{1}\{|U\setminus V|=K\}}
                    {\prod_{s=1}^w\dr{2h_s}}
              \sum_{\substack{
                  U\setminus V=\bigsqcup_s L_s\\
                  V\setminus U=\bigsqcup_s R_s\\
                  |L_s|=|R_s|=h_s\ (s\in[w])}}
              \prod_{s=1}^w \vv_{i_s}[L_s\cup R_s] \, ,
    \end{equation*}
    where \smash{$\vv_i[A]=\prod_{u\in A}\vv_i[u]$}.
    The partition parts are indexed by the fixed square labels \smash{$i_s$}; we sum over all such partitions, with no additional symmetry factor for repeated values of \smash{$h_s$}.
    For a single component, this gives \smash{$\mP_\alpha=\mP_{2h_1,i_1}$}.
\end{definition}

\begin{claim}
    \label{claim:parallel-spider-dominant-coefficient}
    Fix \smash{$4\leq\ell\leq n/2$}.
    Let \smash{$\alpha$} be a disjoint union of balanced spiders with distinct square labels \smash{$i_1,\ldots,i_w$}, where component \smash{$s$} has \smash{$h_s$} leaves on each side.
    Put \smash{$K=\sum_{s=1}^w h_s\leq\ell$}, and let \smash{$\mP_\alpha$} denote the corresponding normalized graph matrix, summed over boundary partitions.
    The remaining \smash{$\ell-K$} boundary vertices are dormant vertices in the intersection of boundaries.

    For \smash{$t\in\{4,8\}$}, the total dominant contribution from all incident square vertices satisfies
    \begin{equation*}
        \biggl[\mP_\alpha\sum_{s=1}^w \mP_{t,i_s}\biggr]_{\mathrm{dom}}
            =\gamma_{\alpha,t}\mP_\alpha \, ,
    \end{equation*}
    where
    \begin{equation*}
        \gamma_{\alpha,t}
            =
            \frac{\binom{n-\ell-K}{t/2}}
                 {\dr{t}}
            \sum_{s=1}^w\binom{h_s}{t/2} \, .
    \end{equation*}
    \begin{enumerate}
        \item For each \smash{$t\in\{4,8\}$}, \smash{$0\leq\gamma_{\alpha,t}\leq1$}.
            Moreover, \smash{$\gamma_{\alpha,t}>0$} if and only if \smash{$n-\ell-K\geq t/2$} and \smash{$h_s\geq t/2$} for some component \smash{$s$}.
        \item The signed combination satisfies
            \begin{equation*}
                |2\gamma_{\alpha,4}-\gamma_{\alpha,8}|<1 \, .
            \end{equation*}
    \end{enumerate}
\end{claim}
\begin{proof}
    Fix output boundaries \smash{$U,V$} and a partition specifying one term of \smash{$\mP_\alpha[U,V]$}.
    Let \smash{$R_s\subseteq V\setminus U$} be the \smash{$h_s$} right leaves of component \smash{$s$}.
    Each dominant contribution chooses a square label \smash{$i_s$} from the sum and has an intermediate boundary of the form
    \begin{equation*}
        W=(V\setminus B)\cup C,
            \qquad
            B\in\binom{R_s}{t/2},
            \quad
            C\in\binom{[n]\setminus(U\cup V)}{t/2} \, .
    \end{equation*}
    In the first factor, the selected component has right leaves \smash{$(R_s\setminus B)\cup C$}.
    The second factor has center \smash{$i_s$} and leaves \smash{$C\cup B$}.
    After identifying the two copies of \smash{$i_s$}, each edge incident to \smash{$C$} occurs twice and cancels, leaving exactly the right leaves \smash{$R_s$}.
    All left leaves and all other components remain unchanged.

    Conversely, every dominant contribution is uniquely specified by such a choice of \smash{$(s,B,C)$}.
    Since \smash{$|U\cup V|=\ell+K$}, summing over \smash{$s$} gives \smash{$\binom{n-\ell-K}{t/2}\sum_{s=1}^w\binom{h_s}{t/2}$} choices.
    The normalization of \smash{$\mP_\alpha$} is unchanged, while \smash{$\mP_{t,i_s}$} contributes the factor \smash{$1/\bigl(\dr{t}\bigr)$}.
    This gives the stated coefficient.

    \emph{Individual bounds.} The components have disjoint right leaf sets, so \smash{$\sum_{s=1}^w\binom{h_s}{t/2}\leq\binom{K}{t/2}$}: the sum counts only those subsets contained within a single component.
    Since \smash{$K\leq\ell$} and \smash{$0\leq n-\ell-K\leq n-\ell$}, we obtain
    \begin{equation*}
        0\leq\gamma_{\alpha,t}
            \leq
            \frac{\binom{n-\ell-K}{t/2}\binom{K}{t/2}}
                 {\dr{t}}
            \leq1 \, .
    \end{equation*}
    The denominator \smash{$\dr{t}$} is positive, so the coefficient formula also gives the stated positivity criterion.

    \emph{Signed bound.} Independently sample \smash{$Q\sim\binom V4$} and \smash{$Q'\sim\binom{[n]\setminus V}4$}.
    Set %
    \smash{$X_s=|Q\cap R_s|$} and \smash{$Y=|Q'\setminus U|$}.
    The sets \smash{$R_s$} are disjoint, so \smash{$\sum_sX_s\leq4$}.
    Counting the six pairs in each sample and using independence gives
    \begin{equation*}
        2\gamma_{\alpha,4}-\gamma_{\alpha,8}
            =\mathbb E\left[
                \frac1{18}\left(\sum_s\binom{X_s}{2}\right)\binom Y2
                -\sum_s\mathbf{1}\{X_s=4,\ Y=4\}
            \right] \, .
    \end{equation*}
    If some \smash{$X_s=Y=4$}, the expression inside the expectation is \smash{$2-1=1$}.
    Otherwise the indicator term vanishes.
    Both binomial factors are at most six, and at least one is at most three: either \smash{$Y\leq3$}, or every \smash{$X_s\leq3$}, in which case \smash{$\sum_s\binom{X_s}{2}\leq3$} since \smash{$\sum_sX_s\leq4$}.
    Thus the expression lies in \smash{$[0,1]$} in every case.

    If \smash{$K<2$}, both coefficients vanish.
    Otherwise, fix two vertices in \smash{$U\setminus V$}.
    The sample \smash{$Q'$} contains both with positive probability, and on this event \smash{$Y\leq2$}, so the expression inside the expectation is at most \smash{$1/3$}.
    Its expectation is therefore strictly less than \smash{$1$}.
    Together with nonnegativity, this proves the claimed absolute-value bound.
\end{proof}

\input{overview_bucketing.tex}

%% file: overview_bucketing.tex
\subsection{Auxiliary Techniques for the Full Tradeoff Window}
Beyond the main challenge of obtaining norm bounds with sharp leading constants for linear combinations of polynomial random matrices, the intricate correlations of the underlying entries also pose new obstacles to achieving the full tradeoff up to \smash{$\ell\sim n$} (rather than only \smash{$\ell\sim n^\delta$} for some small constant \smash{$\delta>0$}).
This section briefly outlines these obstacles and our new technique for addressing them.

\paragraph{Local bounds from averaging across two traversal directions.}

To obtain our block value bounds \smash{$B_q(\cdot)$}, we use the following averaging idea from the trace-method calculation in Theorem A.7 in the full version of~\cite{jon-etal22}, subsequently used in~\cite{cdx26}:
\begin{displayquote}
    For a given self-returning walk (i.e., a circle), we have freedom in encoding the walk in either direction (clockwise or counterclockwise).
    It suffices to pick a minimum-cost direction for the encoding; this cost is at most the average of the costs in the two directions.
\end{displayquote}

In our setting, this observation allows us to bound the factor assigned to a given step by analyzing that step under both traversal directions and taking the geometric mean of the resulting bounds.
This symmetrization is useful because a step that is expensive when viewed in one direction may be much cheaper when viewed in the reverse direction.

\begin{figure}[ht!]
    \centering
    \captionsetup[subfigure]{justification=centering,singlelinecheck=false}
    \newcommand{\drawdirectionstep}[1]{%
        \begin{tikzpicture}[x=1cm, y=1cm, font=\small, line width=0.7pt,
            vertex/.style={draw=black, fill=white, inner sep=1pt, minimum size=6.5mm},
            boundary/.style={draw=black!35, line width=0.8pt},
            identification/.style={draw=black!55, densely dashed, line width=0.6pt}]
            \foreach \x in {-2,2}
                \draw[boundary] (\x,-0.5) ellipse[x radius=0.65cm, y radius=2.7cm];

            \foreach \k/\y/\hub in {1/1.6/i,2/0/j} {
                \node[vertex, circle] (l\k) at (-2,\y) {\diagramlabel{$u_\k$}};
                \node[vertex, circle] (r\k) at (2,\y) {\diagramlabel{$u'_\k$}};
                \node[vertex, rectangle] (\hub) at (0,\y) {\diagramlabel{$\hub$}};
                \draw (l\k) -- (\hub) -- (r\k);
            }
            \node[vertex, circle] (w) at (0,0.8) {\diagramlabel{$w$}};
            \draw (i) -- (w) -- (j);

            \foreach \k/\y in {4/-1,5/-1.8,6/-2.6} {
                \node[vertex, circle, fill=black!5] (l\k) at (-2,\y) {\diagramlabel{$u_\k$}};
                \node[vertex, circle, fill=black!5] (r\k) at (2,\y) {\diagramlabel{$u_\k$}};
                \draw[identification] (l\k) -- (r\k);
            }
            \draw[#1] (-0.65,-3.45) -- (0.65,-3.45);
        \end{tikzpicture}%
    }
    \begin{subfigure}[b]{0.48\textwidth}
        \centering
        \drawdirectionstep{->}
        \caption{First appearances in the forward pass.}
    \end{subfigure}
    \hfill
    \begin{subfigure}[b]{0.48\textwidth}
        \centering
        \drawdirectionstep{<-}
        \caption{Final appearances in the backward pass.}
    \end{subfigure}
    \caption{Vertex appearances in the Kikuchi lift \smash{$\mK_{\beta,\ell}$}.}
    \label{fig:kikuchi-lift-vertex-appearances}
\end{figure}
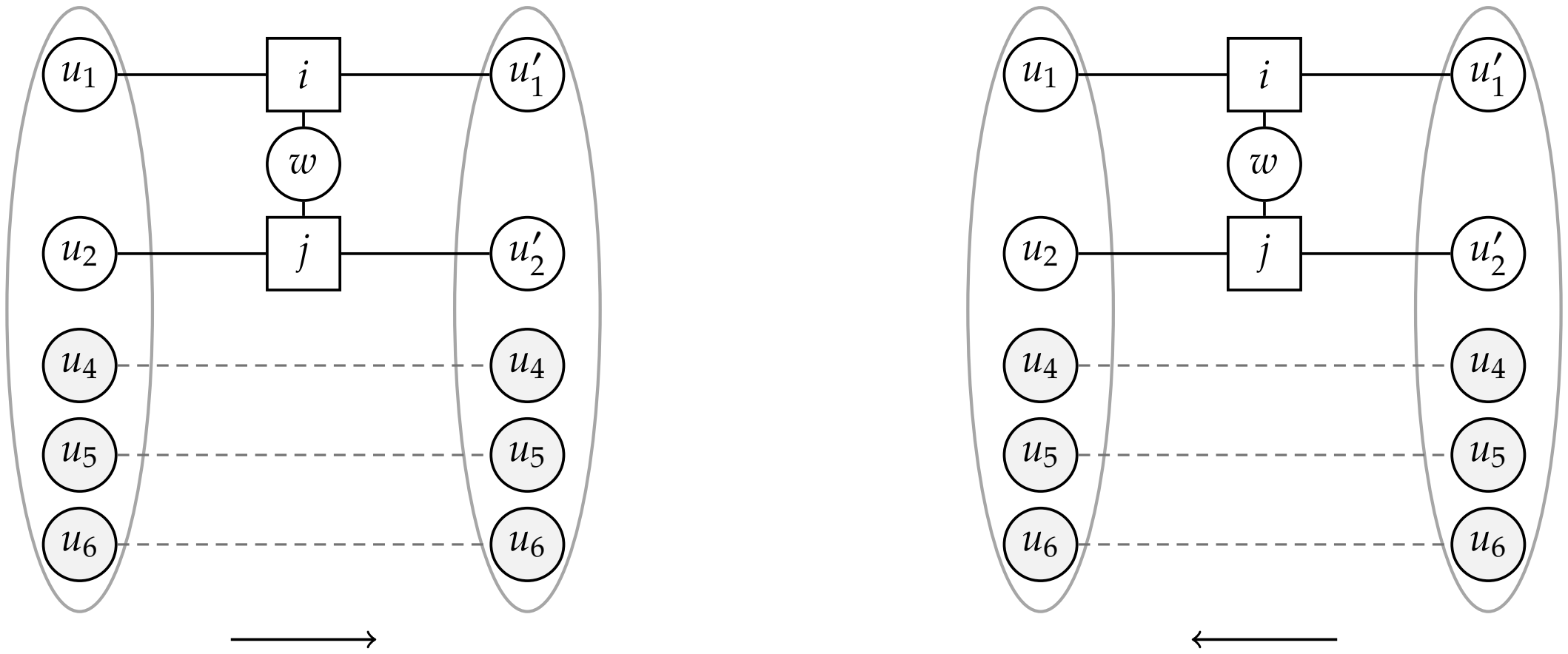

We now apply this principle to derive the desired block-value bound for the steps of \smash{$\mK_{\beta,\ell}$} and, in doing so, illustrate the main idea of our analysis.
\begin{definition}[Kikuchi lift \smash{$\mK_{\beta,\ell}$}] \label{def:beta-kikuchi-lift}
    For \smash{$U,V\in\binom{[n]}{\ell}$}, let \smash{$D=U\triangle V$}, \smash{$L=U\setminus V$}, \smash{$R=V\setminus U$}, and define
    \begin{equation*}
        \mK_{\beta,\ell}[U,V]
        \coloneqq
        \begin{cases}
            \displaystyle
            \sum_{\substack{i,j\in[m]\\i\neq j}}
            \sum_{\substack{A\subseteq D\\|A\cap L|=|A\cap R|=1}}
            \sum_{w\in[n]\setminus D}
            v_i[w]v_j[w]
            \prod_{u\in A}v_i[u]
            \prod_{u\in D\setminus A}v_j[u],
            & |D|=4,\\[2pt]
            0, & \text{otherwise} \, .
        \end{cases}
    \end{equation*}
    As we explain in the preliminaries, this matrix admits a diagrammatic representation in the language of graph matrices, as illustrated in \Cref{fig:kikuchi-lift-vertex-appearances}.
    This matrix is the level-\smash{$\ell$} Kikuchi lift of  the zero-collision multilinear quartic part of the polynomial \smash{$\sum_{i\neq j}\langle v_i,v_j\rangle \langle v_i,\vx\rangle^2\langle v_j,\vx\rangle^2$} arising in the analysis for \smash{$k=3$}.
\end{definition}

For concreteness, we fix our traversal direction from left to right in \smash{$\mK_{\beta,\ell}$}, and consider the following step in which all vertices outside \smash{$\{u_1,u_2,u_4,u_5,u_6\}$} are making their first appearance within the current step, i.e., \smash{$\{u_1',u_2',i,j,w\} $} are all new to the walk.
Such a step is a candidate dominant step in the walk for \smash{$\mK_{\beta,\ell}$}.

\begin{claim}
    Let \smash{$\Fstatus$} be a step of \smash{$\mK_{\beta,\ell}$} in which all vertices outside the current boundary are appearing for the first time for a given traversal direction \smash{$\rightarrow$}.
    We have
    \begin{equation*}
        B_{\rightarrow} (\Fstatus) \leq n^3 \cdot m^2 \cdot \ell^2 \,.
    \end{equation*}
\end{claim}

\begin{proof}
    It follows from a degree bound for a vertex in the Kikuchi graph.
    Concretely, we have
    \begin{enumerate}
        \item Each new incoming vertex from \smash{$\{i,j,w,u_1',u_2'\}$} contributes a factor of \smash{$n$} or \smash{$m$} depending on its vertex type;
        \item Each outgoing vertex from \smash{$\{u_1,u_2\}$} contributes a factor of \smash{$\ell$} as we need to specify which vertex gets removed from the current boundary of \smash{$\{u_1,u_2,u_4,u_5,u_6\} $};
        \item There is no encoding needed for the dormant vertices \smash{$\{u_4,u_5,u_6 \} $} in the intersection.
    \end{enumerate}
\end{proof}

\begin{claim}
    Similarly, let \smash{$\Lstatus$}  be a step of \smash{$\mK_{\beta,\ell}$}  in which all vertices outside the boundary are appearing for the final time in a given direction \smash{$\leftarrow$}.
    We have
    \begin{equation*}
        B_\leftarrow(\Lstatus)= O(\ell)\,.
    \end{equation*}
\end{claim}
\begin{proof}
    A naive encoding could incur a factor as large as \smash{$(2q)^5$}, since one might need to identify up to five vertices that have appeared previously in the walk.
    The key observation from~\cite[Claim~3.14 and Corollary~3.15 in the full version]{kx26}, however, is the following:
    \begin{displayquote}
        If a vertex makes its final appearance at a given step, then every incident edge that has appeared an odd number of times in the prefix must also appear at that step.
    \end{displayquote}
    Consequently, once a last-appearance vertex has been identified, the vertices connected to it through these edges can be recovered without any additional encoding cost.
    Applying this observation to the present step reduces the total encoding cost to \smash{$O(\ell)$}.
\end{proof}

We now combine these one-directional bounds using the two-direction averaging principle described above.
For convenience, fix \smash{$\rightarrow$} as the clockwise traversal direction and \smash{$\leftarrow$} as the counterclockwise direction.
Let \smash{$B_{\rightarrow}(\tau)$} and \smash{$B_{\leftarrow}(\tau)$} denote the block-value bounds obtained from the factor-assignment scheme when \smash{$\tau$} is encoded in the two respective directions, before averaging.
We use \smash{$B(\tau)$} for the final symmetrized block-value bound.

\begin{claim}
    Let \smash{$\tau$} be the current step such that all vertices outside the current boundary are making their first appearance when traversing from left to right in the \smash{$\rightarrow$} direction.
    We have
    \begin{equation*}
        B(\tau) \leq \sqrt{B_{\rightarrow}(\Fstatus) \cdot B_{\leftarrow}(\Lstatus)} =\sqrt{n}^3 \sqrt{m}^2 \sqrt{\ell}^3 \,.
    \end{equation*}
\end{claim}

\begin{proof}
    Our idea is that \smash{$\tau$} is an \smash{$\Fstatus$}-step when traversing in the \smash{$\rightarrow$} direction, while it becomes an \smash{$\Lstatus$}-step in the reversed direction of \smash{$\leftarrow$}.
    Taking the average of the two traversal directions gives us the desired block-value bound, which matches our candidate norm bound for the matrix \smash{$\mK_{\beta,\ell}$}.
\end{proof}

To formally obtain a block-value bound, in addition to considering the \smash{$\Fstatus/\Lstatus$} steps defined above by their vertex-appearance statuses, we need to bound all possible vertex-appearance statuses.
Typically, this can be done by identifying the dominant vertex-appearance status and comparing its block value with those of the remaining statuses.
We defer the formal definition to the subsequent sections.

\paragraph{Pursuing the full tradeoff up to \smash{$\ell \lesssim n$}.}
With the preceding framework in place, we are now ready to illustrate the first challenge specific to our setting: obtaining a sharp norm bound for \smash{$\mK_{\beta,\ell}$} throughout the full range \smash{$\ell\lesssim n$}.
A trace-moment analysis analogous to those used for random CSPs and tensor PCA is sufficient when \smash{$\ell\lesssim n^\varepsilon$}, and can in fact be pushed to roughly \smash{$\ell\lesssim n^{3/4}$}.
The genuine difficulty only emerges once \smash{$\ell\gg n^{3/4}$}.

To see the obstruction, consider an \smash{$\Fstatus_S$}-step in the clockwise direction from left to right.
Here, all edges appearing in the step are new, while every vertex outside the current left boundary makes a \emph{middle appearance}: it has appeared previously in the walk and will appear again later.
A straightforward encoding gives
\begin{equation*}
    B_{\rightarrow}(\Fstatus_S)
    \leq
    \ell^2\cdot O(q)^5 \, .
\end{equation*}
The two outgoing boundary vertices (\smash{$\{u_1,u_2\}$} in \Cref{fig:walk}) contribute the usual factor \smash{$\ell^2$}, while each of the five off-boundary vertices can be identified from one of its previous appearances at a cost of \smash{$O(q)$}.
Recall that we may take
\begin{equation*}
    q=\tilde{\Theta}(\log \MatrixDimension)
    =
    \tilde{O}(\ell) \, .
\end{equation*}
Thus, in the forward direction, this step is still "cheap" enough for our purposes.

The difficulty appears after reversing the traversal direction.
The same outgoing boundary vertices are no longer making their \emph{final} appearances; they remain middle-appearance vertices.
Let us call the resulting reverse step an \smash{$\Lstatus_S$}-step.
Consequently, the succinct last-appearance encoding used for ordinary \smash{$\Lstatus$}-steps, following~\cite{kx26}, is no longer available.
A naive encoding instead gives
\begin{equation*}
    B_{\leftarrow}(\Lstatus_S)
    \leq
    O(q)^5 \, .
\end{equation*}
Indeed, in the reverse traversal, each of the five relevant vertices must in general be identified through a previous occurrence in the walk, incurring an \smash{$O(q)$} cost for each.

Applying the two-direction averaging principle therefore yields only
\begin{equation*}
    \begin{aligned}
        B(\Fstatus_S)
        &\leq
        \sqrt{
        B_{\rightarrow}(\Fstatus_S)\,
        B_{\leftarrow}(\Lstatus_S)
        }
        \leq
        O(\ell q^5)
        \leq
        \ell^6\polylog(n) \, .
    \end{aligned}
\end{equation*}
This is precisely where the naive trace-moment argument ceases to be sharp.
Indeed, our target local bound is \smash{$n^{3/2}m\ell^{3/2}.$}
At the desired overcompleteness threshold \smash{$m\asymp n^{3/2}\sqrt{\ell},$} this becomes \smash{$n^{3/2}m\ell^{3/2} \asymp n^3\ell^2.$}
Hence the naive bound \smash{$\ell^6\polylog(n)$} can be absorbed only when \smash{$\ell\lesssim n^{3/4}$} up to polylogarithmic factors.
This falls short of the full range \smash{$\ell\lesssim n$} that is needed to obtain our desired running time-overcompleteness tradeoff.

\paragraph{Succinct encoding from vertex-degree bucketing.}
To improve the dependence of our norm bound on \smash{$q$}, and hence ultimately on \smash{$\ell$}, we adapt an encoding idea from~\cite{cdx26}.
There, the technique was used to obtain the correct \smash{$q$}-dependence in norm bounds for random hypergraphs, while avoiding the hypergraph decomposition and degree-pruning arguments commonly used in random CSP refutation.

Those tools no longer apply in our setting.
Indeed, both the input tensor and the underlying random variables are fully dense, leaving no meaningful notion of sparsity that could be exploited by removing high-degree vertices from the underlying instance.
The obstruction in our trace-moment calculation is of a different nature: what causes the expensive encoding is not a vertex of high degree in the underlying tensor or hypergraph, but rather a vertex that has high degree within the \emph{global trace walk} itself.

This distinction suggests returning to the encoder-decoder viewpoint of walk counting.
Our crucial observation is that, if the decoder is given the (nonzero) degrees of all vertices in the global walk, then occurrences of high-degree vertices can be encoded much more succinctly than by specifying one of their \smash{$O(q)$} possible previous appearances.
In particular, the following degree-bucketing scheme allows us to replace the naive \smash{$O(q)$} encoding cost by a substantially smaller degree-sensitive cost.
\begin{claim}[Encoding via degree buckets]
    Provided the decoder has access to the nonzero degrees of all vertices in the global walk, a cost of \smash{$\tilde{O}( {O(q)}/{\deg(v_i) } ) $} is sufficient to specify a vertex \smash{$v_i$} that has made a prior appearance in the walk.
\end{claim}
\begin{proof}
    Given the degree information for a walk with \smash{$O(q)$} edges, the decoder may assign each previously appearing vertex to a bucket based on \smash{$\log \deg(v_i)$}; that is, we have a bucket for degrees in \smash{$[2^{t}, 2^{t+1})$} for each \smash{$t\leq O(\log q)$}.
    By Markov's inequality, each bucket contains at most \smash{$O({O(q)}/{\deg(v_i) })  $} vertices.

    Hence, to specify a vertex, it suffices for the encoder to put down the following information:
    \begin{enumerate}
        \item Bucket label corresponding to the vertex-degree: there are at most \smash{$ O(\log q)$} buckets, and this is a factor of \smash{$O(\log \ell ) = \tilde{O}_n(1)$};
        \item Vertex label within a degree-bucket: there are at most \smash{$O({O(q)}/{\deg(v_i) })  $} vertices within a given bucket.
    \end{enumerate}
    Combining the above gives our desired claim.
\end{proof}

Next, to ensure the premise of the above claim, we note that the degree information can be easily communicated at a negligible cost of \smash{$\tilde{O}(1) $} per vertex from the encoder to the decoder by the following observation:

\begin{enumerate}
    \item The encoder may pre-process the degree information of each vertex to appear in the walk at the start of the encoding process.
    \item When each vertex appears for the first time in the encoding process, the encoder may additionally encode the degree-bucket of the new vertex at a cost of \smash{$O(\log \ell ) = \tilde{O}_n(1)$} that is again negligible.
        Formally, this incurs an overhead of \smash{$\tilde{O}(1)$} for each vertex making its first appearance.
\end{enumerate}

With the improved encoding argument above, we are now ready to see how it helps with our block -- value bounds for \smash{$\Fstatus_S$} and \smash{$\Lstatus_S$}.
The upshot of the additional \smash{$1/\deg(\cdot)$} factor from the degree -- bucketing is that when we traverse in the other direction, a \smash{$\deg(\cdot)$} factor from the vertex is sufficient to identify the subsequent vertex -- effectively saving a factor of \smash{$q$} altogether.
Concretely, we have the following claim.

\begin{claim}[Improved bounds for \smash{$\Fstatus_S$} and \smash{$\Lstatus_S$}]
    For an \smash{$\Fstatus_S$}-step (from left to right) of \smash{$\mK_{\beta,\ell}$}, we have
    \begin{equation*}
        B_{\rightarrow} (\Fstatus_S) \leq \tilde{O}(1) \cdot \ell^2 \cdot \frac{q}{\deg(i)} \cdot \frac{q}{\deg(j)} \cdot  q^3
        \,,
    \end{equation*}
    and
    \begin{equation*}
        B_{\leftarrow} (\Lstatus_S) \leq \tilde{O}(1) \cdot \deg(i)\cdot \deg(j) \cdot q^3\,.
    \end{equation*}
\end{claim}
\begin{proof}
    To see our bound for \smash{$B_{\rightarrow}(\Fstatus_S)$}, we apply the improved encoding for vertices \smash{$i$} and \smash{$j$} only.
    The remaining factors are identical to those in the previous bound.

    For our \smash{$B_{\leftarrow}(\Lstatus_S)$} bound, both edges \smash{$(i,u_1')$} and \smash{$(j,u_2')$} have made prior appearances (since each edge needs to appear twice, and each is making a new appearance in the \smash{$\rightarrow$} direction), and hence can be specified at a cost of \smash{$O(q)$} each.
    To identify \smash{$u_1,u_2$}, apply degree-encoding from vertices \smash{$i$} and \smash{$j$}, which gives us a bound of \smash{$\deg(i)\cdot \deg(j)$} in total.
    The vertex \smash{$w$} can be additionally identified in \smash{$O(q)$}.
    Combining the above gives us
    \begin{equation*}
        B_{\rightarrow}(\Lstatus_S) \leq \tilde{O}(1) \cdot q^2 \cdot \deg(i) \cdot \deg(j) \cdot q= q^3 \cdot \deg(i)\cdot \deg(j)\,.
    \end{equation*}
\end{proof}

Finally, applying the averaging principle across traversal directions gives a final block-value bound of
\begin{equation*}
    \sqrt{B_{\rightarrow} (\Fstatus_S) \cdot  B_{\leftarrow} (\Lstatus_S) } \leq \tilde{O}(1)
     \sqrt{q^8 \cdot \ell^2} \leq  \tilde{O}(1) \cdot \ell^{5}\,.
\end{equation*}
Again we compare this to our target norm bound, which dominates as long as \smash{$\ell \lesssim n$}, as desired.
In our subsequent sections, we formally verify the other cases of vertex-appearance status to show that our candidate matrix norm bound indeed holds, and establish bounds for the other matrices that arise in our setting.

%% file: prelims.tex
\section{Preliminaries}
\label{sec:prelims}

\subsection{General Notation}
\label{subsec:general-notation}
For a vector \smash{$\vx\in\R^n$}, we write \smash{$\vx[u]=x_u$} for its \smash{$u$}-th coordinate.
For a subset \smash{$U\subseteq[n]$} and a tuple \smash{$\uu=(u_1,\dots,u_s)\in[n]^s$}, we use the coordinate-product notation
\begin{equation*}
    \vx[U]\coloneqq\prod_{u\in U}x_u,
    \qquad
    \vx[\uu]\coloneqq\prod_{a=1}^{s}x_{u_a} \, .
\end{equation*}
For a positive integer \smash{$\ell \le n$}, we denote by \smash{$\vx^{\circledcirc \ell}$} the vector with entries indexed by \smash{$\binom{[n]}{\ell}$} defined as
\begin{equation*}
    \vx^{\circledcirc \ell}[U] \coloneqq \vx[U] = \prod_{u\in U}x_u \, .
\end{equation*}

For a nonempty finite set \smash{$\Omega$}, we write \smash{$\omega \sim\Omega$} to mean that \smash{$\omega$} is sampled uniformly from \smash{$\Omega$}.
For vectors \smash{$\vx,\vy \in \R^{\Omega}$}, the inner product \smash{$\langle \vx, \vy\rangle$} is defined with respect to expectation, i.e. \smash{$\langle \vx, \vy\rangle = \E_{\omega \sim \Omega} x_\omega y_\omega$}.
The \smash{$L_2$} norm of \smash{$\vx$}, denoted \smash{$\|\vx\|_{L_2}$}, is defined as \smash{$\|\vx\|_{L_2} = \sqrt{\langle \vx, \vx\rangle}$}.

We write \smash{$f=\otil(g)$} to mean \smash{$f \le g/\log^C n$} for a sufficiently large constant \smash{$C>0$}, and use \smash{$\tilde{O}(\cdot)$} to suppress logarithmic factors in \smash{$n$}.
Throughout, we can assume \smash{$m \le \poly(n)$}.

\subsection{Probability}
\label{subsec:probability}

\begin{definition}[Subgaussian random variable]
    \label{def:subgauss}
    Let \smash{$\sigma>0$}.
    A random variable \smash{$X$} is \smash{$\sigma$}-subgaussian if one has \smash{$\Pr[|X|\ge t] \le 2 \exp(-t^2/\sigma^2)$} for all \smash{$t \ge 0$}.
\end{definition}

\begin{fact}[Subgaussian moments, see Proposition 2.6.1 in~\cite{ver26}]
    \label{fact:subgauss-moments}
    Let \smash{$\sigma>0$} and let \smash{$X$} be a \smash{$\sigma$}-subgaussian random variable.
    Then \smash{$\E |X|^p \le 3 p(p/2)^{p/2}\sigma^p$} for all \smash{$p \ge 1$}.
\end{fact}

\begin{fact}[Bernstein's inequality, see Theorem 2.9.5 in~\cite{ver26}]
    \label{fact:bernstein}
    Let \smash{$K>0$} and let \smash{$X_1, \dots, X_N$} be independent mean-zero random variables such that \smash{$|X_i| \le K$} for all \smash{$i \in [N]$}.
    Then, for every \smash{$t \ge 0$}, one has
    \begin{equation*}
        \Pr\left[\left|\sum_{i=1}^N X_i\right| \ge t\right] \le 2 \exp\left(-\frac{t^2/2}{\sum_{i=1}^N \E[X_i^2] + Kt/3}\right) \, .
    \end{equation*}
\end{fact}

\begin{fact}[Matrix norm bound]
    \label{fact:markov-norm}
    Let \smash{$\mM$} be a real-valued \smash{$N\times N$} random matrix, let \smash{$\eta \in (0,1/2)$}, let \smash{$\lambda \in \R_{\ge 0}$}, and let \smash{$q$} be an integer such that \smash{$q \ge (\log N + \lambda)/(2\log(1+\eta))$}.
    Then, with probability at least \smash{$1-\e^{-\lambda}$} one has
    \begin{equation*}
        \|\mM\| \le (1+\eta) \cdot \E\left[\tr\left(\left(\mM \mM^\top\right)^{q}\right)\right]^{\frac{1}{2q}} \, .
    \end{equation*}
\end{fact}
\begin{proof}
    Note that for any \smash{$\theta \ge 0$}, we have that \smash{$\|\mM\| > \theta$} implies \smash{$\tr((\mM \mM^\top)^{q}) > \theta^{2q}$}.
    Hence, by Markov's inequality and the requirement on \smash{$q$}, the claim follows easily.
\end{proof}

\subsection{Sum-of-Squares}\label{subsec:sos-prelims}

\begin{fact}[Sum-of-squares powering, see Fact~17 in~\cite{and-etal26} and Lemma~55 of~\cite{bs23}]
    \label{fact:sos-powers}
    Let \smash{$u$} be a variable, let \smash{$a\ge 0$} be a real constant, and let \smash{$t \ge 1$} be an integer.
    Then
    \begin{equation*}
        \{ u \ge a \}\sststile{2}{u} u^2 \ge a^2 \quad \text{ and } \quad \{ 0 \le u \le a \}\sststile{t}{u} u^t \le a^t\, .
    \end{equation*}
\end{fact}

\begin{fact}[Sum-of-squares simplification, see Lemma A.3 in the full version of~\cite{mss16}]
    \label{fact:sos-simplify}
    Let \smash{$u$} be a variable and let \smash{$a>0$} be a real constant.
    Then
    \begin{equation*}
        \{u^2\le a\} \sststile{2}{u} -\sqrt{a}\le u\le\sqrt{a} \, .
    \end{equation*}
\end{fact}

\begin{fact}[Sum-of-squares Cauchy-Schwarz inequality, see Lemma A.1 in the full version of~\cite{mss16}]
    \label{fact:sos-cauchy-schwarz}
    Let \smash{$\vu \in \R^N$} be a vector of variables,  and let \smash{$f_1,\dots,f_N$} and \smash{$g_1,\dots,g_N$} be real \smash{$N$}-variate polynomials of degrees at most \smash{$d_f$} and \smash{$d_g$}, respectively.
    Then
    \begin{equation*}
        \sststile{2(d_f+d_g)}{\vu}
        \left(\sum_{i=1}^N f_i(\vu) g_i(\vu)\right)^2
        \le \left(\sum_{i=1}^N f_i^2\right)\left(\sum_{i=1}^N g_i^2\right) \, .
    \end{equation*}
\end{fact}

\begin{fact}[Sum-of-squares AM-GM inequality, see Lemma A.1 in the full version of~\cite{bks15}]
    \label{fact:sos-am-gm}
    Let \smash{$\vu \in \R^N$} be a vector of variables.
    Then
    \begin{equation*}
        \{ u_i \ge 0 \quad \forall \, i \in [N]\} \sststile{N}{\vu} \prod_{i=1}^N u_i \le \frac{1}{N}\sum_{i=1}^N u_i^N \, .
    \end{equation*}
\end{fact}

\begin{fact}[Sum-of-squares H\"older's inequality]
    \label{fact:sos-hoelder}
    Let \smash{$\vu \in \R^N$} be a vector of variables,  let \smash{$p,q\ge 1$} be even integers such that \smash{$p\ge q$}, and let \smash{$t \ge 1$} be an integer.
    Then
    \begin{align*}
        \sststile{pt}{\vu} \left(\sum_{i=1}^N u_i^{p}\right)^t  \le   \left(\sum_{i=1}^N u_i^{(p-q)t}\right) \left(\sum_{i=1}^N u_i^{q}\right)^t\, .
    \end{align*}

\end{fact}
\begin{proof} This is a mild generalization of the proof given in~\cite{bks15}, so we include it here for completeness.
    First, we expand the left-hand side and write
    \begin{align*}
        \sststile{pt}{\vu} \left(\sum_{i=1}^N u_i^{p}\right)^t &= \sum_{i_1,\ldots,i_t \in [N]} u_{i_1}^{p} \cdots u_{i_t}^{p}  = \sum_{i_1,\ldots,i_t \in [N]}  \left(u_{i_1} \cdots u_{i_t}\right)^{q} \left(u_{i_1}^{p-q} \cdots u_{i_t}^{p-q}\right)  \, .
    \end{align*}
    For each \smash{$i_1,\ldots,i_t \in [N]$}, we apply \Cref{fact:sos-am-gm} to the \smash{$t$} sum-of-squares (i.e. certifiably non-negative) variables \smash{$u_{i_1}^{p-q},\ldots,u_{i_t}^{p-q}$} to obtain
    \begin{align*}
        \sststile{(p-q)t}{\vu} u_{i_1}^{p-q} \cdots u_{i_t}^{p-q}  \le \frac{1}{t}\sum_{j=1}^t u_{i_j}^{(p-q)t} \le \sum_{i=1}^N u_i^{(p-q)t} \, ,
    \end{align*}
    where the second inequality follows since each \smash{$i \in [N]$} can appear at most \smash{$t$} times in the tuple \smash{$(i_1,\ldots,i_t)$}.
    Since each product \smash{$ \left(u_{i_1} \cdots u_{i_t}\right)^{q}$} is a sum of squares, we can combine the above to conclude
    \begin{align*}
        \sststile{pt}{\vu} \left(\sum_{i=1}^N u_i^{p}\right)^t  \le \sum_{i_1,\ldots,i_t \in [N]}  \left(u_{i_1} \cdots u_{i_t}\right)^{q} \sum_{i=1}^N u_i^{(p-q)t}  =  \left(\sum_{i=1}^N u_i^{q}\right)^t \left(\sum_{i=1}^N u_i^{(p-q)t}\right) \, .
    \end{align*}

\end{proof}

\begin{fact}[Jensen's inequality for pseudoexpectations, see Fact 3.6 in~\cite{abh27}]
    \label{fact:jensen-pseudoexpectations}
    Let \smash{$\vu \in \R^N$} be a vector of variables,  let \smash{$f$} be a real \smash{$N$}-variate polynomial of degree at most \smash{$d$}, and let \smash{$t$} be a positive even integer.
    Then, for any degree-\smash{$dt$} pseudodistribution \smash{$\mu$} one has
    \begin{equation*}
        \pE_{\mu}[f(\vu)]^t \leq \pE_{\mu}[f(\vu)^t] \, .
    \end{equation*}
\end{fact}

\begin{fact}[Certifiable bounds on quadratic forms]
    \label{fact:cert-quad-form}
    Let \smash{$\vu \in \R^N$} be a vector of variables, and let \smash{$\mM $} be a real \smash{$N \times N$} matrix.
    Then
    \begin{equation*}
        \sststile{2}{\vu}  - \|\mM\| \|\vu\|_{L_2}^2 \le \langle \vu, \mM \vu\rangle \le \|\mM\| \|\vu\|_{L_2}^2 \, .
    \end{equation*}
\end{fact}
\begin{proof}
    The claim follows easily from the fact that \smash{$\|\mM\| \mI  \pm (\mM+\mM^\top)/2$} is positive semidefinite.
    Thus, its quadratic form is a sum-of-squares polynomial.
\end{proof}

\subsection{Graph Matrices}
\label{subsec:graph-matrix-prelims}
Graph matrices provide a versatile framework for analyzing structured random matrices arising in average-case problems.
They have played a central role in proving Sum-of-Squares lower bounds for a wide range of average-case inference problems~\cite{bar-etal19, pan21, pr22, jon-etal22, jprx23, kpx24, dkpp24, xu25, px25, px26}.
Beyond the sum-of-squares literature, graph matrices have also been used to analyze power-sum decompositions of polynomials~\cite{bhkx22}, the ellipsoid fitting conjecture~\cite{ptvw23, hkpx23, dlcptx26}, and first-order iterative algorithms, including belief propagation and approximate message passing~\cite{jp25}.

For completeness, we begin with a brief introduction to graph matrix definitions and techniques specialized to our setting.
We refer interested readers to the corresponding section in~\cite{jon-etal22} for a concise introduction to the subject, to~\cite{amp21} for a more comprehensive view, and to~\cite{px26} for the latest results in graph matrices.

\begin{definition}[Random input and edge signs]
    \label{def:random-input}
    The underlying random input is a collection of \smash{$n$}-dimensional Boolean vectors \smash{$\mG = (\vv_1,\ldots,\vv_m)$}, where \smash{$\vv_i\sim\{\pm 1\}^n$} independently for each \smash{$i\in[m]$}.
    Equivalently, we write \smash{$\mG\in \mathbb R^{m\times n}$} for the matrix whose \smash{$i$}-th row is \smash{$\vv_i$}.
    We think of \smash{$\mG$} as a complete bipartite graph that assigns a uniformly random sign to edges \smash{$(i,u) \in [m] \times [n]$}.
\end{definition}

\begin{definition}[Shape]
    \label{def:shape}
    A shape \smash{$\alpha$} is a tuple \smash{$ \alpha=(V(\alpha),L_\alpha,R_\alpha,E(\alpha)) $} associated with a graph \smash{$(V(\alpha),E(\alpha))$}.
    Each vertex in \smash{$V(\alpha)$} is assigned a vertex type in \smash{$\{\Ctype, \Stype\}$}.
    The graph \smash{$(V(\alpha),E(\alpha))$} is bipartite with respect to vertex types, meaning that for each edge \smash{$(a,b) \in E(\alpha)$} we have that \smash{$a$} is of type \smash{$\Stype$} and \smash{$b$} is of type \smash{$\Ctype$}.
    The subsets \smash{$L_\alpha,R_\alpha\subseteq V(\alpha)$} are called the left and right boundaries, respectively.
    The number of circle vertices in \smash{$L_\alpha$} and \smash{$R_\alpha$} must be the same, and also the number of square vertices in \smash{$L_\alpha$} and \smash{$R_\alpha$} must be the same.
    The subset \smash{$V(\alpha)\setminus (L_\alpha \cup R_\alpha)$} must not contain any isolated vertices.
    For a subset \smash{$W \subseteq V(\alpha)$}, we denote by \smash{$W_{\Ctype}$} and \smash{$W_{\Stype}$} the vertices in \smash{$W$} of type \smash{$\Ctype$} and \smash{$\Stype$} respectively.
\end{definition}

\begin{definition}[Vertex separator]
    \label{def:vert-separator}
    Let \smash{$\alpha$} be a shape.
    A vertex separator of \smash{$\alpha$} is a subset \smash{$S \subseteq V(\alpha)$} such that the subgraph \smash{$(V(\alpha),E(\alpha))\setminus S$}, resulting from removing \smash{$S$} and all edges incident on it, has no path from \smash{$L_\alpha$} to \smash{$R_\alpha$} and vice versa.
    Note that if \smash{$S$} contains vertices from \smash{$L_\alpha$} or \smash{$R_\alpha$}, then those vertices automatically do not have a path to \smash{$R_\alpha$} or \smash{$L_\alpha$}, respectively.
\end{definition}

\begin{definition}[Realization of a shape]
    \label{def:realization}
    Given a shape \smash{$\alpha$}, a realization of \smash{$\alpha$} is a function \smash{$\rho:V(\alpha)\to \mathbb N$} that assigns to each vertex a label from the range specified by its  type in a way that no two vertices of the same type get the same label.
    Formally, \smash{$\rho(V(\alpha)_{\Ctype})\subseteq [n]$}, \smash{$\rho(V(\alpha)_{\Stype})\subseteq [m]$}, and the restrictions of \smash{$\rho$}  to \smash{$V(\alpha)_{\Ctype}$} and to \smash{$V(\alpha)_{\Stype}$} are injective.
    We denote by \smash{$\rho(E(\alpha))$} the set of edges in \smash{$[m] \times [n]$} obtained by applying \smash{$\rho$} to the endpoints of each edge of \smash{$E(\alpha)$}.
\end{definition}

In \Cref{fig:overlapping-boundary-shapes}, we illustrate a four-legged spider arising in the analysis for \smash{$k=4$}, and the bridge shape arising in the analysis of the noise terms for \smash{$k=3$}.
Both examples have three isolated vertices shared by the left and right boundaries.

\begin{figure}[ht!]
    \centering
    \captionsetup[subfigure]{justification=centering,singlelinecheck=false}
    \tikzset{
        graph vertex/.style={draw=black, fill=white, line width=0.7pt,
            inner sep=1pt, minimum size=6.5mm},
        graph circle/.style={graph vertex, circle},
        graph square/.style={graph vertex, rectangle},
        graph edge/.style={draw=black, line width=0.7pt},
        graph boundary/.style={draw=black!35, line width=0.8pt},
        graph identification/.style={draw=black!55, densely dashed,
            line width=0.6pt}
    }
    \begin{subfigure}[b]{0.48\textwidth}
        \centering
        \begin{tikzpicture}[x=1cm, y=1cm, font=\small]
            \draw[graph boundary] (-2,-0.5)
                ellipse[x radius=0.65cm, y radius=2.7cm];
            \draw[graph boundary] (2,-0.5)
                ellipse[x radius=0.65cm, y radius=2.7cm];
            \node at (-2,2.5) {\diagramlabel{$L_\alpha$}};
            \node at (2,2.5) {\diagramlabel{$R_\alpha$}};

            \node[graph circle] (l1) at (-2,1.6) {\diagramlabel{$u_1$}};
            \node[graph circle] (l2) at (-2,0) {\diagramlabel{$u_2$}};
            \node[graph circle] (r1) at (2,1.6) {\diagramlabel{$u'_1$}};
            \node[graph circle] (r2) at (2,0) {\diagramlabel{$u'_2$}};
            \node[graph square] (i) at (0,0.8) {\diagramlabel{$i$}};
            \foreach \v in {l1,l2,r1,r2}
                \draw[graph edge] (i) -- (\v);

            \foreach \k/\y in {3/-1,4/-1.8,5/-2.6} {
                \node[graph circle, fill=black!5] (l\k) at (-2,\y) {\diagramlabel{$u_\k$}};
                \node[graph circle, fill=black!5] (r\k) at (2,\y) {\diagramlabel{$u_\k$}};
                \draw[graph identification] (l\k) -- (r\k);
            }
        \end{tikzpicture}
        \caption{Level-\smash{$5$} lift of the four-legged\\spider at lift level \smash{$\ell=5$}.}
        \label{fig:prelims-spider}
    \end{subfigure}
    \hfill
    \begin{subfigure}[b]{0.48\textwidth}
        \centering
        \begin{tikzpicture}[x=1cm, y=1cm, font=\small]
            \draw[graph boundary] (-2,-0.5)
                ellipse[x radius=0.65cm, y radius=2.7cm];
            \draw[graph boundary] (2,-0.5)
                ellipse[x radius=0.65cm, y radius=2.7cm];
            \node at (-2,2.5) {\diagramlabel{$L_{\beta_0}\cup W$}};
            \node at (2,2.5) {\diagramlabel{$R_{\beta_0}\cup W$}};

            \node[graph circle] (l1) at (-2,1.6) {\diagramlabel{$u_1$}};
            \node[graph circle] (l2) at (-2,0) {\diagramlabel{$u_2$}};
            \node[graph circle] (r1) at (2,1.6) {\diagramlabel{$u'_1$}};
            \node[graph circle] (r2) at (2,0) {\diagramlabel{$u'_2$}};
            \node[graph square] (i) at (0,1.6) {\diagramlabel{$i$}};
            \node[graph circle] (w) at (0,0.8) {\diagramlabel{$w$}};
            \node[graph square] (j) at (0,0) {\diagramlabel{$j$}};
            \draw[graph edge] (l1) -- (i) -- (r1);
            \draw[graph edge] (l2) -- (j) -- (r2);
            \draw[graph edge] (i) -- (w) -- (j);

            \foreach \k/\y in {3/-1,4/-1.8,5/-2.6} {
                \node[graph circle, fill=black!5] (l\k) at (-2,\y) {\diagramlabel{$u_\k$}};
                \node[graph circle, fill=black!5] (r\k) at (2,\y) {\diagramlabel{$u_\k$}};
                \draw[graph identification] (l\k) -- (r\k);
            }
        \end{tikzpicture}
        \caption{Level-\smash{$5$} lift of the \smash{$0$}-collision \\ fourth-order noise shape.}
        \label{fig:prelims-h4}
    \end{subfigure}

    \captionsetup{width=.9\linewidth}
    \caption{Examples of shapes with overlapping boundaries. Square vertices take labels in \smash{$[m]$}, and circle vertices take labels in \smash{$[n]$}. The ovals indicate the left and right boundaries. Each dashed line identifies two drawings of the same shared vertex; dashed lines are not edges of the shape.}
    \label{fig:overlapping-boundary-shapes}
\end{figure}

We now describe how a shape gives rise to a matrix once the underlying random input \smash{$\mG$} is fixed.
In this work, we focus on graph matrices whose rows and columns are indexed by sets rather than ordered tuples, consistent with our definition of Kikuchi matrices.

\begin{definition}[Graph matrix of a shape]
    \label{def:graph-matrix-for-shape}
    Let \smash{$\alpha$} be a shape, and recall that the underlying random input is given by the vectors \smash{$\mG = (\vv_1,\dots,\vv_m)$} where \smash{$\vv_i \sim \{\pm 1\}^n$} independently for each \smash{$i \in [m]$}.
    The graph matrix of \smash{$\alpha$} is the random matrix \smash{$\cm_\alpha$} indexed by labelings of the left and right boundaries of \smash{$\alpha$}, where each entry \smash{$((S,S'),(T,T')) \in \bigl( \binom{n}{| (L_\alpha)_{\Ctype}|}  \times  \binom{m}{| (L_\alpha)_{\Stype}|}\bigr) \times \bigl( \binom{n}{| (R_\alpha)_{\Ctype}|}  \times  \binom{m}{| (R_\alpha)_{\Stype}|}\bigr)$} is defined as

    \begin{equation*}
        \cm_{\alpha}[(S,S'),(T,T')]
            =
            \sum_{\substack{
                \rho:\,V(\alpha)\to \mathbb N \\
                \rho \text{ is a realization of } \alpha \\
                \rho((L_\alpha)_{\Ctype})=S, \rho((R_\alpha)_{\Ctype})=T, \\
                \rho((L_\alpha)_{\Stype})=S', \rho((R_\alpha)_{\Stype})=T'
            }}
            \prod_{(i,u)\in \rho(E(\alpha))} \vv_i[u] \, .
    \end{equation*}
\end{definition}

We remark that, for each entry \smash{$\cm_\alpha[(S,S'),(T,T')]$}, the realizations we sum over must map the boundary of \smash{$\alpha$} to \smash{$(S,S'),(T,T')$}.
Thus, the entry is a sum over labelings of the internal vertices \smash{$ V(\alpha)\setminus (L_\alpha\cup R_\alpha)$} and compatible permutations of the elements inside each boundary set \smash{$S,S',T,T'$}.

We will make use of the following norm bounds for graph matrices, which are by now standard tools to handle lower-order terms that do not warrant too much care.

\begin{theorem}[Rough norm bounds for graph matrices -- adapted from Corollary 8.6 of~\cite{amp21}]
    \label{thm:graph-matrix-norm}
    Let \smash{$\alpha$} be a shape, and let \smash{$O_{|V(\alpha)|}(\cdot)$} hide factors solely depending on \smash{$|V(\alpha)|$}.
    With high probability over the underlying random input, we have
    \begin{equation*}
        \begin{aligned}
            \|\cm_\alpha \|
            &\le O_{|V(\alpha)|}\left(\log^{|V(\alpha)|} (n+m)\right) \cdot \max_{S:\text{ \upshape separator for }\alpha } \sqrt{n}^{|V(\alpha )_{\Ctype} \setminus S| }  \sqrt{m}^{|V(\alpha)_{\Stype}\setminus S|}\,.
        \end{aligned}
    \end{equation*}
\end{theorem}
The maximum over vertex separators in the above bound can be calculated by finding a vertex separator of minimum-weight with respect to the function \smash{$w(S)= |S_{\Ctype}|\log_m n+ |S_{\Stype}|$}.
This yields the bound \smash{$\sqrt{n} ^{|V(\alpha)_{\Ctype}|-|S^*_{\Ctype}|}\sqrt{m}^{|V(\alpha)_{\Stype}|-|S^*_{\Stype}|}$}, where \smash{$S^*$} is a minimum weight vertex separator.
In this work, we only make black-box use of \Cref{thm:graph-matrix-norm} when \smash{$|V(\alpha)|=O(1)$}.
Even if the Kikuchi matrices that we consider can be written as graph matrices, the corresponding shape would have a number of vertices proportional to the Kikuchi level.
The dependence on \smash{$|V(\alpha)|$} in the above bound makes a black-box application of \Cref{thm:graph-matrix-norm} inconclusive whenever \smash{$\ell \gtrsim \log n$}.

\subsection{Kikuchi Lifts of Graph Polynomials}

Below we give formal definitions of the Kikuchi matrices that we use throughout our work.
We refer  the reader to the works of~\cite{hkm23, gkm24, wem25, kx26} for an excellent reference.

We are generally interested in the Kikuchi matrix corresponding to a certain kind of polynomial, which can be seen as arising from a shape.

\begin{definition}[Graph polynomial]
    \label{def:graph-poly}
    Let \smash{$\alpha$} be a shape such that \smash{$L_\alpha$} and \smash{$R_\alpha$} are non-empty, disjoint and only contain circle vertices, and let \smash{$r = |L_\alpha \cup R_\alpha|$}.
    The graph polynomial \smash{$p_\alpha(\vx)$} with shape \smash{$\alpha$} is the \smash{$n$}-variate real homogeneous multilinear polynomial of degree \smash{$r$} defined as
    \begin{equation*}
        p_\alpha(\vx) = \binom{n}{r/2} \langle \vx^{\circledcirc r/2} , \mM_{\alpha} \vx^{\circledcirc r/2} \rangle \, .
    \end{equation*}
\end{definition}

We define the Kikuchi matrix with respect to a shape \smash{$\alpha$} which corresponds to a square matrix with $\smash{|L_\alpha| = |R_\alpha| = r/2}$ for some \smash{$r$}.
This corresponds to the Kikuchi lift of the graph polynomial \smash{$p_\alpha$}.

\begin{definition}[Kikuchi lift of a shape]
    \label{def:kikuchi-shape}
    Let \smash{$\alpha$} be a shape such that \smash{$L_\alpha$} and \smash{$R_\alpha$} are non-empty, disjoint and only contain circle vertices, let \smash{$r = |L_\alpha \cup R_\alpha|$}, and let \smash{$\ell$} be an integer with \smash{$r/2 \le \ell \le n-r/2$}.
    The level-\smash{$\ell$} Kikuchi lift $\smash{\mK_{\alpha,\ell}}$  for \smash{$\alpha$} is a matrix with entries indexed by $\smash{U,V \in \binom{[n]}{\ell}}$ and defined as
    \begin{equation*}
        \mK_{\alpha,\ell}[U,V] =
        \begin{cases}
            \mM_{\alpha}[U\setminus V, V\setminus U], & \text{if } |U \triangle V| = r, \\
            0 & \text{otherwise} \, .
        \end{cases}
    \end{equation*}
\end{definition}

The notion of graph polynomials and Kikuchi lifts can be linked via the following basic observation.

\begin{lemma}\label{lem:kikuchi-lift-quadratic-form}
    Let \smash{$\alpha$} be a shape such that \smash{$L_\alpha$} and \smash{$R_\alpha$} are non-empty, disjoint and only contain circle vertices, let \smash{$r = |L_\alpha \cup R_\alpha|$}, and let \smash{$\ell$} be an integer with \smash{$r/2 \le \ell \le n-r/2$}.
    Then
    \begin{equation*}
        \{x_u^2=1 \,\, \forall u\in[n]\} \sststile{2\ell}{\vx}
        p_\alpha(\vx)
        = \frac{\binom{n}{\ell}}{\binom{n-r}{\ell-r/2}}
        \langle \vx^{\circledcirc \ell}, \mK_{\alpha,\ell}\vx^{\circledcirc \ell}\rangle \, .
    \end{equation*}
\end{lemma}

\begin{proof}
    Every pair \smash{$U,V\in\binom{[n]}{\ell}$} with \smash{$|U\triangle V|=r$} can be written uniquely as $U=S\cup W, \qquad V=T\cup W$, where \smash{$S,T\in\binom{[n]}{r/2}$} are disjoint and \smash{$W\in\binom{[n]\setminus(S\cup T)}{\ell-r/2}$}.
    For each fixed pair \smash{$(S,T)$}, there are exactly \smash{$\binom{n-r}{\ell-r/2}$} choices of \smash{$W$}.
    Moreover, the Booleanity constraints give \smash{$\vx[U]\vx[V]=\vx[S]\vx[T]\vx[W]^2=\vx[S]\vx[T]$} in degree at most \smash{$2\ell$}.
    Thus, we have
    \begin{align*}
         \{x_u^2=1 \,\, \forall u\in[n]\} \sststile{2\ell}{\vx}\langle \vx^{\circledcirc \ell}, \mK_{\alpha,\ell}\vx^{\circledcirc \ell}\rangle
        &= \frac{\binom{n-r}{\ell-r/2}}{\binom{n}{\ell}}
        \sum_{\substack{S,T\in\binom{[n]}{r/2}\\ S\cap T=\varnothing}}
        \mM_\alpha[S,T]\vx[S]\vx[T] \\
        &= \frac{\binom{n-r}{\ell-r/2}\binom{n}{r/2}}{\binom{n}{\ell}}
        \langle \vx^{\circledcirc r/2}, \mM_\alpha\vx^{\circledcirc r/2}\rangle \\
        &= \frac{\binom{n-r}{\ell-r/2}}{\binom{n}{\ell}}p_\alpha(\vx) \, .
    \end{align*}
    Rearranging gives the claimed equality.
\end{proof}

%% file: framework.tex
\section{General Framework}\label{sec:framework}

In this section, we describe the algorithmic framework used to find an approximate decomposition of the observed tensor, for both \smash{$k=3$} and \smash{$k=4$}.
We give a formal description of the algorithm in \Cref{subsec:alg-description}.
In \Cref{subsec:proof-wrapper}, we provide a proof wrapper that applies equally well for both cases.
The algorithm and the proof wrapper essentially follow the strategy of Ge and Ma~\cite{gm15}, but we include both here for completeness.
Our technical contributions lie in the order-specific analyses  presented in \Cref{sec:analysis-fourth-order} and \Cref{sec:analysis-third-order}.

\vspace{-0.5em}
\subsection{Algorithm}\label{subsec:alg-description}

At its core, the algorithm uses a sum-of-squares program in variables \smash{$\vx \in \R^n$}.
The constraint system in question enforces that the given tensor \smash{$\mT$} attains a large value when evaluated at \smash{$\vx$}, along with Booleanity of the entries of \smash{$\vx$}.
Formally, we define the following set of constraints.

\begin{definition}[Basic constraint system]
    \label{def:constraint-system}
    Let \smash{$\mT \in (\R^n)^{\otimes k}$} be a tensor, let \smash{$\delta \in  \R_{>0}$}, let \smash{$m \in \N$} and let \smash{$\xi=\xi(k) \in \R_{\ge 0}$} be defined as \smash{$\xi = 0$} if \smash{$\mT$} is of order \smash{$k=3$} and \smash{$\xi = m\cdot(3n^2 -2n)/n^4 $} if \smash{$\mT$} is of order \smash{$k=4$}.
    We define the constraint system \smash{$\cP_{\mT}$} in variables \smash{$\vx \in \R^n$} as
    \begin{equation*}
        \cP_{\mT}^{\delta} = \begin{cases}
            \langle \mT, \vx^{\otimes k} \rangle \ge 1+\xi -\delta\, , \\
            x_u^2 = 1\,, \forall \, u \in [n]\,.
        \end{cases}
    \end{equation*}
\end{definition}

As the algorithm proceeds, it maintains a set of vectors \smash{$S \subseteq \{\pm 1\}^n$} that have been found so far.
At every step, the algorithm adds a new constraint to the sum-of-squares program that enforces near-orthogonality of the solution \smash{$\vx$} to all vectors in \smash{$S$}.
This is formalized in the following definition.

\begin{definition}[Constraint system with near-orthogonality]
    \label{def:orthog-constraint-system}
    Let \smash{$\mT \in (\R^n)^{\otimes k}$} be a tensor, let \smash{$\delta \in \R_{>0}$}, and let \smash{$S$} be a finite subset of \smash{$\R^n$}.
    We define the constraint system \smash{$\cP_{\mT,S}$} in variables \smash{$\vx \in \R^n$} as
    \begin{equation*}
        \cP_{\mT,S}^{\delta} = \cP_{\mT}^{\delta} \cup \{\langle \vx, \vv\rangle^2 \le \delta^{1/4} : \vv \in S\}\,.
    \end{equation*}
\end{definition}

The algorithm will solve for a pseudodistribution of sufficiently high degree satisfying \smash{$\cP_{\mT,S}$}.
To round such a pseudodistribution to a concrete vector in \smash{$\{\pm 1\}^n$}, we use the following theorem of Barak-Kelner-Steurer.

\begin{theorem}[Rounding from moment correlation -- Theorem 5.1 in the full version of~\cite{bks15}]
    \label{thm:rounding-from-moment-correlation}
    For every even \smash{$r > 0$} and \smash{$\eta\in(0,1)$}, there exists a randomized algorithm with running time \smash{$n^{O(r)}$} that takes as input a degree-\smash{$r$} pseudodistribution \smash{$\mu$} over \smash{$L_2$}-unit vectors \smash{$\vu \in \R^n$} such that \smash{$\pE_\mu \langle \vu, \vc \rangle^r \ge \e^{-\eta r}$} for some \smash{$L_2$}-unit vector \smash{$\vc \in \R^n$}, and outputs an \smash{$L_2$}-unit vector \smash{$\vc' \in \R^n$} such that \smash{$\langle \vc',\vc\rangle \ge 1-O(\eta)$} with probability at least \smash{$ 2^{-r/\poly(\eta)}$}.
\end{theorem}

We are now ready to describe the algorithm, which proceeds iteratively: it maintains a partial solution set \smash{$S$} and, at every iteration, it solves a degree-\smash{$\tilde{O}(\ell)$} sum-of-squares relaxation of \smash{$\cP_{\mT,S}$}, and rounds the resulting pseudodistribution to a vector \smash{$\hat{\vw}$} using the algorithm from \Cref{thm:rounding-from-moment-correlation}.
More precisely, the algorithm is the following.

\begin{algorithm}[H]
    \caption{\textsc{TensorDecomp}\smash{$(\mT,\ell, \varepsilon,m)$}}
    \label{alg:decomposition}
    \textit{Input}: tensor {\smash{$\mT \in (\R^n)^{\otimes k}$}}, integer parameter \smash{$\ell \ge 2 \lceil \sfrac{k}{2} \rceil $}, error parameter \smash{$\varepsilon \in (0,1)$}, and integer \smash{$m >0$}.

    \vspace{0.5em}
    Initialize a set \smash{$S$} to \smash{$\emptyset$}, and let \smash{$r = 4\lceil C/\varepsilon \cdot \log n \rceil$} for a large enough constant \smash{$C>0$}.

    For iterations \smash{$j = 1,2,\ldots, m$}:
    \begin{enumerate}
        \item \label{step:solve-sos} Compute a degree-\smash{$\tilde{O}(\ell/\varepsilon)$} sum-of-squares pseudodistribution \smash{$\mu$} for the constraint system \smash{$\cP_{\mT,S}^\varepsilon$} from \Cref{def:orthog-constraint-system}, or declare \smash{$\mathsf{FAIL}$} and halt if the system is infeasible.
        \item \label{step:rounding} Initialize a set \smash{$W$} to \smash{$\emptyset$}.
            Run the algorithm from \Cref{thm:rounding-from-moment-correlation} on \smash{$\mu$} with our \smash{$r$} and \smash{$\eta=O(\varepsilon)$} for \smash{$2^{r/\poly(\varepsilon)}\tilde{O}(1)$} trials.
            For each run outputting a vector \smash{$\vc \in \R^n$}, add \smash{$\sign(\vc)$} to \smash{$W$}.
            If there is \smash{${\vw} \in W$}  satisfying \smash{$\cP_{\mT,S}^{\varepsilon^{1/3}}$}, then add \smash{$\vw$} to~\smash{$S$}.
            Otherwise, declare \smash{$\mathsf{FAIL}$} and halt.
    \end{enumerate}
    Return the set \smash{$S$}.
\end{algorithm}

\subsection{Proof Wrapper}\label{subsec:proof-wrapper}

In this section, we prove that \Cref{alg:decomposition} does output a set of vectors that are close to the original components of the tensor, under a set of deterministic properties.
To state and discuss these properties more concisely, we define the following class of polynomials.

\begin{definition}
    \label{def:r-t}
    Let \smash{$t$} be a positive integer.
    For vectors \smash{$\vv_1, \dots, \vv_m$} sampled independently and uniformly from \smash{$\{\pm 1\}^n$}, we define the random polynomial
    \begin{equation*}
        R_t(\vx) = \sum_{i=1}^m \langle \vv_i,\vx\rangle^t \, .
    \end{equation*}
\end{definition}

The definition below outlines the properties that would make \Cref{alg:decomposition} run correctly.
Showing that they hold with high probability over the draw of the components will be the focus of \Cref{sec:analysis-fourth-order} and \Cref{sec:analysis-third-order}, with our main technical contribution revolving around proving property~\eqref{prop:certified-moment-bounds}.

\begin{definition}[Good input for \Cref{alg:decomposition}]
    \label{def:good-input}
    Let \smash{$\mT \in (\R^n)^{\otimes k}$} be a tensor, let \smash{$\vv_1,\ldots,\vv_m \in \{\pm 1\}^n$} be vectors, let \smash{$\ell$} be an integer, and let \smash{$\varepsilon \in (0,1)$}.
    We say that the tuple \smash{$(\mT, \vv_1,\ldots,\vv_m, \ell,\varepsilon)$} is a good input for \Cref{alg:decomposition} if \smash{$ n \le \poly(m)$}, \smash{$\ell \ge 2 \lceil k/2 \rceil $}, \smash{$k=O(1)$}, \smash{$\varepsilon =\otil(1)$}, and the following conditions hold:
    \begin{enumerate}
        \item \label{prop:planted-near-orthog} For all distinct \smash{$i,j \in [m]$}, one has \smash{$\langle \vv_i,\vv_j\rangle^2 \le o(\varepsilon^{1/4})$}.
        \item \label{prop:planted-feas} The vectors \smash{$\vv_1,\ldots,\vv_m$} satisfy \smash{$\cP_{\mT}^{\varepsilon}$} from \Cref{def:constraint-system}.
        \item \label{prop:certified-moment-bounds} \smash{$\{x_u^2=1, \forall u \in [n]\} \vdash_{2\ell}^{\vx} R_{2k-2}(\vx) \le 1+O(\varepsilon)$} and \smash{$\cP_{\mT}^{\delta} \vdash_{2\ell}^{\vx} R_{2k}(\vx) \ge 1-O(\delta)$} for both \smash{$\delta \in \{\varepsilon,\varepsilon^{1/3}\}$}.
        \item \label{prop:closeness-implies-feasibility} For every \smash{$\delta \in (\varepsilon,1)$} and \smash{$\vw \in \{\pm 1\}^n$} with \smash{$\langle \vw,\vv_i\rangle \ge 1-\delta$} for some \smash{$i \in [m]$}, \smash{$\vw$} satisfies \smash{$\cP_{\mT}^{O(\sqrt{\delta})}$}.
    \end{enumerate}
\end{definition}

Before proving the correctness of \Cref{alg:decomposition} under these assumptions, we highlight that property~\eqref{prop:certified-moment-bounds} above gives the premise needed to apply the rounding algorithm of \Cref{thm:rounding-from-moment-correlation}.

\begin{lemma}[Moment correlation]\label{lem:moment-correlation}
    Let \smash{$\vv_1,\dots,\vv_m \in \R^n$}, let \smash{$\zeta \in (0,1/2)$}, let \smash{$p \ge 4$} be an even integer, let \smash{$\cP$} be a constraint system in variables \smash{$\vx \in \R^n$}, and let \smash{$d$} be a positive integer such that \smash{$\cP \vdash_{d}^{\vx} \sum_{i=1}^{m} \langle \vv_i,\vx\rangle^{p} \ge 1-\zeta$} and \smash{$\cP \vdash_{d}^{\vx} \sum_{i=1}^{m} \langle \vv_i,\vx\rangle^{p-2} \le 1+\zeta$}.
    Then, for any positive even integer \smash{$t$} and any degree-\smash{$2dt$} pseudodistribution \smash{$\mu$} satisfying \smash{$\cP$}, there is some index \smash{$i \in [m]$} such that \smash{$\smash{\pE_\mu[\langle \vv_{i},\vx\rangle^{2t}]} \geq \exp(-O(\zeta t))/m$}.
\end{lemma}
\begin{proof}
    We combine the assumption that \smash{$\pE_\mu  \sum_{i=1}^{m} \langle \vv_i,\vx\rangle^{p} \ge 1-\zeta$} with Jensen's inequality for pseudoexpectations (see \Cref{fact:jensen-pseudoexpectations}) to get the bound
    \begin{align*}
        (1 - \zeta)^{t} \leq \Bigl(\pE\Bigl[\sum_{i=1}^m\langle \vv_{i},\vx\rangle^{p}\Bigr]\Bigr)^{t}  \leq \pE\Bigl[\Bigl(\sum_{i=1}^m\langle \vv_{i},\vx\rangle^{p}\Bigr)^{t}\Bigr] \, .
    \end{align*}
    Now, we upper-bound the right-hand side using the sum-of-squares version of H\"{o}lder's inequality (see \Cref{fact:sos-hoelder}), so we have
    \begin{align*}
        \pE\Bigl[\Bigl(\sum_{i=1}^m\langle \vv_{i},\vx\rangle^{p}\Bigr)^{t}\Bigr] \le \pE\Bigl[\Bigl(\sum_{i=1}^m\langle \vv_{i},\vx\rangle^{p-2}\Bigr)^{t}\Bigl(\sum_{i=1}^m\langle \vv_{i},\vx\rangle^{2t}\Bigr)\Bigr]\, .
    \end{align*}
    By sum-of-squares powering (see \Cref{fact:sos-powers}), the certifiable upper bound on \smash{$\sum_{i=1}^m \langle \vv_i,\vx\rangle^{p-2}$} gives
    \begin{equation*}
        \pE\Bigl[\Bigl(\sum_{i=1}^m\langle \vv_{i},\vx\rangle^{p-2}\Bigr)^{t}\Bigl(\sum_{i=1}^m\langle \vv_{i},\vx\rangle^{2t}\Bigr)\Bigr] \leq (1 + \zeta)^{t}\pE\Bigl[\sum_{i=1}^m\langle \vv_{i}, \vx\rangle^{2t}\Bigr] \, .
    \end{equation*}
    Combining the above three inequalities and dividing by \smash{$(1 + \zeta)^{t}$}, we get
    \begin{equation*}
        \pE\Bigl[\sum_{i=1}^m\langle \vv_{i},\vx\rangle^{2t}\Bigr] \geq \bigl(1 - O(\zeta)\bigr)^{2t} \geq \exp\bigl(-O(\zeta t)\bigr) \, .
    \end{equation*}
    This suffices to show that for some \smash{$i \in [m]$} one has
    \begin{equation*}
        \pE\Bigl[\langle \vv_{i},\vx\rangle^{2t}\Bigr] \geq \frac{\exp\bigl(-O(\zeta t)\bigr)}{m} \,.
    \end{equation*}
\end{proof}

We are now ready to prove correctness of \Cref{alg:decomposition} under the assumptions outlined in \Cref{def:good-input}.
We call this the wrapper lemma, as it allows us to reduce the correctness of the algorithm to proving that the properties in \Cref{def:good-input} hold with high probability for the random draw of the components of the tensor.

\begin{lemma}[Wrapper lemma]
    \label{lem:wrapper}
    Let \smash{$\mT \in (\R^n)^{\otimes k}$} be a tensor, let \smash{$\vv_1,\ldots,\vv_m \in \{\pm 1\}^n$} be vectors, let \smash{$\ell \ge k$} be an integer, and let \smash{$\varepsilon \in (0,1)$}.
    If \smash{$(\mT, \vv_1,\ldots,\vv_m, \ell,\varepsilon)$} is a good input as per \Cref{def:good-input}, then running \Cref{alg:decomposition} as \textup{\textsc{TensorDecomp}}\smash{$(\mT, \ell,\varepsilon,m)$} returns, with high probability, a set of \smash{$m$} vectors \smash{$S=\{\hat{\vv}_1,\ldots,\hat{\vv}_m\}$} satisfying \smash{$\cP_{\mT}^{\varepsilon^{1/3}}$} for which there is a permutation \smash{$\pi:[m] \to [m]$} such that \smash{$\langle \hat{\vv}_i,\vv_{\pi(i)}\rangle^{2 - (k \bmod 2)} \ge 1-O(\varepsilon^{1/3})$} for all \smash{$i \in [m]$}.
\end{lemma}

\begin{proof}
    We prove correctness inductively over iterations \smash{$j =1,\dots, m$} by maintaining an injection \smash{$\pi$} from \smash{$[j]$} to \smash{$[m]$}.
    At the end, \smash{$\pi$} will be a permutation of \smash{$[m]$}.
    We will use \Cref{claim:feasibility-implies-correlation} below to argue that if a vector \smash{$\vw \in W$} passes the test of satisfying \smash{$\cP_{\mT,S}^{\varepsilon^{1/3}}$} in step~\eqref{step:rounding} of any iteration, then it must be close to \smash{$\vv_i$} for some \smash{$i \in [m]$}.

    \begin{claim}
        \label{claim:feasibility-implies-correlation}
        Let \smash{$\vw \in \{\pm 1\}^n$}.
        If \smash{$\vw$} satisfies \smash{$\cP_{\mT}^{\varepsilon^{1/3}}$}, there is \smash{$i \in [m]$} such that \smash{$\langle \vw,\vv_i\rangle^{2 - (k \bmod 2)} \ge 1-O(\varepsilon^{1/3})$}.
    \end{claim}
    \begin{proof}
        Since $\vw$ satisfies \smash{$\cP_{\mT}^{\varepsilon^{1/3}}$}, the good input assumption gives \smash{$R_{2k-2}(\vw) \le 1+O(\varepsilon)$} and $R_{2k}(\vw) \ge 1-O(\varepsilon^{1/3})$.
        Then, H\"older's inequality gives some \smash{$i \in [m]$} such that \smash{$\langle \vw,\vv_i\rangle^{2} \ge 1-O(\varepsilon^{1/3})$}.
        If \smash{$k$} is even, we are done.
        If \smash{$k$} is odd, we also want to rule out \smash{$-\langle \vw,\vv_i\rangle \ge 1-O(\varepsilon^{1/3})$}.
        If that were the case, the good input assumption applied to \smash{$-\vw$} would imply that \smash{$\langle \mT, (-\vw)^{\otimes k}\rangle \ge 1+\xi-O(\varepsilon^{1/6})$}.
        Since \smash{$\langle \mT, \vw^{\otimes k}\rangle = -\langle \mT, (-\vw)^{\otimes k}\rangle \le -(1+\xi-O(\varepsilon^{1/6}))$}, we have a contradiction to \smash{$\vw$} satisfying \smash{$\cP_{\mT}^{\varepsilon^{1/3}}$}.
    \end{proof}

    For the base case of the first iteration, we have that \smash{$S = \emptyset$}, and hence the constraints \smash{$\cP_{\mT,S}^{\varepsilon}$} are feasible by the good input assumption.
    By \Cref{lem:moment-correlation} with \smash{$\zeta=O(\varepsilon)$}, there is some \smash{$i \in [m]$} such that \smash{$\pE[\langle \vv_{i},\vx\rangle^{r}] \geq \exp(-O(\varepsilon r))$}, where \smash{$r$} is defined in \Cref{alg:decomposition}.
    Hence, by \Cref{thm:rounding-from-moment-correlation} with \smash{$\eta=O(\varepsilon)$}, with high probability, the set \smash{$W$} constructed in step~\eqref{step:rounding} contains a vector \smash{$\vw$} such that \smash{$\langle \vw,\vv_i \rangle \ge 1-O(\varepsilon)$} (note that rounding by taking the sign increases the distance to \smash{$\vv_i$} by at most a factor of \smash{$2$}).
    By the good input assumption, \smash{$\vw$} satisfies \smash{$\cP_{\mT}^{\varepsilon^{1/3}}$}, so it also passes the test of satisfying \smash{$\cP_{\mT,\emptyset}^{\varepsilon^{1/3}}$}.
    By \Cref{claim:feasibility-implies-correlation}, any vector from \smash{$W$} that passes the test satisfies \smash{$\langle \vw,\vv_i\rangle^{2 - (k \bmod 2)} \ge 1-O(\varepsilon^{1/3})$} for some \smash{$i \in [m]$}.
    The algorithm adds any such vector to \smash{$S$} and we set \smash{$\pi(1) = i$}.
    This completes the base case.

    For the inductive step, let \smash{$j >1$} and assume that \smash{$S = \{\hat{\vv}_1,\ldots,\hat{\vv}_{j-1}\}$}, and that we have an injection \smash{$\pi:[j-1] \to [m]$} such that \smash{$\langle \hat{\vv}_s,\vv_{\pi(s)}\rangle^{2 - (k \bmod 2)} \ge 1-O(\varepsilon^{1/3})$} for all \smash{$s \in [j-1]$}.
    For all \smash{$i \in [m] \setminus \pi([j-1])$} and all \smash{$s \in [j-1]$}, we have that \smash{$\langle \vv_i,\hat{\vv}_s\rangle^{2} \le \varepsilon^{1/4}$}, since property~\eqref{prop:planted-near-orthog} of \Cref{def:good-input} gives \smash{$\langle \vv_i,\vv_{\pi(s)}\rangle^2 \le o(\varepsilon^{1/4})$} and the induction hypothesis gives \smash{$\langle \hat{\vv}_s,\vv_{\pi(s)}\rangle^{2} \ge 1-O(\varepsilon^{1/3}) = 1-o(\varepsilon^{1/4})$}.
    Hence, the constraints \smash{$\cP_{\mT,S}^{\varepsilon}$} are feasible, since we also know that all vectors \smash{$\vv_i$} satisfy \smash{$\cP_{\mT}^{\varepsilon}$} by the good input assumption.
    By \Cref{lem:moment-correlation}, there is some \smash{$i \in [m]$} such that \smash{$\pE_\mu[\langle \vv_{i},\vx\rangle^{r}] \geq \exp(-O(\varepsilon r))$}, where \smash{$r$} is defined in \Cref{alg:decomposition}.
    Crucially, we observe that such an \smash{$i$} cannot be in \smash{$\pi([j-1])$}, since for all \smash{$s \in [j-1]$} we have \smash{$ \cP_{\mT,S}^{\varepsilon} \vdash_{2}^{\vx} \langle \vx, \vv_{\pi(s)}\rangle^2 \le O(\varepsilon^{1/3}) + 2\langle \vx, \hat{\vv}_{s}\rangle^2 \le 3\varepsilon^{1/4}$} by sum-of-squares Cauchy-Schwarz (see \Cref{fact:sos-cauchy-schwarz}).
    By sum-of-squares powering (see \Cref{fact:sos-powers}), this implies that \smash{$\cP_{\mT,S}^{\varepsilon}\vdash_{r}^{\vx} \langle \vv_{\pi(s)},\vx\rangle^{r} \leq (81\varepsilon)^{r/8}$}, so the pseudodistribution \smash{$\mu$} has \smash{$\pE_\mu \langle \vv_{\pi(s)},\vx\rangle^{r} \leq (81\varepsilon)^{r/8}$}, which is less than \smash{$\exp(-O(\varepsilon r))$}.
    Therefore, there is some \smash{$i \in [m]\setminus \pi([j-1])$} such that \smash{$\pE_\mu[\langle \vv_{i},\vx\rangle^{r}] \geq \exp(-O(\varepsilon r))$}.
    Hence, by \Cref{thm:rounding-from-moment-correlation} with \smash{$\eta=O(\varepsilon)$}, with high probability, the set \smash{$W$} constructed in step~\eqref{step:rounding} contains a vector \smash{$\vw$} such that \smash{$\langle \vw,\vv_i\rangle \ge 1-O(\varepsilon)$} for some \smash{$i \in [m]\setminus \pi([j-1])$}, and \smash{$\langle \vw, \hat{\vv}_s \rangle^2 \le \varepsilon^{1/12}$} for all \smash{$s \in [j-1]$}.
    Thus, by the good input assumption, \smash{$\vw$} satisfies the constraint system \smash{$\cP_{\mT, S}^{\varepsilon^{1/3}}$}.
    By \Cref{claim:feasibility-implies-correlation}, any vector from \smash{$W$} that passes the test satisfies \smash{$\langle \vw,\vv_i\rangle^{2 - (k \bmod 2)} \ge 1-O(\varepsilon^{1/3})$} for some \smash{$i \in [m]$}.
    Note that such an \smash{$i$} cannot be in \smash{$\pi([j-1])$}, since we have already established that \smash{$\langle \vw, \hat{\vv}_s \rangle^2 \le \varepsilon^{1/12}$} for all \smash{$s \in [j-1]$}, which implies that \smash{$\langle \vw, {\vv}_{i'} \rangle^2 \le O(\varepsilon^{1/12})$} for all \smash{$i' \in \pi([j-1])$}.
    Thus, any vector from \smash{$W$} that passes the test satisfies \smash{$\langle \vw,\vv_i\rangle^{2 - (k \bmod 2)} \ge 1-O(\varepsilon^{1/3})$} for some \smash{$i \in [m]\setminus \pi([j-1])$}.
    The algorithm adds any such vector to \smash{$S$} and we update \smash{$\pi(j) = i$}.
    This completes the inductive step.

    Taking a union bound over the event that any iteration fails gives the desired high-probability guarantee.
\end{proof}

%% file: even.tex
\section{Analysis for Fourth-Order Tensors}
\label{sec:analysis-fourth-order}
In this section, we prove \Cref{thm:tensor-decomposition-tradeoff} for \smash{$k=4$}.
For completeness, we include the statement below.

\begin{theorem}\label{thm:even}
    For any positive integers \smash{$n,\ell \ge 4$} and \smash{$m$} such that \smash{$\ell= \otil(n)$} and \smash{$m=\otil(n^{2}\ell)$}, there is an \smash{$n^{\tilde{O}(\ell)}$}-time algorithm that, given as input the entries of a tensor \smash{$\mT = \sum_{i=1}^m \vv_i^{\otimes 4}$} where each \smash{$\vv_i$} is sampled independently and uniformly from \smash{$\{\pm 1\}^n$}, outputs vectors \smash{$\hat{\vv}_1,\dots, \hat{\vv}_m\in \{\pm 1\}^n$} such that with high probability there is a permutation \smash{$\pi: [m] \to [m]$} for which one has \smash{$|\langle \hat{\vv}_i,\vv_{\pi(i)}\rangle| \ge 1-\otil(1)$} for all \smash{$i \in [m]$}.
\end{theorem}

Following the framework discussed in \Cref{sec:framework}, our goal reduces to proving that \smash{$\mT$} is a good input for \Cref{alg:decomposition} as per \Cref{def:good-input}.
We start with property~\eqref{prop:planted-near-orthog}.

\begin{lemma}[Near orthogonality of planted vectors]
    \label{lem:near-orthog}
    Let \smash{$n,m$} be such that  \smash{$m \le n^3$}.
    For \smash{$m$} vectors \smash{$\vv_1,\dots,\vv_m$}  where each \smash{$\vv_i$} is sampled independently and uniformly from \smash{$\{\pm 1\}^n$}, with high probability one has that \smash{$|\langle \vv_i,\vv_j\rangle| \le \tilde{O}(1/\sqrt{n})$} for all distinct \smash{$i,j \in [m]$}.
\end{lemma}
\begin{proof}
    For any distinct \smash{$i,j \in [m]$}, a simple application of Bernstein's inequality (see \Cref{fact:bernstein}) gives that \smash{$|\langle \vv_i,\vv_j\rangle| \le \tilde{O}(1/\sqrt{n})$}.
    Hence the claim follows.
\end{proof}

Next, we prove property~\eqref{prop:planted-feas} of \Cref{def:good-input}, which states that the planted vectors satisfy the constraint system \smash{$\cP_{\mT}$} from \Cref{def:constraint-system}.

\begin{lemma}[Feasibility of \smash{$\cP_{\mT}$} for \smash{$k=4$}]
    \label{lem:feasibility-4}
    Let \smash{$n,m$} be such that \smash{$m=\otil(n^{3})$}.
    For \smash{$\mT = \sum_{i=1}^m \vv_i^{\otimes 4}$} where each \smash{$\vv_i$} is sampled independently and uniformly from \smash{$\{\pm 1\}^n$}, with high probability one has that for every \smash{$i \in [m]$}
    \begin{equation*}
        \langle \mT, \vv_i^{\otimes 4}\rangle \ge 1+ m \frac{n(3n-2)}{n^4}-\otil(1) \, .
    \end{equation*}
\end{lemma}
\begin{proof}
    For all \smash{$i \in [m]$}, we have \smash{$\langle \mT, \vv_i^{\otimes 4}\rangle = 1+ \sum_{j \in [m]\setminus \{i\}}\langle  \vv_i,\vv_j\rangle^4$}, so our goal reduces to showing that the contribution of the cross terms is lower bounded by \smash{$m\cdot{n(3n-2)}/{n^4} -\otil(1)$} with high probability for any value of \smash{$m$} in the admissible range.
    To show this, we use the following stronger claim.

    \begin{claim}
        \label{claim:quartic-cross-term-lower-bound}
        With high probability, for all \smash{$\vw \in \{\pm 1\}^n$} and all \smash{$i \in [m]$}, one has
        \begin{equation*}
            \Bigl(\sum_{j \in [m]\setminus \{i\}} \langle \vw,\vv_j\rangle^4\Bigr) \ge (m-1)\frac{n(3n-2)}{n^4} -\otil(1) \, .
        \end{equation*}
    \end{claim}
    \begin{proof}
        Fix \smash{$\vw \in \{\pm1\}^n$} and \smash{$i \in [m]$}.
        One can see that for any \smash{$j \in [m]$} we have \smash{$\E \langle \vw,\vv_j\rangle^4 = n(3n-2)/n^4$}.
        Call this quantity \smash{$\mu$} for convenience.
        For \smash{$\varepsilon>0$}, we want to bound the probability of
        \begin{equation*}
            -\sum_{j \in [m]\setminus \{i\}} \langle \vw,\vv_j\rangle^4 > -  (m-1)\mu  + \varepsilon
        \end{equation*}
        by \smash{$1/2^{4n}$}, so that we can then union bound over \smash{$\vw$} and \smash{$i \in [m]$}.
        To do this, we multiply both sides by a scalar \smash{$\lambda >0$} and exponentiate.
        We have to compare
        \begin{equation*}
                \E \exp\Bigl( - \lambda \sum_{j \in [m]\setminus \{i\}} \langle \vw,\vv_j\rangle^4 \Bigr) \quad \text{ and } \quad \exp
            \Bigl( -\lambda (m-1)\mu +\lambda \varepsilon\Bigr)\, .
        \end{equation*}
        The first quantity can be upper-bounded as
        \begin{align*}
             \E \exp\Bigl( - \lambda \sum_{j \in [m]\setminus \{i\}} \langle \vw,\vv_j\rangle^4 \Bigr) & \le \left(\E_{\vv \sim \{\pm 1\}^n} \left[1- \lambda \langle \vw,\vv\rangle^4  + \frac{\lambda^2}{2} \langle \vw,\vv\rangle^8 \right]\right)^{m-1}\\
            & \le \left(1- \lambda \mu + O( \lambda^2 \mu^2)\right)^{m-1} \\
            &  \le \exp\Bigl(  - \lambda(m-1)\mu + O( \lambda^2 m \mu^2) \Bigr) \, .
        \end{align*}
        Thus, we can take \smash{$\lambda = 5n/\varepsilon$}, and as long as \smash{$\varepsilon \ge C\sqrt{m/n^3}$} for a sufficiently large constant \smash{$C>0$}, Markov's inequality gives the desired probability bound of \smash{$1/2^{4n}$}.

    \end{proof}

    By \Cref{claim:quartic-cross-term-lower-bound}, with high probability we know that the cross terms in \smash{$\langle \mT, \vv_i^{\otimes 4}\rangle$} are lower bounded by \smash{$(m-1)\mu -\otil(1)$}, which follows by taking \smash{$\vw=\vv_i$}.
    Absorbing the \smash{$-\mu$} term into \smash{$\otil(1)$}, we have the claim.

\end{proof}

Next, we have to ensure property~\eqref{prop:certified-moment-bounds} of \Cref{def:good-input}.
This property asks for a sum-of-squares derivation of a lower bound on the sum of eighth powers and an upper bound on the sum of sixth powers from the constraint system \smash{$\cP_{\mT}$} as in \Cref{def:constraint-system}.

\begin{lemma}[Property~\eqref{prop:certified-moment-bounds} of \Cref{def:good-input} for \smash{$k=4$}]
    \label{lem:certified-moment-bounds-4}
    Let \smash{$n,\ell \ge 4$} and \smash{$m$} be such that \smash{$\ell= \otil(n)$} and \smash{$m=\otil(n^{2}\ell)$}.
    For \smash{$\mT = \sum_{i=1}^m \vv_i^{\otimes 4}$} where each \smash{$\vv_i$} is sampled independently and uniformly from \smash{$\{\pm 1\}^n$}, with high probability one has
    \begin{equation*}
        \{x_u^2=1 \, \,\,\forall u \in [n]\} \sststile{6}{\vx} R_6(\vx) \le 1+\otil(1)  \quad \text{ and } \quad  \cP_{\mT}^\delta \sststile{2\ell}{\vx} R_8(\vx) \ge 1-2\delta-\otil(1) \,\,\, \forall \, \delta \in (0,1)\, .
    \end{equation*}
\end{lemma}

The first part of the statement is given by the following lemma.
Although the proof of the same statement presented in~\cite{gm15} works only up to the spectral threshold, it can easily be strengthened using graph matrices.
Therefore, we defer the proof to \Cref{subsec:sum-of-sixth-powers}.

\begin{restatable}{lemma}{sumofsixthpowersbound}
    \label{lem:r6}
    Let \smash{$n,m$} be such that \smash{$m=\otil(n^{3})$}.
    For vectors \smash{$\vv_1,\dots, \vv_m$} sampled independently and uniformly from \smash{$\{\pm 1\}^n$}, with high probability one has
    \begin{equation*}
        \{x_u^2=1 \, \,\,\forall u \in [n]\} \sststile{6}{\vx} R_6(\vx) \le 1+\otil(1) \, .
    \end{equation*}
\end{restatable}

Proving the second bound in \Cref{lem:certified-moment-bounds-4} is more challenging.
Again, we will use the language of graph matrices, which we introduced in \Cref{subsec:graph-matrix-prelims}.
Hence, let us introduce the shapes that our analysis will revolve around.

\begin{definition}[Spider shape]
    \label{def:spider-shape}
    For \smash{$r\in\{4,8\}$}, we define the \smash{$r$}-legged spider shape to be the shape \smash{$\alpha_r=(V(\alpha_r),L_{\alpha_r}, R_{\alpha_r}, E(\alpha_r))$} where \smash{$L_{\alpha_r}$} and \smash{$R_{\alpha_r}$} each consist of  \smash{$r/2$} distinct circle vertices, \smash{$V(\alpha_r)$} additionally contains one square vertex, and \smash{$E(\alpha_r)$} has an edge from the square vertex to each circle vertex.
    Pictorially, \smash{$\alpha_4$} and \smash{$\alpha_8$} are the following shapes:
    \begin{center}
        \begin{tikzpicture}[font=\small, line width=0.7pt,
            vertex/.style={draw, fill=white, inner sep=0pt, minimum size=4mm},
            boundary/.style={draw=black!35, line width=0.8pt}]
            \foreach \legs/\perSide/\offset in {4/2/0cm,8/4/5cm} {
                \begin{scope}[xshift=\offset]
                    \node[vertex, rectangle] (hub) at (0,0) {};
                    \foreach \side/\boundaryName in {-1/L,1/R} {
                        \draw[boundary] (1.4*\side,0) ellipse[x radius=0.43cm, y radius=1.12cm];
                        \node[above] at (1.4*\side,1.12) {\diagramlabel{$\boundaryName_{\alpha_{\legs}}$}};
                        \foreach \j in {1,...,\perSide} {
                            \node[vertex, circle] (leaf) at (1.4*\side,{0.75-1.5*(\j-1)/(\perSide-1)}) {};
                            \draw (hub) -- (leaf);
                        }
                    }
                    \node[below] at (0,-1.12) {\diagramlabel{$\alpha_{\legs}$}};
                \end{scope}
            }
        \end{tikzpicture}
    \end{center}
\end{definition}

For our analysis, it will be convenient to work with certain rescalings of the graph polynomials (introduced in \Cref{def:graph-poly}) associated with these shapes, which we now define.

\begin{definition}[Spider polynomials]
    \label{def:s-r}
    Let \smash{$r \in \{4,8\}$}.
    For vectors \smash{$\vv_1, \dots, \vv_m$} sampled independently and uniformly from \smash{$\{\pm 1\}^n$}, let \smash{$p_{\alpha_r}$} be the graph polynomial whose shape is the \smash{$r$}-legged spider shape with random input (of the underlying graph matrix) given by \smash{$\vv_1, \dots, \vv_m$}.
    Then, we define the \smash{$r$}-legged spider polynomial \smash{$s_r$} as
    \begin{equation*}
        s_r(\vx) = \frac{1}{r!\binom{n}{r}} \,\, p_{\alpha_r}(\vx)\, .
    \end{equation*}
\end{definition}

The spider polynomials \smash{$s_4$} and \smash{$s_8$} can also be interpreted as rescalings of the multilinear parts of \smash{$\langle \mT, \vx^{\otimes 4}\rangle = R_4(\vx)$} and \smash{$R_8(\vx)$}, as the following remark shows.

\begin{remark}
    \label{rmk:spider-poly-expansion}
    For each \smash{$r$}-element set \smash{$S\subseteq[n]$}, there are \smash{$r!$} bijections from the circle vertices of \smash{$\alpha_r$} to \smash{$S$}.
    Thus
    \begin{equation*}
        s_r(\vx) = \frac{1}{\binom{n}{r}}
        \sum_{i\in[m]}\sum_{\substack{S\subseteq[n]:\\|S|=r}}\vv_i[S]\vx[S] \, .
    \end{equation*}
\end{remark}

It is not hard  to relate \smash{$s_4$} and \smash{$s_8$} to \smash{$R_4$} and \smash{$R_8$}, which is what the next two lemmas do.

\begin{restatable}{lemma}{fourthpowerspidercomparison}\label{lem:r4-s4}
    Let \smash{$n,m$} be such that \smash{$m=\otil(n^{3})$}.
    For vectors \smash{$\vv_1,\dots, \vv_m$} sampled independently and uniformly from \smash{$\{\pm 1\}^n$}, with high probability one has
    \begin{equation*}
        \{x_u^2=1 \, \,\,\forall u \in [n]\} \sststile{4}{\vx}  -\otil(1) \le\langle \mT, \vx^{\otimes 4}\rangle-\left(s_4(\vx)+m \cdot \frac{n(3n-2)}{n^4}\right) \le \otil(1) \, .
    \end{equation*}
\end{restatable}

\begin{restatable}{lemma}{eighthpowerspidercomparison}\label{lem:r8-s8}
    Let \smash{$n,m$} be such that \smash{$m=\otil(n^{3})$}.
    For vectors \smash{$\vv_1,\dots, \vv_m$} sampled independently and uniformly from \smash{$\{\pm 1\}^n$}, with high probability one has
    \begin{equation*}
        \{x_u^2=1 \, \,\,\forall u \in [n]\} \sststile{8}{\vx} -\otil(1) \le R_8(\vx)-s_8(\vx) \le \otil(1) \, .
    \end{equation*}
\end{restatable}

The proofs of \Cref{lem:r4-s4} and \Cref{lem:r8-s8} are deferred to \Cref{subsec:fourth-power-spider-comparison} and \Cref{subsec:eighth-power-spider-comparison}, respectively.
The main technical ingredient for the proof of \Cref{lem:certified-moment-bounds-4} is the following result: a certifiable bound for a linear combination of spider matrices that is tight in the leading constant.
We prove this in \Cref{subsec:spider-fight-bound}.

\begin{restatable}[Spider fight bound]{lemma}{spiderfightbound}
    \label{lem:spider-comb}
    Let \smash{$n,\ell \ge 4$} and \smash{$m$} be such that \smash{$\ell= \otil(n)$} and \smash{$m=\otil(n^{2}\ell)$}.
    For vectors \smash{$\vv_1,\dots, \vv_m$} sampled independently and uniformly from \smash{$\{\pm 1\}^n$}, with high probability one has
    \begin{equation*}
        \{x_u^2=1 \, \,\,\forall u \in [n]\} \sststile{2\ell}{\vx}2s_4(\vx)-s_8(\vx) \le 1+ \otil(1) \, .
    \end{equation*}
\end{restatable}

We now show how to use \Cref{lem:spider-comb} to prove \Cref{lem:certified-moment-bounds-4}.

\begin{proof}[Proof of \Cref{lem:certified-moment-bounds-4}]
    The upper bound on \smash{$R_6(\vx)$} follows directly from \Cref{lem:r6}.
    For the lower bound on \smash{$R_8(\vx)$}, \Cref{lem:r8-s8} gives that with high probability
    \begin{equation}
        \label{eq:r8-s8-comparison}
        \{x_u^2=1 \, \,\,\forall u \in [n]\} \sststile{8}{\vx} \,\,\,-\otil(1) \le R_8(\vx) -s_8(\vx) \le \otil(1) \, ,
    \end{equation}
    and \Cref{lem:r4-s4} gives
    \begin{equation}
        \label{eq:r4-s4-comparison}
        \{x_u^2=1 \, \,\,\forall u \in [n]\} \sststile{4}{\vx} \,\,\,-\otil(1) \le \langle \mT, \vx^{\otimes 4}\rangle -\left(s_4(\vx) + m \cdot \frac{n(3n-2)}{n^4} \right) \le \otil(1) \, .
    \end{equation}
    Crucially, \Cref{lem:spider-comb} gives that with high probability we have
    \begin{equation}
        \label{eq:s8-lower-bound-from-s4}
        \{x_u^2=1 \, \,\,\forall u \in [n]\} \sststile{2\ell}{\vx} s_8(\vx) \ge 2s_4(\vx)-1-\otil(1) \, .
    \end{equation}
    Combining Eqs.~\eqref{eq:r4-s4-comparison} and \eqref{eq:s8-lower-bound-from-s4} with the first constraint of \smash{$\cP_{\mT}^\delta$} from \Cref{def:constraint-system}, i.e. {$\langle \mT, \vx^{\otimes 4}\rangle \ge 1+ mn (3n-2)/n^4-\delta$}, we have
    \begin{equation*}
        \cP_{\mT}^\delta \sststile{2\ell}{\vx} s_8(\vx) \ge 1-2\delta-\otil(1) \, .
    \end{equation*}
    We combine this with Eq.~\eqref{eq:r8-s8-comparison} to conclude the proof.
\end{proof}

Finally, we show property~\eqref{prop:closeness-implies-feasibility}, which follows easily from facts we have already proved.

\begin{lemma}[Closeness implies high value for \smash{$k=4$}]
    \label{lem:closeness-implies-high-value-4}
    Let \smash{$n,m$} be such that \smash{$m=\otil(n^3)$}.
    For \smash{$\mT = \sum_{i=1}^m \vv_i^{\otimes 4}$} where each \smash{$\vv_i$} is sampled independently and uniformly from \smash{$\{\pm 1\}^n$}, with high probability, for every \smash{$\delta \in (0,1)$}, every \smash{$\vw \in \{\pm 1\}^n$} such that \smash{$\langle \vw, \vv_i\rangle \ge 1-\delta $} for some \smash{$i \in [m]$} satisfies
    \begin{equation*}
        \langle \mT, \vw^{\otimes 4} \rangle \ge 1+ m \frac{n(3n-2)}{n^4}-4\delta-\otil(1) \, .
    \end{equation*}
\end{lemma}
\begin{proof}
    By \Cref{claim:quartic-cross-term-lower-bound}, with high probability we know that for all \smash{$\vw \in \{\pm 1\}^n$} and all \smash{$i \in [m]$}, one has that the cross terms \smash{$ \sum_{j \in [m]\setminus \{i\}} \langle \vw,\vv_j\rangle^4$} are lower bounded by \smash{$m \cdot n(3n-2)/n^4 -\otil(1)$}.
    Thus, for any \smash{$\vw \in \{\pm 1\}^n$} such that \smash{$\langle \vw, \vv_i\rangle \ge 1-\delta$} for some \smash{$i \in [m]$}, we have
    \begin{equation*}
        \langle \mT, \vw^{\otimes 4} \rangle = \langle \vw, \vv_i\rangle^4 + \sum_{j \in [m]\setminus \{i\}} \langle \vw, \vv_j\rangle^4 \ge 1-4\delta + m \frac{n(3n-2)}{n^4}-\otil(1) \, .
    \end{equation*}
\end{proof}

We are now equipped to prove \Cref{thm:even} by combining the lemmas above with the proof wrapper from \Cref{subsec:proof-wrapper}.

\begin{proof}[Proof of \Cref{thm:even}.]
    We take \smash{$\varepsilon \in (0,1)$} that is larger than all the \smash{$\otil(1)$} additive losses in \Cref{lem:feasibility-4}, \Cref{lem:certified-moment-bounds-4} and \Cref{lem:closeness-implies-high-value-4}.
    Moreover, we can choose \smash{$\varepsilon$} so that \smash{$\varepsilon =\otil(1)$} and also \smash{$1/\varepsilon = \tilde{O}(1)$}.
    We run \Cref{alg:decomposition} on the input tensor \smash{$\mT = \sum_{i=1}^m \vv_i^{\otimes 4}$}.
    The running time follows from the description of the algorithm and our choice of \smash{$\varepsilon$}.
    By \Cref{lem:wrapper}, the algorithm outputs a valid approximate decomposition \smash{$\hat{\vv}_1, \ldots, \hat{\vv}_m$} with high probability if \smash{$(\mT, \vv_1, \ldots, \vv_m,\ell,\varepsilon)$} is a good input as per \Cref{def:good-input}.
    By \Cref{lem:near-orthog}, \Cref{lem:feasibility-4}, \Cref{lem:certified-moment-bounds-4} and \Cref{lem:closeness-implies-high-value-4}, with high probability the input tensor \smash{$\mT$} satisfies all properties of a good input.
\end{proof}

\input{spider_fight}

%% file: spider_fight.tex
\subsection{Spider Fight Bound}
\label{subsec:spider-fight-bound}

The goal of this section is to prove a tight \smash{$1+\otil(1)$} bound on the random polynomial \smash{$2s_4(\vx)-s_8(\vx)$}, where \smash{$s_r(\vx)$} is the \smash{$r$}-legged spider polynomial defined in \Cref{def:s-r}.

\spiderfightbound*

To prove this, we write the spider polynomials in matrix form via a rescaling of their Kikuchi lifts (defined in \Cref{def:kikuchi-shape}), which we refer to as spider matrices.

\begin{definition}[Spider matrices]
    \label{def:normalized-spider-matrices}
    Let \smash{$\ell$} be an integer such that \smash{$4 \le \ell \le n-4$}, let \smash{$r \in \{4,8\}$}, and let \smash{$ \dr{r}=\binom{\ell}{r/2}\binom{n-\ell}{r/2}$}.
    For vectors \smash{$\vv_1,\dots, \vv_m$} sampled independently and uniformly from \smash{$\{\pm 1\}^n$}, let \smash{$\mK_{\alpha_r,\ell}$} be the level-\smash{$\ell$} Kikuchi lift for the \smash{$r$}-legged spider shape with random input (of the underlying graph matrix) given by \smash{$\vv_1, \dots, \vv_m$}.
    Then, we define the \smash{$r$}-legged spider matrix \smash{$\mS_{r}$} as
    \begin{equation*}
        \mS_r = \frac{1}{\bigl((r/2)!\bigr)^2 \, \dr{r}} \,\, \mK_{\alpha_r,\ell} \, .
    \end{equation*}
\end{definition}

In \Cref{rmk:spider-poly-expansion}, we rewrote the spider polynomials \smash{$s_4$} and \smash{$s_8$} explicitly as the multilinear parts of \smash{$R_4(\vx)$} and \smash{$R_8(\vx)$}.
Similarly, we can rewrite spider matrices as follows.

\begin{remark}
    \label{rmk:spider-matrix-entries}
    By definition of \smash{$\alpha_r$} and \smash{$\mK_{\alpha_r,\ell}$}, the spider matrix \smash{$\mS_r$} is indexed by sets \smash{$U,V \in \binom{[n]}{\ell}$}.
    Also, by definition of \smash{$\mK_{\alpha_r,\ell}$}, the only non-zero entries of \smash{$\mS_r$} are those where \smash{$|U\triangle V|=r$}.
    In that case the left and right boundaries of \smash{$\alpha_r$} can be labeled by \smash{$U\setminus V$} and \smash{$V\setminus U$}, respectively, in \smash{$((r/2)!)^2$} ways.
    Each realization of \smash{$\alpha_r$} mapping the left boundary to \smash{$U \setminus V$}, the right boundary to \smash{$V\setminus U$}, and the square vertex to some \smash{$i \in [m]$}, contributes \smash{$\vv_i[U\triangle V]$} to \smash{$\mM_{\alpha_r}$}.
    Hence, each entry \smash{$\mS_{r}[U,V]$} can be written as
    \begin{equation*}
        \mS_{r}[U,V]
               =\frac{\mathbf1\{|U\mathbin\triangle V|=r\}}
                            {\dr{r}}
                            \sum_{i=1}^m\vv_i[U\triangle V]\,.
    \end{equation*}
\end{remark}

It is easy to see how to relate spider matrices to spider polynomials, as shown by the following simple fact.

\begin{lemma}
    \label{lem:from-poly-to-matrix}
    Let \smash{$\ell$} be an integer such that \smash{$4 \le \ell \le n-4$}, and let \smash{$r \in \{4,8\}$}.
    For vectors \smash{$\vv_1,\dots, \vv_m$} sampled independently and uniformly from \smash{$\{\pm 1\}^n$}, with probability \smash{$1$} one has
    \begin{equation*}
        \{x_u^2=1 \, \,\,\forall u \in [n]\} \sststile{2\ell}{\vx} s_r(\vx) = \langle \vx^{\circledcirc\ell}, \mS_r \, \vx^{\circledcirc\ell} \rangle \, .
    \end{equation*}
\end{lemma}
\begin{proof}
    By \Cref{def:s-r}, the polynomial \smash{$s_r$} is a rescaling of the graph polynomial \smash{$p_{\alpha_r}$}.
    Hence, we can use \Cref{lem:kikuchi-lift-quadratic-form} to get
    \begin{align*}
        \{x_u^2=1 \, \,\,\forall u \in [n]\} \sststile{2\ell}{\vx} s_r(\vx) & = \frac{1}{r!\binom{n}{r}} \, \, p_{\alpha_r}(\vx) \\
        & = \frac{\binom{n}{\ell}}{r!\binom{n}{r}\binom{n-r}{\ell-r/2}}
            \langle \vx^{\circledcirc\ell},\, \mK_{\alpha_r,\ell} \, \vx^{\circledcirc\ell}\rangle \, .
    \end{align*}
    Recalling \Cref{def:normalized-spider-matrices}, the matrix \smash{$\mS_r$} is a rescaling of the Kikuchi lift \smash{$\mK_{\alpha_r,\ell}$}.
    Hence, we conclude
    \begin{align*}
        \{x_u^2=1 \, \,\,\forall u \in [n]\} \sststile{2\ell}{\vx} s_r(\vx) & = \frac{\binom{n}{\ell}}{r!\binom{n}{r}\binom{n-r}{\ell-r/2}}
            \langle \vx^{\circledcirc\ell},\, \mK_{\alpha_r,\ell} \, \vx^{\circledcirc\ell}\rangle \\
        & = \frac{\binom{n}{\ell}\bigl((r/2)!\bigr)^2\,\dr{r}}{r!\binom{n}{r}\binom{n-r}{\ell-r/2}}
            \langle \vx^{\circledcirc\ell}, \mS_r\vx^{\circledcirc\ell}\rangle \, .
    \end{align*}
    The fraction multiplying the last quadratic form is actually \smash{$1$}, which can be shown by substituting \smash{$\dr{r}=\binom{\ell}{r/2}\binom{n-\ell}{r/2}$} and expanding the binomial coefficients.
\end{proof}

The remainder of this section is devoted to proving the following result, which implies \Cref{lem:spider-comb}.

\begin{lemma}
    \label{lem:spider-norm-bound}
    Let \smash{$n,\ell \ge 4$} and \smash{$m$} be such that \smash{$\ell= \otil(n)$} and \smash{$m=\otil(n^{2}\ell)$}.
    For vectors \smash{$\vv_1,\dots, \vv_m$} sampled independently and uniformly from \smash{$\{\pm 1\}^n$}, with high probability one has
    \begin{equation*}
        \|2\mS_4-\mS_8\| \le 1+\otil(1) \, .
    \end{equation*}
\end{lemma}

This lets us easily prove \Cref{lem:spider-comb}, as we now show.

\begin{proof}[Proof of \Cref{lem:spider-comb}]
    \Cref{lem:spider-norm-bound} ensures that with high probability we have \smash{$\|2\mS_4-\mS_8\| \le 1+\otil(1) $}.
    By \Cref{fact:cert-quad-form}, this spectral norm bound of a matrix gives a degree-\smash{$2\ell$} sum-of-squares proof that \smash{$ \langle \vx^{\circledcirc\ell}, (2\mS_4-\mS_8)\,\vx^{\circledcirc\ell} \rangle \le \bigl(1+\otil(1)\bigr)\|\vx^{\circledcirc\ell}\|_{L_2}^2$}.
    Applying \Cref{lem:from-poly-to-matrix} to both \smash{$\mS_4$} and \smash{$\mS_8$}, we have a degree-\smash{$2\ell$} sum-of-squares derivation of \smash{$ \langle \vx^{\circledcirc\ell}, (2\mS_4-\mS_8)\,\vx^{\circledcirc\ell} \rangle =2s_4(\vx)-s_8(\vx)$} from the Booleanity constraints.
    Hence, the claim follows.
\end{proof}

In what follows, we prove \Cref{lem:spider-norm-bound}.

\subsubsection{Terminology and Definitions}

We fix positive integers \smash{$n,m$} and \smash{$\ell \ge 4$} such that \smash{$\ell= \otil(n)$} and \smash{$m=\otil(n^{2}\ell)$}.
Also fix a positive integer \smash{$q$} to be determined later, which should be thought of as \smash{$\approx \ell \log n$}.
Recall that \smash{$\dr{r}=\binom{\ell}{r/2}\binom{n-\ell}{r/2}$} for \smash{$r \in \{4,8\}$}.
For convenience, we define the coefficients
\begin{equation*}
    c(r) = \frac{1}{\dr{r}} (2\cdot\ind(r=4)- \ind(r=8)),
    \qquad r\in\{4,8\} \, .
\end{equation*}

We additionally introduce the following notions.
We start by defining a generalized spider walk, which we use to represent trace walks for the matrix \smash{$2\mS_4-\mS_8$}.
The idea is for each step $t$ to record its two endpoint boundaries \smash{$U_{t-1}$} and \smash{$U_t$}.
If the size of their symmetric difference is $4$ or $8$, the step is also characterized by the square vertex label used (which gives the edges for the step).
We also allow the symmetric difference to be $0$, in which case the step acts as the identity.
This additional twist will facilitate our discussion and analysis.

\begin{definition}[Generalized spider walk]
    A length-\smash{$t$} generalized spider walk \smash{$\omega$} consists of a sequence of boundaries \smash{$U_0,\dots,U_t \in \binom{[n]}{\ell}$} and indices \smash{$i_{t'} \in [m] \cup \{0\}$} such that \smash{$|U_{t'-1} \triangle U_{t'}| \in \{0,4,8\}$} and \smash{$i_{t'} \neq 0$} if and only if \smash{$U_{t'-1} \neq U_{t'}$}.
    A step is called an \smash{$\mI$}-step, an \smash{$\mS_4$}-step, or an \smash{$\mS_8$}-step, depending on the symmetric difference \smash{$U_{t'-1} \triangle U_{t'}$}.
    For each \smash{$t' \in [t]$}, we denote the sub-walk consisting of the first \smash{$t'-1$} steps as \smash{$\omega_{<t'}$}.
    The multiset of edges of \smash{$\omega$}, denoted \smash{$E(\omega)$}, contains all the pairs \smash{$(i,u) \in [m] \times [n]$} such that \smash{$u \in U_{t'-1} \triangle U_{t'}$} and \smash{$i=i_{t'}$} for some \smash{$t' \in [t]$}, with multiplicities.
\end{definition}

As we saw in~\Cref{sec:overview-spiders}, the graph on the right of each product in~\Cref{fig:four-legged-spider-product,fig:eight-legged-spider-products,fig:spider-evolution-slack} depicts the ``active'' shape after the two steps.
We formalize this idea by constructing a shape that is essentially the same graph given by the walk where edges with even multiplicity have been removed.

\begin{definition}[Active shape]
    \label{def:active-shape}
    Let \smash{$\omega$} be a length-\smash{$t$} generalized spider walk.
    The active shape of \smash{$\omega$}, denoted \smash{$\alpha(\omega)$}, consists of the graph obtained by retaining the edges of \smash{$\omega$} that have odd multiplicity and removing isolated vertices outside of the starting and final boundaries \smash{$U_0$} and \smash{$U_t$}.
    The left and right sides \smash{$L_{\alpha(\omega)}, R_{\alpha(\omega)}$} are \smash{$U_0$} and \smash{$U_t$}, respectively.
\end{definition}

In~\Cref{sec:overview-spiders} we also discussed dominant steps in spider walks: those where the left active circles are appearing for the last time, the square is making a middle appearance, and the active circles on the right are appearing for the first time.
We rephrase the classification into dominant and slack steps in terms of the active shape, rather than in terms of the full walk history.

\begin{definition}[Dominant steps and slack steps]
    Let \smash{$\omega$} be a length-\smash{$t$} generalized spider walk.
    A step \smash{$t' \in [t]$} where \smash{$U_{t'-1} \neq U_{t'}$} is called dominant if every vertex in \smash{$U_{t'-1} \setminus U_{t'}$} has exactly one neighbor in \smash{$\alpha(\omega_{<t'})$} and that neighbor is \smash{$i_{t'}$}, and none of the vertices \smash{$U_{t'} \setminus U_{t'-1}$} appears in \smash{$\alpha(\omega_{<t'})$}.
    A slack step is a step that is not dominant.
\end{definition}

We can think of squaring \smash{$2\mS_4-\mS_8$} as taking a step in a length-$2$ trace walk, and we can think of the product \smash{$(2\mS_4-\mS_8)^{t-1} \cdot (2\mS_4-\mS_8)$} as extending a length-$(t-1)$ walk to a length-$t$ walk.
In our analysis, we will want to consider such matrix products while only retaining the contributions from extensions whose final step is dominant.
This operation is defined below.

\begin{definition}[Dominant matrix product]
    \label{def:dom-matrix-prod}
    Let \smash{$\alpha$} be an active shape.
    The dominant matrix product \smash{$[\mM_{\alpha}, (2\mS_4-\mS_8)]_{\mathrm{dom}}$} is a matrix indexed by sets \smash{$U,V \in \binom{[n]}{\ell}$} where each entry accounts only for walks where the last step is dominant, i.e. the entry \smash{$(U,V)$} is defined as
    \begin{equation*}
        \sum_{\substack{\tau: \text{ realization of }\alpha\\\text{s.t. } \tau(L_\alpha) = U}} \prod_{(i,u) \in \tau(E_\alpha)} \vv_i[u] \sum_{\substack{i \in [m],\\ X= \tau(R_\alpha)\setminus V, Y =V\setminus \tau(R_\alpha) \text{ s.t.}\\|X|=|Y| \in \{2,4\},\\ \{j \in [m]: (j,x) \in \tau(E_\alpha)\} = \{i\} \, \forall x \in X,\\ y \notin \tau(V(\alpha)_{\Ctype}) \, \forall y \in Y}} c(|X \cup Y|) \vv_i[X\cup Y] \, .
    \end{equation*}

\end{definition}

As we observed in~\Cref{sec:overview-spiders}, the dominant products in~\Cref{fig:four-legged-spider-product,fig:eight-legged-spider-products} give a scalar multiple of the first spider.
We now generalize factors such as \smash{$\gamma_{8,4}$} and \smash{$\gamma_{8,8}$} to an arbitrary active shape.

\begin{definition}[Dominant contributing factor]
    \label{def:dominant-contributing-factor}
    Let \smash{$r \in \{4,8\}$}, let \smash{$\omega$} be a length-\smash{$t$} generalized spider walk, and let \smash{$\alpha$} be its active shape.
    For each \smash{$i \in [m]$}, denote by \smash{$h_i$} the number of vertices in \smash{$R_\alpha$} whose unique neighbor in \smash{$\alpha$} is \smash{$i$}, which are vertices that have appeared in \smash{$\omega$} an even number of times with every index \smash{$j \in [m]$} except \smash{$i$}.
    Additionally, denote by \smash{$z$} the size of \smash{$[n]\setminus V(\alpha)_{\Ctype}$}, which are the vertices outside \smash{$U_0 \cup U_t$} that have appeared in \smash{$\omega$} an even number of times with every index \smash{$i \in [m]$}.
    We define the \smash{$(\alpha,\mS_r)$}-dominant factor, denoted \smash{$\gamma_{\alpha,r}$}, as
    \begin{equation*}
        \gamma_{\alpha,r} = \frac{\binom{z}{r/2}}{\dr{r}}\sum_{i \in [m]} \binom{h_i}{r/2} \, .
    \end{equation*}
\end{definition}

To analyze the trace, we restrict to closed trace walks in \smash{$2\mS_4-\mS_8$}.
Since dominant steps do not change the active shape, we collapse them into an identity step, hence obtaining a generalized spider walk where now every non-identity step is a slack step.
Additionally, we attach to each identity step (which comes from collapsing a dominant step) the dominant factor cost $2\gamma_{\alpha,4}-\gamma_{\alpha,8}$.
This is formalized below.

\begin{definition}[Reduced walk]
    \label{def:red-walk}
    A reduced walk \smash{$\omega$} is a length-\smash{$2q$} generalized spider walk where the starting and final boundaries coincide, i.e. \smash{$U_{2q}=U_0$}, and  every \smash{$\mS_4$}- or \smash{$\mS_8$}-step is a slack step.
    The cost and value of \smash{$\omega$} are respectively defined as
    \begin{equation*}
        \begin{aligned}
            \cost(\omega) = \prod_{\substack{t \in [2q]:\\t \text{ is an } \mI-\text{ step}}} (2\cdot \gamma_{\alpha(\omega_{<t}),4} - \gamma_{\alpha(\omega_{<t}),8}) \prod_{\substack{t \in [2q]:\\t \text{ is an \smash{$\mS_4$}- or \smash{$\mS_8$}-step}}} c(|U_{t-1} \triangle U_{t}|) \, ,
        \end{aligned}
    \end{equation*}
    \begin{equation*}
        \val(\omega) = \cost(\omega) \prod_{(i,u) \in E(\omega)} \vv_i[u] \, .
    \end{equation*}
\end{definition}

\subsubsection{Grouping Trace Walks into Reduced Walks}
\label{subsubsec:grouping-reduced-walks}

We show that the dominant matrix product \smash{$[\mM_{\alpha}, (2\mS_4-\mS_8)]_{\mathrm{dom}}$} from \Cref{def:dom-matrix-prod} admits a clean recurrence relation in terms of the dominant contributing factors \smash{$\gamma_{\alpha,r}$} from \Cref{def:dominant-contributing-factor} and \smash{$\mM_{\alpha}$} itself.

\begin{lemma}[Recurrence formula for dominant products]
    \label{lem:recurrence-dom}
    Let \smash{$\alpha$} be an active shape.
    Then, one has
    \begin{equation*}
        [\mM_{\alpha}, (2\mS_4-\mS_8)]_{\mathrm{dom}} = (2\gamma_{\alpha,4} -\gamma_{\alpha,8})\mM_{\alpha} \, .
    \end{equation*}
\end{lemma}
\begin{proof}
    We restrict the dominant matrix product to \smash{$\mS_r$} for \smash{$r \in \{4,8\}$}, and we analyze \smash{$[\mM_{\alpha}, \mS_r]_{\mathrm{dom}}$}.
    For \smash{$U,V \in \binom{[n]}{\ell}$}, the entry \smash{$(U,V)$} of this matrix is given by
    \begin{equation*}
        \frac{1}{\dr{r}}\sum_{\substack{\tau: \text{ realization of }\alpha\\\text{s.t. } \tau(L_\alpha) = U}} \prod_{(i,u) \in \tau(E_\alpha)} \vv_i[u] \sum_{\substack{i \in [m],\\ X= \tau(R_\alpha)\setminus V, Y =V\setminus \tau(R_\alpha) \text{ s.t.}\\|X|=|Y|=r/2,\\ \{j \in [m]: (j,x) \in \tau(E_\alpha)\} = \{i\} \, \forall x \in X,\\ y \notin \tau(V(\alpha)_{\Ctype}) \, \forall y \in Y}} \vv_i[X\cup Y] \, .
    \end{equation*}
    We observe that any choice of \smash{$\tau, i, X, Y$} above gives a valid realization \smash{$\tau'$} of \smash{$\alpha$} for the entry \smash{$(U,V)$} of \smash{$\mM_{\alpha}$}.
    To see this, set \smash{$\tau'(R_\alpha)=V$}, and set the rest of \smash{$\tau'$} identically to \smash{$\tau$}.
    Because \smash{$i,X,Y$} are chosen to form a dominant step and \smash{$\alpha$} does not have duplicated edges, we have
    \begin{equation*}
        \prod_{(i,u) \in \tau(E_\alpha)} \vv_i[u]\vv_i[X\cup Y] = \prod_{(i,u) \in \tau'(E_\alpha)}\vv_i[u] \, .
    \end{equation*}
    Finally, the number of choices for \smash{$\tau, i, X, Y$} that give the same \smash{$\tau'$} is exactly \smash{$\binom{z}{r/2}\sum_{i \in [m]} \binom{h_i}{r/2}$}, for \smash{$z$} and \smash{$h_i$} as defined in \Cref{def:dominant-contributing-factor}.
    Importantly, the values of \smash{$z$} and \smash{$h_i$} are the same for any \smash{$\tau'$}.
    Therefore, \smash{$[\mM_{\alpha}, \mS_r]_{\mathrm{dom}} = \gamma_{\alpha,r} \mM_{\alpha}$} and the claim follows by linearity.
\end{proof}

Using the lemma above, we can rewrite the trace of \smash{$(2\mS_4-\mS_8)^{2q}$} as a sum over reduced walks.
The recurrence relation is what allows us to ``reduce'' consecutive dominant steps into a single scalar factor.

\begin{lemma}[Grouping into reduced walks]
    \label{lem:reduced-walk-trace-rewriting}
    For each boundary \smash{$U_0 \in\binom{[n]}{\ell}$}, let \smash{$\mathcal R_{2q}(U_0)$} be the collection of reduced walks starting at \smash{$U_0$}.
    Then
    \begin{equation*}
        \tr\bigl((2\mS_4-\mS_8)^{2q}\bigr)
            =\sum_{U_0\in\binom{[n]}\ell}
               \sum_{\omega \in\mathcal R_{2q}(U_0)}\val(\omega) \, .
    \end{equation*}
\end{lemma}

\begin{proof}
    For each \smash{$t =0,\dots, 2q$}, we consider the shape of the first \smash{$t$} steps of a reduced walk: this is determined by an \smash{$\ell$}-size set \smash{$B$} representing the starting boundary, and \smash{$t$} shapes \smash{$(\beta_{t'})_{t' \in [t]}$}, where each of them is either an empty shape or the shape of a slack \smash{$r$}-leg spider, for some \smash{$r \in \{4,8\}$}.
    Across \smash{$B,\beta_1,\ldots,\beta_t$}, two occurrences are represented by the same element exactly when they refer to the same vertex of the walk.
    The concatenation of the non-empty shapes must be realizable as a walk in \smash{$(2\mS_4-\mS_8)^t$}.
    We denote this by \smash{$\rho=(B,\beta_1,\dots,\beta_t)$}, and we call \smash{$\rho$} a length-\smash{$t$} prefix.
    Then, we define the active shape of \smash{$\rho$} analogously to the active shape of a spider walk, and we denote it by \smash{$\alpha^*(\rho)$}.
    The restriction of \smash{$\rho$} to its first \smash{$t'-1$} steps is denoted by \smash{$\rho_{<t'}$}.

    For any length-\smash{$t$} prefix \smash{$\rho$}, we write
    \begin{equation*}
        \mM_{\alpha^*(\rho)} (2\mS_4-\mS_8) = [\mM_{\alpha^*(\rho)} ,(2\mS_4-\mS_8 )]_{\mathrm{dom}} + [\mM_{\alpha^*(\rho)}, (2\mS_4-\mS_8)]_{\mathrm{slack}} \, ,
    \end{equation*}
    where \smash{$[\cdot]_{\mathrm{slack}}$} is simply the difference between the whole matrix product  and the dominant contribution, since every walk in the matrix product \smash{$\mM_{\alpha^*(\rho)} (2\mS_4-\mS_8)$} that is not accounted for in \smash{$[\mM_{\alpha^*(\rho)} ,(2\mS_4-\mS_8 )]_{\mathrm{dom}}$} must have a slack step as its last step.
    Then, by \Cref{lem:recurrence-dom} we have
    \begin{equation*}
        \refstepcounter{equation}\tag{\theequation}
        \label{eq:rec-dom}
        [\mM_{\alpha^*(\rho)} ,(2\mS_4-\mS_8 )]_{\mathrm{dom}} = (2\gamma_{\alpha^*(\rho),4}-\gamma_{\alpha^*(\rho),8})\mM_{\alpha^*(\rho)} \, .
    \end{equation*}
    Moreover, we can write the contribution of the slack steps as the concatenation of \smash{$\rho$} with a new slack step \smash{$\beta$}, which we denote by \smash{$\rho \odot \beta$}.
    A subtlety that requires care is that \smash{$\mM_{\alpha^*(\rho)}$} and \smash{$\mM_{\alpha^*(\rho \odot \beta)}$} consider only the realizations of the active shapes \smash{$\alpha^*(\rho)$} and \smash{$\alpha^*(\rho \odot \beta)$} rather than counting the number of length-\smash{$t$} and length-\smash{$(t+1)$} walks, respectively.
    Hence, we need to manually account for this  under-counting.

    For a walk \smash{$\omega$}, we define its prefix shape \smash{$\rho(\omega)$}, which can be inferred from \smash{$\omega$}.
    Moreover, we can think of \smash{$\omega$} as a sequence of realizations, with one realization for each step shape.
    In particular, \smash{$\omega$} gives a realization of \smash{$\alpha^*(\rho(\omega))$}, which we denote by \smash{$\tau_\omega$}.
    For a prefix \smash{$\rho'$}, fix an arbitrary realization \smash{$\tau$} of \smash{$\alpha^*(\rho')$} and fix the graph \smash{$H_{\rho'}=(\tau(V(\alpha^*(\rho'))), \tau(E(\alpha^*(\rho'))))$}.
    We define \smash{$\kappa(\rho')$} to be the number of walks with prefix shape \smash{$\rho'$} such that \smash{$(\tau_\omega(V(\alpha^*(\rho'))), \tau_\omega(E(\alpha^*(\rho'))))$} is \smash{$H_{\rho'}$}, normalized by the number of permutations of \smash{$\tau(V(\alpha^*(\rho')))$} that yield the same graph \smash{$H_{\rho'}$}.
    More precisely, we define

    \begin{equation*}
        \kappa(\rho') = \frac{\left|\left\{\text{walk }\omega :\, \rho(\omega) = \rho' \text{ and } (\tau_\omega(V(\alpha^*(\rho'))), \tau_\omega(E(\alpha^*(\rho')))) = H_{\rho'} \right\}\right|}{\left|\aut\left(H_{\rho'}\right)\right|} \, ,
    \end{equation*}

    where \smash{$\aut(H_{\rho'})$} is the set of automorphisms of \smash{$H_{\rho'}$}.
    Note that the choice of \smash{$\tau$} used to define \smash{$H_{\rho'}$} does not matter.
    With this definition of \smash{$\kappa(\rho')$}, we can write

    \begin{equation*}
        \refstepcounter{equation}\tag{\theequation}
        \label{eq:rec-slack}
        {\kappa(\rho)} [\mM_{\alpha^*(\rho)}, (2\mS_4-\mS_8)]_{\mathrm{slack}} = \sum_{\beta: \text{ slack w.r.t }\alpha^*(\rho)}{\kappa(\rho \odot \beta)} c(|L_\beta \cup R_\beta|)\mM_{\alpha^*(\rho \odot \beta)} \, .
    \end{equation*}

    Equality follows because multiplying the left-hand side by \smash{$\kappa(\rho)$}  and  each term on the right-hand side by \smash{$\kappa(\rho \odot \beta)$}  ensures that each side counts distinct walks once.

    Now we want to combine Eqs.~\eqref{eq:rec-dom} and \eqref{eq:rec-slack} to reach the desired conclusion.
    For convenience, we adapt the notion of cost from \Cref{def:red-walk} to any length-\smash{$t$} prefix \smash{$\rho$} by defining
    \begin{equation*}
        \cost(\rho) = \prod_{\substack{t'\in [t]:\\\beta_{t'} \text{ is empty}}} (2\cdot \gamma_{\alpha^*(\rho_{<t'}),4} - \gamma_{\alpha^*(\rho_{<t'}),8}) \prod_{\substack{t'\in [t]:\\\beta_{t'} \text{ is non empty}}} c(|L_{\beta_{t'}} \cup R_{\beta_{t'}}|) \, .
    \end{equation*}

    \begin{claim}
        \label{claim:reduced-walk-prefix-identity}
        Let \smash{$U_0 \in\binom{[n]}{\ell}$} be a starting boundary, let \smash{$t =0,\dots, 2q$}, and let \smash{$\rho$} be a length-\smash{$t$} prefix, and let \smash{$\cR_{2q}(U_0,\rho)$} be the set of reduced walks \smash{$\omega$} starting at \smash{$U_0$} such that \smash{$\omega_{<t+1}$} is a realization of \smash{$\rho$}.
        Then
        \begin{equation*}
            (\mM_{\alpha^*(\rho)} (2\mS_4-\mS_8)^{2q-t})[U_0,U_0]  \cdot \kappa(\rho) \cost(\rho)= \sum_{\omega \in \cR_{2q}(U_0,\rho)} \val(\omega) \, .
        \end{equation*}
    \end{claim}
    \begin{proof}
        One can prove this by induction over \smash{$t$}.
        For the base case \smash{$t=2q$}, fix any length-\smash{$2q$} prefix \smash{$\rho$}.
        Hence, \smash{$\cR_{2q}(U_0,\rho)$} is the set of realizations of \smash{$\rho$} with starting boundary \smash{$U_0$}.
        Observe that all realizations \smash{$\omega$} of \smash{$\rho$} that lead to the same realization \smash{$\tau$} of \smash{$\alpha^*(\rho)$} satisfy
        \begin{equation*}
            \prod_{(i,u) \in E(\omega)} \vv_i[u] = \prod_{(i,u) \in \tau(E_{\alpha^*(\rho)})} \vv_i[u] \, ,
        \end{equation*}
        since \smash{$\alpha^*(\rho)$} is obtained by removing edges with even multiplicity.
        The base case thus follows from the definition of \smash{$\kappa(\rho)$}, \smash{$\cost(\rho)$}, and \smash{$\val(\omega)$}.

        For the induction step, assume the claim for any length-\smash{$(t+1)$} prefix.
        First, we factor out \smash{$\mM_{\alpha^*(\rho)} (2\mS_4-\mS_8)$} from \smash{$\mM_{\alpha^*(\rho)} (2\mS_4-\mS_8)^{2q-t}$}.
        By an application of Eqs.~\eqref{eq:rec-dom} and \eqref{eq:rec-slack}, the left-hand side \smash{$(\mM_{\alpha^*(\rho)} (2\mS_4-\mS_8)^{2q-t})[U_0,U_0]  \cdot \kappa(\rho) \cost(\rho)$} can be written as the sum of the dominant and slack contributions:
        \begin{equation*}
            \begin{gathered}
                (2\gamma_{\alpha^*(\rho),4}-\gamma_{\alpha^*(\rho),8})(\mM_{\alpha^*(\rho)}(2\mS_4-\mS_8)^{2q-t-1})[U_0,U_0] \cdot \kappa(\rho) \cost(\rho) \\
                       +\\
                       \sum_{\beta: \text{ slack w.r.t }\alpha^*(\rho)}\frac{\kappa(\rho \odot \beta)}{\kappa(\rho)} c(|L_\beta \cup R_\beta|)(\mM_{\alpha^*(\rho \odot \beta)}(2\mS_4-\mS_8)^{2q-t-1})[U_0,U_0] \cdot \kappa(\rho) \cost(\rho) \, .
            \end{gathered}
        \end{equation*}
        We can then apply the induction hypothesis to each term separately.
        For the dominant term, we apply it with the prefix \smash{$\rho'$} defined as the extension of \smash{$\rho$} with an empty shape, i.e. \smash{$\rho' = \rho \odot \emptyset$}.
        Since \smash{$\alpha^*(\rho) = \alpha^*(\rho')$}, \smash{$\kappa(\rho) =\kappa(\rho')$}, \smash{$(2\gamma_{\alpha^*(\rho),4}-\gamma_{\alpha^*(\rho),8})\cost(\rho) = \cost(\rho')$}, we get
        \begin{equation*}
            (2\gamma_{\alpha^*(\rho),4}-\gamma_{\alpha^*(\rho),8})(\mM_{\alpha^*(\rho)}(2\mS_4-\mS_8)^{2q-t-1})[U_0,U_0] \cdot \kappa(\rho) \cost(\rho) = \sum_{\omega \in \cR_{2q}(U_0,\rho \odot \emptyset)} \val(\omega) \, .
        \end{equation*}
        For the slack terms, we apply the induction hypothesis with the prefix \smash{$\rho'= \rho \odot \beta$}.
        Since \smash{$c(|L_\beta \cup R_\beta|)\cost(\rho) = \cost(\rho')$}, we get
        \begin{equation*}
            \frac{\kappa(\rho \odot \beta)}{\kappa(\rho)} c(|L_\beta \cup R_\beta|)(\mM_{\alpha^*(\rho \odot \beta)}(2\mS_4-\mS_8)^{2q-t-1})[U_0,U_0] \cdot \kappa(\rho) \cost(\rho) = \sum_{\omega \in \cR_{2q}(U_0,\rho \odot\beta )} \val(\omega) \, .
        \end{equation*}
        Therefore, we conclude
        \begin{equation*}
            \begin{aligned}
                (\mM_{\alpha^*(\rho)} (2\mS_4-\mS_8)^{2q-t})[U_0,U_0]  \cdot \kappa(\rho) \cost(\rho) & = \sum_{\substack{\beta: \text{ s.t.}\\ \beta \text{ is empty, or } \\ \beta \text{ is slack w.r.t }\alpha^*(\rho)}}\sum_{\omega \in \cR_{2q}(U_0,\rho \odot\beta )} \val(\omega) \\
                        & = \sum_{\omega \in \cR_{2q}(U_0,\rho )} \val(\omega) \, .
            \end{aligned}
        \end{equation*}
    \end{proof}

    The statement now follows by applying \Cref{claim:reduced-walk-prefix-identity} with \smash{$t=0$} and summing over \smash{$U_0$}.
\end{proof}

\subsubsection{Applying Block Value Bounds}

We are left with the task of assigning block value bounds to dominant and slack steps that we will apply to the reduced walks.
First, we show that the contribution of dominant steps is bounded by \smash{$1$}.

\begin{lemma}[Bound on dominant contributing factor]
    \label{lem:dom-factor-bound}
    Let \smash{$\omega$} be a generalized spider walk, and let \smash{$\alpha$} be its active shape.
    Then, one has
    \begin{equation*}
        0 \le 2\gamma_{\alpha,4} -\gamma_{\alpha,8} \le 1 \,.
    \end{equation*}
\end{lemma}
\begin{proof}
    Recall from \Cref{def:dominant-contributing-factor} that \smash{$z$} is the size of \smash{$[n]\setminus V(\alpha)_{\Ctype}$}, and \smash{$h_i$} is the number of vertices in \smash{$R_\alpha$} whose unique neighbor in \smash{$\alpha$} is \smash{$i$}.
    For convenience, let \smash{$Z = [n]\setminus V(\alpha)_{\Ctype}$} and call \smash{$H_i$} the set of vertices in \smash{$R_\alpha$} whose unique neighbor in \smash{$\alpha$} is \smash{$i$}, so \smash{$z=|Z|$} and \smash{$h_i=|H_i|$}.
    Note that the sets \smash{$H_i$} must be mutually disjoint, by definition.

    We prove the statement by seeing \smash{$\gamma_{\alpha,4}$} and \smash{$\gamma_{\alpha,8}$} as the expectations of a random experiment.
    First, we observe that \smash{$\gamma_{\alpha,8}$} can be rephrased quite naturally by sampling a random \smash{$4$}-element subset of \smash{$[n]\setminus L_\alpha$} and of \smash{$R_\alpha$} as follows:
    \begin{equation*}
        \gamma_{\alpha,8} = \frac{\binom{|Z|}{4}}{\binom{|R_\alpha|}{4} \binom{|[n]\setminus L_\alpha|}{4}}\sum_{i \in [m]} \binom{|H_i|}{4} = \E_{\substack{W \sim \binom{[n]\setminus L_\alpha}{4} \\ Q \sim \binom{R_\alpha}{4}}} \left[\ind\left(W \subseteq Z\right)\ind\left(\exists ! \, i \in [m]: \, Q \subseteq H_i\right)\right] \, .
    \end{equation*}
    For  \smash{$\gamma_{\alpha,4}$}, we still sample \smash{$W$} and \smash{$Q$} as above, and then we count the number of pairs from \smash{$W$} that are in \smash{$Z$} and the number of pairs of \smash{$Q$} that are in each \smash{$H_i$}, i.e.
    \begin{equation*}
        \begin{aligned}
            \gamma_{\alpha,4} & = \frac{\binom{|Z|}{2}}{\binom{|R_\alpha|}{2} \binom{|[n]\setminus L_\alpha|}{2}}\sum_{i \in [m]} \binom{|H_i|}{2} \\
                    & = \E_{\substack{W \sim \binom{[n]\setminus L_\alpha}{4} \\ Q \sim \binom{R_\alpha}{4}}} \left[\frac{1}{6}\left|\left\{\{u,v\} \in \binom{W}{2}: u,v \in Z\right\}\right| \cdot \frac{1}{6}\left|\left\{\{u,v\} \in \binom{Q}{2}: \exists ! \, i \in [m] \text{ s.t. } u,v \in H_i\right\}\right| \right] \, .
        \end{aligned}
    \end{equation*}
    Finally, we analyze the linear combination \smash{$2\gamma_{\alpha,4} -\gamma_{\alpha,8}$} pointwise by fixing \smash{$W$} and \smash{$Q$}, and bounding the argument of the expectation from above and below.

    If at least one of \smash{$\ind\left(W \subseteq Z\right), \ind\left(\exists ! \, i \in [m]: \, Q \subseteq H_i\right)$} evaluates to zero, then there can be at most \smash{$3$} pairs contributing to the corresponding set in \smash{$\gamma_{\alpha,4}$}, while the other set always contains at most \smash{$6$} pairs.
    In this case we then have an upper bound of~\smash{$1$}, and trivially a lower bound of \smash{$0$}.

    If both indicators \smash{$\ind\left(W \subseteq Z\right)$}, \smash{$\ind\left(\exists ! \, i \in [m]: \, Q \subseteq H_i\right)$} evaluate to one, then the contribution to the expectation is exactly \smash{$2-1=1$}, since \smash{$W$} and \smash{$Q$} each contain exactly \smash{$6$} pairs.
\end{proof}

Non-dominant steps can indeed be shown to account for a negligible contribution to the expected trace, which we prove in \Cref{claim:slack-step-contribution}.
Then, we can put together reduced-walk grouping from \Cref{lem:reduced-walk-trace-rewriting} and the bound on the dominant factor from \Cref{lem:dom-factor-bound} to prove \Cref{lem:spider-norm-bound}.

\begin{proof}[Proof of \Cref{lem:spider-norm-bound}]
    By \Cref{fact:markov-norm}, it suffices to bound the expected trace of \smash{$(2\mS_4-\mS_8)^{2q}$} with $q \ge  \log\binom{n}{\ell} \log^C n$ for a large enough constant \smash{$C>0$}.
    Then, using linearity of expectation and applying \Cref{lem:reduced-walk-trace-rewriting}, we can rewrite the expected trace as
    \begin{equation*}
        \E \left[\tr((2\mS_4-\mS_8)^{2q}) \right] = \sum_{U_0\in\binom{[n]}\ell}
               \sum_{\omega\in\cR_{2q}(U_0)}\mathbb E[\val(\omega)] \, .
    \end{equation*}
    We note that \smash{$E[\val(\omega)]$} is non-zero only if every edge \smash{$(i,u)$} appears in \smash{$\omega$} with even multiplicity.
    For convenience, we denote by \smash{$\cR^*_{2q}(U_0)$} the set of reduced walks \smash{$\omega \in \cR_{2q}(U_0)$} where every edge has even multiplicity.
    Then, for every \smash{$\mS_4$}- or \smash{$\mS_8$}-step in a walk \smash{$\omega$} in \smash{$\cR^*_{2q}(U_0)$}, we can unambiguously determine if a vertex or edge is appearing for the first or last time, or is making a middle appearance (meaning neither first nor last).
    We then appropriately assign a status from \smash{$\{\Fstatus,\Lstatus,\Mstatus\}$} to each active vertex and edge in \smash{$\omega$}, where \smash{$\bot$} is assigned to \smash{$\mI$}-steps in \smash{$\omega$}.
    For each step of a reduced walk \smash{$\omega$}, we record the appearance status of the active vertices and edges in it, together with one integer in \smash{$\{0,\dots,\lceil \log(16q) \rceil\}$} for each active vertex in the step.
    Such integers specify the logarithmic bucket\footnote{The logarithmic bucket of the degree of a vertex \smash{$x$} in \smash{$\omega$} is the integer  \smash{$\lceil \log( \deg_\omega(x)+1) \rceil$} where \smash{$\deg_\omega(x)$} is the number of distinct edges (without multiplicity) incident on \smash{$x$} in \smash{$E(\omega)$}.} of the degree of the active vertices\footnote{Technically, the vertices in \smash{$U_0=U_t$} are handled slightly differently: they are always labeled \smash{$\Mstatus$}, and the status information should also record the logarithmic bucket of their degrees.}.
    Then, we denote by \smash{$\sigma(\omega)$} the tuple where each entry specifies the above information for each step of \smash{$\omega$}.
    The set of all possible such tuples \smash{$\sigma$} is denoted by \smash{$\Gamma_{2q}(U_0)$}.
    Finally, the set of reduced walks with status information \smash{$\sigma \in \Gamma_{2q}(U_0)$} is denoted by \smash{$\cR^*_{2q}(U_0,\sigma)$}.
    Using this notation, we can write
    \begin{equation*}
        \sum_{\omega\in\cR_{2q}(U_0)}\mathbb E[\val(\omega)] = \sum_{\omega\in\cR^*_{2q}(U_0)}\cost(\omega) = \sum_{\sigma \in \Gamma_{2q}(U_0)}  \sum_{\omega\in\cR^*_{2q}(U_0,\sigma)}\cost(\omega) \, .
    \end{equation*}
    Observe that the status information \smash{$\sigma$} determines how many \smash{$\mI$}-steps, \smash{$\mS_4$}-steps, and \smash{$\mS_8$}-steps occur in each walk \smash{$\omega \in \cR^*_{2q}(U_0,\sigma)$}.
    Moreover, by \Cref{def:red-walk}, the contribution of an \smash{$\mI$}-step to \smash{$\cost(\omega)$} is exactly \smash{$2\gamma_{\alpha,4}-\gamma_{\alpha,8}$} for some active shape \smash{$\alpha$}.
    By \Cref{lem:dom-factor-bound}, we have that \smash{$2\gamma_{\alpha,4}-\gamma_{\alpha,8} \in [0,1]$} for any \smash{$\alpha$}.
    Hence
    \begin{align*}
        \sum_{\omega\in\cR_{2q}(U_0)}\mathbb E[\val(\omega)] & \le  \sum_{\sigma \in \Gamma_{2q}(U_0)}  \sum_{\omega\in\cR^*_{2q}(U_0,\sigma)} |\cost(\omega) | \\
        & \le \sum_{\sigma \in \Gamma_{2q}(U_0)} \sum_{\omega\in\cR^*_{2q}(U_0,\sigma)} \prod_{\substack{t \in [2q]:\\t \text{ is an \smash{$\mS_4$}- or \smash{$\mS_8$}-step in \smash{$\omega$}}}} \left|c(|U_{t-1} \triangle U_t|)\right|\, .
    \end{align*}
    To bound the inner sum, we use the following claim.
    \begin{claim}
        \label{claim:slack-step-contribution}
        Let \smash{$\sigma \in \Gamma_{2q}(U_0)$}, and denote by \smash{$s(\sigma)$} the number of \smash{$\mS_4$} and \smash{$\mS_8$}-steps mandated by \smash{$\sigma$}.
        For some \smash{$\varepsilon = \otil(1)$}, one has
        \begin{equation*}
            \sum_{\omega\in\cR^*_{2q}(U_0,\sigma)} \prod_{\substack{t \in [2q]:\\t \text{ is an \smash{$\mS_4$}- or \smash{$\mS_8$}-step in \smash{$\omega$}}}}  \left|c(|U_{t-1} \triangle U_t|)\right| \le \varepsilon^{s(\sigma)} \, .
        \end{equation*}
    \end{claim}
    \begin{proof}
        For a walk \smash{$\omega \in \cR^*_{2q}(U_0,\sigma)$}, consider the first \smash{$t-1$} steps for some \smash{$t \in [2q]$}: given \smash{$\omega_{<t}$}, and given the status information that \smash{$\sigma$} provides for the \smash{$t$}-th step, denoted \smash{$\sigma_t$}, we want to find a valid upper bound \smash{$B(\sigma_t)$} on the number of ways to extend \smash{$\omega_{<t}$} to a length-\smash{$t$} walk that is consistent with \smash{$\sigma_{\le t}$}.
        Then, provided that \smash{$t$} is not an \smash{$\mI$}-step in \smash{$\sigma$}, its contribution to the left-hand side above is at most \smash{$|c(r_{\sigma,t})|B(\sigma_t)$}, where \smash{$r_{\sigma,t}$} denotes the size of the symmetric difference mandated by \smash{$\sigma_t$}.
        By definition, \smash{$|c(r_{\sigma,t})|$} is always at most \smash{$2/\dr{r_{\sigma,t}}$}.
        For convenience, denote by \smash{$T_\sigma$} the subset of \smash{$[2q]$} corresponding to \smash{$\mS_4$} and \smash{$\mS_8$}-steps.
        With this notation, we have
        \begin{equation*}
            \sum_{\omega\in\cR^*_{2q}(U_0,\sigma)} \prod_{\substack{t \in [2q]:\\t \text{ is an \smash{$\mS_4$}- or \smash{$\mS_8$}-step in \smash{$\omega$}}}} \left|c(|U_{t-1} \triangle U_t|)\right|  \le \prod_{t \in T_\sigma} \frac{2}{\dr{r_{\sigma,t}}}B(\sigma_t) \, .
        \end{equation*}
        However, we can hope to get a better bound by observing that every walk can be traversed in either direction: since every edge of the closed walk has even multiplicity, the edges of odd multiplicity before a reversed step are exactly those of odd multiplicity just after the corresponding forward step, so the reverse of a dominant step is also dominant.
        Hence, the net contribution of walks in \smash{$\cR^*_{2q}(U_0,\sigma)$} is the same as the contribution of those in \smash{$\cR^*_{2q}(U_0,\rev({\sigma}))$}, i.e.
        \begin{equation*}
            \sum_{\omega\in\cR^*_{2q}(U_0,\sigma)} \prod_{\substack{t \in [2q]:\\t \text{ is an \smash{$\mS_4$}- or \smash{$\mS_8$}-step in \smash{$\omega$}}}} \left|c(|U_{t-1} \triangle U_t|)\right|  =\sum_{\omega\in\cR^*_{2q}(U_0,\rev(\sigma))} \prod_{\substack{t \in [2q]:\\t \text{ is an \smash{$\mS_4$}- or \smash{$\mS_8$}-step in \smash{$\omega$}}}} \left|c(|U_{t-1} \triangle U_t|)\right| \, .
        \end{equation*}
        Hence, we can use the \smash{$B(\cdot)$} values that yield the best bound:
        \begin{equation*}
            \begin{aligned}
                \sum_{\omega\in\cR^*_{2q}(U_0,\sigma)} \prod_{\substack{t \in [2q]:\\t \text{ is an \smash{$\mS_4$}- or \smash{$\mS_8$}-step in \smash{$\omega$}}}} \left|c(|U_{t-1} \triangle U_t|)\right|  & \le \min \left\{\prod_{t \in T_\sigma} \frac{2}{\dr{r_{\sigma,t}}}B(\sigma_t), \prod_{t \in T_{\rev(\sigma)}}\frac{2}{\dr{r_{\rev({\sigma}),t}}}B(\rev({\sigma})_t)\right\} \\
                        & \le \prod_{t \in T_\sigma} \frac{2}{\dr{r_{{\sigma},t}}}\sqrt{B(\sigma_t)B(\rev({\sigma}_t))} \, .
            \end{aligned}
        \end{equation*}

        Our goal then reduces to finding valid \smash{$B(\cdot)$} values such that for each \smash{$\sigma$} and each \smash{$t \in T_\sigma$} one has \smash{$\sqrt{B(\sigma_t)B(\rev({\sigma}_t))} =\otil(\dr{r_{{\sigma},t}})$}.
        First, we note that any non-\smash{$\mI$}-step in \smash{$\sigma$} has to be compatible with a slack step.
        In particular, we cannot have a slack step where all active vertices on the left have \smash{$\Lstatus$} status, all active vertices on the right have \smash{$\Fstatus$} status, and the middle square vertex has \smash{$\Mstatus$} status.
        Moreover, the active vertices on the left cannot be appearing for the first time, and vertices on the right cannot be appearing for the last time.

        First, consider the case where the middle square vertex has status \smash{$\Mstatus$}.
        Let \smash{$r \in \{4,8\}$} be the number of active circle vertices.
        Also, let \smash{$a_1,a_2,b_1,b_2 \in \{0,\dots,r/2\}$} such that \smash{$a_1+a_2+b_1+b_2 \ge 1$}, where \smash{$a=a_1+a_2$} is the number of \smash{$\Mstatus$} vertices on the left, \smash{$b=b_1+b_2$} is the number of \smash{$\Mstatus$} vertices on the right, and \smash{$a_1$} and \smash{$b_1$} count, on the left and right respectively, the number of vertices with \smash{$\Mstatus$} status whose incident edge has status \smash{$\Fstatus$} in this step.
        Using degree bucketing, the number of possibilities for this step is at most
        \begin{equation*}
            d_{\Stype}^{r/2-a} O(q)^{a_1} d_{\Stype}^{a_2} \frac{O(q \log q)}{d_{\Stype}} n^{r/2-b} O(q)^{b_1} d_{\Stype}^{b_2} \, .
        \end{equation*}
        The number of choices for the same step in the reverse direction is at most
        \begin{equation*}
            n^{r/2-a} O(q)^{a_2} d_{\Stype}^{a_1} \frac{O(q \log q)}{d_{\Stype}} d_{\Stype}^{r/2-b} O(q)^{b_2} d_{\Stype}^{b_1} \, .
        \end{equation*}
        The product of these is
        \begin{equation*}
            (nd_{\Stype})^{r/2-a} (O(q)d_{\Stype})^{a} \frac{O(q^2 \log^2 q)}{d^2_{\Stype}} (nd_{\Stype})^{r/2-b} (O(q)d_{\Stype})^{b} = (nd_{\Stype})^{r-(a+b)}(O(q)d_{\Stype})^{a+b}\frac{O(q^2 \log^2 q)}{d^2_{\Stype}} \, .
        \end{equation*}
        Since \smash{$q \log^2 q =\otil(n)$}, this quantity is maximized when \smash{$a+b =1$}, in which case we can bound the product by \smash{$O(n^{r-1} q^{r-1}q^2\log^2 q)=\otil(\dr{r}^2)$}.

        Next, consider the case when the middle square has status \smash{$\Lstatus$}.
        If we also know that at least one of the active vertices on the left has status \smash{$\Lstatus$} too, the number of choices for this step is at most \smash{$\ell$}.
        In the backward direction, the number of choices is always at most \smash{$\ell^{r/2} m n^{r/2}$}.
        Since \smash{$m = \otil(n^2 \ell)$}, their product is bounded by \smash{$O(\ell^{r/2+1}  m n^{r/2} ) =\otil(\dr{r}^2)$}.

        If instead the middle square has status \smash{$\Lstatus$} but none of the active circle  vertices on the left has status \smash{$\Lstatus$}, the number of choices is \smash{$\ell \max_{u: \text{ circle on the left}}d_{\Ctype}(u)$}.
        In the backward direction, none of the active circle vertices on the right has status \smash{$\Fstatus$}, so the cost is at most
        \begin{equation*}
            \ell^{r/2} m \prod_{u: \text{ circle on the right}}\frac{O(q \log q)}{d_{\Ctype}(u)} \, .
        \end{equation*}
        The product is at most \smash{$\ell^{r/2+1}m (q\log q)^{r/2} = o(q^{r+2} n^2) = \otil(\dr{r}^2)$}.
        The case where the middle square vertex has status \smash{$\Fstatus$} is symmetric, so we are done.
    \end{proof}

    Finally, we remark that the status information \smash{$\sigma(\omega)$}, for each step \smash{$t$} of \smash{$\omega$}, only specifies the status of the active vertices and edges, meaning the vertices in \smash{$U_{t-1} \triangle U_t \cup \{i_t\}$} and the edges incident on them.
    Hence, there are at most \smash{$|\{\Fstatus,\Lstatus,\Mstatus\}|^{8+8+1} (1+\lceil \log(16q)\rceil)^{8+1}=\tilde{O}(1)$} possible status combinations for any given \smash{$\mS_4$}- or \smash{$\mS_8$}-step.
    Additionally, choosing the logarithmic degree bucket of vertices in \smash{$U_0$} costs an additional one-time \smash{$(1+\lceil \log(16q)\rceil)^{\ell}$} factor.
    Thus, by \Cref{claim:slack-step-contribution} we have the bound
    \begin{equation*}
        \E \left[\tr((2\mS_4-\mS_8)^{2q}) \right] \le \sum_{U_0 \in \binom{[n]}{\ell}} \sum_{\sigma \in \Gamma_{2q}(U_0)} 1^{2q-s(\sigma)}\varepsilon^{s(\sigma)} \le \binom{n}{\ell} O(\log q)^{\ell} \left( 1+\tilde{O}(\varepsilon)\right)^{2q} \, .
    \end{equation*}
    By our choice of \smash{$q$}, taking the \smash{$2q$}-th root on both sides and applying \Cref{fact:markov-norm} gives the desired bound.
\end{proof}

%% file: odd.tex
\section{Analysis for Third-Order Tensors}
\label{sec:analysis-third-order}

In this section, we prove \Cref{thm:tensor-decomposition-tradeoff} for \smash{$k=3$}.
For completeness, we include the statement below.

\begin{theorem}\label{thm:odd}
    For any positive integers \smash{$n,\ell \ge 4$} and \smash{$m$} such that \smash{$\ell= \otil(n)$} and \smash{$m=\otil(n^{3/2}\sqrt{\ell})$}, there is an \smash{$n^{\tilde{O}(\ell)}$}-time algorithm that, given as input the entries of a tensor \smash{$\mT = \sum_{i=1}^m \vv_i^{\otimes 3}$} where each \smash{$\vv_i$} is sampled independently and uniformly from \smash{$\{\pm 1\}^n$}, outputs vectors \smash{$\hat{\vv}_1,\dots, \hat{\vv}_m\in \{\pm 1\}^n$} such that with high probability there is a permutation \smash{$\pi: [m] \to [m]$} for which one has \smash{$\langle \hat{\vv}_i,\vv_{\pi(i)}\rangle \ge 1-\otil(1)$} for all \smash{$i \in [m]$}.
\end{theorem}

Following the framework discussed in \Cref{sec:framework}, our goal reduces to proving that \smash{$\mT$} is a good input for \Cref{alg:decomposition} as per \Cref{def:good-input}.
Property~\eqref{prop:planted-near-orthog}, i.e. near-orthogonality of the components \smash{$\vv_i$}, has already been proved in \Cref{lem:near-orthog}.
Hence, we move on to proving property~\eqref{prop:planted-feas}, which states that the planted vectors satisfy the constraint system \smash{$\cP_{\mT}$} from \Cref{def:constraint-system}.

\begin{lemma}[Feasibility of \smash{$\cP_{\mT}$} for \smash{$k=3$}]
    \label{lem:feasibility-3}
    Let \smash{$n,m$} be such that \smash{$m=\otil(n^{2})$}.
    For \smash{$\mT = \sum_{i=1}^m \vv_i^{\otimes 3}$} where each \smash{$\vv_i$} is sampled independently and uniformly from \smash{$\{\pm 1\}^n$}, with high probability one has that for every \smash{$i \in [m]$}
    \begin{equation*}
        \langle \mT, \vv_i^{\otimes 3}\rangle \ge 1-\otil(1) \, .
    \end{equation*}
\end{lemma}

\begin{proof}
    For each \smash{$i \in [m]$}, we can write \smash{$\langle \mT, \vv_i^{\otimes 3} \rangle$} as the sum of the diagonal term \smash{$ \langle \vv_i, \vv_i\rangle^3=1$} and the cross terms \smash{$\sum_{j\in [m] \setminus \{i\}} \langle \vv_j, \vv_i\rangle^3$}.
    To control the cross terms we fix a realization \smash{$\vv_i=\vv^*$}, take a large enough positive even integer constant \smash{$t$}, and apply Markov's inequality to bound the probability that \smash{$(\sum_{j\in [m] \setminus \{i\}} \langle \vv_j,\vv^*\rangle^3)^t$} exceeds \smash{$ 1/n^{0.1t}$}.
    Each of the random variables \smash{$(\langle \vv_j,\vv^*\rangle^3)_{j\in [m] \setminus \{i\}}$} has mean zero, and each \smash{$(\langle \vv_j,\vv^*\rangle)_{j\in [m] \setminus \{i\}}$} is \smash{$\sqrt{2/n}$}-subgaussian (see \Cref{def:subgauss}).
    Hence, for each \smash{$j \in [m]\setminus \{i\}$}, we have \smash{$\E[\langle \vv_j,\vv^*\rangle^{3t}] \le O(1/n^{3t/2})$} by \Cref{fact:subgauss-moments}.
    Expanding the expectation of \smash{$(\sum_{j\in [m] \setminus \{i\}} \langle \vv_j,\vv^*\rangle^3)^t$}, every non-vanishing term can consist of at most \smash{$t/2$} distinct indices \smash{$j \in [m]\setminus \{i\}$}.
    Hence we can bound the expectation by \smash{$O(m^{t/2})O(1/n^{3t/2})$}.
    Finally, Markov's inequality gives that \smash{$(\sum_{j\in [m] \setminus \{i\}} \langle \vv_j,\vv^*\rangle^3)^t$} exceeds \smash{$ 1/n^{0.1t}$} with probability at most \smash{$1/n^{0.4 t}$}.
    Taking the \smash{$t$}-th root on both sides and doing a union bound over \smash{$i \in [m]$} lets us conclude that with high probability we have \smash{$|\sum_{j\in [m] \setminus \{i\}} \langle \vv_j, \vv_i\rangle^3| \le 1/n^{0.1} \le \otil(1)$} for all \smash{$i \in [m]$}.

\end{proof}

Next, we have to ensure property~\eqref{prop:certified-moment-bounds} of \Cref{def:good-input}.
This property asks for a sum-of-squares derivation of a lower bound on the sum of sixth powers and an upper bound on the sum of fourth powers, from the constraint system \smash{$\cP_{\mT}$} as in \Cref{def:constraint-system}.

\begin{lemma}[Property~\eqref{prop:certified-moment-bounds} of \Cref{def:good-input} for \smash{$k=3$}]
    \label{lem:certified-moment-bounds-3}
    Let \smash{$n,\ell \ge 4$} and \smash{$m$} be such that \smash{$\ell= \otil(n)$} and \smash{$m=\otil(n^{3/2}\sqrt{\ell})$}.
    For \smash{$\mT = \sum_{i=1}^m \vv_i^{\otimes 3}$} where each \smash{$\vv_i$} is sampled independently and uniformly from \smash{$\{\pm 1\}^n$}, with high probability one has
    \begin{equation*}
        \{x_u^2=1 \, \,\,\forall u \in [n]\} \sststile{8}{\vx}R_4(\vx) \le 1+\otil(1) \quad \text{ and } \quad  \cP_{\mT}^\delta \sststile{2\ell}{\vx} R_6(\vx) \ge 1-4\delta-\otil(1) \,\,\, \forall \, \delta \in (0,1/4) \, .
    \end{equation*}
\end{lemma}

To prove the lemma, we will rely on certifiable bounds on the following ``noise'' polynomials, which arise from isolating the ``signal'' in \smash{$R_t(\vx)^2$}, as we shall see.

\begin{definition}[Noise polynomials]
    \label{def:noise-poly}
    Let \smash{$t \in \{4,6\}$}.
    For vectors \smash{$\vv_1, \dots, \vv_m$} sampled independently and uniformly from \smash{$\{\pm 1\}^n$}, we define the random polynomial
    \begin{equation*}
        h_t(\vx) = \sum_{\substack{i,j \in [m]:\\i\neq j}}\langle \vv_{i},\vv_{j}\rangle\langle \vv_{i},\vx\rangle^{t/2}\langle \vv_{j},\vx\rangle^{t/2} \, .
    \end{equation*}
\end{definition}

We rely on the following three bounds, where the upper bound on \smash{$h_4$} represents the main technical contribution for the case \smash{$k=3$}, as it relies on non-trivial trace moment analysis of Kikuchi matrices.
The proof of \Cref{lem:h4} is presented in \Cref{subsec:bounding-h4}.
The proof of \Cref{lem:h6} is deferred to \Cref{subsec:bounding-h6}.

\begin{restatable}{lemma}{fourthordernoisebound}
    \label{lem:h4}
    Let \smash{$n,\ell \ge 2$} and \smash{$m$} be such that \smash{$\ell= \otil(n)$} and \smash{$m=\otil(n^{3/2}\sqrt{\ell})$}.
    For vectors \smash{$\vv_1,\dots, \vv_m$} sampled independently and uniformly from \smash{$\{\pm 1\}^n$}, with high probability one has
    \begin{equation*}
        \{x_u^2=1 \, \,\,\forall u \in [n]\} \sststile{2\ell}{\vx} h_4(\vx) \le \otil(1) \, .
    \end{equation*}
\end{restatable}

\begin{restatable}{lemma}{sixthordernoisebound}
    \label{lem:h6}
    Let \smash{$n,m$} be such that \smash{$m=\otil(n^{2})$}.
    For vectors \smash{$\vv_1,\dots, \vv_m$} sampled independently and uniformly from \smash{$\{\pm 1\}^n$}, with high probability one has
    \begin{equation*}
        \{x_u^2=1 \, \,\,\forall u \in [n]\} \sststile{6}{\vx} h_6(\vx) \le \otil(1) \, .
    \end{equation*}
\end{restatable}

We now show how to combine these bounds with \Cref{lem:r6} (which we already used in the previous section) to prove \Cref{lem:certified-moment-bounds-3}.

\begin{proof}[Proof of \Cref{lem:certified-moment-bounds-3}]
    By an application of the sum-of-squares version of Cauchy-Schwarz (see \Cref{fact:sos-cauchy-schwarz}), we have
    \begin{equation}
        \label{eq:odd-first-cs}
        \begin{aligned}
            \{x_u^2=1 \, \,\,\forall u \in [n]\} \sststile{6}{\vx} \langle \mT, \vx^{\otimes 3}\rangle^2 & = \left\langle \vx,  \sum_{i=1}^m \langle \vv_i,\vx\rangle^2 \vv_i \right\rangle^2 \\
            & \le \|\vx\|_{L_2}^2 \left\| \sum_{i=1}^m \langle \vv_i,\vx\rangle^2 \vv_i \right\|_{L_2}^2 \\
            & = R_4(\vx) + h_4(\vx) \, .
        \end{aligned}
    \end{equation}
    Moreover, by sum-of-squares powering (see \Cref{fact:sos-powers}), we have
    \begin{align*}
        \cP_{\mT}^\delta \sststile{6}{\vx} \langle \mT, \vx^{\otimes 3}\rangle^2 \ge (1-\delta)^2 \ge 1-2\delta \, .
    \end{align*}
    Combining Eq.~\eqref{eq:odd-first-cs} and the lower bound on \smash{$\langle \mT, \vx^{\otimes 3}\rangle^2$} with the bound \smash{$h_4(\vx) \le \otil(1)$} from \Cref{lem:h4}, with high probability we have
    \begin{align*}
        \cP_{\mT}^\delta \sststile{2\ell}{\vx} R_4(\vx) \ge 1-2\delta-\otil(1) \, ,
    \end{align*}
    and, by sum-of-squares powering (see \Cref{fact:sos-powers}),
    \begin{align*}
        \cP_{\mT}^\delta \sststile{2\ell}{\vx} R_4(\vx)^2 \ge (1-2\delta-\otil(1))^2 \ge 1-4\delta-\otil(1) \, .
    \end{align*}
    Now, we give the same  Cauchy-Schwarz treatment to \smash{$R_4(\vx)$}, so we get
    \begin{equation}
        \label{eq:odd-second-cs}
        \begin{aligned}
            \{x_u^2=1 \, \,\,\forall u \in [n]\} \sststile{8}{\vx} R_4(\vx)^2 & = \left\langle \vx,  \sum_{i=1}^m \langle \vv_i,\vx\rangle^3 \vv_i \right\rangle^2 \\
            & \le \|\vx\|_{L_2}^2 \left\| \sum_{i=1}^m \langle \vv_i,\vx\rangle^3 \vv_i \right\|_{L_2}^2 \\
            & = R_6(\vx) + h_6(\vx) \, .
        \end{aligned}
    \end{equation}
    Combining Eq.~\eqref{eq:odd-second-cs} and the lower bound on \smash{$R_4(\vx)^2$} with the bound \smash{$h_6(\vx) \le \otil(1)$} from \Cref{lem:h6}, with high probability we have
    \begin{align*}
        \cP_{\mT}^\delta \sststile{2\ell}{\vx} R_6(\vx) \ge 1-4\delta-\otil(1) \, .
    \end{align*}
    Moreover, using the bound \smash{$R_6(\vx) \le 1+\otil(1)$} from \Cref{lem:r6} together with Eq.~\eqref{eq:odd-second-cs}, with high probability we have
    \begin{equation*}
        \{x_u^2=1 \, \,\,\forall u \in [n]\} \sststile{8}{\vx} R_4(\vx)^2 \le 1+\otil(1) \, .
    \end{equation*}
    By taking square roots within the sum-of-squares proof system (see \Cref{fact:sos-simplify}), with high probability we have
    \begin{align*}
        \{x_u^2=1 \, \,\,\forall u \in [n]\} \sststile{8}{\vx} R_4(\vx) \le \sqrt{1+\otil(1)} =1+\otil(1) \, .
    \end{align*}

\end{proof}

We are only left with showing property~\eqref{prop:closeness-implies-feasibility} of \Cref{def:good-input}: every vector close to a planted component has high tensor value.

\begin{lemma}[Closeness implies high value for \smash{$k=3$}]
    \label{lem:closeness-implies-high-value-3}
    Let \smash{$n,\ell \ge 4$} and \smash{$m$} be such that \smash{$\ell= \otil(n)$} and \smash{$m=\otil(n^{3/2}\sqrt{\ell})$}.
    For \smash{$\mT = \sum_{i=1}^m \vv_i^{\otimes 3}$} where each \smash{$\vv_i$} is sampled independently and uniformly from \smash{$\{\pm 1\}^n$}, with high probability, for every \smash{$\delta \in (0,1)$}, every \smash{$\vw \in \{\pm 1\}^n$} such that \smash{$\langle \vw, \vv_i\rangle \ge 1-\delta$} for some \smash{$i \in [m]$} satisfies
    \begin{equation*}
        \langle \mT, \vw^{\otimes 3} \rangle \ge 1-11\sqrt{\delta}-\otil(1)\, .
    \end{equation*}
\end{lemma}

\begin{proof}
    Let \smash{$\delta \in (0,1)$} and \smash{$\vw \in \{\pm 1\}^n$} be such that \smash{$\langle \vw, \vv_i\rangle \ge 1-\delta$} for some \smash{$i \in [m]$}.
    We rewrite
    \begin{equation}
        \label{eq:cubic-objective-expansion}
        \langle \mT, \vw^{\otimes 3} \rangle = \langle \mT, \vv_i^{\otimes 3} \rangle + \langle \mT, (\vw-\vv_i) \otimes \vw^{\otimes 2} \rangle + \langle \mT, \vv_i \otimes (\vw-\vv_i) \otimes \vw \rangle + \langle \mT, \vv_i^{\otimes 2} \otimes (\vw-\vv_i) \rangle \, .
    \end{equation}
    The first term is lower bounded by \smash{$1-\otil(1)$} by \Cref{lem:feasibility-3}.
    The second and fourth terms can be written as \smash{$\langle \mT, (\vw - \vv_i) \otimes \vx^{\otimes 2} \rangle$}, where \smash{$\vx$} is a Boolean vector, either \smash{$\vw$} or \smash{$\vv_i$}.
    Then, by Cauchy-Schwarz, we have
    \begin{align*}
        \langle \mT, (\vw - \vv_i) \otimes \vx^{\otimes 2} \rangle^2 & \le \| \vw-\vv_i \|^2_{L_2}  \cdot \left(R_4(\vx) + h_4(\vx)\right) \, .
    \end{align*}
    The bounds on \smash{$R_4(\vx)$} from \Cref{lem:certified-moment-bounds-3} and on \smash{$h_4(\vx)$} from \Cref{lem:h4} apply, and since \smash{$\langle \vw, \vv_i\rangle \ge 1-\delta$} implies \smash{$ \| \vw-\vv_i \|^2_{L_2} \le 2\delta$}, we have \smash{$ |\langle \mT, (\vw - \vv_i) \otimes \vx^{\otimes 2} \rangle| \le 2\sqrt{\delta}$}.

    The third term, namely \smash{$\langle \mT, \vv_i \otimes (\vw-\vv_i) \otimes \vw \rangle$}, is slightly more involved.
    After an application of Cauchy-Schwarz, we have
    \begin{align*}
        \langle \mT, \vv_i \otimes (\vw-\vv_i) \otimes \vw \rangle^2 & \le \| \vw-\vv_i \|^2_{L_2}  \left\| \sum_{j=1}^m \langle \vv_j,\vv_i \rangle \langle \vv_j, \vw\rangle \vv_j  \right\|_{L_2}^2 \\
        & \le 2\delta \cdot \left\| \sum_{j=1}^m \langle \vv_j,\vv_i \rangle \langle \vv_j, \vw\rangle \vv_j  \right\|_{L_2}^2 \, .
    \end{align*}
    Again, it suffices to bound the norm of \smash{$ \sum_{j=1}^m \langle \vv_j,\vv_i \rangle \langle \vv_j, \vw\rangle \vv_j$} by a constant for all Boolean vectors \smash{$\vw,\vv_i$}.
    We rewrite
    \begin{equation*}
        \langle \vv_j,\vv_i \rangle \langle \vv_j, \vw\rangle = \frac{1}{4} \left(\left( \langle \vv_j, \vw\rangle + \langle \vv_j,\vv_i \rangle\right)^2- \left(\langle \vv_j, \vw\rangle - \langle \vv_j,\vv_i \rangle\right)^2\right) \, .
    \end{equation*}
    Hence, we have the bound
    \begin{equation*}
        \left\| \sum_{j=1}^m \langle \vv_j,\vv_i \rangle \langle \vv_j, \vw\rangle \vv_j  \right\|_{L_2}^2 \le  \frac{1}{4}\max_{\vw' \in \{\pm \vv_i\}} \left\| \sum_{j=1}^m \langle \vv_j, \vw + \vw' \rangle^2  \, \vv_j  \right\|_{L_2}^2 = 4 \max_{\vw' \in \{\pm \vv_i\}} \left\| \sum_{j=1}^m \left\langle \vv_j, \E_{\vx \sim \cD(\vw,\vw')}[ \vx] \right\rangle^2  \, \vv_j  \right\|_{L_2}^2
    \end{equation*}
    where \smash{$\cD(\vw, \vw')$} is a distribution over \smash{$ \vx \in \{\pm 1\}^n$} where \smash{$x_u$} is set to \smash{$w_u$} or \smash{$w'_u$} with equal probability, independently for each coordinate \smash{$u \in [n]$}.
    For any \smash{$j \in [m]$} and any Boolean vectors \smash{$\vw,\vw'$}, we have
    \begin{align*}
        \left\langle \vv_j, \E_{\vx \sim \cD(\vw,\vw')}[ \vx] \right\rangle^2 = \frac{1}{4n^2}\sum_{u =1}^n (w_u+w'_u)^2 + \frac{1}{n^2}\sum_{\substack{u,u' \in [n]:\\u \neq u'}} \vv_j[u]\vv_j[u'] \E \vx_u \E \vx_{u'} \, ,
    \end{align*}
    and
    \begin{align*}
        \E_{\vx \sim \cD(\vw,\vw')} \left[\left\langle \vv_j,  \vx \right\rangle^2\right] = \frac{1}{n} + \frac{1}{n^2}\sum_{\substack{u,u' \in [n]:\\u \neq u'}} \vv_j[u]\vv_j[u'] \E \vx_u \E \vx_{u'} \, .
    \end{align*}
    Thus, with Jensen's inequality we can bound
    \begin{align*}
        \left\| \sum_{j=1}^m \left\langle \vv_j, \E_{\vx \sim \cD(\vw,\vw')}[ \vx] \right\rangle^2  \, \vv_j  \right\|_{L_2}^2  & = \left\|  \E_{\vx \sim \cD(\vw,\vw')} \left[ \sum_{j=1}^m \left(\left\langle \vv_j, \vx \right\rangle^2 -\frac{1}{4n}\|\vw-\vw'\|_{L_2}^2 \right)  \, \vv_j \right]  \right\|_{L_2}^2 \\
        & \le \E_{\vx \sim \cD(\vw,\vw')} \left\| \left[ \sum_{j=1}^m \left(\left\langle \vv_j, \vx \right\rangle^2 -\frac{1}{4n}\|\vw-\vw'\|_{L_2}^2 \right)  \, \vv_j \right]  \right\|_{L_2}^2 \\
        & \le 2 \E_{\vx \sim \cD(\vw,\vw')} \left\| \left[ \sum_{j=1}^m \left\langle \vv_j, \vx \right\rangle^2   \, \vv_j \right]  \right\|_{L_2}^2 + \frac{2}{n^2} \left\| \sum_{j=1}^m  \vv_j \right\|_{L_2}^2 \, .
    \end{align*}
    For the second term, with probability \smash{$1-\otil(1)$} we have
    \begin{equation*}
        \left\| \sum_{j=1}^m  \vv_j \right\|_{L_2}^2 = m + \sum_{\substack{j,j' \in [m]:\\j \neq j'}} \langle \vv_j,\vv_{j'} \rangle  = \otil(n^2) \, ,
    \end{equation*}
    since Chebyshev's inequality allows us to bound the cross terms by \smash{$\tilde{O}(m/\sqrt{n})$} in absolute value (one can get a high-probability bound by applying Markov's inequality to higher moments).
    For the first term, we have the point-wise bound
    \begin{align*}
        \left\| \left[ \sum_{j=1}^m \left\langle \vv_j, \vx \right\rangle^2   \, \vv_j \right]  \right\|_{L_2}^2 & = R_4(\vx) + h_4(\vx) \, ,
    \end{align*}
    for all \smash{$\vx \in \{\pm 1\}^n$}.
    By \Cref{lem:h4} and \Cref{lem:certified-moment-bounds-3}, we can bound this by \smash{$1+\otil(1)$}.
    Putting the bounds above together, we have
    \begin{align*}
        \langle \mT, \vv_i \otimes (\vw-\vv_i) \otimes \vw \rangle^2 & \le 2\delta \cdot 8\Bigl(2\bigl(1+\otil(1)\bigr)+\otil(1)\Bigr) \, .
    \end{align*}
    Taking square roots we get the lower bound on the third term of Eq.~\eqref{eq:cubic-objective-expansion}, which gives the claim.
\end{proof}

We are now equipped to prove \Cref{thm:odd} by combining the lemmas above with the proof wrapper from \Cref{subsec:proof-wrapper}.

\begin{proof}[Proof of \Cref{thm:odd}.]
    We take \smash{$\varepsilon \in (0,1)$} that is larger than all the \smash{$\otil(1)$} additive losses in \Cref{lem:feasibility-3}, \Cref{lem:certified-moment-bounds-3} and \Cref{lem:closeness-implies-high-value-3}.
    Moreover, we can choose \smash{$\varepsilon$} so that \smash{$\varepsilon =\otil(1)$} and also \smash{$1/\varepsilon = \tilde{O}(1)$}.
    We run \Cref{alg:decomposition} on the input tensor \smash{$\mT = \sum_{i=1}^m \vv_i^{\otimes 3}$}.
    The running time follows from the description of the algorithm and our choice of \smash{$\varepsilon$}.
    By \Cref{lem:wrapper}, the algorithm outputs a valid approximate decomposition \smash{$\hat{\vv}_1, \ldots, \hat{\vv}_m$} with high probability if \smash{$(\mT, \vv_1, \ldots, \vv_m,\ell,\varepsilon)$} is a good input as per \Cref{def:good-input}.
    By \Cref{lem:near-orthog}, \Cref{lem:feasibility-3}, \Cref{lem:certified-moment-bounds-3} and \Cref{lem:closeness-implies-high-value-3}, with high probability the input tensor \smash{$\mT$} satisfies all properties of a good input.
\end{proof}

\subsection{Bounding Fourth-Order Noise}\label{subsec:bounding-h4}

The goal of this section is to bound the noise polynomial \smash{$h_4(\vx)$}, defined in \Cref{def:noise-poly}.
Specifically, we show the following.

\fourthordernoisebound*

The core of our analysis consists in bounding the dominating parts of \smash{$h_4$}.
Together, these terms form the degree-\smash{$4$} multilinear part of \smash{$h_{4}(\vx)=\sum_{i\neq j}\langle \vv_{i},\vv_{j}\rangle\langle \vv_{i},\vx\rangle^{2}\langle \vv_{j},\vx\rangle^{2}$}, where the indices being summed over in the four inner products \smash{$\langle \vv_{i},\vx\rangle^{2}\langle \vv_{j},\vx\rangle^{2}$} are all distinct.
The resulting polynomial can be written as a linear combination of two graph polynomials: depending on whether the index being summed over in the inner product \smash{$\langle \vv_{i},\vv_j\rangle$} is distinct from the indices used for \smash{$\langle \vv_{i},\vx\rangle^{2}\langle \vv_{j},\vx\rangle^{2}$}, we have \smash{$0$} or \smash{$1$} collisions among indices in \smash{$[n]$}.
Concretely, we will analyze the following two shapes.

\begin{definition}[\smash{$0$}-collision fourth-order noise shape]
    \label{def:fourth-order-noise-shape-0}
    We define the \smash{$0$}-collision fourth-order noise shape to be the shape \smash{$\beta_0=(V(\beta_0),L_{\beta_0},R_{\beta_0},E(\beta_0))$} where \smash{$L_{\beta_0}$} and \smash{$R_{\beta_0}$} each consist of two distinct circle vertices, \smash{$V(\beta_0)$} additionally contains two square vertices and one more circle vertex, and \smash{$E(\beta_0)$} has an edge from each square vertex to one vertex in \smash{$L_{\beta_0}$}, to one in \smash{$R_{\beta_0}$}, and to the circle vertex in \smash{$V(\beta_0) \setminus (L_{\beta_0} \cup R_{\beta_0})$}.
    Pictorially, \smash{$\beta_0$} is the following shape:
    \begin{center}
        \begin{tikzpicture}[font=\small, line width=0.7pt,
            vertex/.style={draw, fill=white, inner sep=0pt, minimum size=4mm},
            boundary/.style={draw=black!35, line width=0.8pt}]
            \node[vertex, circle] (middle) at (0,0) {};
            \foreach \row/\height in {top/0.75,bottom/-0.75} {
                \node[vertex, rectangle] (\row) at (0,\height) {};
                \draw (\row) -- (middle);
            }
            \foreach \side/\boundaryName in {-1/L,1/R} {
                \draw[boundary] (1.4*\side,0) ellipse[x radius=0.43cm, y radius=1.12cm];
                \node[above] at (1.4*\side,1.12) {\diagramlabel{$\boundaryName_{\beta_0}$}};
                \foreach \row/\height in {top/0.75,bottom/-0.75} {
                    \node[vertex, circle] (leaf) at (1.4*\side,\height) {};
                    \draw (leaf) -- (\row);
                }
            }
            \node[below] at (0,-1.12) {\diagramlabel{$\beta_0$}};
        \end{tikzpicture}
    \end{center}
\end{definition}

\begin{definition}[\smash{$1$}-collision fourth-order noise shape]
    \label{def:fourth-order-noise-shape-1}
    We define the \smash{$1$}-collision fourth-order noise shape to be the shape \smash{$\beta_1=(V(\beta_1),L_{\beta_1},R_{\beta_1},E(\beta_1))$} where \smash{$L_{\beta_1}$} and \smash{$R_{\beta_1}$} each consist of two distinct circle vertices, \smash{$V(\beta_1)$} additionally contains two square vertices, and \smash{$E(\beta_1)$} has an edge from one square vertex to both circles in \smash{$L_{\beta_1}$} and one circle in \smash{$R_{\beta_1}$}, and an edge from the other square vertex to the remaining circle in \smash{$R_{\beta_1}$}.
    Pictorially, \smash{$\beta_1$} is the following shape:
    \begin{center}
        \begin{tikzpicture}[font=\small, line width=0.7pt,
            vertex/.style={draw, fill=white, inner sep=0pt, minimum size=4mm},
            boundary/.style={draw=black!35, line width=0.8pt}]
            \foreach \side/\boundaryName in {-1/L,1/R} {
                \draw[boundary] (1.4*\side,0) ellipse[x radius=0.43cm, y radius=1.12cm];
                \node[above] at (1.4*\side,1.12) {\diagramlabel{$\boundaryName_{\beta_1}$}};
                \node[vertex, circle] (\boundaryName-top) at (1.4*\side,0.75) {};
                \node[vertex, circle] (\boundaryName-bottom) at (1.4*\side,-0.75) {};
            }
            \node[vertex, rectangle] (top) at (0,0.75) {};
            \node[vertex, rectangle] (bottom) at (0,-0.75) {};
            \draw (top) -- (R-top);
            \draw (L-top) -- (bottom);
            \draw (L-bottom) -- (bottom) -- (R-bottom);
            \node[below] at (0,-1.12) {\diagramlabel{$\beta_1$}};
        \end{tikzpicture}
    \end{center}
\end{definition}

We will bound separately the contribution to \smash{$h_4$} from its terms of degree less than \smash{$4$}, which can be written explicitly as follows.

\begin{definition}[Low-degree part of \smash{$h_4$}]
    \label{def:h-less-4}
    For vectors \smash{$\vv_1, \dots, \vv_m$} sampled independently and uniformly from \smash{$\{\pm 1\}^n$}, we define the low-degree part of \smash{$h_4$} to be the polynomial \smash{$h_{<4}$} given by
    \begin{equation*}
        h_{<4}(\vx) = \frac{1}{n^4}\sum_{\substack{u_1,u_2,u_3,u_4 \in [n]:\\ |\{u_1,u_2,u_3,u_4\}| <4}}
            \sum_{\substack{i,j\in[m]:\\ i\neq j}}
            \langle \vv_{i},\vv_{j}\rangle \cdot
            \vv_{i}[(u_1,u_2)]\vv_{j}[(u_3,u_4)] \, \vx[(u_1,u_2,u_3,u_4)] \, .
    \end{equation*}
\end{definition}

Our goal is then to prove the following three certifiable bounds.

\begin{restatable}[Bound on \smash{$\beta_0$}]{lemma}{zerocollisionbound}
    \label{lem:bound-beta0}
    Let \smash{$n,\ell \ge 2$} and \smash{$m$} be such that \smash{$\ell= \otil(n)$} and \smash{$m=\otil(n^{3/2}\sqrt{\ell})$}.
    For vectors \smash{$\vv_1, \dots, \vv_m$} sampled independently and uniformly from \smash{$\{\pm 1\}^n$}, let \smash{$p_{\beta_0}$} be the graph polynomial whose shape is the \smash{$0$}-collision fourth-order noise shape with random input (of the underlying graph matrix) given by \smash{$\vv_1, \dots, \vv_m$}.
    Then, with high probability one has
    \begin{equation*}
        \{x_u^2=1 \, \,\,\forall u \in [n]\} \sststile{2\ell}{\vx} p_{\beta_0}(\vx) \le \otil(n^5) \, .
    \end{equation*}
\end{restatable}

\begin{restatable}[Bound on \smash{$\beta_1$}]{lemma}{onecollisionbound}
    \label{lem:bound-beta1}
    Let \smash{$n,\ell \ge 2$} and \smash{$m$} be such that \smash{$\ell= \otil(n)$} and \smash{$m=\otil(n^{3/2}\sqrt{\ell})$}.
    For vectors \smash{$\vv_1, \dots, \vv_m$} sampled independently and uniformly from \smash{$\{\pm 1\}^n$}, let \smash{$p_{\beta_1}$} be the graph polynomial whose shape is the \smash{$1$}-collision fourth-order noise shape with random input (of the underlying graph matrix) given by \smash{$\vv_1, \dots, \vv_m$}.
    Then, with high probability one has
    \begin{equation*}
        \{x_u^2=1 \, \,\,\forall u \in [n]\} \sststile{2\ell}{\vx} p_{\beta_1}(\vx) \le \otil(n^5) \, .
    \end{equation*}
\end{restatable}

\begin{restatable}[Bound on \smash{$h_{< 4}$}]{lemma}{lowdegreepartbound}
    \label{lem:bound-h-less-4}
    Let \smash{$n,m$} be such that \smash{$m=\otil(n^{2})$}.
    For vectors \smash{$\vv_1,\dots, \vv_m$} sampled independently and uniformly from \smash{$\{\pm 1\}^n$}, with high probability one has
    \begin{equation*}
        \{x_u^2=1 \, \,\,\forall u \in [n]\} \sststile{4}{\vx} h_{< 4}(\vx) \le \otil(1) \, .
    \end{equation*}
\end{restatable}

The rest of the section is devoted to showing \Cref{lem:bound-beta0}.
The proof of \Cref{lem:bound-beta1} is very similar, so we defer it to \Cref{subsec:one-collision-noise-bound}.
\Cref{lem:bound-h-less-4} follows from standard graph matrix tools, and we defer its proof to \Cref{subsec:low-degree-fourth-order-noise}.
Before proving \Cref{lem:bound-beta0}, we show how to combine these three lemmas to get \Cref{lem:h4}.

\begin{proof}[Proof of \Cref{lem:h4}]
    First, note that we can open up the four inner products \smash{$\langle \vv_{i},\vx\rangle^{2}\langle \vv_{j},\vx\rangle^{2}$} in \smash{$h_{4}(\vx)=\sum_{i\neq j}\langle \vv_{i},\vv_{j}\rangle\langle \vv_{i},\vx\rangle^{2}\langle \vv_{j},\vx\rangle^{2}$} and separate the terms where the four indices are all distinct and those where they collide.
    Recalling the definition of \smash{$h_{<4}$} from \Cref{def:h-less-4}, we have
    \begin{align*}
            h_4(\vx) & = \frac{1}{n^4}\sum_{\substack{u_1,u_2,u_3,u_4 \in [n]}}
        \sum_{\substack{i,j\in[m]:\\ i\neq j}}
        \langle \vv_{i},\vv_{j}\rangle \cdot
        \vv_{i}[(u_1,u_2)]\vv_{j}[(u_3,u_4)] \, \vx[(u_1,u_2,u_3,u_4)] \\
        & = h_{<4}(\vx) + \frac{4}{n^4} \sum_{\substack{S,T\in\binom{[n]}{2}:\\ S\cap T=\emptyset}}
            \sum_{\substack{i,j\in[m]:\\ i\neq j}}
            \langle \vv_{i},\vv_{j}\rangle \vv_{i}[S]\vv_{j}[T] \, \vx[S\cup T]  \, .
    \end{align*}
    For the second term, we open up the sum over \smash{$u \in [n]$} in the inner product \smash{$\langle \vv_{i},\vv_{j}\rangle$}, and the contribution from \smash{$u \notin S \cup T$} is given by
    \begin{equation*}
        \hat{h}_4^0(\vx) \coloneqq \frac{4}{n^5} \sum_{\substack{S,T\in\binom{[n]}{2}:\\ S\cap T=\emptyset}} \sum_{u \in [n] \setminus (S \cup T)}
        \sum_{\substack{i,j\in[m]:\\ i\neq j}}
        \vv_{i}[S \cup \{u \}]\vv_{j}[T \cup \{u \} ] \, \vx[S\cup T] \, ,
    \end{equation*}
    while the contribution from \smash{$u \in S \cup T$} is given by
    \begin{equation*}
        \hat{h}_4^1(\vx) \coloneqq \frac{4}{n^5} \sum_{\substack{S,T\in\binom{[n]}{2}:\\ S\cap T=\emptyset}} \sum_{u \in  S \cup T}
        \sum_{\substack{i,j\in[m]:\\ i\neq j}}
        \vv_{i}[u]\vv_{j}[u]\vv_{i}[S]\vv_{j}[T] \, \vx[S\cup T] \, .
    \end{equation*}
    In \smash{$\hat{h}_4^0(\vx)$} we have \smash{$0$} collisions among indices over \smash{$[n]$}, giving the shape \smash{$\beta_0$} from \Cref{def:fourth-order-noise-shape-0}.
    Since every term in \smash{$\hat{h}_4^0(\vx)$} corresponds to \smash{$4$} possible realizations in \smash{$\mM_{\beta_0}$} (by reordering inside \smash{$S$} and \smash{$T$}), we have \smash{$\hat{h}_4^0(\vx) = n^{-5} p_{\beta_0}(\vx)$}.
    In \smash{$\hat{h}_4^1(\vx)$} we have \smash{$1$} collision among indices over \smash{$[n]$}, giving the shape \smash{$\beta_1$} from \Cref{def:fourth-order-noise-shape-1}.
    Since every term in \smash{$\hat{h}_4^1(\vx)$} corresponds to one realization in \smash{$\mM_{\beta_1}$} (due to the asymmetry in the shape), we have \smash{$\hat{h}_4^1(\vx) = 4 n^{-5} p_{\beta_1}(\vx)$}.
    Thus,
    \begin{equation*}
        h_4(\vx) = h_{<4}(\vx) + \frac{1}{n^5} p_{\beta_0}(\vx) + \frac{4}{n^5} p_{\beta_1}(\vx) \, .
    \end{equation*}
    Plugging in the bounds from \Cref{lem:bound-beta0}, \Cref{lem:bound-beta1}, and \Cref{lem:bound-h-less-4} gives the claim.
\end{proof}

In the remainder of \Cref{sec:analysis-third-order}, we prove \Cref{lem:bound-beta0}, whereas \Cref{lem:bound-beta1} and \Cref{lem:bound-h-less-4} are deferred to \Cref{appendix:remaining-third-order-bounds}.

\subsection{Bounding the 0-Collision Fourth-Order Noise Shape}
\label{subsec:zero-collision-noise-bound}

Recall the shape \smash{$\beta_0$} defined in \Cref{def:fourth-order-noise-shape-0}.
Our goal is to obtain the following certifiable bound on its graph polynomial \smash{$p_{\beta_0}$}.

\zerocollisionbound*

We prove this by bounding the spectral norm of the Kikuchi lift of the shape \smash{$\beta_0$}.

\begin{lemma}
    \label{lem:kikuchi-beta0}
    Let \smash{$n,m$} be such that \smash{$m=\otil(n^2)$}, and let \smash{$\ell \ge 2$} be an integer such that \smash{$m =\otil(n^{3/2}\sqrt{\ell})$}, \smash{$ \ell =\tilde{O}(m/n)$}, and \smash{$ \ell =\otil(n)$}.
    For vectors \smash{$\vv_1, \dots, \vv_m$} sampled independently and uniformly from \smash{$\{\pm 1\}^n$}, let \smash{$\mK_{\beta_0,\ell}$} be the level-\smash{$\ell$} Kikuchi lift for the \smash{$0$}-collision fourth-order noise shape with random input (of the underlying graph matrix) given by \smash{$\vv_1, \dots, \vv_m$}.
    Then, with high probability one has
    \begin{equation*}
        \|\mK_{\beta_0,\ell}\| \le \tilde{O}\left(m n^{3/2} \ell^{3/2}\right) \, .
    \end{equation*}
\end{lemma}

\begin{remark}\label{rmk:beta0-kikuchi-lift}
    We can see that the basic lift \smash{$\mK_{\beta_0,2}$} is equivalent to the graph matrix \smash{$\mM_{\beta_0}$}.
    Inspecting the shape \smash{$\beta_0$} in \Cref{def:fourth-order-noise-shape-0}, we see that a minimum-weight vertex separator is given by either two circle vertices or two square vertices.
    Hence, \Cref{thm:graph-matrix-norm} gives a norm bound of \smash{$\tilde{O}(mn^{3/2}+n^{5/2})$}, which together with  \Cref{fact:cert-quad-form} and \Cref{lem:kikuchi-lift-quadratic-form} gives \smash{$p_{\beta_0}(\vx) \le \otil(n^5)$} only when \smash{$m =\otil(n^{3/2})$}, i.e. below the spectral threshold.
    One could also apply\footnote{The version of \Cref{thm:graph-matrix-norm} that we stated would actually give an exponential dependence on \smash{$\ell$}, but the original version in Corollary 8.6 of~\cite{amp21} gives the factor \smash{$\ell^7$}.} \Cref{thm:graph-matrix-norm} to the shape of the lifted matrix \smash{$\mK_{\beta_0,\ell}$}, illustrated in \Cref{fig:beta0-level-six}.
    However, this matrix has dimension \smash{$\binom{n}{\ell}$}, so the polylogarithmic factors from \Cref{thm:graph-matrix-norm} would only give the bound \smash{$p_{\beta_0}(\vx) \le \tilde{O}(m n^{7/2}+n^{9/2}) \ell^{O(1)}$}, which actually worsens as we increase \smash{$\ell$}.
\end{remark}

\begin{figure}[htbp]
    \centering
    \begin{tikzpicture}[font=\small, line width=0.7pt,
        vertex/.style={draw, fill=white, inner sep=0pt, minimum size=4mm},
        boundary/.style={draw=black!35, line width=0.8pt},
        identification/.style={draw=black!55, densely dashed, line width=0.6pt}]
        \foreach \side/\boundaryName in {-1/L,1/R} {
            \draw[boundary] (1.4*\side,-1.2) ellipse[x radius=0.48cm, y radius=2.4cm];
            \node[above] at (1.4*\side,1.2) {\diagramlabel{$\boundaryName_{\beta_0}\cup W$}};
        }
        \node[vertex, circle] (middle) at (0,0) {};
        \foreach \row/\height in {top/0.75,bottom/-0.75} {
            \node[vertex, rectangle] (\row) at (0,\height) {};
            \node[vertex, circle] (L-\row) at (-1.4,\height) {};
            \node[vertex, circle] (R-\row) at (1.4,\height) {};
            \draw (L-\row) -- (\row) -- (R-\row);
            \draw (\row) -- (middle);
        }
        \foreach \height in {-1.45,-2.02,-2.59,-3.16} {
            \node[vertex, circle, fill=black!5] (L-shared) at (-1.4,\height) {};
            \node[vertex, circle, fill=black!5] (R-shared) at (1.4,\height) {};
            \draw[identification] (L-shared) -- (R-shared);
        }
    \end{tikzpicture}
    \caption{The shape \smash{$\beta_0$} with four isolated circle vertices \smash{$W$} added to both boundaries (\smash{$\ell=6$}). Each dashed line identifies the two drawings of one vertex of \smash{$W$}.}
    \label{fig:beta0-level-six}
\end{figure}

It is easy to see how the norm bound on \smash{$\mK_{\beta_0,\ell}$} from \Cref{lem:kikuchi-beta0} gives \Cref{lem:bound-beta0}.

\begin{proof}[Proof of \Cref{lem:bound-beta0}]
    We consider two cases depending on the regime of \smash{$m$}.
    If \smash{$m \le n^{1.1}$}, we define the Kikuchi level as \smash{$\ell^*=2$}, and we can bound the spectral norm of \smash{$\mK_{\beta_0,\ell^*} = \mM_{\beta_0}$} using \Cref{thm:graph-matrix-norm}, which gives \smash{$\|\mK_{\beta_0,\ell^*}\| \le \tilde{O}(mn^{3/2}+n^{5/2})$} with high probability.
    If \smash{$m > n^{1.1}$}, we define the Kikuchi level as \smash{$\ell^*= \max\{2,\lceil m^2/n^3 \cdot \log^C n \rceil\}$} for a large enough constant \smash{$C>0$}.
    By the assumptions on \smash{$n,m,\ell$}, there are choices for \smash{$C$} such that \smash{$\ell^* \le \ell$}, \smash{$m =\otil(n^{3/2}\sqrt{\ell^*})$}, \smash{$ \ell^* =\tilde{O}(m/n)$}, \smash{$ \ell^* =\otil(n)$}.
    We then invoke \Cref{lem:kikuchi-beta0} with \smash{$\ell^*$}, which guarantees \smash{$\|\mK_{\beta_0,\ell^*}\| \le \tilde{O}(m n^{3/2} {\ell^*}^{3/2})$} with high probability.

    In both cases, we apply \Cref{lem:kikuchi-lift-quadratic-form} to express \smash{$p_{\beta_0}(\vx)$} as a scalar multiple of the quadratic form of \smash{$\mK_{\beta_0,\ell^*}$}, then apply \Cref{fact:cert-quad-form} to obtain a sum-of-squares upper bound on this quadratic form from the spectral norm:
    \begin{align*}
        \{x_u^2=1 \, \,\,\forall u \in [n]\} \sststile{2\ell}{\vx} p_{\beta_0}(\vx) & = \frac{\binom{n}{\ell^*}}{\binom{n-4}{\ell^*-2}} \langle \vx^{\circledcirc \ell^*}, \, \mK_{\beta_0,\ell^*} \, \vx^{\circledcirc \ell^*} \rangle \\
        & = \frac{1}{\ell^*(\ell^*-1)} \cdot \frac{n(n-1)(n-2)(n-3)}{(n-\ell^*)(n-\ell^*-1)}  \langle \vx^{\circledcirc \ell^*}, \, \mK_{\beta_0,\ell^*} \, \vx^{\circledcirc \ell^*} \rangle \\
        & \le \frac{n^2}{{\ell^*}^2} \cdot \tilde{O}\left(mn^{3/2}{\ell^*}^{3/2}+n^{5/2}\right) \left\| \vx^{\circledcirc \ell^*} \right\|_{L_2}^2 \, .
    \end{align*}
    Since \smash{$\vx^{\circledcirc \ell^*}$} has \smash{$L_2$}-norm \smash{$1$}, we get the bound \smash{$\tilde{O}(mn^{7/2}/\sqrt{\ell^*}) + \tilde{O}(n^{9/2})$}, and recalling \smash{$m =\otil(n^{3/2}\sqrt{\ell^*})$} lets us conclude the proof.
\end{proof}

We next introduce the setup that we use to prove \Cref{lem:kikuchi-beta0}.

\subsubsection{Bounding Kikuchi \smash{$\beta_0$}-Walks via Cost Assignments}
\label{subsubsec:beta0-walk-cost-assignments}

We bound the spectral norm of level-\smash{$\ell$} Kikuchi matrices through the trace \smash{$\E \tr(\mK_{\beta_0,\ell}^{2q})$} for an appropriate \smash{$q$}, as done in~\cite{kpx24,kx26}.
We do this by analyzing trace walks with shape \smash{$\beta_0$} (see \Cref{def:fourth-order-noise-shape-0} for the definition of this shape).

\begin{definition}[Closed \smash{$\beta_0$}-walk]
    \label{def:closed-beta0-walk}
    Let \smash{$\beta_0$} be the \smash{$0$}-collision fourth-order noise shape.
    A closed length-\smash{$t$} \smash{$\beta_0$}-walk \smash{$\omega$} consists of a sequence of boundaries \smash{$U_0,\dots,U_{t-1},U_t=U_0 \in \binom{[n]}{\ell}$}, indices \smash{$u_{t'} \in [n]$}, \smash{$i_{t'},j_{t'} \in [m]$}, and subsets \smash{$A_{t'},B_{t'} \subseteq U_{t'-1} \triangle U_{t'}$}, subject to the following conditions for each \smash{$t' \in [t]$}: \smash{$|U_{t'-1} \triangle U_{t'}| =4$}, \smash{$i_{t'} \ne j_{t'}$}, \smash{$u_{t'} \notin U_{t'-1} \triangle U_{t'}$}, \smash{$A_{t'}\cap B_{t'} =\emptyset $}, and the sets \smash{$A_{t'} \cap (U_{t'-1} \setminus U_{t'})$}, \smash{$A_{t'} \cap (U_{t'} \setminus U_{t'-1})$}, {$B_{t'} \cap (U_{t'-1} \setminus U_{t'})$}, \smash{$B_{t'} \cap (U_{t'} \setminus U_{t'-1})$} all consist of a single vertex.
    The active vertices of the \smash{$t'$}-th step are \smash{$u_{t'}$}, \smash{$i_{t'},j_{t'}$} and those in \smash{$U_{t'-1} \triangle U_{t'}$}.
    The edges of the \smash{$t'$}-th step are the pairs \smash{$(i_{t'},u) \in [m] \times [n]$} with \smash{$u \in A_{t'} \cup \{u_{t'}\}$} and the pairs \smash{$(j_{t'},u) \in [m] \times [n]$} with \smash{$u \in B_{t'} \cup \{u_{t'}\}$}.
    The multiset of edges of \smash{$\omega$}, denoted \smash{$E(\omega)$}, contains the edges of all the steps, with multiplicities.
    We denote the sub-walk consisting of the first \smash{$t'-1$} steps as \smash{$\omega_{<t'}$}.
\end{definition}

As we shall see, the only walks contributing to the expected trace are those where every edge has even multiplicity.

\begin{definition}[Even \smash{$\beta_0$}-walk]
    \label{def:even-beta0-walk}
    A closed \smash{$\beta_0$}-walk \smash{$\omega$} is even if every edge in \smash{$E(\omega)$} has even multiplicity.
\end{definition}

Similarly to the proof of \Cref{lem:spider-norm-bound}, we can assign a status from \smash{$\{\Fstatus, \Lstatus, \Mstatus\}$} to each vertex and edge appearing in an even trace walk.

\begin{definition}[Appearance status]
    \label{def:beta0-appearance-status}
    Let \smash{$\omega$} be an even closed length-\smash{$t$} \smash{$\beta_0$}-walk, and let \smash{$t' \in [t]$} be a step.
    The appearance status of the active vertices and edges of the \smash{$t'$}-th step is a label from \smash{$\{\Fstatus, \Lstatus, \Mstatus\}$}, depending on whether that vertex or edge appears in a prior step in the walk (if not, then it is its first appearance), or in a future step (if not, then it is its last appearance), or in both (it is making a middle appearance).
    The status information of each step also records one integer in \smash{$\{0,\dots,\lceil \log(6t) \rceil\}$} for each active vertex in the step.
    Such integers specify the logarithmic bucket\footnote{The logarithmic bucket of the degree of a vertex \smash{$x$} in \smash{$\omega$} is the integer  \smash{$\lceil \log( \deg_\omega(x)+1) \rceil$} where \smash{$\deg_\omega(x)$} is the number of distinct edges (without multiplicity) incident on \smash{$x$} in \smash{$E(\omega)$}.} of the degree of the active vertices\footnote{Technically, the vertices in \smash{$U_0=U_t$} are handled slightly differently: they are always labeled \smash{$\Mstatus$}, and the status information should also record the logarithmic bucket of their degrees.}.
\end{definition}

\begin{remark}
    In an even closed walk, there is a unique way to assign a label from \smash{$\{\Fstatus, \Lstatus, \Mstatus\}$} to its vertices and edges: due to even multiplicities, the first and last appearances must be distinct.
\end{remark}

As in \Cref{claim:slack-step-contribution}, we will use the fact that each walk can be encoded in either the forward or backward direction.
In particular, we will consider the reverse appearance status of a step.

\begin{definition}[Reverse appearance status]
    Let \smash{$\sigma$} be the appearance status for a step in an even closed \smash{$\beta_0$}-walk.
    We define the reverse appearance status \smash{$\rev(\sigma)$} to be the appearance status obtained by swapping the status of vertices in \smash{$L_{\beta_0}$} and \smash{$R_{\beta_0}$}, and changing every \smash{$\Fstatus$} to \smash{$\Lstatus$} and vice versa.
\end{definition}

Again, similarly to the proof of \Cref{claim:slack-step-contribution}, we want to bound the trace by bounding the number of extensions of a length-\smash{$t$} walk to a length-\smash{$(t+1)$} walk.
This is captured by the definition of a cost assignment function.

\begin{definition}[Cost assignment function]
    \label{def:beta0-cost-assignment}
    Let \smash{$q$} be a positive integer.
    A cost assignment function \smash{$B_{\beta_0,q}(\cdot)$} maps an appearance status \smash{$\sigma$} for a step in an even closed length-\smash{$2q$} \smash{$\beta_0$}-walk to an upper bound on the number of choices for a step with appearance status \smash{$\sigma$} (which includes appearances and logarithmic degree buckets) in such a walk.
    More specifically, for any even closed length-\smash{$2q$} \smash{$\beta_0$}-walk \smash{$\omega$} and any \smash{$t \in [2q]$}, the value \smash{$B_{\beta_0,q}(\sigma)$} is an upper bound on the number of realizations for the active vertices and edges at the \smash{$t$}-th step such that concatenating \smash{$\omega_{<t}$} with such a realization can be extended to an even closed length-\smash{$2q$} \smash{$\beta_0$}-walk (consistent with the status information -- appearances and degree buckets -- of the first \smash{$t$} steps of \smash{$\omega$}).
    We sometimes drop the subscript \smash{$\beta_0$} in \smash{$B_{\beta_0,q}(\cdot)$} for compactness.
\end{definition}

Our main technical contribution is to characterize the level-\smash{$\ell$} Kikuchi walks of \smash{$\mM_{\beta_0}$} and define an appropriate cost function \smash{$B_{\beta_0,q}(\cdot)$}.
To characterize a step in the Kikuchi walk, we consider the choices needed to move from a Kikuchi boundary \smash{$U$} to a boundary \smash{$U'$}.
Recalling the shape of the Kikuchi lift of \smash{$\beta_0$} from \Cref{rmk:beta0-kikuchi-lift}, taking a step from \smash{$U$} to \smash{$U'$} involves making the following combinatorial choices:
\begin{enumerate}
    \item two circle vertices in \smash{$U$} to remove, corresponding to the left circles with incident edges;
    \item the three vertices on the bridge, corresponding to the two squares and the middle circle;
    \item two right circles with incident edges to complete the Kikuchi boundary \smash{$U'$}.
\end{enumerate}

While a {naive} case analysis leads to many possibilities, we split the analysis into two cases, depending on whether both square vertices are appearing for the first time in the walk.
If that is the case, we refer to such an appearance status as global, since it allows for a more global analysis.
If not, we refer to it as a local case, since it requires a more local analysis.

\begin{restatable*}[Global cases]{lemma}{globalstepcost}
    \label{lem:global-odd}
    Let \smash{$n,m$} be such that \smash{$m=\otil(n^2)$}, let \smash{$\ell \ge 2$} be an integer such that \smash{$m =\otil(n^{3/2}\sqrt{\ell})$}, \smash{$ \ell =\tilde{O}(m/n)$}, and \smash{$ \ell =\otil(n)$}, and let \smash{$q$} be a positive integer such that \smash{$q = \tilde{O}(\ell)$} and \smash{$q \ge \ell$}.
    Also let \smash{$\gamma$} be a step appearance status where both the square vertices are in first appearance \smash{$\Fstatus$}.
    Then, there exists a valid cost assignment function \smash{$B_{\beta_0,q}(\cdot)$} such that
    \begin{equation*}
        B_{\beta_0,q}(\gamma)B_{\beta_0,q}(\rev(\gamma)) \leq \smash{\tilde{O}(m^{2}n^{3}q^{3})} \, .
    \end{equation*}
\end{restatable*}

\begin{restatable*}[Local cases]{lemma}{localstepcost}
    \label{lem:local-odd}
    Let \smash{$n,m$} be such that \smash{$m=\otil(n^2)$}, let \smash{$\ell \ge 2$} be an integer such that \smash{$m =\otil(n^{3/2}\sqrt{\ell})$}, \smash{$ \ell =\tilde{O}(m/n)$}, and \smash{$ \ell =\otil(n)$}, and let \smash{$q$} be a positive integer such that \smash{$q = \tilde{O}(\ell)$} and \smash{$q \ge \ell$}.
    Also let \smash{$\lambda$} be a step appearance status where both the square vertices are in middle appearance \smash{$\Mstatus$} or one square vertex is in middle appearance \smash{$\Mstatus$} and the other is in first \smash{$\Fstatus$}.
    Then, there exists a valid cost assignment function \smash{$B_{\beta_0,q}(\cdot)$} such that
    \begin{equation*}
        B_{\beta_0,q}(\lambda)B_{\beta_0,q}(\rev(\lambda)) \leq \smash{\tilde{O}(m^{2}n^{3}q^{3})} \, .
    \end{equation*}
\end{restatable*}

Before proving \Cref{lem:global-odd} and \Cref{lem:local-odd} in \Cref{subsec:global-odd} and \Cref{subsec:local-odd} respectively, we show how to use them to prove \Cref{lem:kikuchi-beta0}.

\begin{proof}[Proof of \Cref{lem:kikuchi-beta0}]
    By \Cref{fact:markov-norm}, it suffices to take \smash{$q = \lceil 20 \ell \log n \rceil$} and bound the \smash{$2q$}-th root of the expected trace of \smash{$\mK_{\beta_0,\ell}^{2q}$} by \smash{$\tilde{O}(mn^{3/2}\ell^{3/2})$}.
    To do so, fix a starting boundary \smash{$U_0\in\binom{[n]}{\ell}$}, and define \smash{$\cR_{2q}(U_0)$} to be the set of closed length-\smash{$2q$} \smash{$\beta_0$}-walks starting at \smash{$U_0$}.
    We have

    \begin{align*}
        \E\tr(\mK_{\beta_0,\ell}^{2q})
        & = \sum_{U_0 \in\binom{[n]}{\ell}} \sum_{\omega \in \cR_{2q}(U_0)} \E \left[\prod_{(i,u) \in E(\omega)} \vv_i[u] \right] \, .
    \end{align*}

    Since each \smash{$\vv_i[u]$} is an independent Rademacher, even walks give a contribution of \smash{$1$} to the expected trace, while the contribution of every other walk vanishes.
    Denote by \smash{$\cR^*_{2q}(U_0)$} the set of even walks in \smash{$\cR_{2q}(U_0)$}, and for each even walk \smash{$\omega$} let \smash{$\sigma(\omega)=(\sigma_1,\ldots,\sigma_{2q})$} be the tuple of appearance statuses of the active vertices and edges at each step.
    Let \smash{$\Gamma_{2q}(U)$} be the set of such sequences and denote by \smash{$\cR^*_{2q}(U,\sigma)$} the set of walks with status sequence \smash{$\sigma$}.
    Then
    \begin{equation*}
        \E\tr(\mK_{\beta_0,\ell}^{2q})
        = \sum_{U\in\binom{[n]}{\ell}} |\cR^*_{2q}(U)|
        = \sum_{U\in\binom{[n]}{\ell}}\ \sum_{\sigma\in\Gamma_{2q}(U)}
            |\cR^*_{2q}(U,\sigma)| \, .
    \end{equation*}

    We next bound the size of \smash{$\cR^*_{2q}(U,\sigma)$}.
    Note that there is a bijection between the walks in this set and those in \smash{$\cR^*_{2q}(U,\rev(\sigma))$}, where \smash{$\rev(\sigma)$} is the status sequence where we take the reverse of each step \smash{$\rev(\sigma_t)$} and reverse their order in the sequence: a walk in \smash{$\cR^*_{2q}(U,\sigma)$} can be obtained by reversing a walk in \smash{$\cR^*_{2q}(U,\rev(\sigma))$}.
    Then, for any valid cost assignment function \smash{$B_q(\cdot)$} as per \Cref{def:beta0-cost-assignment}, we have
    \begin{align*}
        |\cR^*_{2q}(U,\sigma)|
        &\le \min\bigg\{\prod_{t=1}^{2q} B_q(\sigma_t),
                        \prod_{t=1}^{2q} B_q(\rev(\sigma_t))\bigg\} \le \prod_{t=1}^{2q}\sqrt{B_q(\sigma_t)B_q(\rev(\sigma_t))} \, .
    \end{align*}

    We construct a valid cost assignment function by combining the ones promised by \Cref{lem:global-odd} and \Cref{lem:local-odd}, which we can do since they cover different cases.
    This covers appearance statuses where both squares are \smash{$\Fstatus$} (from \Cref{lem:global-odd}), both are \smash{$\Lstatus$} (by reversal in \Cref{lem:global-odd}), both are \smash{$\Mstatus$} (from \Cref{lem:local-odd}), one is \smash{$\Mstatus$} and one is \smash{$\Fstatus$} (from \Cref{lem:local-odd}),  and one is \smash{$\Mstatus$} and one is \smash{$\Lstatus$} (by reversal in \Cref{lem:local-odd}).

    It remains to define a cost assignment for the case where one square is \smash{$\Fstatus$} and one square is \smash{$\Lstatus$}.
    We pay \smash{$O(q)$} to choose the \smash{$\Lstatus$} square.
    This determines the three circles incident on it: one on the left, one on the right, and one in the middle.
    Choosing where to put each costs an additional \smash{$O(1)$} factor.
    Choosing the remaining left circle costs \smash{$\ell$}, choosing the remaining right circle costs \smash{$n$}, and choosing the remaining square costs \smash{$m$}.
    The same count applies in reverse, so the product of the two bounds is \smash{$O((qm\ell n)^2)=O(m^2n^3q^3)$}, since \smash{$\ell^2\le nq$}.

    Combining the bounds from \Cref{lem:global-odd} and \Cref{lem:local-odd} with the one we just established for the remaining case, we have
    \begin{align*}
        |\cR^*_{2q}(U,\sigma)|
        &\le \prod_{t=1}^{2q}\sqrt{B_q(\sigma_t)B_q(\rev(\sigma_t))} \le \left(\tilde{O}\bigl(m^2n^3q^3\bigr)\right)^{q} \, .
    \end{align*}

    Each step has seven active vertices and six edges, so \smash{$|\Gamma_{2q}(U)|\le (3^{13} )^{2q} \lceil \log (12q) \rceil^{\ell+7\cdot 2q}= \tilde{O}(1)^{2q}$}.
    Summing the bound for each status sequence therefore gives
    \begin{equation*}
        \left(\E\tr\bigl(\mK_{\beta_0,\ell}^{2q}\bigr)\right)^{\frac{1}{2q}}
        \le \binom{n}{\ell}^{1/(2q)} \tilde{O}(mn^{3/2}q^{3/2})
        = \tilde{O}(mn^{3/2}\ell^{3/2}) \, ,
    \end{equation*}
    where \smash{$\binom{n}{\ell}^{1/(2q)}\le n^{\ell/(2q)}=O(1)$} by our choice of \smash{$q$}.
\end{proof}

\subsection{Cost Assignment for Global Cases}\label{subsec:global-odd}

In this section, we bound the cost of \emph{global steps}, as described in \Cref{subsubsec:beta0-walk-cost-assignments}, for length-\smash{$2q$} walks in the level-\smash{$\ell$} Kikuchi lifts of the polynomial \smash{$p_{\beta_0}(\vx)$}.
In particular, we prove the following lemma.

\globalstepcost

Recall the graph-matrix structure of the level-\smash{$\ell$} Kikuchi lift of  \smash{$\beta_0$} (see \Cref{rmk:beta0-kikuchi-lift}).
We split the analysis into two cases.
In \Cref{subsubsec:entire-bridge-first}, we consider the case in which both the middle circle  and the square vertices are in their first appearance.
In \Cref{subsubsec:squares-first-circle-middle}, we consider the case in which the two square vertices are in their first appearance, while the middle circle is in middle appearance.
We do not need to analyze the case where both square vertices are in their first appearance and the middle circle is in its last appearance, since every edge must appear an even number of times.
Finally, in \Cref{subsubsec:putting-together-global-case}, we combine the bounds in \Cref{subsubsec:entire-bridge-first} and \Cref{subsubsec:squares-first-circle-middle} to prove \Cref{lem:global-odd}.

We note that the case when both the square vertices are appearing last is symmetric to this case as we analyze both the forward and the backward pass.

\subsubsection{All Bridge Vertices Are First}\label{subsubsec:entire-bridge-first}

We begin with the case when all the vertices on the bridge are appearing for the first time.

\newcommand{\drawbetazerostep}[1]{%
    \begin{tikzpicture}[scale=1.15, transform shape, font=\small, line width=0.7pt,
        vertex/.style={draw, fill=none, inner sep=0pt, minimum size=4mm},
        boundary/.style={draw=black!35, line width=0.8pt}]
        \foreach \side/\xpos in {L/-2.7,R/2.7} {
            \draw[boundary] (\xpos,0) ellipse[x radius=0.43cm, y radius=1.45cm];
            \node[vertex, circle] (\side-top) at (\xpos,1.02) {};
            \node[vertex, circle] (\side-bottom) at (\xpos,-1.02) {};
        }
        \node[vertex, rectangle] (top) at (0,1.02) {};
        \node[vertex, circle] (middle) at (0,0) {};
        \node[vertex, rectangle] (bottom) at (0,-1.02) {};
        \draw (L-top) -- (top) -- (R-top);
        \draw (L-bottom) -- (bottom) -- (R-bottom);
        \draw (top) -- (middle) -- (bottom);
        #1
    \end{tikzpicture}%
}

\begin{figure}[ht]
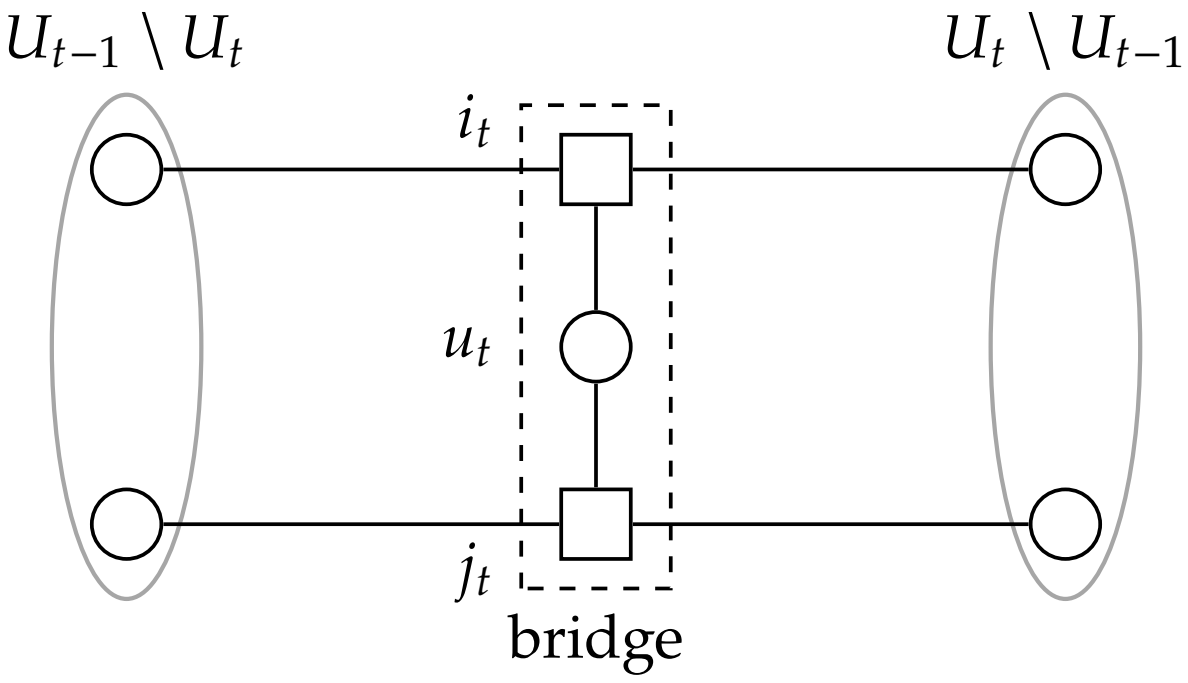

    \centering
    \drawbetazerostep{
        \node[above] at (-2.7,1.45) {\diagramlabel{$U_{t-1}\setminus U_t$}};
        \node[above] at (2.7,1.45) {\diagramlabel{$U_t\setminus U_{t-1}$}};
        \node[left] at (-0.43,1.30) {\diagramlabel{$i_t$}};
        \node[left] at (-0.43,0) {\diagramlabel{$u_t$}};
        \node[left] at (-0.43,-1.30) {\diagramlabel{$j_t$}};
        \draw[dashed] (-0.43,-1.39) rectangle (0.43,1.39);
        \node[below] at (0,-1.39) {bridge};
    }
    \caption{We call the two squares and the middle circle the bridge of the step.}
    \label{fig:beta0-step-bridge}
\end{figure}

\begin{mdframed}[
    linewidth=0.5pt,
    innerleftmargin=12pt,
    innerrightmargin=12pt,
    innertopmargin=12pt,
    innerbottommargin=10pt,
    skipabove=10pt,
    skipbelow=10pt
]

    \noindent\textbf{Assignment scheme: the whole bridge is appearing for the first time.}

    \vspace{0.6em}

    \noindent\textbf{Forward pass.}
    \begin{enumerate}[
        leftmargin=2em,
        topsep=0.4em,
        itemsep=0.25em,
        parsep=0pt,
        partopsep=0pt
    ]
        \item assign a cost of \smash{$q$} to each vertex that appears on the left;
        \item assign a cost of \smash{$m$} to each square vertex;
        \item assign a cost of \smash{$n$} to the circle vertex in the middle;
        \item assign a cost of \smash{$n$} to each circle vertex on the right.
    \end{enumerate}

    \vspace{0.3em}

    \noindent\textbf{Backward pass.}
    \begin{enumerate}[
        leftmargin=2em,
        topsep=0.4em,
        itemsep=0.25em,
        parsep=0pt,
        partopsep=0pt
    ]
        \item assign a cost of \smash{$q$} to identify the top-right edge.
    \end{enumerate}

\end{mdframed}

We now argue the correctness of this assignment scheme.

\begin{claim}\label{claim:beta0-all-bridge-first-cost}
    The total cost incurred in the forward and the backward pass for this step is upper-bounded by \smash{$O(m^{2}n^{3}q^{3})$} and this is a valid cost assignment to bound the number of steps when the whole bridge is \smash{$\Fstatus$}.
\end{claim}

\begin{proof}
    We first bound the total cost.
    The two vertices on the left contribute a factor of \smash{$q$} each, giving \smash{$q^{2}$}.
    The two square vertices contribute a factor of \smash{$m$} each, giving \smash{$m^{2}$}.
    Similarly, the three circle vertices contribute a factor of \smash{$n$} each, giving \smash{$n^{3}$}.
    Finally, the reverse pass contributes another factor of \smash{$q$}.
    Thus, the total cost is \smash{$q^{3}m^{2}n^{3}$}.

    To see why this is a valid cost assignment, in the forward pass, there are at most \smash{$\ell$} possibilities for each of the two vertices inside the left Kikuchi boundary \smash{$U$}.
    Since the square vertices are first, there are at most \smash{$m$} possibilities for each of them, giving a cost of at most \smash{$m^{2}$}.
    Since the middle circle vertex is also first, it can be identified at a cost of at most \smash{$n$}.
    In the worst case, we also pay a factor of \smash{$n$} to identify each vertex on the right.
    As the top square in the bridge is appearing for the first time, an edge incident on it is also appearing for the first time, and in particular, it will appear again (as every edge has to appear an even number of times).

    Thus, in the backward pass, this edge has appeared before and can be identified at a cost of at most \smash{$O(q)$}.
    Once this edge is identified, it fixes the top square vertex.
    Since this is the last appearance of the top square vertex, all edges incident to it are fixed, which in turn fixes the middle circle vertex.
    By the same argument, since the middle circle vertex is also appearing for the last time, all edges incident to it are fixed, which fixes the bottom square vertex on the bridge.
    The same argument then fixes both the left and right circle vertices.
    Therefore, a cost of \smash{$O(q)$} is enough to identify the labels of all vertices in the backward pass, and hence to identify the step in the Kikuchi walk.
\end{proof}

\begin{figure}[ht]
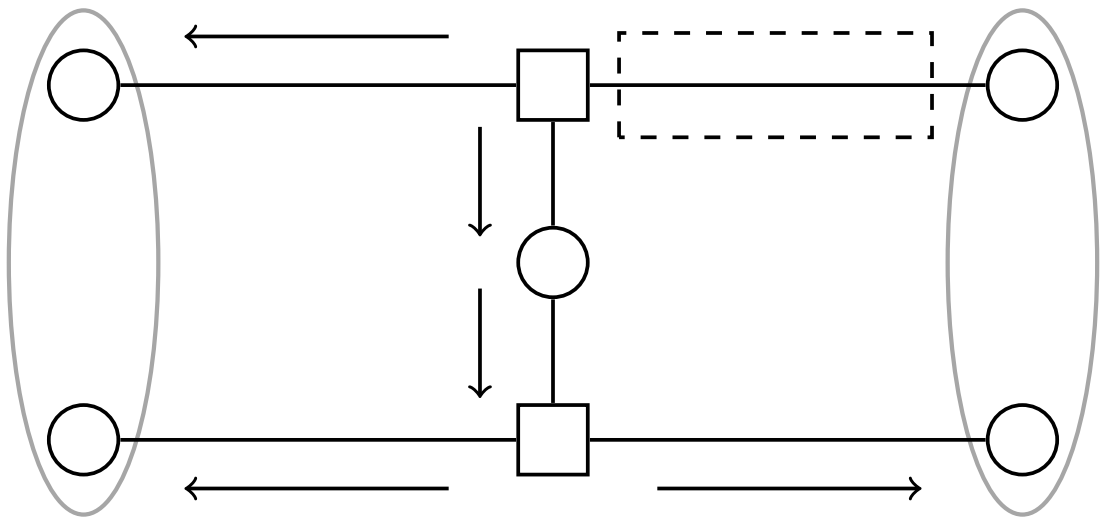

    \centering
    \drawbetazerostep{
        \draw[dashed] (0.38,0.72) rectangle (2.18,1.32);
        \draw[->] (-0.60,1.30) -- (-2.12,1.30);
        \draw[->] (-0.42,0.78) -- (-0.42,0.15);
        \draw[->] (-0.42,-0.15) -- (-0.42,-0.78);
        \draw[->] (-0.60,-1.30) -- (-2.12,-1.30);
        \draw[->] (0.60,-1.30) -- (2.12,-1.30);
    }
    \caption{If the two square vertices and the middle circle appear for the first time in the forward pass, then they, along with all edges incident to them, appear for the last time in the backward pass. Hence, the only unfixed edge is the one highlighted by the dashed area.}
    \label{fig:beta0-all-bridge-first-backward-pass}
\end{figure}

\subsubsection{The Squares Are First, the Circle Is Middle}\label{subsubsec:squares-first-circle-middle}

We now consider the case in which the two square vertices on the bridge appear for the first time, while the circle vertex has appeared before.
Since each square vertex, and hence every edge incident to it, appears for the first time, it must appear again later in the walk.
Therefore, the circle vertex cannot be appearing for the last time, and so it is in a middle appearance.

\begin{mdframed}[
    linewidth=0.5pt,
    innerleftmargin=12pt,
    innerrightmargin=12pt,
    innertopmargin=12pt,
    innerbottommargin=10pt,
    skipabove=10pt,
    skipbelow=10pt
]

    \noindent\textbf{Assignment scheme: the squares are appearing first, but the circle is middle.}

    \vspace{0.6em}

    \noindent\textbf{Forward pass.}
    \begin{enumerate}[
        leftmargin=2em,
        topsep=0.4em,
        itemsep=0.25em,
        parsep=0pt,
        partopsep=0pt
    ]
        \item assign a cost of \smash{$q$} to each vertex that appears on the left;
        \item assign a cost of \smash{$m$} to each square vertex;
        \item assign a cost of \smash{$\tilde{O}(q/d_{\circ})$} to the circle vertex in the middle;
        \item assign a cost of \smash{$n$} to each circle vertex on the right.
    \end{enumerate}

    \vspace{0.3em}

    \noindent\textbf{Backward pass.}
    \begin{enumerate}[
        leftmargin=2em,
        topsep=0.4em,
        itemsep=0.25em,
        parsep=0pt,
        partopsep=0pt
    ]
        \item assign a cost of \smash{$q$} to identify the top-right edge;
        \item assign a cost of \smash{$d_{\circ}$} to identify the bottom square.
    \end{enumerate}

\end{mdframed}

We now argue the correctness of this assignment scheme.
\begin{claim}\label{claim:beta0-squares-first-circle-middle-cost}
    The total cost incurred in the forward and the backward pass for this step is upper-bounded by \smash{$\tilde{O}(m^{2}n^{2}q^{4})$} and this is a valid cost assignment to bound the number of steps when the two squares are \smash{$\Fstatus$} and the circle is \smash{$\Mstatus$}.
\end{claim}

\begin{proof}
    We first bound the total cost.
    In the forward pass, we assign a cost of \smash{$O(q)$} to each of the two circles on the left, a cost of \smash{$m$} to each of the two squares, a cost of \smash{$\tilde{O}(q/d_{\circ})$} to the middle circle, and a cost of \smash{$O(n)$} to each of the two circles on the right.
    This gives a total cost of \smash{$\tilde{O}(q^{3}m^{2}n^{2}/d_{\circ})$} for the forward pass.
    In the backward pass, we assign a cost of \smash{$O(q)$} to identify the top-right edge and a cost of \smash{$d_{\circ}$} to identify the bottom square.
    Overall, this gives a total cost of \smash{$\tilde{O}(m^{2}n^{2}q^{4})$}.

    To see why this is a valid assignment scheme, first consider the forward pass.
    The two vertices on the left can be identified at a total cost of \smash{$O(q^2)$}.
    Since the two square vertices are first, they can be identified at a cost of \smash{$O(m^{2})$}.
    In the worst case, each of the two circle vertices on the right can be identified at a cost of \smash{$O(n)$}, giving a total cost of \smash{$O(n^{2})$}.
    Since the middle circle vertex has appeared before, we identify it at a cost of \smash{$O(q/d_{\circ} \cdot \log q)$}.
    Indeed, there are at most \smash{$O(\log q)$} buckets of circle vertices, and the bucket containing the middle circle has at most \smash{$O(q/d_{\circ})$} circle vertices.
    Thus, the total cost of the forward pass is \smash{$\tilde{O}(q^{3}m^{2}n^{2}/d_{\circ})$}.

    Analogous to the proof of \Cref{claim:beta0-all-bridge-first-cost}, since the top square is in \smash{$\Fstatus$}-appearance in the forward pass, it is in its last appearance in the backward pass.
    Therefore, an edge incident to it must have appeared before in the backward pass and can be identified at a cost of \smash{$O(q)$}.
    Once this edge is identified, the top square and the top circle are fixed.
    Since the top square is in its last appearance, all edges incident to it are also fixed, which fixes the left circle.
    The same argument fixes the middle circle.
    Now, since the bottom square appears for the first time in the forward pass, every edge incident to it also appears for the first time.
    Therefore, in the backward pass, such an edge is in its last appearance and must have appeared before.
    It can thus be identified at a cost of \smash{$O(d_{\circ})$}.
    Once the bottom square is fixed, its two remaining neighbors, the left circle and the right circle, are fixed, since the bottom square is in its last appearance in the backward pass.
\end{proof}

\begin{figure}[ht]
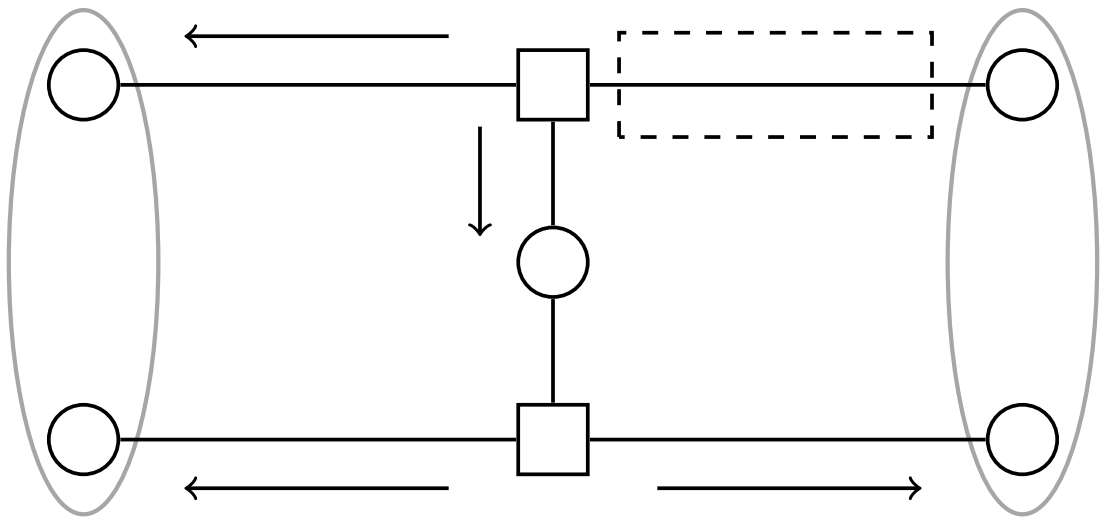

    \centering
    \drawbetazerostep{
        \draw[dashed] (0.38,0.72) rectangle (2.18,1.32);
        \draw[->] (-0.60,1.30) -- (-2.12,1.30);
        \draw[->] (-0.42,0.78) -- (-0.42,0.15);
        \draw[->] (-0.60,-1.30) -- (-2.12,-1.30);
        \draw[->] (0.60,-1.30) -- (2.12,-1.30);
    }
    \caption{If the two square vertices are \smash{$\Fstatus$} and the middle circle appears before, in the backward pass, their choice still fixes all edges except the one highlighted by the dashed area.}
    \label{fig:beta0-squares-first-circle-middle-backward-pass}
\end{figure}

\subsubsection{Putting Cases Together}\label{subsubsec:putting-together-global-case}

We are ready to prove \Cref{lem:global-odd}.

\begin{proof}[Proof of \Cref{lem:global-odd}]
    By \Cref{claim:beta0-all-bridge-first-cost} and \Cref{claim:beta0-squares-first-circle-middle-cost}, we obtain the following bound on the cost:
    \begin{equation*}
        B_{q}(G_{b})B_{q}(\mathrm{rev}(G_{b})) \leq \smash{\tilde{O}(m^{2}n^{3}\ell^{3})} \, ,
    \end{equation*}
    as the upper bound in \Cref{claim:beta0-squares-first-circle-middle-cost} is \smash{$\tilde{O}(m^{2}n^{2}q^{4})$}, which is at most \smash{$O(m^{2}n^{3}\ell^{3})$} as long as \smash{$\ell =\otil(n)$}.
    This suffices to prove the claim.
\end{proof}

\subsection{Cost Assignment for Local Cases}
\label{subsec:local-odd}

In this section, we bound the cost of \emph{local steps}, as described in \Cref{subsubsec:beta0-walk-cost-assignments}, for length-\smash{$2q$} walks in the level-\smash{$\ell$} Kikuchi lifts of the polynomial \smash{$p_{\beta_0}(\vx)$}.
In particular, we prove the following lemma.

\localstepcost

Analogously to \Cref{subsec:global-odd}, we split the analysis into two cases.
In \Cref{subsubsec:local-odd-case-1} we consider the case when both the square vertices are in middle appearance.
In \Cref{subsubsec:local-odd-case-2} we consider the case when one of the square vertices is in middle appearance and the other is in first appearance.
In \Cref{subsubsec:putting-together-local-case}, we combine the bounds in \Cref{subsubsec:local-odd-case-1} and \Cref{subsubsec:local-odd-case-2} to prove \Cref{lem:local-odd}.

\subsubsection{Both Square Vertices Are Middle}\label{subsubsec:local-odd-case-1}
We begin with the case in which both square vertices are in middle appearance.
To fully determine the step, recall from \Cref{subsec:bounding-h4} that one must specify the labels for six possibilities.
By symmetry, however, it suffices to bound the cost for three distinct cases: \smash{$(i)$} choosing the top and bottom edges on the left, \smash{$(ii)$} choosing the middle circle, and \smash{$(iii)$} choosing the top and bottom edges on the right.

We state our assignment for each case and prove its correctness.

\begin{mdframed}[
    linewidth=0.5pt,
    innerleftmargin=12pt,
    innerrightmargin=12pt,
    innertopmargin=12pt,
    innerbottommargin=10pt,
    skipabove=10pt,
    skipbelow=10pt
]

    \noindent\textbf{Assignment scheme for the left edges, when both squares are middle.}

    \begin{enumerate}[
        leftmargin=2em,
        topsep=0.4em,
        itemsep=0.25em,
        parsep=0pt,
        partopsep=0pt
    ]
        \item If the edge is first, assign it a cost of \smash{$\tilde{O}(\ell q/d_{\square})$} in the forward pass and \smash{$O(d_{\square})$} in the backward pass.
        \item If the edge is middle, assign it a cost of \smash{$q$} in both the forward and the backward pass.
        \item If the edge is last, assign it a cost of \smash{$q$} in the forward pass and \smash{$n$} in the backward pass.
    \end{enumerate}

\end{mdframed}

We now argue the correctness of this assignment scheme.

\begin{claim}\label{claim:local-odd-case-1-left-edges}
    The total cost for choosing a left edge when the two squares on the bridge are middle is upper-bounded by \smash{$O(qn)$}.
\end{claim}

\begin{proof}
    The total cost is \smash{$\tilde{O}(q^{2})$} when the edge is first or in middle appearance, and \smash{$O(qn)$} when the edge is in its last appearance.

    We now show that this is a valid cost assignment.
    For starters, suppose that the edge is first.
    There are at most \smash{$\ell$} possibilities for choosing the left circle vertex in the left Kikuchi boundary.
    Since the square vertex is in middle appearance, it can be identified at a cost of \smash{$O((q/d_{\square})\log q)$}: there are \smash{$O(\log q)$} possibilities for the bucket containing the square vertex, and each bucket contains at most \smash{$O(q/d_{\square})$} square vertices.
    Since the edge is first in the forward pass, it is in its last appearance in the backward pass.
    It must therefore have appeared before in the backward pass, and can be identified at a cost of \smash{$d_{\square}$}.

    If the edge is in middle appearance, it can be identified at a cost of \smash{$O(q)$} in both the forward and backward passes.
    Finally, suppose that the edge is in its last appearance.
    In the forward pass, it can be identified at a cost of \smash{$O(q)$} as it must have appeared before.
    In the backward pass, we can identify a circle vertex at a cost of \smash{$O(n)$} in the worst case, which then fixes the edge.
\end{proof}

We now turn to the assignment scheme for choosing the middle circle.

\begin{mdframed}[
    linewidth=0.5pt,
    innerleftmargin=12pt,
    innerrightmargin=12pt,
    innertopmargin=12pt,
    innerbottommargin=10pt,
    skipabove=10pt,
    skipbelow=10pt
]

    \noindent\textbf{Assignment scheme for the middle circle, when both squares are middle.}

    \begin{enumerate}[
        leftmargin=2em,
        topsep=0.4em,
        itemsep=0.25em,
        parsep=0pt,
        partopsep=0pt
    ]
        \item If the circle is first, assign it a cost of \smash{$O(n)$} in the forward pass and \smash{$O(q)$} in the backward pass.
        \item If the circle is middle, assign it a cost of \smash{$O(q)$} in both passes.
        \item If the circle is appearing for the last time, assign it a cost of \smash{$O(q)$} in the forward pass and \smash{$O(n)$} in the backward pass.
    \end{enumerate}

\end{mdframed}

We are ready to argue correctness for the cost assignment of choosing the middle circle.

\begin{claim}\label{claim:local-odd-case-1-middle-circle}
    The total cost for choosing the middle circle when the two squares on the bridge are middle is upper-bounded by \smash{$O(qn)$}.
\end{claim}

\begin{proof}
    To bound the cost of our assignment scheme, suppose first that the circle is appearing for the first or last time.
    In either case, the cost is \smash{$O(qn)$}.
    If the circle is in Middle status, the cost is \smash{$O(q^{2})$}.
    Thus, the overall cost is bounded by \smash{$O(qn)$}.

    We now argue that this is a valid cost assignment.
    If the circle is first in the forward pass, then there are at most \smash{$n$} possibilities to label it, and it must appear again because each edge incident to it at this step is appearing for the first time and must recur.
    Thus, in the backward pass, it must have appeared previously and hence it can be identified with a cost of \smash{$O(q)$}.

    If the circle is middle, it can be identified with a cost of \smash{$O(q)$} in both directions.
    Finally, symmetric to the first case, if the circle is appearing for the last time in the forward pass it can be identified with a cost of \smash{$O(q)$} in the forward pass as it has appeared before, and in the backward pass, there are at most \smash{$n$} possibilities to identify it in the worst case.
\end{proof}

Finally, we present our assignment scheme for choosing the right edges.

\begin{mdframed}[
    linewidth=0.5pt,
    innerleftmargin=12pt,
    innerrightmargin=12pt,
    innertopmargin=12pt,
    innerbottommargin=10pt,
    skipabove=10pt,
    skipbelow=10pt
]

    \noindent\textbf{Assignment scheme for the right edge, when both squares are middle.}

    \begin{enumerate}[
        leftmargin=2em,
        topsep=0.4em,
        itemsep=0.25em,
        parsep=0pt,
        partopsep=0pt
    ]
        \item If the circle is first, assign it a cost of \smash{$O(n)$} in the forward pass and \smash{$O(q)$} in the backward pass.
            Otherwise, for the following we assume the circle is not first.
        \item If the edge is first, assign it a cost of \smash{$(q/d_{\circ})\log q$} in the forward pass and \smash{$\ell d_{\circ}$} in the backward pass.
        \item If the edge is middle, assign a cost of \smash{$O(q)$} in both passes.
        \item If the edge is in its last appearance, assign it a cost of \smash{$d_{\square}$} in the forward pass and \smash{$\ell(q/d_{\square})\log q$} in the backward pass.
    \end{enumerate}

\end{mdframed}

We now justify the validity of the cost assignment for choosing the right edges.

\begin{claim}\label{claim:local-odd-case-1-right-edges}
    The total cost for choosing the right edges when the two squares on the bridge are middle is upper-bounded by \smash{$O(qn)$}.
\end{claim}

\begin{proof}
    To bound the cost assignment of our scheme, in the case the circle is first, the total cost is \smash{$O(qn)$}.
    Otherwise, if the circle is not first but the edge is middle, the cost is \smash{$O(q^{2})$}.
    In the case the edge is first, the cost is \smash{$(q/d_{\circ})\log q \times \ell d_{\circ} = \tilde{O}(q^{2})$} (and resp. in the case the edge is last, \smash{$(q/d_{\square})\log q \times \ell d_{\square} = \tilde{O}(q^{2})$}).
    Thus, the maximum is \smash{$O(qn)$}.

    We now show that this is a valid cost-assignment scheme.
    Suppose first that the circle is in its first appearance in the forward pass.
    There are at most \smash{$O(n)$} possibilities for choosing it.
    In the backward pass, there are at most \smash{$\ell \leq q$} possibilities for choosing the circle vertex inside the Kikuchi boundary.

    Next, suppose that the circle is not in \smash{$\Fstatus$}-appearance, but the edge is first.
    In the forward pass, we can identify the right circle by first choosing its bucket, for which there are \smash{$O(\log q)$} possibilities, and then choosing one of the \smash{$O(q/d_{\circ})$} circle vertices in that bucket.
    In the backward pass, there are at most \smash{$\ell$} possibilities for choosing the right circle.
    Moreover, since the edge is first in the forward pass, it is in \smash{$\Lstatus$}-appearance in the backward pass and must have appeared before.
    Thus, there are at most \smash{$\ell d_{\circ}$} possibilities overall for identifying the edge in the backward pass.

    The argument is symmetric when the edge is in its last appearance.
    In the forward pass, the edge has appeared before and can therefore be identified with at most \smash{$d_{\square}$} possibilities.
    In the backward pass, since the square is in middle appearance, it can be identified with \smash{$\tilde{O}(q/d_{\square})$} possibilities, together with at most \smash{$O(\ell)$} possibilities for choosing the right circle.
    Finally, if the edge is in middle appearance, it can be identified with \smash{$O(q)$} possibilities in both the forward and backward passes.
\end{proof}

Now we move on to the other case, when one square is middle and the other is first.
\subsubsection{One Square Is First and One Is Middle}
\label{subsubsec:local-odd-case-2}
Without loss of generality, we assume that the top square is in \smash{$\Fstatus$} appearance and the bottom square is in \smash{$\Mstatus$} appearance.
In this case, the choice of the top-left edge (resp. top-right edge) is not symmetric to that of the bottom-left edge (resp. bottom-right edge).
We make this distinction in the cost assignment scheme used to characterize the steps, beginning with the left edges.

\begin{mdframed}[
    linewidth=0.5pt,
    innerleftmargin=12pt,
    innerrightmargin=12pt,
    innertopmargin=12pt,
    innerbottommargin=10pt,
    skipabove=10pt,
    skipbelow=10pt
]

    \noindent\textbf{Assignment scheme for left edges and middle circle when top square is \smash{$\Fstatus$} and bottom square is \smash{$\Mstatus$}.}
    \vspace{0.6em}

    \noindent\textbf{Top-left edge.}
    \begin{enumerate}[
        leftmargin=2em,
        topsep=0.4em,
        itemsep=0.25em,
        parsep=0pt,
        partopsep=0pt
    ]
        \item In the forward pass we assign it a cost of \smash{$O(\ell m)$} and in the backward pass we assign it a cost of \smash{$O(1)$}.
    \end{enumerate}

    \vspace{0.3em}

    \noindent\textbf{Bottom-left edge.}
    \begin{enumerate}[
        leftmargin=2em,
        topsep=0.4em,
        itemsep=0.25em,
        parsep=0pt,
        partopsep=0pt
    ]
        \item If the edge is \smash{$\Fstatus$}, in the forward pass we assign it a cost of \smash{$\ell \cdot O((q/d_{\square})\log q)$} and in the backward pass, we assign it a cost of \smash{$O(d_{\square})$}.
        \item If the edge is middle, we assign it a cost of \smash{$O(q)$} in both directions.
        \item If the edge is \smash{$\Lstatus$}, then we assign it a cost of \smash{$q$} in the forward pass, and \smash{$O(n)$} in the backward pass.
    \end{enumerate}

    \vspace{0.3em}

    \noindent\textbf{Middle vertex.}
    \begin{enumerate}[
        leftmargin=2em,
        topsep=0.4em,
        itemsep=0.25em,
        parsep=0pt,
        partopsep=0pt
    ]
        \item In the forward pass we assign it a cost of \smash{$O(n)$} and in the backward pass we assign it a cost of \smash{$O(1)$}.
    \end{enumerate}

\end{mdframed}

Now we argue the correctness of our cost-assignment scheme.
\begin{claim}\label{claim:local-odd-case-2-left-edges-and-middle-vertex}
    When the top square is \smash{$\Fstatus$} and the bottom square is \smash{$\Mstatus$}, the total costs for choosing the top-left edge, the bottom-left edge, and the middle vertex are \smash{$O(\ell m)$}, \smash{$O(qn)$}, and \smash{$O(n)$}, respectively.
\end{claim}

\begin{proof}
    For the top-left edge, the total cost is \smash{$O(\ell m)$}.
    To see why this is valid, there are at most \smash{$\ell$} choices for the left circle vertex in the left Kikuchi boundary and at most \smash{$m$} possibilities for the top square.
    Since the top square is in \smash{$\Fstatus$}-appearance in the forward pass, it is in its last appearance in the backward pass.
    Therefore, all edges incident to it are fixed, so a cost of \smash{$O(1)$} is enough in the backward pass.

    For the bottom-left edge, if the edge is in \smash{$\Fstatus$}  status, we pay a cost of \smash{$\tilde{O}(\ell q)$}.
    If the edge is middle, we pay a cost of \smash{$O(q^{2})$}.
    Finally, if the edge is in \smash{$\Lstatus$}-appearance, we pay a cost of \smash{$O(nq)$}.
    To argue its validity, as the bottom square is middle, in the forward pass we can identify its bucket with \smash{$O(\log q)$} possibilities and there are at most \smash{$O(q/d_{\square})$} square vertices in its bucket.
    Since the edge is in \smash{$\Fstatus$} appearance, it must be in \smash{$\Lstatus$} appearance in the backward pass, which means it has appeared before in the backward pass, and there are at most \smash{$O(d_{\square})$} such edges.
    If the edge is in \smash{$\Mstatus$}  status, there are \smash{$O(q)$} possibilities in either direction.
    Finally, if the edge is in \smash{$\Lstatus$}  status, there are \smash{$q$} possibilities to identify such an edge, and in the backward pass, one can choose the left circle with at most \smash{$O(n)$} possibilities giving a total cost of \smash{$O(qn)$}.

    For the middle circle vertex, the total cost is \smash{$O(n)$}.
    In the forward pass, there are at most \smash{$n$} possibilities for its label.
    Since the top square is in \smash{$\Fstatus$} status in the forward pass, it is in \smash{$\Lstatus$} status in the backward pass.
    This fixes all edges incident to the top square, and hence fixes the middle circle.
    Therefore, a cost of \smash{$O(1)$} is enough in the backward pass.
\end{proof}

We now give our assignment scheme for the right edges.

\begin{mdframed}[
    linewidth=0.5pt,
    innerleftmargin=12pt,
    innerrightmargin=12pt,
    innertopmargin=12pt,
    innerbottommargin=10pt,
    skipabove=10pt,
    skipbelow=10pt
]

    \noindent\textbf{Assignment scheme for right edges when top square is \smash{$\Fstatus$} and bottom square is \smash{$\Mstatus$}.}
    \vspace{0.6em}

    \noindent\textbf{Top-right edge.}
    \begin{enumerate}[
        leftmargin=2em,
        topsep=0.4em,
        itemsep=0.25em,
        parsep=0pt,
        partopsep=0pt
    ]
        \item If the circle on the right is first, in the forward pass we assign it a cost of \smash{$O(n)$} and in the backward pass we assign it a cost of \smash{$O(\ell)$}.
        \item If the circle on the right is middle, we assign a cost of \smash{$O((q/d_{\circ})\log q)$} on the forward pass, and \smash{$O(\ell d_{\circ})$} on the backward pass.
    \end{enumerate}

    \vspace{0.3em}

    \noindent\textbf{Bottom-right edge.}
    \begin{enumerate}[
        leftmargin=2em,
        topsep=0.4em,
        itemsep=0.25em,
        parsep=0pt,
        partopsep=0pt
    ]
        \item If the edge is \smash{$\Fstatus$} and the right circle is \smash{$\Fstatus$}, in the forward pass we assign it a cost of \smash{$O(n)$} and in the backward pass we assign it a cost of \smash{$O(\ell)$}.
        \item If the edge is \smash{$\Fstatus$}, and the circle is middle, in the forward pass we assign it a cost of \smash{$O((q/d_{\circ})\log q)$} and in the backward pass, we assign it a cost of \smash{$O(\ell d_{\circ})$}.
        \item If the edge is middle, we assign it a cost of \smash{$O(q)$} in both directions.
        \item If the edge is in \smash{$\Lstatus$} status, we assign it a cost of \smash{$d_{\square}$} in the forward pass, and \smash{$O(\ell(q/d_{\square})\log q)$} in the backward pass.
    \end{enumerate}

\end{mdframed}

We now argue the correctness of our assignment scheme.

\begin{claim}\label{claim:local-odd-case-2-right-edges}
    The total cost for each right edge is \smash{$O(nq)$}, when the top square is \smash{$\Fstatus$} and the bottom square is middle \smash{$\Mstatus$}.
\end{claim}

\begin{proof}
    For the top-right edge, if the right circle is first in the forward pass, we pay a total cost of \smash{$O(n\ell)$}.
    If the right circle is in middle appearance, we pay a cost of \smash{$\tilde{O}(q^{2})$}.
    Thus, the maximum cost is \smash{$O(n\ell)$}, which is at most \smash{$O(nq)$}.

    To see why this is valid, suppose first that the right circle is first.
    There are at most \smash{$O(n)$} possibilities for identifying it in the forward pass, and it must be in \smash{$\Lstatus$}  status in the backward pass.
    Thus, paying a cost of \smash{$O(\ell)$} to identify the right circle in the backward pass fixes all edges incident to it, and hence identifies the top square.

    Now suppose that the right circle is in middle appearance.
    In the forward pass, we can identify its bucket with \smash{$O(\log q)$} possibilities, and there are at most \smash{$O(q/d_{\circ})$} circle vertices in that bucket.
    This gives a cost of \smash{$O((q/d_{\circ})\log q)$}.
    In the backward pass, we first pay a cost of \smash{$O(\ell)$} to identify the right circle in the right Kikuchi boundary.
    Since the top square is in \smash{$\Fstatus$}  status in the forward pass, it is in \smash{$\Lstatus$}  status in the backward pass.
    Therefore, an edge incident to it must have appeared before in the backward pass and can be identified at a cost of \smash{$O(d_{\circ})$}.
    This gives a total cost of \smash{$O(\ell d_{\circ})$} in the backward pass.

    For the bottom-right edge, if both the edge and the right circle are in \smash{$\Fstatus$}  status, we pay a total cost of \smash{$O(n\ell)$}.
    This dominates the remaining cases, each of which has cost at most \smash{$\tilde{O}(q^{2})$}.
    To see why this is a valid cost assignment, suppose first that the right circle is in \smash{$\Fstatus$}  status.
    There are at most \smash{$n$} possibilities for its label in the forward pass.
    Since the right circle is in \smash{$\Fstatus$}  status in the forward pass, it is in \smash{$\Lstatus$}  status in the backward pass.
    Thus, choosing the right circle from at most \smash{$\ell$} possibilities inside the right Kikuchi boundary fixes all edges incident to it, since these edges are also in their last appearance.

    Next, suppose that the edge is in \smash{$\Fstatus$}  status but the right circle is in middle appearance.
    In the forward pass, we can identify the bucket containing the right circle with at most \smash{$O(\log q)$} possibilities, and this bucket contains at most \smash{$O(q/d_{\circ})$} circle vertices.
    Since the edge is in \smash{$\Fstatus$}  status in the forward pass, it is in \smash{$\Lstatus$}  status in the backward pass and must therefore have appeared before.
    Thus, after choosing the right circle with at most \smash{$O(\ell)$} possibilities, the edge can be identified with at most \smash{$O(d_{\circ})$} possibilities.
    If the edge is in middle appearance, it can be identified with at most \smash{$O(q)$} possibilities in both the forward and backward passes.
    Finally, if the edge is in \smash{$\Lstatus$}  status, then it has appeared before and can be identified with at most \smash{$O(d_{\square})$} possibilities in the forward pass.
    In the backward pass, since the bottom square is in middle appearance, there are at most \smash{$O(\ell)$} possibilities for choosing the right circle.
    We then identify the bucket containing the bottom square with \smash{$O(\log q)$} possibilities, and there are at most \smash{$O(q/d_{\square})$} square vertices in that bucket.
\end{proof}
Finally, we combine the above bounds.

\subsubsection{Putting Cases Together}
\label{subsubsec:putting-together-local-case}

We are ready to prove \Cref{lem:local-odd}.
\begin{proof}[Proof of \Cref{lem:local-odd}]
    We begin with the case where both squares are in middle appearance.
    By combining \Cref{claim:local-odd-case-1-left-edges}, \Cref{claim:local-odd-case-1-middle-circle}, and \Cref{claim:local-odd-case-1-right-edges}, we bound the total cost by multiplying the costs of choosing the left edges, the middle vertex, and the right edges, which gives \smash{$O(qn)^{2}\times O(qn)\times O(qn)^{2}=O(q^{5}n^{5})$}.
    This is upper-bounded by \smash{$\tilde{O}(m^{2}n^{3}\ell^{3})$}, since \smash{$q = \tilde{O}(\ell)$} and \smash{$\ell = \tilde{O}(m/n)$}.

    Next, consider the case where one square is middle and one is first.
    By \Cref{claim:local-odd-case-2-left-edges-and-middle-vertex} and \Cref{claim:local-odd-case-2-right-edges}, we again bound the total cost by multiplying the costs of the individual choices for the left edges, the middle vertex, and the right edges.
    This gives \smash{$O(\ell m)\times O(qn)\times O(n)\times O(nq)^{2}=O(q^{4}n^{4}m)$}.
    This is at most \smash{$\tilde{O}(m^{2}n^{3}\ell^{3})$}, since \smash{$q = \tilde{O}(\ell)$} and \smash{$\ell = \tilde{O}(m/n)$}.
\end{proof}

%% file: even_appendix.tex
\section{Remaining Bounds for the Fourth-Order Case}
In this section we prove \Cref{lem:r6}, \Cref{lem:r4-s4}, and \Cref{lem:r8-s8}.

\subsection{Bounding the Sum of Sixth Powers}\label{subsec:sum-of-sixth-powers}

In this section, we prove a certifiable upper bound on \smash{$R_6(\vx)$}, as defined in \Cref{def:r-t}.
The proof is a refinement of the argument for the same claim in~\cite{gm15}, in order to make the bound apply all the way to \smash{$m=\otil(n^3)$}.

\sumofsixthpowersbound*

\begin{proof}
    Recalling the definition of \smash{$R_t$} (see \Cref{def:r-t}), we write
    \begin{equation*}
        R_6(\vx) =\sum_{i = 1}^m \langle \vv_i,\vx\rangle^6 = \sum_{i=1}^m \left(\sum_{s=1}^3 R_{3,i}^{(s)}(\vx)\right)^2  \, ,
    \end{equation*}
    where for each \smash{$i \in [m]$} and \smash{$s \in [3]$} we define
    \begin{equation*}
        R_{3,i}^{(s)}(\vx) = \frac{1}{n^3}\sum_{\substack{\uu \in [n]^3:\\|\{u_1,u_2,u_3\}|=s}} \vv_i[\uu]\vx[\uu] \, ,
    \end{equation*}
    which can be thought of as the terms with \smash{$s$} distinct indices (arising from expanding the cubic inner product) corresponding to the \smash{$i$}-th component in \smash{$R_3$}.
    We observe that
    \begin{equation*}
        \{x_u^2=1 \,\,\, \forall u \in [n]\} \sststile{3}{\vx} R_{3,i}^{(1)}(\vx)+R_{3,i}^{(2)}(\vx) = \frac{3n-2}{n^2} \langle \vv_i,\vx\rangle \, .
    \end{equation*}
    Therefore, we have the sum-of-squares rewriting
    \begin{equation*}
        \{x_u^2=1 \,\,\, \forall u \in [n]\}  \sststile{6}{\vx} R_6(\vx) =\sum_{i = 1}^m  \left(\frac{3n-2}{n^2} \langle \vv_i,\vx\rangle+ R_{3,i}^{(3)}(\vx)\right)^2 \, .
    \end{equation*}
    For any \smash{$\varepsilon>0$}, there is a degree-\smash{$2$} sum-of-squares proof in variables \smash{$x,y$} that \smash{$2xy \le x^2/\varepsilon + \varepsilon y^2$}, so we have
    \begin{equation*}
        \{x_u^2=1 \,\,\, \forall u \in [n]\}  \sststile{6}{\vx} R_6(\vx) \le  \left(1+\varepsilon\right) \sum_{i = 1}^m \left(R_{3,i}^{(3)}(\vx)\right)^2 + \left(1+\frac{1}{\varepsilon}\right)\frac{(3n-2)^2}{n^4}\sum_{i = 1}^m \langle \vv_i,\vx\rangle^2\, .
    \end{equation*}
    We then bound the two terms separately.

    \begin{claim}
        \label{claim:first-r6}
        With high probability, one has
        \begin{equation*}
            \{x_u^2=1 \,\,\, \forall u \in [n]\}  \sststile{6}{\vx} \sum_{i = 1}^m \left(R_{3,i}^{(3)}(\vx)\right)^2  \le 1+\otil(1)\, .
        \end{equation*}
    \end{claim}
    \begin{proof}
        Let \smash{$\mV$} be the \smash{$\binom{n}{3} \times m$} matrix whose \smash{$i$}-th column is \smash{$\binom{n}{3}^{-1/2} \vv_i^{\circledcirc 3}$}.
        Then, we have
        \begin{equation*}
            \sum_{i = 1}^m \left(R_{3,i}^{(3)}(\vx)\right)^2 = \frac{(3!)^2 \binom{n}{3}^2}{n^6}\sum_{i=1}^m \langle \vv_i^{\circledcirc 3}, \vx^{\circledcirc 3} \rangle^2 = \frac{(3!)^2 \binom{n}{3}^2}{n^6} \langle \vx^{\circledcirc 3}, \, \mV \mV^\top \vx^{\circledcirc 3}\rangle \, .
        \end{equation*}
        Moreover, note that \smash{$\|\mV \mV^\top\| = \|\mV^\top \mV\|$} and \smash{$\mV^\top \mV= \mI + \mM $}, where \smash{$\mM$} is an \smash{$m \times m$} matrix with zeros along the diagonal and for every two distinct indices \smash{$i,j \in [m]$} the entry is \smash{$\mM[i,j] = \langle \vv_i^{\circledcirc 3}, \vv_j^{\circledcirc 3} \rangle $}.
        In particular, we can write \smash{$\mM = \binom{n}{3}^{-1} (3!)^{-1} \, \mM_{\alpha}$}, where \smash{$\alpha$} is the shape illustrated in \Cref{fig:r6-gram-triples}.

        \begin{figure}[htbp]
            \centering
            \begin{tikzpicture}[font=\small, line width=0.7pt,
                vertex/.style={draw, inner sep=0pt, minimum size=4mm},
                boundary/.style={draw=black!35, line width=0.8pt}]
                \foreach \name/\xpos in {i/-1.6,j/1.6} {
                    \draw[boundary] (\xpos,0) ellipse[x radius=0.36cm, y radius=0.54cm];
                    \node[vertex, rectangle] (\name) at (\xpos,0) {};
                    \node[above] at (\xpos,0.54) {\diagramlabel{$\name$}};
                }
                \foreach \index/\height in {1/1,2/0,3/-1} {
                    \node[vertex, circle, label=above:\diagramlabel{$u_{\index}$}] (u) at (0,\height) {};
                    \draw (i) -- (u) -- (j);
                }
            \end{tikzpicture}
            \caption{The shape \smash{$\alpha$} of the off-diagonal term \smash{$\mM$} in \smash{$\mV^\top\mV$}.}
            \label{fig:r6-gram-triples}
        \end{figure}

        By \Cref{thm:graph-matrix-norm}, with high probability we have \smash{$\|\mM_{\alpha}\| \le \tilde{O}(n^{3/2}\sqrt{m})$}, which implies $\|\mV\mV^\top\| \le 1+\otil(1)$ as long as \smash{$m =\otil(n^3)$}.
        Therefore, using \Cref{fact:cert-quad-form}, with high probability we have
        \begin{equation*}
            \{x_u^2=1 \,\,\, \forall u \in [n]\}  \sststile{6}{\vx} \sum_{i = 1}^m \left(R_{3,i}^{(3)}(\vx)\right)^2  =  \frac{(3!)^2 \binom{n}{3}^2}{n^6} \langle \vx^{\circledcirc 3}, \, \mV \mV^\top \vx^{\circledcirc 3}\rangle \le \|\vx^{\circledcirc 3}\|_{L_2}^2 \left(1+\otil(1)\right) = 1+\otil(1)\, .
        \end{equation*}

    \end{proof}

    \begin{claim}
        \label{claim:second-r6}
        With high probability, one has
        \begin{equation*}
            \{x_u^2=1 \,\,\, \forall u \in [n]\}  \sststile{2}{\vx} \sum_{i = 1}^m \langle \vv_i,\vx\rangle^2  \le \otil(n^2)\, .
        \end{equation*}
    \end{claim}
    \begin{proof}
        We have
        \begin{equation*}
            \{x_u^2=1 \,\,\, \forall u \in [n]\}  \sststile{2}{\vx} \sum_{i = 1}^m \langle \vv_i,\vx\rangle^2  = \frac{m}{n} + \frac{1}{n^2} p_{\alpha'}(\vx)\, ,
        \end{equation*}
        where \smash{$\alpha'$} is the shape illustrated in \Cref{fig:r6-alpha-prime}.
        Using the basic lift with \smash{$\ell=1$}, \Cref{lem:kikuchi-lift-quadratic-form} and \Cref{fact:cert-quad-form} give a degree-\smash{$2$} sum-of-squares proof (using the Booleanity constraints to prove \smash{$\|\vx\|_{L_2}^2=1$}) that \smash{$p_{\alpha'}(\vx) \le n \|\mM_{\alpha'}\|$}.
        By \Cref{thm:graph-matrix-norm}, with high probability we have  \smash{$\|\mM_{\alpha'} \|\le \tilde{O}(n+\sqrt{mn})$}.

        \begin{figure}[htbp]
            \centering
            \begin{tikzpicture}[font=\small, line width=0.7pt,
                vertex/.style={draw, inner sep=0pt, minimum size=4mm},
                boundary/.style={draw=black!35, line width=0.8pt}]
                \foreach \index/\xpos in {1/-1.6,2/1.6} {
                    \draw[boundary] (\xpos,0) ellipse[x radius=0.36cm, y radius=0.54cm];
                    \node[vertex, circle] (u-\index) at (\xpos,0) {};
                    \node[above] at (\xpos,0.54) {\diagramlabel{$u_{\index}$}};
                }
                \node[vertex, rectangle, label=above:\diagramlabel{$i$}] (i) at (0,0) {};
                \draw (u-1) -- (i) -- (u-2);
            \end{tikzpicture}
            \caption{The shape \smash{$\alpha'$} of the graph polynomial \smash{$p_{\alpha'}(\vx)$}.}
            \label{fig:r6-alpha-prime}
        \end{figure}

        Hence, with high probability we have
        \begin{equation*}
            \{x_u^2=1 \,\,\, \forall u \in [n]\}  \sststile{2}{\vx} \sum_{i = 1}^m \langle \vv_i,\vx\rangle^2  \le \frac{m}{n} + \frac{1}{n}\tilde{O}(n+\sqrt{mn}) = \otil(n^2) \, ,
        \end{equation*}
        as long as \smash{$m =\otil(n^3)$}.

    \end{proof}

    Choosing \smash{$\varepsilon=\otil(1)$} appropriately, we use \Cref{claim:first-r6} and \Cref{claim:second-r6} to conclude that with high probability
    \begin{align*}
        \{x_u^2=1 \,\,\, \forall u \in [n]\}  \sststile{6}{\vx} R_6(\vx) & \le  \left(1+\varepsilon\right) \sum_{i = 1}^m \left(R_{3,i}^{(3)}(\vx)\right)^2 + \left(1+\frac{1}{\varepsilon}\right)\frac{(3n-2)^2}{n^4}\sum_{i = 1}^m \langle \vv_i,\vx\rangle^2 \\
        & \le \left(1+\varepsilon\right)\left(1+\otil(1)\right) + \left(1+\frac{1}{\varepsilon}\right)\frac{(3n-2)^2}{n^4} \otil(n^2) \\
        & \le 1+\otil(1)\, .
    \end{align*}

\end{proof}

\subsection{Restricting the Sum of Eighth Powers to the 8-Legged Spider}
\label{subsec:eighth-power-spider-comparison}

In this section, we show that working with \smash{$s_8$} instead of \smash{$R_8$} keeps the bounds essentially unchanged, as long as \smash{$m =\otil(n^3)$}.

\eighthpowerspidercomparison*

\begin{proof}
    We write
    \begin{equation*}
        R_8(\vx) = \sum_{s=1}^8 R_8^{(s)}(\vx) \quad \text{ where for each \smash{$s \in [8]$} we define } \quad  R_8^{(s)}(\vx) \coloneqq \frac{1}{n^8} \sum_{i=1}^m\sum_{\substack{\uu \in [n]^8:\\|\{u_1,\dots,u_8\}|=s}} \vv_i[\uu]\vx[\uu] \, .
    \end{equation*}
    Note that
    \begin{equation*}
        R_8^{(8)}(\vx) = \frac{8! \binom{n}{8}}{n^8} s_8(\vx) \quad \text{ and } s_8(\vx) = \frac{1}{8!\binom{n}{8}} p_{\alpha_8}(\vx)  \, ,
    \end{equation*}
    where \smash{$\alpha_8$} is the \smash{$8$}-legged spider shown in \Cref{fig:r8-spider-shapes}.
    Additionally, we have
    \begin{align*}
        \{x_u^2=1 \, \,\,\forall u \in [n]\} \sststile{8}{\vx} \sum_{s=1}^7 R_8^{(s)}(\vx) = &  \,  \frac{n+ c_{2,0} \cdot \binom{n}{2}+c_{3,0} \binom{n}{3}+c_{4,0} \binom{n}{4}}{n^8}\cdot m \\
        & + \frac{c_{2,2}+c_{3,2}(n-2)+c_{4,2}\binom{n-2}{2}+c_{5,2}\binom{n-2}{3}}{n^8} \cdot p_{\alpha_2}(\vx) \\
        & + \frac{c_{4,4}+c_{5,4}(n-4)+c_{6,4}\binom{n-4}{2}}{n^8}  \cdot p_{\alpha_4}(\vx)\\
        & + \frac{c_{6,6}+c_{7,6}(n-6)}{n^8} \cdot p_{\alpha_6}(\vx) \, ,
    \end{align*}
    where the coefficients \smash{$c_{a,b} \in \R_{>0}$} are absolute constants independent of \smash{$n$} and \smash{$m$}, and \smash{$\alpha_2,\alpha_4,\alpha_6$} are the other spiders in \Cref{fig:r8-spider-shapes}.
    By \Cref{thm:graph-matrix-norm}, with high probability we have the following bounds:
    \begin{equation*}
        \|\mM_{\alpha_2}\| \le \tilde{O}(n+\sqrt{mn})\, , \,\, \|\mM_{\alpha_4}\| \le \tilde{O}(n^2+n\sqrt{m})\, , \,\, \|\mM_{\alpha_6}\| \le \tilde{O}(n^3)\, , \,\, \|\mM_{\alpha_8}\| \le \tilde{O}(n^4) \, .
    \end{equation*}

    \begin{figure}[htbp]
        \centering
        \begin{tikzpicture}[font=\small, line width=0.7pt,
            vertex/.style={draw, fill=white, inner sep=0pt, minimum size=4mm},
            boundary/.style={draw=black!35, line width=0.8pt}]
            \foreach \legs/\perSide/\offset in {2/1/0cm,4/2/3.8cm,6/3/7.6cm,8/4/11.4cm} {
                \begin{scope}[xshift=\offset]
                    \node[vertex, rectangle] (hub) at (0,0) {};
                    \pgfmathsetlengthmacro{\boundaryHeight}{(0.43+0.30*(\perSide-1))*1cm}
                    \foreach \side in {-1,1} {
                        \draw[boundary] (1.15*\side,0) ellipse[x radius=0.40cm, y radius=\boundaryHeight];
                        \foreach \j in {1,...,\perSide} {
                            \node[vertex, circle] (leaf) at (1.15*\side,{0.30*(\perSide+1-2*\j)}) {};
                            \draw (hub) -- (leaf);
                        }
                    }
                    \node[below] at (0,-1.42) {\diagramlabel{$\alpha_{\legs}$}};
                \end{scope}
            }
        \end{tikzpicture}
        \caption{The spider shapes appearing in \smash{$R_8$}.}
        \label{fig:r8-spider-shapes}
    \end{figure}
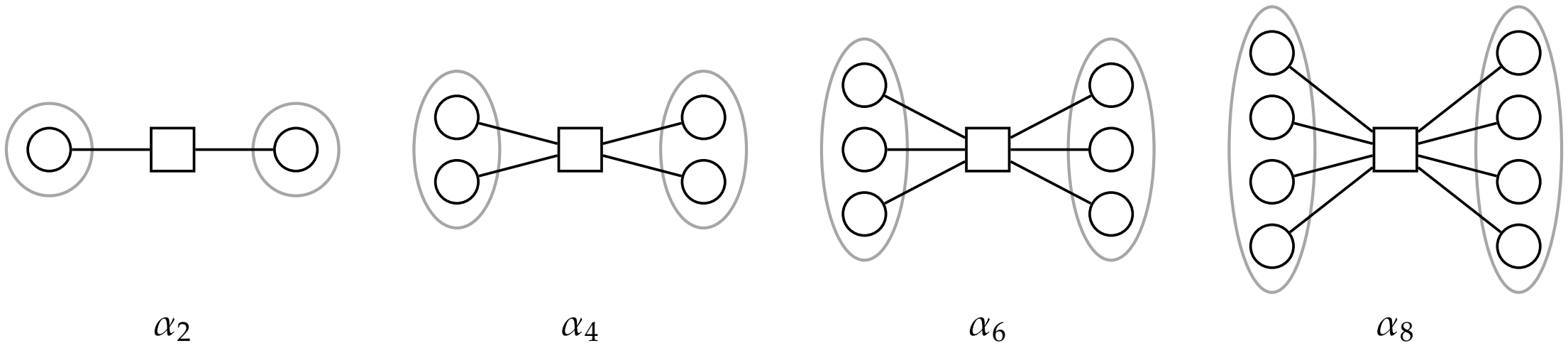

    Using \Cref{lem:kikuchi-lift-quadratic-form} with the corresponding basic lift for \smash{$\ell \in \{1,2,3,4\}$}, together with \Cref{fact:cert-quad-form}, we have
    \begin{equation*}
        \{x_u^2=1 \, \,\,\forall u \in [n]\} \sststile{8}{\vx} \begin{cases}
            -\tilde{O}(n^2+n^{3/2}\sqrt{m}) \le p_{\alpha_2}(\vx) \le \tilde{O}(n^2+n^{3/2}\sqrt{m}) \\
            -\tilde{O}(n^4+n^{3}\sqrt{m}) \le p_{\alpha_4}(\vx) \le \tilde{O}(n^4+n^{3}\sqrt{m})  \\
            -\tilde{O}(n^6) \le p_{\alpha_6}(\vx) \le \tilde{O}(n^6)  \\
            -\tilde{O}(n^8) \le p_{\alpha_8}(\vx) \le \tilde{O}(n^8) \, .
        \end{cases}
    \end{equation*}
    Since we have established that
    \begin{equation*}
        R_8(\vx) - s_8(\vx) = \left(\frac{8! \binom{n}{8}}{n^8}-1\right) \frac{1}{8!\binom{n}{8}} p_{\alpha_8}(\vx) + \sum_{s=1}^7 R_8^{(s)}(\vx) \, ,
    \end{equation*}
    with high probability we have
    \begin{equation*}
        \{x_u^2=1 \, \,\,\forall u \in [n]\} \sststile{8}{\vx} -\left(1-\frac{8! \binom{n}{8}}{n^8}\right)\cdot \tilde{O}(1)-\tilde{O}\left(\frac{1}{n}\right) \le R_8(\vx) - s_8(\vx) \le \left(1-\frac{8! \binom{n}{8}}{n^8}\right)\cdot \tilde{O}(1)+\tilde{O}\left(\frac{1}{n}\right) \, .
    \end{equation*}
    Observing that \smash{$1-8! \binom{n}{8}/n^8 = \Theta(1/n)$}, we are done.

\end{proof}

\subsection{Restricting the Tensor Value to the 4-Legged Spider}
\label{subsec:fourth-power-spider-comparison}

In this section, we show that the difference between \smash{$\langle \mT, \vx^{\otimes 4}\rangle $} (which can also be seen as the polynomial \smash{$R_4$}, see \Cref{def:r-t}) and its multilinear part \smash{$s_4$} is  essentially \smash{$m\E_{\vv,\vw} \langle \vv,\vw\rangle^4$}.

\fourthpowerspidercomparison*
\begin{proof}
    We write
    \begin{equation*}
        \langle \mT,\vx^{\otimes 4}\rangle = \sum_{s=1}^4 R_4^{(s)}(\vx) \quad \text{ where for each \smash{$s \in [4]$} we define } \,\,  R_4^{(s)}(\vx) \coloneqq \frac{1}{n^4} \sum_{i=1}^m\sum_{\substack{\uu \in [n]^4:\\|\{u_1,u_2,u_3,u_4\}|=s}} \vv_i[\uu]\vx[\uu] \, .
    \end{equation*}
    Note that
    \begin{equation*}
        R_4^{(4)}(\vx) = \frac{4! \binom{n}{4}}{n^4} s_4(\vx) \quad \text{ and } s_4(\vx) = \frac{1}{4!\binom{n}{4}} p_{\alpha_4}(\vx)  \, ,
    \end{equation*}
    where \smash{$\alpha_4$} is the \smash{$4$}-legged spider shape shown in \Cref{fig:r8-spider-shapes}.
    Additionally, we have
    \begin{align*}
        \{x_u^2=1 \, \,\,\forall u \in [n]\} \sststile{4}{\vx} \sum_{s=1}^3 R_4^{(s)}(\vx) & =  \,  m \cdot \frac{n+ \frac{1}{2}\binom{4}{2}n(n-1)}{n^4} + \frac{4+\binom{4}{2}(n-2)}{n^4} \cdot p_{\alpha_2}(\vx) \\
        & = m \cdot \frac{n(3n-2)}{n^4} + \frac{4+\binom{4}{2}(n-2)}{n^4} \cdot p_{\alpha_2}(\vx)\, ,
    \end{align*}
    where \smash{$\alpha_2$} is the shape shown in \Cref{fig:r8-spider-shapes}.
    By \Cref{thm:graph-matrix-norm}, with high probability we have \smash{$\|\mM_{\alpha_2}\| \le \tilde{O}(n+\sqrt{mn})$}, so again by \Cref{lem:kikuchi-lift-quadratic-form} and \Cref{fact:cert-quad-form} we have
    \begin{align*}
        \{x_u^2=1 \, \,\,\forall u \in [n]\} \sststile{2}{\vx} -\tilde{O}(n^2+n^{3/2}\sqrt{m}) \le p_{\alpha_2}(\vx) \le \tilde{O}(n^2+n^{3/2}\sqrt{m}) \, .
    \end{align*}
    In particular, for \smash{$m =\otil(n^3)$}, with high probability we have
    \begin{align*}
        \{x_u^2=1 \, \,\,\forall u \in [n]\} \sststile{4}{\vx} -\otil(1) \le  \sum_{s=1}^3 R_4^{(s)}(\vx) -  m \cdot \frac{n+ \frac{1}{2}\binom{4}{2}n(n-1)}{n^4}  \le \otil(1)\, .
    \end{align*}
    Recall that we have established earlier in the proof that
    \begin{equation*}
        \langle \mT, \vx^{\otimes 4}\rangle  - s_4(\vx) = \left(\frac{4! \binom{n}{4}}{n^4}-1\right) \frac{1}{4!\binom{n}{4}} p_{\alpha_4}(\vx) + \sum_{s=1}^3 R_4^{(s)}(\vx) \, .
    \end{equation*}
    By \Cref{thm:graph-matrix-norm}, with high probability we have \smash{$\|\mM_{\alpha_4}\| \le \tilde{O}(n^2+n\sqrt{m})$}, so again by \Cref{lem:kikuchi-lift-quadratic-form} and \Cref{fact:cert-quad-form} we have
    \begin{align*}
        \{x_u^2=1 \, \,\,\forall u \in [n]\} \sststile{4}{\vx} -\tilde{O}(n^4+n^{3}\sqrt{m}) \le p_{\alpha_4}(\vx) \le \tilde{O}(n^4+n^{3}\sqrt{m}) \, ,
    \end{align*}
    which for \smash{$m=\otil(n^3)$} gives
    \begin{align*}
        \{x_u^2=1 \, \,\,\forall u \in [n]\} \sststile{4}{\vx} -\tilde{O}(\sqrt{n}) \le \frac{1}{4!\binom{n}{4}}p_{\alpha_4}(\vx) \le \tilde{O}(\sqrt{n}) \, .
    \end{align*}
    To conclude, we have
    \begin{equation*}
        \{x_u^2=1 \, \,\,\forall u \in [n]\} \sststile{4}{\vx}
        \begin{cases}
            \langle \mT, \vx^{\otimes 4}\rangle-\left(s_4(\vx)+m \cdot \frac{n(3n-2)}{n^4}\right) &  \le \hphantom{-} \left(1-\frac{4! \binom{n}{4}}{n^4}\right) \tilde{O}(\sqrt{n}) + \otil(1) \\
            \langle \mT, \vx^{\otimes 4}\rangle-\left(s_4(\vx)+m \cdot \frac{n(3n-2)}{n^4}\right) & \ge -\left(1-\frac{4! \binom{n}{4}}{n^4}\right) \tilde{O}(\sqrt{n}) - \otil(1) \, .
        \end{cases}
    \end{equation*}
    Observing that \smash{$1-4! \binom{n}{4}/n^4 = \Theta(1/n)$}, we are done.
\end{proof}

%% file: odd_appendix.tex
\section{Remaining Bounds for the Third-Order Case}
\label{appendix:remaining-third-order-bounds}

\subsection{Bounding the \smash{$1$}-Collision Fourth-Order Noise Shape}\label{subsec:one-collision-noise-bound}

Recall the shape \smash{$\beta_1$} defined in \Cref{def:fourth-order-noise-shape-1}.
Our goal is to obtain the following certifiable bound on its graph polynomial \smash{$p_{\beta_1}$}.

\onecollisionbound*

The proof is analogous to the proof of \Cref{lem:bound-beta0}: we prove \Cref{lem:bound-beta1} by bounding the spectral norm of the Kikuchi lift of the shape \smash{$\beta_1$}.

\begin{lemma}
    \label{lem:kikuchi-beta1}
    Let \smash{$n,m$} be such that \smash{$m=\otil(n^2)$}, and let \smash{$\ell \ge 2$} be an integer such that \smash{$m =\otil(n^{3/2}\sqrt{\ell})$}, \smash{$ \ell =\tilde{O}(m/n)$}, and \smash{$ \ell =\otil(n)$}.
    For vectors \smash{$\vv_1, \dots, \vv_m$} sampled independently and uniformly from \smash{$\{\pm 1\}^n$}, let \smash{$\mK_{\beta_1,\ell}$} be the level-\smash{$\ell$} Kikuchi lift for the \smash{$1$}-collision fourth-order noise shape with random input (of the underlying graph matrix) given by \smash{$\vv_1, \dots, \vv_m$}.
    Then, with high probability one has
    \begin{equation*}
        \|\mK_{\beta_1,\ell}\| \le \tilde{O}\left(m n^{3/2} \ell^{3/2}\right) \, .
    \end{equation*}
\end{lemma}

\begin{remark}\label{rmk:beta1-kikuchi-lift}
    We can see that the basic lift \smash{$\mK_{\beta_1,2}$} is equivalent to the graph matrix \smash{$\mM_{\beta_1}$}.
    Inspecting the shape \smash{$\beta_1$} in \Cref{def:fourth-order-noise-shape-1}, we see that a minimum-weight vertex separator is given by the bottom-right circle vertex, or the bottom square vertex.
    Hence, \Cref{thm:graph-matrix-norm} gives a norm bound of \smash{$\tilde{O}(mn^{3/2}+\sqrt{m}n^{2})$}, which together with  \Cref{fact:cert-quad-form} and \Cref{lem:kikuchi-lift-quadratic-form} gives \smash{$p_{\beta_1}(\vx) \le \otil(n^5)$} only when \smash{$m =\otil(n^{3/2})$}, i.e. below the spectral threshold.
    One could also apply\footnote{The version of \Cref{thm:graph-matrix-norm} that we stated would actually give an exponential dependence on \smash{$\ell$}, but the original version in Corollary 8.6 of~\cite{amp21} gives the factor \smash{$\ell^6$}.} \Cref{thm:graph-matrix-norm} to the shape of the lifted matrix \smash{$\mK_{\beta_1,\ell}$}, illustrated in \Cref{fig:beta1-level-six}.
    However, this matrix has dimension \smash{$\binom{n}{\ell}$}, so the polylogarithmic factors from \Cref{thm:graph-matrix-norm} would only give the bound \smash{$p_{\beta_1}(\vx) \le \tilde{O}(m n^{7/2}+\sqrt{m}n^4) \ell^{O(1)}$}, which actually worsens as we increase \smash{$\ell$}.
\end{remark}

\begin{figure}[htbp]
    \centering
    \begin{tikzpicture}[font=\small, line width=0.7pt,
        vertex/.style={draw, fill=white, inner sep=0pt, minimum size=4mm},
        boundary/.style={draw=black!35, line width=0.8pt},
        identification/.style={draw=black!55, densely dashed, line width=0.6pt}]
        \foreach \side/\boundaryName in {-1/L,1/R} {
            \draw[boundary] (1.4*\side,-1.2) ellipse[x radius=0.48cm, y radius=2.4cm];
            \node[above] at (1.4*\side,1.2) {\diagramlabel{$\boundaryName_{\beta_1}\cup W$}};
        }
        \foreach \row/\height in {top/0.75,bottom/-0.75} {
            \node[vertex, rectangle] (\row) at (0,\height) {};
            \node[vertex, circle] (L-\row) at (-1.4,\height) {};
            \node[vertex, circle] (R-\row) at (1.4,\height) {};
        }
        \draw (top) -- (R-top);
        \draw (L-top) -- (bottom);
        \draw (L-bottom) -- (bottom) -- (R-bottom);
        \foreach \height in {-1.45,-2.02,-2.59,-3.16} {
            \node[vertex, circle, fill=black!5] (L-shared) at (-1.4,\height) {};
            \node[vertex, circle, fill=black!5] (R-shared) at (1.4,\height) {};
            \draw[identification] (L-shared) -- (R-shared);
        }
    \end{tikzpicture}
    \caption{The shape \smash{$\beta_1$} with four isolated circle vertices \smash{$W$} added to both boundaries (\smash{$\ell=6$}). Each dashed line identifies the two drawings of one vertex of \smash{$W$}.}
    \label{fig:beta1-level-six}
\end{figure}

It is easy to see how the norm bound on \smash{$\mK_{\beta_1,\ell}$} from \Cref{lem:kikuchi-beta1} gives \Cref{lem:bound-beta1}.

\begin{proof}[Proof of \Cref{lem:bound-beta1}]
    We consider two cases depending on the regime of \smash{$m$}.
    If \smash{$m \le n^{1.1}$}, we define the Kikuchi level as \smash{$\ell^*=2$}, and we can bound the spectral norm of \smash{$\mK_{\beta_1,\ell^*} = \mM_{\beta_1}$} using \Cref{thm:graph-matrix-norm}, which gives \smash{$\|\mK_{\beta_1,\ell^*}\| \le \tilde{O}(mn^{3/2}+\sqrt{m}n^{2})$} with high probability.
    If \smash{$m > n^{1.1}$}, we define the Kikuchi level as \smash{$\ell^*= \max\{2,\lceil m^2/n^3 \cdot \log^C n \rceil\}$} for a large enough constant \smash{$C>0$}.
    By the assumptions on \smash{$n,m,\ell$}, there are choices for \smash{$C$} such that \smash{$\ell^* \le \ell$}, \smash{$m =\otil(n^{3/2}\sqrt{\ell^*})$}, \smash{$ \ell^* =\tilde{O}(m/n)$}, \smash{$ \ell^* =\otil(n)$}.
    We then invoke \Cref{lem:kikuchi-beta1} with \smash{$\ell^*$}, which guarantees \smash{$\|\mK_{\beta_1,\ell^*}\| \le \tilde{O}(m n^{3/2} {\ell^*}^{3/2})$} with high probability.

    In both cases, we apply \Cref{lem:kikuchi-lift-quadratic-form} to express \smash{$p_{\beta_1}(\vx)$} as a scalar multiple of the quadratic form of \smash{$\mK_{\beta_1,\ell^*}$}, then apply \Cref{fact:cert-quad-form} to obtain a sum-of-squares upper bound on this quadratic form from the spectral norm:
    \begin{align*}
        \{x_u^2=1 \, \,\,\forall u \in [n]\} \sststile{2\ell}{\vx} p_{\beta_1}(\vx) & = \frac{\binom{n}{\ell^*}}{\binom{n-4}{\ell^*-2}} \langle \vx^{\circledcirc \ell^*}, \, \mK_{\beta_1,\ell^*} \, \vx^{\circledcirc \ell^*} \rangle \\
        & = \frac{1}{\ell^*(\ell^*-1)} \cdot \frac{n(n-1)(n-2)(n-3)}{(n-\ell^*)(n-\ell^*-1)}  \langle \vx^{\circledcirc \ell^*}, \, \mK_{\beta_1,\ell^*} \, \vx^{\circledcirc \ell^*} \rangle \\
        & \le \frac{n^2}{{\ell^*}^2} \cdot \tilde{O}\left(mn^{3/2}{\ell^*}^{3/2}+\sqrt{m}n^{2}\right) \left\| \vx^{\circledcirc \ell^*} \right\|_{L_2}^2 \, .
    \end{align*}
    Since \smash{$\vx^{\circledcirc \ell^*}$} has \smash{$L_2$}-norm \smash{$1$}, we get the bound \smash{$\tilde{O}(mn^{7/2}/\sqrt{\ell^*}) + \tilde{O}(n^{9/2})$}, and recalling \smash{$m =\otil(n^{3/2}\sqrt{\ell^*})$} lets us conclude the proof.
\end{proof}

We next introduce the setup that we use to prove \Cref{lem:kikuchi-beta1}.

\subsubsection{Bounding Kikuchi \smash{$\beta_1$}-Walks via Cost Assignments}
\label{subsubsec:beta1-walk-cost-assignments}

We bound the spectral norm of level-\smash{$\ell$} Kikuchi matrices through the trace \smash{$\E \tr((\mK_{\beta_1,\ell}\mK_{\beta_1,\ell}^\top)^{q})$} for an appropriate \smash{$q$}, as done in~\cite{kpx24,kx26}.
We do this by analyzing trace walks with shape \smash{$\beta_1$} (see \Cref{def:fourth-order-noise-shape-1} for the definition of this shape).

\begin{definition}[Closed \smash{$\beta_1$}-walk]
    \label{def:closed-beta1-walk}
    Let \smash{$\beta_1$} be the \smash{$1$}-collision fourth-order noise shape.
    A closed length-\smash{$t$} \smash{$\beta_1$}-walk \smash{$\omega$} consists of a sequence of boundaries \smash{$U_0,\dots,U_{t-1},U_t=U_0 \in \binom{[n]}{\ell}$}, indices \smash{$i_{t'},j_{t'} \in [m]$} and \smash{$u_{t'},v_{t'} \in U_{t'}\triangle U_{t'-1}$} subject to the following conditions for each \smash{$t' \in [t]$}: \smash{$|U_{t'-1} \triangle U_{t'}| =4$}, \smash{$i_{t'} \ne j_{t'}$}, \smash{$u_{t'} \in U_{t'-1}\setminus U_{t'}$} and \smash{$v_{t'} \in U_{t'}\setminus U_{t'-1}$} if \smash{$t'$} is odd, and \smash{$u_{t'} \in U_{t'}\setminus U_{t'-1}$} and \smash{$v_{t'} \in U_{t'-1}\setminus U_{t'}$} if \smash{$t'$} is even.
    The active vertices of the \smash{$t'$}-th step are \smash{$i_{t'},j_{t'}$} and those in \smash{$U_{t'-1} \triangle U_{t'}$}.
    The edges of the \smash{$t'$}-th step are the pairs \smash{$(j_{t'},u) \in [m] \times [n]$} with \smash{$u \in (U_{t'}\triangle U_{t'-1}) \setminus \{v_{t'}\}$} and the pair \smash{$(i_{t'},v_{t'}) \in [m] \times [n]$}.
    The multiset of edges of \smash{$\omega$}, denoted \smash{$E(\omega)$}, contains the edges of all the steps, with multiplicities.
    We denote the sub-walk consisting of the first \smash{$t'-1$} steps as \smash{$\omega_{<t'}$}.
\end{definition}

Again, the only walks contributing to the expected trace are those where every edge has even multiplicity.

\begin{definition}[Even \smash{$\beta_1$}-walk]
    \label{def:even-beta1-walk}
    A closed \smash{$\beta_1$}-walk \smash{$\omega$} is even if every edge in \smash{$E(\omega)$} has even multiplicity.
\end{definition}

We assign a status from \smash{$\{\Fstatus, \Lstatus, \Mstatus\}$} to each vertex and edge appearing in an even trace walk.

\begin{definition}[Appearance status]
    \label{def:beta1-appearance-status}
    Let \smash{$\omega$} be an even closed length-\smash{$t$} \smash{$\beta_1$}-walk, and let \smash{$t' \in [t]$} be a step.
    The appearance status of the active vertices and edges of the \smash{$t'$}-th step is a label from \smash{$\{\Fstatus, \Lstatus, \Mstatus\}$}, depending on whether that vertex or edge appears in a prior step in the walk (if not, then it is its first appearance), or in a future step (if not, then it is its last appearance), or in both (it is making a middle appearance).
    The status information of each step also records the parity bit indicating whether \smash{$t'$} is even or odd, and also one integer in \smash{$\{0,\dots,\lceil \log(6t) \rceil\}$} for each active vertex in the step.
    Such integers specify the logarithmic bucket\footnote{The logarithmic bucket of the degree of a vertex \smash{$x$} in \smash{$\omega$} is the integer  \smash{$\lceil \log( \deg_\omega(x)+1) \rceil$} where \smash{$\deg_\omega(x)$} is the number of distinct edges (without multiplicity) incident on \smash{$x$} in \smash{$E(\omega)$}.} of the degree of the active vertices\footnote{Technically, the vertices in \smash{$U_0=U_t$} are handled slightly differently: they are always labeled \smash{$\Mstatus$}, and the status information should also record the logarithmic bucket of their degrees.}.
\end{definition}

We will use the fact that each walk can be encoded in either the forward or backward direction.
In particular, we will consider the reverse appearance status of a step.

\begin{definition}[Reverse appearance status]
    Let \smash{$\sigma$} be the appearance status for a step in an even closed \smash{$\beta_1$}-walk.
    We define the reverse appearance status \smash{$\rev(\sigma)$} to be the appearance status obtained by swapping the status of vertices in \smash{$L_{\beta_1}$} and \smash{$R_{\beta_1}$}, changing every \smash{$\Fstatus$} to \smash{$\Lstatus$} and vice versa, and flipping the bit determining whether the step is even or odd.
\end{definition}

We want to bound the trace by bounding the number of extensions of a length-\smash{$t$} walk to a length-\smash{$(t+1)$} walk.
This is captured by the definition of a cost assignment function.

\begin{definition}[Cost assignment function]
    \label{def:beta1-cost-assignment}
    Let \smash{$q$} be a positive integer.
    A cost assignment function \smash{$B_{\beta_1,q}(\cdot)$} maps an appearance status \smash{$\sigma$} for a step in an even closed length-\smash{$2q$} \smash{$\beta_1$}-walk to an upper bound on the number of choices for a step with appearance status \smash{$\sigma$} (which includes appearances and logarithmic degree buckets) in such a walk.
    More specifically, for any even closed length-\smash{$2q$} \smash{$\beta_1$}-walk \smash{$\omega$} and any \smash{$t \in [2q]$}, the value \smash{$B_{\beta_1,q}(\sigma)$} is an upper bound on the number of realizations for the active vertices and edges at the \smash{$t$}-th step such that concatenating \smash{$\omega_{<t}$} with such a realization can be extended to an even closed length-\smash{$2q$} \smash{$\beta_1$}-walk  (consistent with the status information -- appearances and degree buckets -- of the first \smash{$t$} steps of \smash{$\omega$}).
    We sometimes drop the subscript \smash{$\beta_1$} in \smash{$B_{\beta_1,q}(\cdot)$} for compactness.
\end{definition}

The next lemma guarantees the existence of an appropriate cost function \smash{$B_{\beta_1,q}(\cdot)$}.

\begin{restatable}{lemma}{costassignbetaone}
    \label{lem:cost-assignment-beta1}
    Let \smash{$n,m$} be such that \smash{$m=\otil(n^2)$}, let \smash{$\ell \ge 2$} be an integer such that \smash{$m =\otil(n^{3/2}\sqrt{\ell})$}, \smash{$ \ell =\tilde{O}(m/n)$}, and \smash{$ \ell =\otil(n)$}, and let \smash{$q$} be a positive integer such that \smash{$q = \tilde{O}(\ell)$} and \smash{$q \ge \ell$}.
    Then, there exists a valid cost assignment function \smash{$B_{\beta_1,q}(\cdot)$} such that, for any step appearance status \smash{$\sigma$} one has
    \begin{equation*}
        B_{\beta_1,q}(\sigma)B_{\beta_1,q}(\rev(\sigma)) \leq \smash{\tilde{O}(m^{2}n^{3}q^{3})} \, .
    \end{equation*}
\end{restatable}

\begin{proof}
    \Cref{fig:beta1-components} highlights that \smash{$\beta_1$} consists of two connected components.
    Since the components are separated, there is no flow of information between the two components, meaning that the best bound we can get is a product bound.

    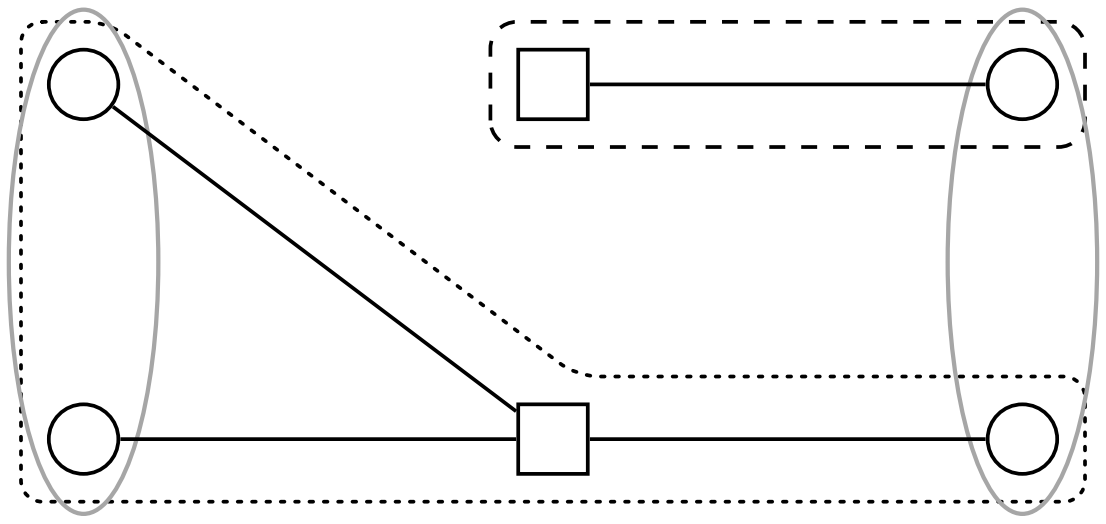
\begin{figure}[ht]
        \centering
        \begin{tikzpicture}[scale=1.15, transform shape, font=\small, line width=0.7pt,
            vertex/.style={draw, fill=none, inner sep=0pt, minimum size=4mm},
            boundary/.style={draw=black!35, line width=0.8pt}]
            \draw[dashed, rounded corners=5pt] (-0.36,0.66) rectangle (3.06,1.38);
            \draw[dotted, line cap=round, rounded corners=4pt]
                (-3.06,1.38) -- (-2.56,1.38) -- (0.14,-0.66) -- (3.06,-0.66)
                -- (3.06,-1.38) -- (-3.06,-1.38) -- cycle;
            \foreach \side/\xpos in {L/-2.7,R/2.7} {
                \draw[boundary] (\xpos,0) ellipse[x radius=0.43cm, y radius=1.45cm];
                \node[vertex, circle] (\side-top) at (\xpos,1.02) {};
                \node[vertex, circle] (\side-bottom) at (\xpos,-1.02) {};
            }
            \node[vertex, rectangle] (top) at (0,1.02) {};
            \node[vertex, rectangle] (bottom) at (0,-1.02) {};
            \draw (top) -- (R-top);
            \draw (L-top) -- (bottom);
            \draw (L-bottom) -- (bottom) -- (R-bottom);
        \end{tikzpicture}
        \caption{The dashed area highlights the top-right component of \smash{$\beta_1$}, and the dotted area highlights the bottom-left component.}
        \label{fig:beta1-components}
    \end{figure}

    Thus, we give a cost assignment function for \smash{$\beta_1$} by separately bounding the costs of identifying the top-right and bottom-left components and multiplying the costs.
    More formally, for any  \smash{$B_{\beta_1,q}(\cdot)$} and any step appearance status information \smash{$\sigma$}, we denote by \smash{$B^{\BL}_{\beta_1,q}(\sigma)$} and \smash{$B^{\TR}_{\beta_1,q}(\sigma)$} the costs assigned by \smash{$B_{\beta_1,q}(\cdot)$} for identifying the bottom-left and top-right components respectively.
    We prove the following claims.

    \begin{restatable*}{claim}{betaonetoprightcost}\label{claim:beta1-top-right-cost}
        There exists a valid cost-assignment function \smash{$B_{\beta_1,q}(\cdot)$} such that for any step appearance status information \smash{$\sigma$} one has \smash{$B^{\TR}_{\beta_1,q}(\sigma) B^{\TR}_{\beta_1,q}(\rev(\sigma)) = O(mnq)$}.
    \end{restatable*}

    \begin{restatable*}{claim}{betaonebottomleftcost}\label{claim:beta1-bottom-left-cost}
        There exists a valid cost-assignment function \smash{$B_{\beta_1,q}(\cdot)$} such that for any step appearance status information \smash{$\sigma$} one has $\smash{B^{\BL}_{\beta_1,q}(\sigma) B^{\BL}_{\beta_1,q}(\rev(\sigma)) =\tilde{O}(mn^{2}\ell^{2})}$.
    \end{restatable*}

    We defer the proofs of \Cref{claim:beta1-top-right-cost} and \Cref{claim:beta1-bottom-left-cost} to \Cref{subsubsec:beta1-top-right-cost} and \Cref{subsubsec:beta1-bottom-left-cost} respectively.

    Assuming these intermediate claims we can conclude the proof.
    We define our final cost assignment function \smash{$B_{2q}(\sigma)$} as \smash{$B^{\TR}_{\beta_1,q}(\sigma)B^{\BL}_{\beta_1,q}(\sigma)$}, which gives a valid cost assignment function as per \Cref{def:beta1-cost-assignment}.
    The claimed bound then follows.

\end{proof}

Finally, we can conclude the proof of \Cref{lem:kikuchi-beta1} similarly to \Cref{lem:kikuchi-beta0}.

\begin{proof}[Proof of \Cref{lem:kikuchi-beta1}]
    The argument proceeds exactly in the same way as for proving \Cref{lem:kikuchi-beta0}, with the only difference that now we consider the trace of \smash{$(\mK_{\beta_1,\ell}\mK_{\beta_1,\ell}^\top)^{q}$} since \smash{$\beta_1$} is not symmetric.
    This difference is captured by the definition of a \smash{$\beta_1$}-walk (see \Cref{def:closed-beta1-walk}).
    For a starting boundary \smash{$U_0\in\binom{[n]}{\ell}$} we define \smash{$\cR_{2q}(U_0)$} to be the set of closed length-\smash{$2q$} \smash{$\beta_1$}-walks starting at \smash{$U_0$}.
    Then
    \begin{align*}
        \E\tr\left(\bigl(\mK_{\beta_1,\ell}\mK_{\beta_1,\ell}^\top\bigr)^{q}\right)
        & = \sum_{U_0 \in\binom{[n]}{\ell}} \sum_{\omega \in \cR_{2q}(U_0)} \E \left[\prod_{(i,u) \in E(\omega)} \vv_i[u] \right] \, .
    \end{align*}
    The proof can then be completed by repeating the same steps as for \Cref{lem:kikuchi-beta0} by using the \smash{$\beta_1$} version of the same objects.
\end{proof}

In the next sections we describe our cost assignment schemes, proving \Cref{claim:beta1-top-right-cost} and \Cref{claim:beta1-bottom-left-cost}.
We remark that our tables are written in terms of odd forward steps and their corresponding even backward steps.
Nevertheless, the same bounds apply for even forward steps and their corresponding odd backward steps by exchanging the forward and backward costs stated in our cost assignment tables.

\subsubsection{Bounding the Top-Right Cost}\label{subsubsec:beta1-top-right-cost}

In this section, we bound the cost for identifying the top-right component.
In particular, we prove the following.

\betaonetoprightcost

\begin{mdframed}[
    linewidth=0.5pt,
    innerleftmargin=12pt,
    innerrightmargin=12pt,
    innertopmargin=12pt,
    innerbottommargin=10pt,
    skipabove=10pt,
    skipbelow=10pt
]

    \noindent\textbf{Assignment scheme for the top-right component.}
    \vspace{0.6em}

    \noindent\textbf{When it is first.}
    \begin{enumerate}[
        leftmargin=2em,
        topsep=0.4em,
        itemsep=0.25em,
        parsep=0pt,
        partopsep=0pt
    ]
        \item If both the square and the circle are new, assign it a cost of \smash{$O(mn)$} in the forward pass.
            In the backward pass, assign it a cost of \smash{$O(q)$}.
        \item If the square is new and the circle is middle, assign it a cost of \smash{$O(mq)$} in the forward pass, and a cost of \smash{$O(q)$} in the backward pass.
        \item If the square is middle and the circle is new, assign it a cost of \smash{$O(qn)$} in the forward pass and \smash{$O(q)$} in the backward pass.
        \item If the square is middle and the circle is middle, we assign a cost of \smash{$O(q^{2})$} in the forward pass and \smash{$O(q)$} in the backward pass.
    \end{enumerate}

    \vspace{0.3em}

    \noindent\textbf{When it appears last.}
    \begin{enumerate}[
        leftmargin=2em,
        topsep=0.4em,
        itemsep=0.25em,
        parsep=0pt,
        partopsep=0pt
    ]
        \item If the square is appearing for the last time and the circle is appearing for the last time, then we assign it a cost of \smash{$O(q)$} in the forward pass and \smash{$O(m\ell)$} in the backward pass.
        \item If the square is appearing for the last time and the circle is in middle appearance, then we assign it a cost of \smash{$O(q)$} in the forward pass and \smash{$O(\ell m)$} in the backward pass.
        \item If both the square and circle are middle, then we assign it a cost of \smash{$O(q)$} in the forward pass and a cost of \smash{$O(q^{2})$} in the backward pass.
        \item If the square is middle and the circle is last, then we assign it a cost of \smash{$O(q)$} in the forward pass and \smash{$O(q^{2})$} in the backward pass.
    \end{enumerate}

\end{mdframed}

Note that if the edge is in its first appearance, then neither the circle nor the square can be in its last appearance.
Likewise, if the edge is in its last appearance, then neither the circle nor the square can be in its first appearance.
This is because every edge must appear an even number of times.
Now we argue the correctness of the cost-assignment scheme described above.

\begin{proof}[Proof of \Cref{claim:beta1-top-right-cost}]
    We first bound the cost of the assignment scheme.
    When the edge is in its first appearance, the maximum cost is \smash{$O(mnq)$}, which occurs when both the circle and square vertices are new.
    In the remaining cases, the costs are \smash{$O(mq^{2})$}, \smash{$O(nq^{2})$}, and \smash{$O(q^{3})$}, all of which are dominated by \smash{$\tilde{O}(mnq)$} since \smash{$q =\tilde{O}(\ell)=\tilde{O}(n)$} and \smash{$q =\tilde{O}(\ell)=\tilde{O}(m/n)$}.
    When the edge is in its final appearance, the maximum cost is \smash{$O(mq^{2})$}, which occurs when both the square and circle vertices are in their final appearance, or when the square is in its final appearance and the circle is in middle appearance.
    In the remaining cases, the cost is \smash{$O(q^{3})$}, which is dominated by \smash{$O(mq^{2})$} for the same reason as above.

    We now show that this is a valid cost-assignment scheme.
    Since the edge is in its first appearance in the forward pass, it is in its last appearance in the backward pass.
    Thus, it has appeared before in the backward pass and can be identified at a cost of \smash{$O(q)$} in all cases.
    It remains to bound the cost in the forward pass.
    If both the circle and the square are new, there are at most \smash{$n$} possibilities for the circle and \smash{$m$} possibilities for the square.
    If the square is new and the circle is in middle appearance, there are at most \smash{$m$} possibilities for the square and \smash{$O(q)$} possibilities for the circle, giving a cost of \smash{$O(mq)$}.
    Similarly, if the square is in middle appearance and the circle is new, there are at most \smash{$O(q)$} possibilities for the square and \smash{$O(n)$} possibilities for the circle.
    Finally, if both are in middle appearance, there are at most \smash{$O(q)$} possibilities for each, giving a cost of \smash{$O(q^{2})$}.

    When the edge is in its last appearance, it can always be identified with a cost of \smash{$O(q)$} in the forward pass as it has appeared before.
    In the backward pass, if the square is last, there are still only \smash{$\ell \leq q$} possibilities to select the circle vertex irrespective of whether it appears last or middle, but there are \smash{$m$} possibilities to select the square vertex as it is new in the backward pass.
    If the square is middle, irrespective of whether the circle is last or middle, they can be identified with \smash{$O(q)$} possibilities each giving a cost of \smash{$O(q^{2})$} (as there are again only \smash{$\ell \leq q$} possibilities to select the circle).

    Finally, if the edge is middle, we can assign a cost of \smash{$O(q)$} in both directions, giving a total of \smash{$O(q^{2})$}, which is upper-bounded by the other costs.
\end{proof}

\subsubsection{Bounding the Bottom-Left Cost}\label{subsubsec:beta1-bottom-left-cost}

In this section, we bound the cost for identifying the bottom component.
In particular, we prove the following.

\betaonebottomleftcost

The analysis considers two cases separately: the case where the middle square vertex is in first or last appearance, and the case where the middle square vertex is in middle appearance.
Then, we combine the bounds in both cases to prove \Cref{claim:beta1-bottom-left-cost}.
We begin with the first case.

\smallskip
\noindent
\textbf{The middle square is in first or last appearance.} Below we give the cost assignment scheme for shape \smash{$\beta_1$} in this case.

\begin{mdframed}[
    linewidth=0.5pt,
    innerleftmargin=12pt,
    innerrightmargin=12pt,
    innertopmargin=12pt,
    innerbottommargin=10pt,
    skipabove=10pt,
    skipbelow=10pt
]

    \noindent\textbf{Assignment scheme for the bottom-left component.}
    \vspace{0.6em}

    \noindent\textbf{When it is first.}
    \begin{enumerate}[
        leftmargin=2em,
        topsep=0.4em,
        itemsep=0.25em,
        parsep=0pt,
        partopsep=0pt
    ]
        \item In this case, assign a cost of \smash{$O(mnq^{2})$} in the forward pass and \smash{$O(q)$} in the backward pass.
    \end{enumerate}

    \vspace{0.3em}

    \noindent\textbf{When it is last.}
    \begin{enumerate}[
        leftmargin=2em,
        topsep=0.4em,
        itemsep=0.25em,
        parsep=0pt,
        partopsep=0pt
    ]
        \item In this case, assign a cost of \smash{$O(q)$} in the forward pass and \smash{$O(mn^{2}q)$} in the backward pass.
    \end{enumerate}

\end{mdframed}

We are ready to prove the correctness of our cost-assignment scheme.
\begin{claim}\label{claim:beta1-bottom-left-first-or-last-square}
    The total cost for identifying the bottom-left component when the square vertex is in its first or last appearance is bounded by \smash{$O(mn^{2}q^{2})$}.
\end{claim}

\begin{proof}
    First, we bound the cost of our assignment scheme.
    When the middle square is in its first appearance, the cost is at most \smash{$O(mnq^{3})$}, while when it is in its last appearance, the cost is at most \smash{$O(mn^{2}q^{2})$}.
    The former is dominated by the latter since \smash{$q \leq n/\poly\log n$}.

    To argue correctness, suppose that the middle square is in its first appearance in the forward pass.
    We can identify the middle square at a cost of \smash{$O(m)$} and the right circle vertex with at most \smash{$O(n)$} possibilities.
    There are also at most \smash{$\ell^{2} \leq q^{2}$} possibilities for identifying the two circle vertices on the left.
    Since the middle square is in its first appearance in the forward pass, it is in its last appearance in the backward pass.
    Thus, identifying the bottom-right edge at a cost of \smash{$O(q)$} fixes the middle square and the right circle vertex, which in turn fixes the edges incident to the two left circle vertices.

    If the square is in its last appearance, then every edge incident to it is also in its last appearance.
    We can identify the right edge at a cost of \smash{$O(q)$}, which fixes the square and all edges incident to it.
    In the backward pass, the square is in its first appearance, so we can identify it at a cost of \smash{$O(m)$}.
    We can then identify the two circle vertices on the left at a cost of \smash{$O(n^{2})$}, while there are still at most \smash{$\ell \leq q$} possibilities for choosing the circle vertex on the right.
\end{proof}

Now, we analyze the other case.

\smallskip
\noindent
\textbf{The square is in middle appearance.} Below we give the cost assignment scheme for shape \smash{$\beta_1$} in this case.
We analyze the left edges and the right edge separately, and then bound the total cost by the product of the largest costs from the two analyses.

\begin{mdframed}[
    linewidth=0.5pt,
    innerleftmargin=12pt,
    innerrightmargin=12pt,
    innertopmargin=12pt,
    innerbottommargin=10pt,
    skipabove=10pt,
    skipbelow=10pt
]

    \noindent\textbf{Assignment scheme for left edges of the bottom-left component.}
    \vspace{0.6em}

    \noindent\textbf{}
    \begin{enumerate}[
        leftmargin=2em,
        topsep=0.4em,
        itemsep=0.25em,
        parsep=0pt,
        partopsep=0pt
    ]
        \item If the edge is in middle appearance, assign a cost of \smash{$O(q)$} in both directions.
        \item If the edge is in its first appearance, assign a cost of \smash{$O(\ell(q/d_{\square})\log q)$} in the forward pass, and \smash{$O(d_{\square})$} in the backward pass.
        \item If the edge is in its last appearance, assign a cost of \smash{$O(q)$} in the forward pass and \smash{$O(n)$} in the backward pass.
    \end{enumerate}
\end{mdframed}

\begin{claim}\label{claim:beta1-bottom-left-left-edge-cost}
    The total cost for identifying the left edges in the bottom-left component is bounded by \smash{$O(nq)$} for each of the two edges.
\end{claim}

\begin{proof}
    First, we give a bound on the cost.
    The maximum is achieved when the edge is in its last appearance.
    In the other two cases, the cost is upper-bounded by \smash{$\tilde{O}(q^{2})$}.

    To argue the validity of the cost assignment, suppose first that the edge is in middle appearance.
    Then it can be identified at a cost of \smash{$O(q)$} in both directions.
    If the edge is in its first appearance, there are \smash{$O(\ell)$} possibilities for choosing the circle vertex inside the left Kikuchi boundary.
    Since the square is in middle appearance, there are \smash{$O(\log q)$} buckets in which it can lie, with at most \smash{$O(q/d_{\square})$} vertices in each bucket.
    Finally, if the edge is in its last appearance, then it has appeared before in the forward pass, so there are \smash{$O(q)$} possibilities for identifying it.
    In the backward pass, the left circle can be identified with \smash{$O(n)$} possibilities.

\end{proof}

Now, we give our cost assignment scheme for the right edge.
\begin{mdframed}[
    linewidth=0.5pt,
    innerleftmargin=12pt,
    innerrightmargin=12pt,
    innertopmargin=12pt,
    innerbottommargin=10pt,
    skipabove=10pt,
    skipbelow=10pt
]

    \noindent\textbf{Assignment scheme for right edge of the bottom-left component.}
    \vspace{0.6em}

    \noindent\textbf{When the right circle is middle.}
    \begin{enumerate}[
        leftmargin=2em,
        topsep=0.4em,
        itemsep=0.25em,
        parsep=0pt,
        partopsep=0pt
    ]
        \item If the edge is appearing for the first time, we assign a cost of \smash{$O((q/d_{\circ})\log q)$} in the forward pass and \smash{$O(\ell d_{\circ})$} in the backward pass.
        \item If the edge is appearing for the last time, we assign a cost of \smash{$O(d_{\square})$} in the forward pass, and \smash{$O(\ell (q/d_{\square})\log q)$} in the backward pass.
        \item If the edge is middle, we assign a cost of \smash{$O(q)$} in both directions.
    \end{enumerate}

    \noindent\textbf{When the right circle is not middle.}
    \begin{enumerate}[
        leftmargin=2em,
        topsep=0.4em,
        itemsep=0.25em,
        parsep=0pt,
        partopsep=0pt
    ]
        \item When the right circle is appearing for the first time, we assign a cost of \smash{$O(n)$} in the forward direction and \smash{$O(q)$} in the backward direction.
        \item When the right circle is appearing for the last time, we pay a cost of \smash{$O(d_{\square})$} in the forward direction, and a cost of \smash{$O(\ell (q/d_{\square})\log q)$} in the backward direction.
    \end{enumerate}
\end{mdframed}

We are now ready to prove the correctness of our assignment scheme.

\begin{claim}\label{claim:beta1-bottom-left-right-edge-cost}
    The total cost for identifying the right edge in the bottom-left component is bounded by \smash{$O(nq)$}.
\end{claim}

\begin{proof}
    We first bound the cost.
    If the right circle is middle, then the cost in all of the cases can be bounded by \smash{$\tilde{O}(q^{2})$}.
    If the right circle is not middle, the maximum cost is \smash{$O(nq)$}, which is achieved when the right circle is appearing for the first time.

    We now argue the validity of our cost assignment.
    Suppose first that the right circle is in middle appearance and the edge is in its first appearance.
    We can identify the bucket containing the right circle with \smash{$O(\log q)$} possibilities, and there are at most \smash{$O(q/d_{\circ})$} vertices in that bucket.
    Since the edge is in its first appearance in the forward pass, it is in its last appearance in the backward pass and has therefore appeared before.
    We can then choose one of the \smash{$\ell$} possible circle vertices and one of its incident edges with \smash{$d_{\circ}$} possibilities.
    If the edge is in its last appearance in the forward pass, then it has appeared before and can be identified with \smash{$O(d_{\square})$} possibilities.
    In the backward pass, we can again identify the circle in the right Kikuchi boundary with \smash{$O(\ell)$} possibilities.
    Since the square is in middle appearance, we can identify its bucket with \smash{$O(\log q)$} possibilities, and there are at most \smash{$O(q/d_{\square})$} vertices in that bucket.
    Finally, if the edge is in middle appearance, then it can be identified with \smash{$O(q)$} possibilities in both directions.

    If the right circle is not in middle appearance and is instead in its first appearance, then there are at most \smash{$O(n)$} possibilities for identifying it.
    Since the right circle is in its first appearance in the forward pass, it is in its last appearance in the backward pass.
    Thus, identifying the right circle with \smash{$O(\ell)$} possibilities in the backward pass also fixes the edge and identifies the square.
    Finally, if the right circle is in its last appearance in the forward pass, then every edge incident to it is also in its last appearance and must have appeared before.
    We can therefore identify the edge with \smash{$O(d_{\square})$} possibilities.
    In the backward pass, there are still at most \smash{$O(\ell)$} possibilities for identifying the right circle.
    Since the square is in middle appearance, we can identify its bucket with \smash{$O(\log q)$} possibilities, and there are at most \smash{$O(q/d_{\square})$} vertices in that bucket.
\end{proof}

Finally, we can conclude the analysis for the bottom-left cost.

\begin{proof}[Proof of \Cref{claim:beta1-bottom-left-cost}]
    We bound the cost for identifying the bottom-left component by bounding the maximum over the cases that we considered.
    If the square is in first or last appearance, the cost is $\smash{\tilde{O}(mn^{2}\ell^{2})}$ by \Cref{claim:beta1-bottom-left-first-or-last-square}.
    Otherwise, by \Cref{claim:beta1-bottom-left-left-edge-cost} and \Cref{claim:beta1-bottom-left-right-edge-cost}, the cost for selecting each edge is \smash{$O(nq)$}, which gives a total cost of \smash{$O(n^{3}q^{3})$}.
    Since we assume \smash{$\ell = \tilde{O}(m/n)$}, we conclude that \smash{$O(n^{3}q^{3})$} is at most $\smash{\tilde{O}(mn^{2}\ell^{2})}$.
\end{proof}

\subsection{Bounding the Low-Degree Part of the Fourth-Order Noise}\label{subsec:low-degree-fourth-order-noise}

In this section, we prove bounds on \smash{$h_{<4}(\vx)$}, as defined in \Cref{def:h-less-4}.
In particular, we prove the following.

\lowdegreepartbound*

\begin{proof}
    Recall that
    \begin{equation*}
        h_{<4}(\vx) = \frac{1}{n^4}\sum_{\substack{u_1,u_2,u_3,u_4 \in [n]:\\ |\{u_1,u_2,u_3,u_4\}| <4}}
            \sum_{\substack{i,j\in[m]:\\ i\neq j}}
            \langle \vv_{i},\vv_{j}\rangle \cdot
            \vv_{i}[(u_1,u_2)]\vv_{j}[(u_3,u_4)] \, \vx[(u_1,u_2,u_3,u_4)] \, .
    \end{equation*}
    Therefore, it suffices to bound
    \begin{equation*}
        q(\vx) \coloneqq \sum_{\substack{u_1,u_2,u_3,u_4 \in [n]:\\ |\{u_1,u_2,u_3,u_4\}| <4}}
            \sum_{\substack{i,j\in[m]:\\ i\neq j}}\sum_{u \in [n]}
            \vv_{i}[u]\vv_{j}[u] \cdot
            \vv_{i}[(u_1,u_2)]\vv_{j}[(u_3,u_4)] \, \vx[(u_1,u_2,u_3,u_4)]
    \end{equation*}
    by \smash{$\otil(n^5)$}.
    To do this, we separate the terms depending on how many collisions (or distinct vertices) there are among \smash{$u_1,u_2,u_3,u_4$}.
    \begin{itemize}
        \item \textit{All indices collide.} These terms can be written as
            \begin{equation*}
                \sum_{\substack{u \in [n]}}
                    \sum_{\substack{i,j\in[m]:\\ i\neq j}}\sum_{w \in [n]}
                    \vv_{i}[w]\vv_{j}[w] \cdot
                    \vv_{i}[u]^2\vv_{j}[u]^2 \, x_u^4 \, .
            \end{equation*}
            Then
            \begin{equation*}
                \{x_u^2=1 \, \,\,\forall u \in [n]\} \sststile{4}{\vx} \sum_{\substack{u \in [n]}}
                \sum_{\substack{i,j\in[m]:\\ i\neq j}}\sum_{w \in [n]}
                \vv_{i}[w]\vv_{j}[w] \cdot
                \vv_{i}[u]^2\vv_{j}[u]^2 \, x_u^4 = n\sum_{\substack{i,j\in[m]:\\ i\neq j}}\sum_{w \in [n]}
                \vv_{i}[w]\vv_{j}[w] \, ,
            \end{equation*}
            which means we only need to bound a scalar.
            For a fixed \smash{$i \in [m]$}, Bernstein's inequality (see \Cref{fact:bernstein}) gives that \smash{$\sum_{\substack{j\in[m] \setminus \{i\}}}\sum_{w \in [n]} \vv_{i}[w]\vv_{j}[w]$} is bounded by \smash{$O(\sqrt{mn \log n})$} in absolute value with high probability.
            A triangle inequality over \smash{$i \in [m]$} and a union bound give an absolute value bound of \smash{$O(m^{3/2}n^{3/2}\sqrt{\log n})$} on \smash{$n\sum_{i\neq j}\sum_{w \in [n]} \vv_{i}[w]\vv_{j}[w]$} with high probability.
            Hence, with high probability we have a certifiable bound on this contribution of \smash{$\otil(n^5)$} when \smash{$m =\otil(n^2)$}.

        \item \textit{Two distinct indices.} There are three main cases to consider.
            The first case is when the two indices coming from the same inner product collide, namely \smash{$u_{1}=u_{2}$} and \smash{$u_{3}=u_{4}$}, with these two values distinct.
            The second case is when indices coming from different inner products collide, for example \smash{$u_{1}=u_{3}$} and \smash{$u_{2}=u_{4}$}, with the two values distinct.

            In the first case, we have
            \begin{equation*}
                \sum_{\substack{w,w' \in [n]\\ w\ne w'}}
                    \sum_{\substack{i,j\in[m]:\\ i\neq j}}\sum_{u \in [n]}
                    \vv_{i}[u]\vv_{j}[u] \cdot
                    \vv_{i}[w]^2\vv_{j}[w']^2 \, x_w^2 x_{w'}^2 \, .
            \end{equation*}
            Again, then we have a degree-\smash{$4$} sum-of-squares proof (from the Booleanity constraints) that
            \begin{equation*}
                \sum_{\substack{w,w' \in [n]\\ w\ne w'}}
                    \sum_{\substack{i,j\in[m]:\\ i\neq j}}\sum_{u \in [n]}
                    \vv_{i}[u]\vv_{j}[u] \cdot
                    \vv_{i}[w]^2\vv_{j}[w']^2 \, x_w^2 x_{w'}^2 = n(n-1)\sum_{\substack{i,j\in[m]:\\ i\neq j}}\sum_{u \in [n]}
                    \vv_{i}[u]\vv_{j}[u] \, ,
            \end{equation*}
            which means we only need to bound a scalar.
            For a fixed \smash{$u \in [n]$}, Bernstein's inequality (see \Cref{fact:bernstein}) bounds \smash{$Z_u \coloneqq \sum_{i \in [m]} \vv_i[u]$} in absolute value by \smash{$O(\sqrt{m \log n})$} with high probability.
            By rewriting \smash{$n(n-1)\sum_{i\neq j}\sum_{u \in [n]} \vv_{i}[u]\vv_{j}[u]$} as \smash{$n(n-1)\sum_u (Z_u^2 - m)$}, we can bound our scalar by \smash{$O(n^3 m \log n)$} in absolute value with high probability, by a union bound over \smash{$u \in [n]$}.
            Hence, with high probability we have a certifiable bound on this contribution of \smash{$\otil(n^5)$} when \smash{$m =\otil(n^2)$}.

            In the second case, we have
            \begin{equation*}
                2\sum_{\substack{w,w' \in [n]\\ w\ne w'}}
                    \sum_{\substack{i,j\in[m]:\\ i\neq j}}\sum_{u \in [n]}
                    \vv_{i}[u]\vv_{j}[u] \cdot
                    \vv_{i}[(w,w')] \vv_{j}[(w,w')] \, x_w^2 x_{w'}^2 \, ,
            \end{equation*}
            where the factor of \smash{$2$} comes from considering the two cases \smash{$u_1=u_3\neq u_2=u_4$} and $u_1=u_4\neq u_2=u_3$.
            Again, we have a degree-\smash{$4$} sum-of-squares proof (from the Booleanity constraints) that the above polynomial equals the scalar
            \begin{equation*}
                \begin{aligned}
                    2n \sum_{u_{1} \neq u_{2}}\sum_{i \neq j} \vv_{i}[u_{1}] \vv_{i}[u_{2}] \vv_{j}[u_{1}] \vv_{j}[u_{2}]  \langle \vv_{i},\vv_{j}\rangle & = 2n \sum_{i \neq j} \langle \vv_{i},\vv_{j}\rangle\sum_{u_{1} \neq u_{2}}\vv_{i}[u_{1}] \vv_{i}[u_{2}] \vv_{j}[u_{1}] \vv_{j}[u_{2}]  \\
                            & = 2n\sum_{i \neq j} \langle \vv_{i},\vv_{j}\rangle \Bigl(\sum_{u_{1},u_{2}}\vv_{i}[u_{1}] \vv_{i}[u_{2}] \vv_{j}[u_{1}] \vv_{j}[u_{2}] - n\Bigr) \\
                            & = 2n^3\sum_{i \neq j} \langle \vv_{i},\vv_{j}\rangle^3 - 2n^2\sum_{i \neq j} \langle \vv_{i},\vv_{j}\rangle\, .
                \end{aligned}
            \end{equation*}
            With high probability, the first term is bounded in absolute value by \smash{$O(m n^{3-0.1})$} (using the same argument as in the proof of \Cref{lem:feasibility-3}), and the second term is bounded in absolute value by \smash{$O(mn^2{\log n})$} (using Bernstein's inequality).
            Hence, with high probability we have a certifiable bound on this contribution of \smash{$\otil(n^5)$} when \smash{$m =\otil(n^2)$}.

            The third case occurs when three indices are equal and one is different.
            These terms can be written as
            \begin{equation*}
                    4\sum_{\substack{w,w'\in[n]:\\ w\neq w'}}\sum_{u \in [n]} \sum_{\substack{i,j\in[m]:\\ i\neq j}} \vv_{i}[u]\vv_{j}[u] \cdot
                \vv_{i}[(w,w')] \, \vx[(w,w',w',w')]  \, .
            \end{equation*}
            Under the Booleanity constraints, this polynomial can be rewritten via a degree-\smash{$4$} sum-of-squares proof as \smash{$4q'(\vx)$}, where
            \begin{equation}
                \label{eq:def-q-prime}
                    q'(\vx)\coloneqq \sum_{\substack{w,w'\in[n]:\\ w\neq w'}}\sum_{u \in [n]} \sum_{\substack{i,j\in[m]:\\ i\neq j}} \vv_{i}[u]\vv_{j}[u] \cdot
                \vv_{i}[(w,w')] \, x_w x_{w'}  \, .
            \end{equation}
            To bound \smash{$q'$}, we write \smash{$q'(\vx) = p_{\alpha'_1}(\vx)+p_{\alpha'_2}(\vx)+p_{\alpha'_3}(\vx)$} where \smash{$\alpha'_1,\alpha'_2,\alpha'_3$} are the shapes illustrated in \Cref{fig:q-prime-shapes}.
            Using the basic lift with \smash{$\ell=1$}, \Cref{lem:kikuchi-lift-quadratic-form} and \Cref{fact:cert-quad-form} give a degree-\smash{$2$} sum-of-squares proof (using the Booleanity constraints to prove \smash{$\|\vx\|_{L_2}^2=1$}) that \smash{$p_{\alpha}(\vx) \le n \|\mM_\alpha\|$} for each \smash{$\alpha \in \{\alpha'_1,\alpha'_2,\alpha'_3\}$}.
            \begin{figure}[htbp]
                \centering
                \begin{tikzpicture}[font=\small, line width=0.7pt,
                    vertex/.style={draw, fill=none, inner sep=0pt, minimum size=4mm},
                    boundary/.style={draw=black!35, line width=0.8pt}]
                    \foreach \panel/\offset/\condition in
                        {1/0/{u=u_3}, 2/4.2/{u=u_4}, 3/8.4/{u\notin\{u_3,u_4\}}} {
                        \begin{scope}[xshift=\offset cm]
                            \foreach \side/\xpos/\index in {left/-1.25/3,right/1.25/4} {
                                \draw[boundary] (\xpos,0) ellipse[x radius=0.36cm, y radius=0.54cm];
                                \node[vertex, circle] (\side-\panel) at (\xpos,0) {};
                                \node[above] at (\xpos,0.54) {\diagramlabel{$u_{\index}$}};
                            }
                            \node[vertex, rectangle, label=left:\diagramlabel{$i$}] (i-\panel) at (0,0.85) {};
                            \node[vertex, rectangle, label=left:\diagramlabel{$j$}] (j-\panel) at (0,-0.85) {};
                            \node at (0,-1.5) {\diagramlabel{$\alpha'_{\panel}\quad(\condition)$}};
                        \end{scope}
                    }
                    \draw (left-1) -- (i-1);
                    \draw (right-1) -- (j-1);
                    \draw (left-2) -- (j-2);
                    \draw (right-2) -- (i-2);
                    \node[vertex, circle, label=right:\diagramlabel{$u$}] (u) at (i-3 |- left-3) {};
                    \draw (i-3) -- (u) -- (j-3);
                    \draw (left-3) -- (j-3) -- (right-3);
                \end{tikzpicture}
                \caption{The three shapes contributing to \smash{$q'(\vx)$} when \smash{$u_1=u_2$}.}
                \label{fig:q-prime-shapes}
            \end{figure}
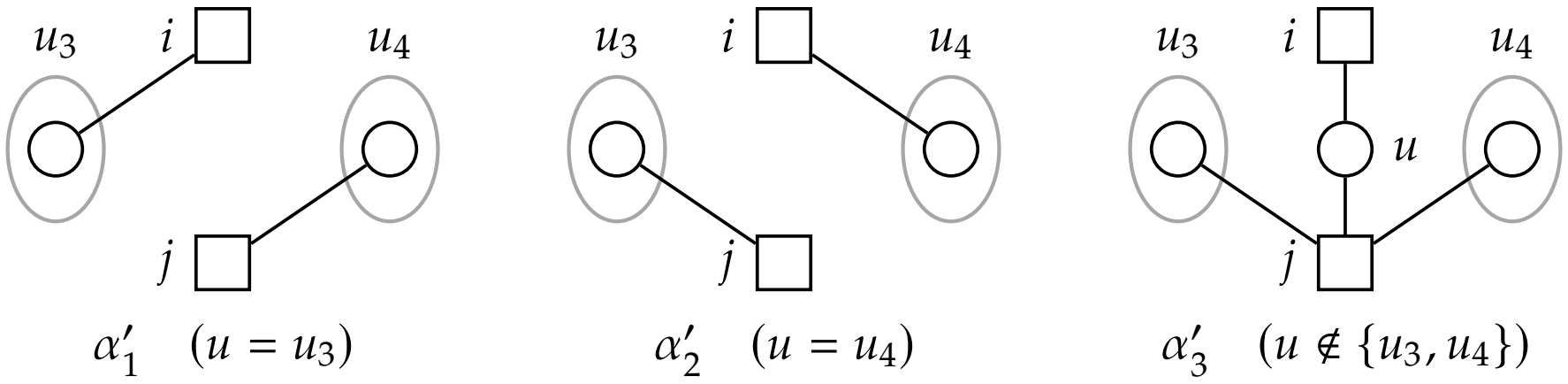
            By \Cref{thm:graph-matrix-norm}, with high probability we have \smash{$\|\mM_{\alpha'_1}\|, \|\mM_{\alpha'_2}\| \le \tilde{O}(mn)$} since there are no paths from the left to the right boundary.
            For the third shape, \Cref{thm:graph-matrix-norm} gives that \smash{$\|\mM_{\alpha'_3}\| \le \tilde{O}(mn+n^{3/2}\sqrt{m})$}.
            Hence, with high probability we have a certifiable bound of \smash{$\otil(n^4)$} on \smash{$q'(\vx)$} when \smash{$m =\otil(n^2)$}.

        \item \textit{Three distinct indices.} In this case there is exactly one pair of indices among \smash{$u_1,u_2,u_3,u_4$} that collide (i.e., have the same value).
            By symmetry, it suffices to consider the two cases for the unique colliding pair:  \smash{$u_{1} = u_{2}$} and \smash{$u_{1} = u_{3}$}.
            All the other \smash{$4$}  cases (corresponding to a different colliding pair) can be written as one of these two, so we ignore them for the sake of conciseness.
            We start with the first case.
            The sum can be written as
            \begin{equation*}
                \sum_{\substack{u_1,u_2,u_3,u_4 \in [n]:\\ |\{u_1,u_2,u_3,u_4\}| =3, \, u_1=u_2}}
                \sum_{\substack{i,j\in[m]:\\ i\neq j}}\sum_{u \in [n]}
                \vv_{i}[u]\vv_{j}[u] \cdot
                \vv_{i}[(u_1,u_1)]\vv_{j}[(u_3,u_4)] \, \vx[(u_1,u_1,u_3,u_4)] \, .
            \end{equation*}
            Then we have a degree-\smash{$4$} sum-of-squares proof (from the Booleanity constraints) that the above polynomial equals
            \begin{equation*}
                (n-2)\sum_{\substack{u_3,u_4 \in [n]:\\  u_3\neq u_4}}
                \sum_{\substack{i,j\in[m]:\\ i\neq j}}\sum_{u \in [n]}
                \vv_{i}[u]\vv_{j}[u] \cdot
                \vv_{j}[(u_3,u_4)] \, x_{u_3} x_{u_4}  \, .
            \end{equation*}
            Therefore, we want to bound \smash{$q'(\vx)$}, which we defined in Eq.~\eqref{eq:def-q-prime}, by \smash{$\otil(n^4)$}.
            We already did this above for the case of two distinct indices.

            For the second case, where \smash{$u_1=u_3$}, the terms can be written as
            \begin{equation*}
                \sum_{\substack{u_1,u_2,u_3,u_4 \in [n]:\\ |\{u_1,u_2,u_3,u_4\}| =3, \, u_1=u_3}}
                \sum_{\substack{i,j\in[m]:\\ i\neq j}}\sum_{u \in [n]}
                \vv_{i}[u]\vv_{j}[u] \cdot
                \vv_{i}[(u_1,u_2)]\vv_{j}[(u_1,u_4)] \, \vx[(u_1,u_2,u_1,u_4)] \, .
            \end{equation*}
            Then we have a degree-\smash{$4$} sum-of-squares proof (from the Booleanity constraints) that the above polynomial equals
            \begin{equation*}
                q''(\vx)\coloneqq\sum_{\substack{u_1,u_2,u_4 \in [n]:\\  |\{u_1,u_2,u_4\}|=3}}
                    \sum_{\substack{i,j\in[m]:\\ i\neq j}}\sum_{u \in [n]}
                    \vv_{i}[u]\vv_{j}[u] \cdot
                    \vv_{i}[(u_1,u_2)]\vv_{j}[(u_1,u_4)] \, x_{u_2} x_{u_4}  \, .
            \end{equation*}
            We want to have a certifiable bound of \smash{$\otil(n^5)$} on \smash{$q''(\vx)$}.
            To do this, we write
            \begin{equation*}
                q''(\vx) = (n-2)p_{\alpha''_1}(\vx)+p_{\alpha''_2}(\vx)+p_{\alpha''_3}(\vx)+p_{\alpha''_4}(\vx) \,,
            \end{equation*}
            where \smash{$\alpha''_1,\alpha''_2,\alpha''_3,\alpha''_4$} are the shapes illustrated in \Cref{fig:q-double-prime-shapes}.
            For \smash{$\alpha''_1$}, we have a factor of \smash{$n-2$} because \smash{$u_1$} cancels from the inner terms but it is still being summed over in \smash{$q''$}.
            Again, using the basic lift with \smash{$\ell=1$}, by \Cref{lem:kikuchi-lift-quadratic-form} and \Cref{fact:cert-quad-form} (and by the Booleanity constraints) it is enough to bound \smash{$\|\mM_{\alpha''_1}\|$} by \smash{$\otil(n^3)$}, and the spectral norms of the other graph matrices for \smash{$\alpha''_2,\alpha''_3,\alpha''_4$} by \smash{$\otil(n^4)$}.
            As already discussed in \Cref{fig:q-prime-shapes}, \Cref{thm:graph-matrix-norm} gives that \smash{$\|\mM_{\alpha''_1}\|\le \tilde{O}(mn)=\otil(n^3)$} and \smash{$\|\mM_{\alpha''_2}\|,\|\mM_{\alpha''_3}\| \le \tilde{O}(mn+n^{3/2}\sqrt{m}) = \otil(n^3)$} with high probability.
            For the graph matrix of \smash{$\alpha''_4$}, \Cref{thm:graph-matrix-norm} gives that its spectral norm is bounded by \smash{$\tilde{O}(mn^{3/2}+\sqrt{m}n^2)$} with high probability.
            Hence, with high probability we have a certifiable bound  of \smash{$\otil(n^5)$} on \smash{$q''(\vx)$} when \smash{$m =\otil(n^2)$}.
            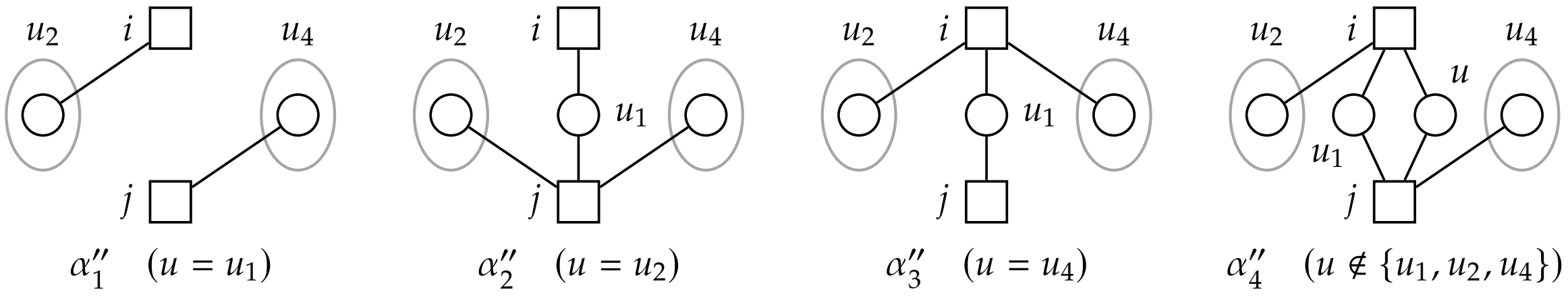
\begin{figure}[htbp]
                \centering
                \begin{tikzpicture}[font=\small, line width=0.7pt,
                    vertex/.style={draw, fill=none, inner sep=0pt, minimum size=4mm},
                    boundary/.style={draw=black!35, line width=0.8pt}]
                    \foreach \panel/\offset/\condition in
                        {1/0/{u=u_1}, 2/4/{u=u_2}, 3/8/{u=u_4}, 4/12/{u\notin\{u_1,u_2,u_4\}}} {
                        \begin{scope}[xshift=\offset cm]
                            \foreach \side/\xpos/\index in {left/-1.25/2,right/1.25/4} {
                                \draw[boundary] (\xpos,0) ellipse[x radius=0.36cm, y radius=0.54cm];
                                \node[vertex, circle] (\side-\panel) at (\xpos,0) {};
                                \node[above] at (\xpos,0.54) {\diagramlabel{$u_{\index}$}};
                            }
                            \node[vertex, rectangle, label=left:\diagramlabel{$i$}] (i-\panel) at (0,0.85) {};
                            \node[vertex, rectangle, label=left:\diagramlabel{$j$}] (j-\panel) at (0,-0.85) {};
                            \node at (0,-1.5) {\diagramlabel{$\alpha''_{\panel}\quad(\condition)$}};
                        \end{scope}
                    }
                    \draw (left-1) -- (i-1);
                    \draw (right-1) -- (j-1);
                    \foreach \panel in {2,3} {
                        \node[vertex, circle, label=right:\diagramlabel{$u_1$}] (shared-\panel) at (i-\panel |- left-\panel) {};
                        \draw (i-\panel) -- (shared-\panel) -- (j-\panel);
                    }
                    \draw (left-2) -- (j-2) -- (right-2);
                    \draw (left-3) -- (i-3) -- (right-3);
                    \begin{scope}[shift={(i-4 |- left-4)}]
                        \node[vertex, circle] (shared-4) at (-0.4,0) {};
                        \node[vertex, circle] (u-4) at (0.4,0) {};
                        \node at (-0.65,-0.4) {\diagramlabel{$u_1$}};
                        \node at (0.65,0.4) {\diagramlabel{$u$}};
                    \end{scope}
                    \draw (left-4) -- (i-4) -- (shared-4) -- (j-4) -- (right-4);
                    \draw (i-4) -- (u-4) -- (j-4);
                \end{tikzpicture}
                \captionsetup{margin={\dimexpr\leftmargin+1cm\relax,\dimexpr\rightmargin+1cm\relax}}
                \caption{The four shapes contributing to \smash{$q''(\vx)$} when \smash{$u_1=u_3$}.}
                \label{fig:q-double-prime-shapes}
            \end{figure}

    \end{itemize}

\end{proof}

\subsection{Bounding the Sixth-Order Noise}\label{subsec:bounding-h6}

In this section, we prove a certifiable bound on \smash{$h_6(\vx)$}, as defined in \Cref{def:noise-poly}.
In particular, we prove the following.

\sixthordernoisebound*

\begin{proof}
    We begin by defining several polynomials that will arise repeatedly in analyzing the various terms of \smash{$h_6$}:
    \begin{equation*}
        p_1(\vx)\coloneqq\sum_{\substack{u_1,u_2 \in [n]:\\u_1\neq u_2}}\left( \sum_{i=1}^m \vv_i[u_1]\vv_i[u_2] \right) x_{u_1} x_{u_2} \, ,
    \end{equation*}

    \begin{equation*}
        p_2(\vx)\coloneqq\sum_{\substack{u_1,u_2 \in [n]:\\u_1\neq u_2}}\left( \sum_{\substack{i,j \in [m]:\\i\neq j}}\sum_{\substack{w\in [n]:\\w\neq u_1,u_2}} \vv_i[w] \vv_j[w] \vv_i[u_1]\vv_j[u_2] \right) x_{u_1} x_{u_2}\, ,
    \end{equation*}

    \begin{equation*}
        p_3(\vx)\coloneqq\sum_{\substack{u_1,u_2 \in [n]:\\u_1\neq u_2}}\left( \sum_{\substack{i,j \in [m]:\\i\neq j}}\langle \vv_i,\vv_j\rangle \vv_i[u_1]\vv_j[u_2] \right) x_{u_1} x_{u_2}\, ,
    \end{equation*}
    \begin{equation*}
        p_4(\vx)\coloneqq\sum_{\substack{\uu \in [n]^3:\\|\{u_1,u_2,u_3\}|=3}} \left(\sum_{\substack{i,j \in [m]:\\i\neq j}}\langle \vv_i,\vv_j\rangle \vv_i[\uu]\vv_j[u_3]\right) x_{u_1}x_{u_2}\, ,
    \end{equation*}
    \begin{equation*}
        p_5(\vx)\coloneqq\sum_{\substack{\uu \in [n]^4:\\|\{u_1,u_2,u_3,u_4\}|=4}} \left(\sum_{\substack{i,j \in [m]:\\i\neq j}}\langle \vv_i,\vv_j\rangle \vv_i[u_1]\vv_j[u_2]\vv_j[u_3]\vv_j[u_4]\right) \vx[\uu]\, .
    \end{equation*}
    Now we prove certifiable bounds for each of them.

    \begin{claim}
        \label{claim:p1}
        With high probability
        \begin{equation*}
            \{x_u^2=1 \,\,\, \forall u \in [n]\} \sststile{2}{\vx} p_1(\vx) \le \tilde{O}(n^{3/2} \sqrt{m}+n^2 ) \, .
        \end{equation*}
    \end{claim}
    \begin{proof}
        We write \smash{$p_1(\vx) = p_{\alpha_1}(\vx)$}, where \smash{$\alpha_1$} is the shape in \Cref{fig:p1-shape}.
        Using the basic lift with \smash{$\ell=1$}, \Cref{lem:kikuchi-lift-quadratic-form} and \Cref{fact:cert-quad-form} give a degree-\smash{$2$} sum-of-squares proof (using the Booleanity constraints to prove \smash{$\|\vx\|_{L_2}^2=1$}) that \smash{$p_{\alpha_1}(\vx) \le n \|\mM_{\alpha_1}\|$}.
        By \Cref{thm:graph-matrix-norm}, we have  \smash{$\|\mM_{\alpha_1} \|\le \tilde{O}(n+\sqrt{mn})$} with high probability.
        Hence the claim.
        \begin{figure}[htbp]
            \centering
            \begin{tikzpicture}[font=\small, line width=0.7pt,
                vertex/.style={draw, fill=none, inner sep=0pt, minimum size=4mm},
                boundary/.style={draw=black!35, line width=0.8pt}]
                \foreach \index/\xpos in {1/-1.25,2/1.25} {
                    \draw[boundary] (\xpos,0) ellipse[x radius=0.36cm, y radius=0.54cm];
                    \node[vertex, circle] (u-\index) at (\xpos,0) {};
                    \node[above] at (\xpos,0.54) {\diagramlabel{$u_{\index}$}};
                }
                \node[vertex, rectangle, label=above:\diagramlabel{$i$}] (i) at (0,0) {};
                \draw (u-1) -- (i);
                \draw (i) -- (u-2);
            \end{tikzpicture}
            \caption{The shape \smash{$\alpha_1$} of the graph polynomial \smash{$p_1(\vx)$}.}
            \label{fig:p1-shape}
        \end{figure}
    \end{proof}

    \begin{claim}
        \label{claim:p2}
        With high probability
        \begin{equation*}
            \{x_u^2=1 \,\,\, \forall u \in [n]\} \sststile{2}{\vx} p_2(\vx) \le \tilde{O}(mn^2+n^{5/2} \sqrt{m}) \, .
        \end{equation*}
    \end{claim}
    \begin{proof}
        We write \smash{$p_2(\vx) = p_{\alpha_2}(\vx)$}, where \smash{$\alpha_2$} is the shape in \Cref{fig:p2-shape}.
        Using the basic lift with \smash{$\ell=1$}, \Cref{lem:kikuchi-lift-quadratic-form} and \Cref{fact:cert-quad-form} give a degree-\smash{$2$} sum-of-squares proof (using the Booleanity constraints to prove \smash{$\|\vx\|_{L_2}^2=1$}) that \smash{$p_{\alpha_2}(\vx) \le n \|\mM_{\alpha_2}\|$}.
        By \Cref{thm:graph-matrix-norm}, we have  \smash{$\|\mM_{\alpha_2} \|\le \tilde{O}(mn+n^{3/2} \sqrt{m})$} with high probability.
        Hence the claim.
        \begin{figure}[htbp]
            \centering
            \begin{tikzpicture}[font=\small, line width=0.7pt,
                vertex/.style={draw, fill=none, inner sep=0pt, minimum size=4mm},
                boundary/.style={draw=black!35, line width=0.8pt}]
                \foreach \index/\xpos in {1/-1.35,2/1.35} {
                    \draw[boundary] (\xpos,0) ellipse[x radius=0.36cm, y radius=0.54cm];
                    \node[vertex, circle] (u-\index) at (\xpos,0) {};
                    \node[above] at (\xpos,0.54) {\diagramlabel{$u_{\index}$}};
                }
                \node[vertex, rectangle, label=left:\diagramlabel{$i$}] (i) at (0,0.85) {};
                \node[vertex, circle, label=right:\diagramlabel{$w$}] (w) at (0,0) {};
                \node[vertex, rectangle, label=left:\diagramlabel{$j$}] (j) at (0,-0.85) {};
                \draw (u-1) -- (i) -- (w) -- (j) -- (u-2);
            \end{tikzpicture}
            \caption{The shape \smash{$\alpha_2$} of the graph polynomial \smash{$p_2(\vx)$}.}
            \label{fig:p2-shape}
        \end{figure}
    \end{proof}

    \begin{claim}
        \label{claim:p3}
        With high probability
        \begin{equation*}
            \{x_u^2=1 \,\,\, \forall u \in [n]\} \sststile{2}{\vx} p_3(\vx) \le \tilde{O}(\sqrt{n}m^{3/2}+n m+n^{3/2} \sqrt{m}) \, .
        \end{equation*}
    \end{claim}
    \begin{proof}
        We write \smash{$p_3(\vx)=2(m-1)/n \cdot p_1(\vx)+1/n \cdot p_2(\vx)$}.
        The claim follows by \Cref{claim:p1} and \Cref{claim:p2}.
    \end{proof}

    \begin{claim}
        \label{claim:p4}
        With high probability
        \begin{equation*}
            \{x_u^2=1 \,\,\, \forall u \in [n]\} \sststile{2}{\vx} p_4(\vx) \le \tilde{O}(n^{3/2}m^{3/2}+n^2 m)\, .
        \end{equation*}
    \end{claim}
    \begin{proof}
        We can write \smash{$p_4=2/n \cdot p_2+(n-2)(m-1)/n \cdot p_1+1/n \cdot p_{\alpha_4}(\vx)$}, where \smash{$\alpha_4$} is the shape illustrated in \Cref{fig:p4-shape}.
        \begin{figure}[htbp]
            \centering
            \begin{tikzpicture}[font=\small, line width=0.7pt,
                vertex/.style={draw, fill=none, inner sep=0pt, minimum size=4mm},
                boundary/.style={draw=black!35, line width=0.8pt}]
                \foreach \index/\xpos in {1/-1.25,2/1.25} {
                    \draw[boundary] (\xpos,0) ellipse[x radius=0.36cm, y radius=0.54cm];
                    \node[vertex, circle] (u-\index) at (\xpos,0) {};
                    \node[above] at (\xpos,0.54) {\diagramlabel{$u_{\index}$}};
                }
                \node[vertex, rectangle, label=left:\diagramlabel{$i$}] (i) at (0,0.85) {};
                \node[vertex, rectangle, label=left:\diagramlabel{$j$}] (j) at (0,-0.85) {};
                \node[vertex, circle] (u-3) at (-0.4,0) {};
                \node[vertex, circle] (w) at (0.4,0) {};
                \node at (-0.65,-0.4) {\diagramlabel{$u_3$}};
                \node at (0.65,-0.4) {\diagramlabel{$w$}};
                \draw (u-1) -- (i) -- (u-2);
                \draw (i) -- (u-3) -- (j) -- (w) -- (i);
            \end{tikzpicture}
            \caption{The shape \smash{$\alpha_4$} of the graph polynomial \smash{$p_{\alpha_4}(\vx)$}.}
            \label{fig:p4-shape}
        \end{figure}
        Using the basic lift with \smash{$\ell=1$}, \Cref{lem:kikuchi-lift-quadratic-form} and \Cref{fact:cert-quad-form} give a degree-\smash{$2$} sum-of-squares proof (using the Booleanity constraints to prove \smash{$\|\vx\|_{L_2}^2=1$}) that \smash{$p_{\alpha_4}(\vx) \le n \|\mM_{\alpha_4}\|$}.
        By \Cref{thm:graph-matrix-norm}, we have  \smash{$\|\mM_{\alpha_4} \|\le \tilde{O}(mn^{3/2}+n^2{\sqrt{m}})$} with high probability.
        We can bound \smash{$p_1$} and \smash{$p_2$} by \Cref{claim:p1} and \Cref{claim:p2}.
        Combining these bounds with our rewriting of \smash{$p_4$}, we get the claim.
    \end{proof}

    \begin{claim}
        \label{claim:p5}
        With high probability
        \begin{equation*}
            \{x_u^2=1 \,\,\, \forall u \in [n]\} \sststile{4}{\vx} p_5(\vx) \le  \tilde{O}(mn^3+n^{7/2}\sqrt{m} ) \, .
        \end{equation*}
    \end{claim}
    \begin{proof}
        We write \smash{$p_5(\vx) = \frac{1}{n}\bigl((m-1)p_{\alpha_5}(\vx)+3p_{\alpha'_5}(\vx)+p_{\alpha''_5}(\vx)\bigr)$} where \smash{$\alpha_5, \alpha'_5,\alpha''_5$} are the shapes illustrated in \Cref{fig:p5-shapes}.
        Using the basic lift with \smash{$\ell=2$}, \Cref{lem:kikuchi-lift-quadratic-form} and \Cref{fact:cert-quad-form} give a degree-\smash{$4$} sum-of-squares proof (using the Booleanity constraints to prove \smash{$\|\vx^{\circledcirc 2}\|_{L_2}^2=1$}) that \smash{$p_{\alpha}(\vx) \le n^2 \|\mM_{\alpha}\|$} for each \smash{$\alpha \in \{\alpha_5, \alpha'_5,\alpha''_5\}$}.
        By \Cref{thm:graph-matrix-norm}, with high probability we have  \smash{$\|\mM_{\alpha_5} \|\le \tilde{O}(n^2)$}, \smash{$\|\mM_{\alpha'_5} \|\le \tilde{O}(mn+n^2)$}, and \smash{$\|\mM_{\alpha''_5} \|\le \tilde{O}(n^{5/2}{\sqrt{m}})$}.
        Combining these bounds with our rewriting of \smash{$p_5$}, we get the claim.
        \begin{figure}[htbp]
            \centering
            \begin{tikzpicture}[font=\small, line width=0.7pt,
                vertex/.style={draw, fill=none, inner sep=0pt, minimum size=4mm},
                boundary/.style={draw=black!35, line width=0.8pt}]
                \foreach \panel/\offset/\shapename in {1/0/\alpha_5,2/4.6/\alpha'_5,3/9.2/\alpha''_5} {
                    \begin{scope}[xshift=\offset cm]
                        \foreach \xpos/\topindex/\bottomindex in {-1.4/1/2,1.4/3/4} {
                            \draw[boundary] (\xpos,0) ellipse[x radius=0.43cm, y radius=1.12cm];
                            \node[vertex, circle] (u\topindex-\panel) at (\xpos,0.75) {};
                            \node[vertex, circle] (u\bottomindex-\panel) at (\xpos,-0.75) {};
                            \node[above] at (\xpos,1.12) {\diagramlabel{$u_{\topindex}$}};
                            \node[below] at (\xpos,-1.12) {\diagramlabel{$u_{\bottomindex}$}};
                        }
                        \node at (0,-1.9) {\diagramlabel{$\shapename$}};
                    \end{scope}
                }
                \node[vertex, rectangle, label=above:\diagramlabel{$i$}] (i-1) at (0,0) {};
                \foreach \index in {1,2,3,4} {
                    \draw (i-1) -- (u\index-1);
                }
                \foreach \panel/\offset in {2/4.6,3/9.2} {
                    \node[vertex, rectangle, label=above:\diagramlabel{$i$}] (i-\panel) at (\offset,0.75) {};
                    \node[vertex, rectangle, label=below:\diagramlabel{$j$}] (j-\panel) at (\offset,-0.75) {};
                    \draw (u1-\panel) -- (i-\panel);
                    \draw (u2-\panel) -- (j-\panel) -- (u4-\panel);
                }
                \draw (i-2) -- (u3-2);
                \node[vertex, circle, label=left:\diagramlabel{$w$}] (w) at (9.2,0) {};
                \draw (i-3) -- (w) -- (j-3);
                \draw (j-3) -- (u3-3);
            \end{tikzpicture}
            \caption{The three shapes contributing to \smash{$p_5(\vx)$} in Claim~\ref{claim:p5}.}
            \label{fig:p5-shapes}
        \end{figure}
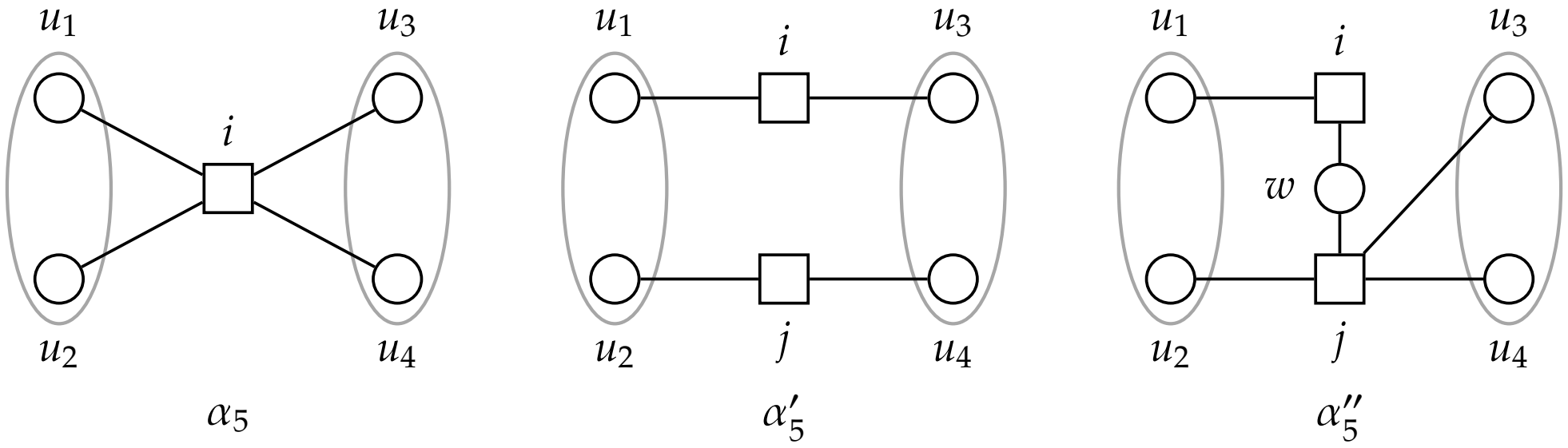

    \end{proof}
    We are now ready to bound \smash{$h_6$}.
    Recalling \Cref{def:noise-poly}, we write
    \begin{equation*}
        \begin{aligned}
            h_6(\vx) & = \sum_{\substack{i,j \in [m]:\\i\neq j}}\langle \vv_i,\vv_j\rangle \langle \vv_i, \vx\rangle^3 \langle \vv_j, \vx\rangle^3\\
                    & = \frac{1}{n^6}\sum_{\uu \in [n]^6} \left( \sum_{\substack{i,j \in [m]:\\i\neq j}}\vv_i[u_1]\vv_i[u_2]\vv_i[u_3]\vv_j[u_4]\vv_j[u_5]\vv_j[u_6] \, \langle \vv_i,\vv_j\rangle  \right) \vx[\uu] \\
                    & = \frac{1}{n^6}\sum_{s=1}^6 h_6^{(s)}(\vx) \, ,
        \end{aligned}
    \end{equation*}
    where for \smash{$s \in [6]$} we define
    \begin{equation*}
        h_6^{(s)}(\vx) = \sum_{\substack{\uu \in [n]^6:\\\left|\{u_p\}_{p=1}^6\right|=s\\}} \left( \sum_{\substack{i,j \in [m]:\\i\neq j}} \vv_i[u_1]\vv_i[u_2]\vv_i[u_3]\vv_j[u_4]\vv_j[u_5]\vv_j[u_6] \, \langle \vv_i,\vv_j\rangle \right) \vx[\uu] \, .
    \end{equation*}
    We analyze each of these polynomials separately.
    \begin{itemize}
        \item For \smash{$s=1$}, the Booleanity constraints give a degree-\smash{$6$} sum-of-squares proof that \smash{$h_6^{(1)}(\vx)$} is identical to the scalar
            \begin{equation*}
                \sum_{u =1}^n \sum_{\substack{i,j \in [m]:\\i\neq j}} \vv_i[u] \vv_j[u] \, \langle \vv_i,\vv_j\rangle = n\sum_{\substack{i,j \in [m]:\\i\neq j}} \langle \vv_i,\vv_j\rangle^2 \, .
            \end{equation*}
            By a simple application of Bernstein's inequality (see \Cref{fact:bernstein}) and a union bound, we get an upper bound of \smash{$O(m^2 \log n)$} with high probability.
            Hence we get
            \begin{equation}
                \label{eq:case-s1}
                \{x_u^2=1 \,\,\, \forall u \in [n]\} \sststile{6}{\vx} h_6^{(1)}(\vx) \le \tilde{O}(m^2) \, .
            \end{equation}
        \item For \smash{$s=2$}, the Booleanity constraints give a degree-\smash{$6$} sum-of-squares proof that
            \begin{equation*}
                \begin{aligned}
                    h_6^{(2)}(\vx)= \left(\binom{6}{1}+\frac{1}{2}\binom{6}{3}\right) p_3(\vx)
                                + \binom{6}{2}(n-1)h_6^{(1)}(\vx) \, .
                \end{aligned}
            \end{equation*}
            The first term arises by having each of the two distinct values appearing an odd number of times in \smash{$\uu$} (either \smash{$1$} and \smash{$5$} or \smash{$3$} and \smash{$3$}).
            The second term arises by having each of the two distinct value appearing an even number of times in \smash{$\uu$} (hence \smash{$2$} and \smash{$4$}).
            By \Cref{claim:p3} and Eq.~\eqref{eq:case-s1}, with high probability we have
            \begin{equation}
                \label{eq:case-s2}
                \{x_u^2=1 \,\,\, \forall u \in [n]\} \sststile{6}{\vx} h_6^{(2)}(\vx)\le \tilde{O}(\sqrt{n}m^{3/2}+n^{3/2} \sqrt{m}+m^2n) \, .
            \end{equation}

        \item For \smash{$s=3$}, the Booleanity constraints give a degree-\smash{$6$} sum-of-squares proof that
            \begin{equation*}
                h_6^{(3)}(\vx) = 33(n-2)\cdot p_3(\vx)+42 \cdot p_4(\vx)+9\lambda+6\mu \, ,
            \end{equation*}
            where
            \begin{equation*}
                \begin{aligned}
                    \lambda = \sum_{\substack{u_1,u_2,u_3 \in [n]:\\|\{u_1,u_2,u_3\}|=3}} \sum_{\substack{i,j \in [m]:\\i\neq j}} \vv_i[u_1]\vv_j[u_1] \langle \vv_i,\vv_j\rangle \, ,
                \end{aligned}
            \end{equation*}
            \begin{equation*}
                \begin{aligned}
                    \mu=  \sum_{\substack{u_1,u_2,u_3 \in [n]:\\|\{u_1,u_2,u_3\}|=3}} \sum_{\substack{i,j \in [m]:\\i\neq j}}  \langle \vv_i,\vv_j\rangle\vv_i[u_1]\vv_j[u_1]\vv_i[u_2]\vv_j[u_2]\vv_i[u_3]\vv_j[u_3] \, .
                \end{aligned}
            \end{equation*}
            Note that \smash{$\lambda = 2 \binom{n-1}{2} h_6^{(1)}$}, so we can use Eq.~\eqref{eq:case-s1} to bound it by \smash{$n^2\cdot \tilde{O}(m^2)=\tilde{O}(m^2n^2)$} with high probability.
            For \smash{$\mu$}, we write
            \begin{equation*}
                \begin{aligned}
                    \mu  = &  n^3 \sum_{\substack{i,j \in [m]:\\i\neq j}} \langle \vv_i,\vv_j\rangle^4 - 3(n-1) h_6^{(1)} - h_6^{(1)} \, .
                \end{aligned}
            \end{equation*}
            The first term is bounded by \smash{$n^3 \cdot \tilde{O}( m^2/n^2)$} with high probability by Bernstein's inequality.
            Using Eq.~\eqref{eq:case-s1} to handle the other terms, we can bound \smash{$\mu$} in absolute value by \smash{$\tilde{O}(m^2 n)$}, with high probability.
            Together with \Cref{claim:p3} and \Cref{claim:p4}, with high probability we have
            \begin{equation}
                \label{eq:case-s3}
                \{x_u^2=1 \,\,\, \forall u \in [n]\} \sststile{6}{\vx} h_6^{(3)}(\vx)\le \tilde{O}(n^{3/2}m^{3/2}+n^2 m^2+n^{5/2} \sqrt{m}) \, .
            \end{equation}

        \item For \smash{$s=4$},  the Booleanity constraints give a degree-\smash{$6$} sum-of-squares proof that
            \begin{equation*}
                h_6^{(4)}(\vx)=2\left(1+\binom{3}{2} 3\right)\cdot p_5(\vx)+3^2 (n-2)(n-3)\cdot p_3(\vx)+2 \binom{3}{2}3(n-3) \cdot p_4(\vx) + 3^2\cdot 2\cdot q^{(4)}(\vx) \, .
            \end{equation*}
            where
            \begin{equation*}
                q^{(4)}(\vx) = \sum_{\substack{\uu \in [n]^4:\\|\{u_1,u_2,u_3,u_4\}|=4}} \left(\sum_{\substack{i,j \in [m]:\\i\neq j}} \langle\vv_i,\vv_j\rangle \vv_i[u_1]\vv_j[u_1]\vv_i[u_2]\vv_j[u_2]\vv_i[u_3]\vv_j[u_4]\right) x_{u_3} x_{u_4} \, .
            \end{equation*}
            We rewrite \smash{$q^{(4)}(\vx)=2(n-3)/n \cdot p_{\alpha_1^{(4)}}(\vx)+2/n \cdot p_{\alpha_2^{(4)}}(\vx)+1/n\cdot p_{\alpha_3^{(4)}}(\vx)$}, where \smash{$\alpha_1^{(4)},\alpha_2^{(4)},\alpha_3^{(4)}$} are the shapes illustrated in \Cref{fig:s4-q-shapes}.
            Using the basic lift with \smash{$\ell=1$}, \Cref{lem:kikuchi-lift-quadratic-form} and \Cref{fact:cert-quad-form} give a degree-\smash{$2$} sum-of-squares proof (using the Booleanity constraints to prove \smash{$\|\vx\|_{L_2}^2=1$}) that \smash{$p_{\alpha}(\vx) \le n \|\mM_{\alpha}\|$} for each \smash{$\alpha \in \{\alpha_1^{(4)}, \alpha_2^{(4)},\alpha_3^{(4)}\}$}.
            By \Cref{thm:graph-matrix-norm}, with high probability we have  \smash{$\|\mM_{\alpha_1^{(4)}} \|\le \tilde{O}(nm+n^{3/2}\sqrt{m})$}, \smash{$\|\mM_{\alpha_2^{(4)}} \|\le \tilde{O}(n^{3/2}m+n^{2}\sqrt{m})$}, and \smash{$\|\mM_{\alpha_3^{(4)}} \|\le \tilde{O}(n^2 m+n^{5/2}\sqrt{m})$}.
            \begin{figure}[htbp]
                \centering
                \begin{tikzpicture}[font=\small, line width=0.7pt,
                    vertex/.style={draw, fill=none, inner sep=0pt, minimum size=4mm},
                    boundary/.style={draw=black!35, line width=0.8pt}]
                    \foreach \panel/\offset/\radius in {1/0/1.35,2/4.275/1.35,3/9/1.8} {
                        \begin{scope}[xshift=\offset cm]
                            \foreach \index/\side in {3/-1,4/1} {
                                \draw[boundary] (\side*\radius,0) ellipse[x radius=0.36cm, y radius=0.54cm];
                                \node[vertex, circle] (u\index-\panel) at (\side*\radius,0) {};
                                \node[above] at (\side*\radius,0.54) {\diagramlabel{$u_{\index}$}};
                            }
                            \node at (0,-1.55) {\diagramlabel{$\alpha_{\panel}^{(4)}$}};
                        \end{scope}
                    }
                    \node[vertex, rectangle, label=left:\diagramlabel{$i$}] (i-1) at (0,0.85) {};
                    \node[vertex, circle, label=right:\diagramlabel{$u_2$}] (u2-1) at (0,0) {};
                    \node[vertex, rectangle, label=left:\diagramlabel{$j$}] (j-1) at (0,-0.85) {};
                    \draw (u3-1) -- (i-1) -- (u2-1) -- (j-1) -- (u4-1);

                    \foreach \panel/\offset/\spread in {2/4.275/0.4,3/9/0.75} {
                        \begin{scope}[xshift=\offset cm]
                            \node[vertex, rectangle, label=left:\diagramlabel{$i$}] (i-\panel) at (0,0.85) {};
                            \node[vertex, rectangle, label=left:\diagramlabel{$j$}] (j-\panel) at (0,-0.85) {};
                            \node[vertex, circle] (u1-\panel) at (-\spread,0) {};
                            \node[vertex, circle] (u2-\panel) at (\spread,0) {};
                            \node at ({-\spread-0.25},-0.4) {\diagramlabel{$u_1$}};
                        \end{scope}
                        \draw (i-\panel) -- (u1-\panel) -- (j-\panel) -- (u2-\panel) -- (i-\panel);
                        \draw (u3-\panel) -- (i-\panel);
                    }
                    \node[below right] at (u2-2) {\diagramlabel{$u_2$}};
                    \draw (i-2) -- (u4-2);

                    \node[above right] at (u2-3) {\diagramlabel{$u_2$}};
                    \node[vertex, circle] (w) at (9,0) {};
                    \node at (8.7,-0.24) {\diagramlabel{$w$}};
                    \draw (i-3) -- (w) -- (j-3) -- (u4-3);
                \end{tikzpicture}
                \caption{The shapes contributing to \smash{$q^{(4)}$} for the case \smash{$s=4$}.}
                \label{fig:s4-q-shapes}
            \end{figure}

            Combining these bounds with our rewriting of \smash{$q^{(4)}$}, with high probability we have
            \begin{equation*}
                \{x_u^2=1 \,\,\, \forall u \in [n]\} \sststile{2}{\vx} q^{(4)}(\vx)\le \tilde{O}(n^2 m+n^{5/2}\sqrt{m}) \, .
            \end{equation*}
            Using \Cref{claim:p3}, \Cref{claim:p4}, and \Cref{claim:p5}, with high probability we have
            \begin{equation}
                \label{eq:case-s4}
                \{x_u^2=1 \,\,\, \forall u \in [n]\} \sststile{6}{\vx} h_6^{(4)}(\vx)\le \tilde{O}(n^3 m+n^{7/2}\sqrt{m}+n^{5/2}m^{3/2})  \, .
            \end{equation}

        \item For \smash{$s=5$}, the Booleanity constraints give a degree-\smash{$6$} sum-of-squares proof that
            \begin{equation*}
                h_6^{(5)}(\vx)=2\binom{3}{2}(n-4) \cdot p_5(\vx)+ 3^2 \cdot q^{(5)}(\vx) \, ,
            \end{equation*}
            where
            \begin{equation*}
                q^{(5)}(\vx) = \sum_{\substack{\uu \in [n]^5:\\|\{u_1,u_2,u_3,u_4,u_5\}|=5}} \left(\sum_{\substack{i,j \in [m]:\\i\neq j}} \langle\vv_i,\vv_j\rangle \vv_i[u_1]\vv_i[u_2]\vv_i[u_3]\vv_j[u_1]\vv_j[u_4]\vv_j[u_5]\right) x_{u_2}x_{u_3}x_{u_4}x_{u_5} \, .
            \end{equation*}
            We rewrite \smash{$q^{(5)}(\vx)=4/n \cdot p_{\alpha^{(5)}_1}(\vx)+(n-4)/n \cdot p_{\alpha^{(5)}_2}(\vx)+1/n \cdot p_{\alpha^{(5)}_3}(\vx)$}, where \smash{$\alpha_1^{(5)},\alpha_2^{(5)},\alpha_3^{(5)}$} are the shapes illustrated in \Cref{fig:s5-q-shapes}.
            Using the basic lift with \smash{$\ell=2$}, \Cref{lem:kikuchi-lift-quadratic-form} and \Cref{fact:cert-quad-form} give a degree-\smash{$4$} sum-of-squares proof (using the Booleanity constraints to prove \smash{$\|\vx^{\circledcirc 2}\|_{L_2}^2=1$}) that \smash{$p_{\alpha}(\vx) \le n^2 \|\mM_{\alpha}\|$} for each \smash{$\alpha \in \{\alpha_1^{(5)}, \alpha_2^{(5)},\alpha_3^{(5)}\}$}.
            By \Cref{thm:graph-matrix-norm}, with high probability we have  \smash{$\|\mM_{\alpha_1^{(5)}} \|\le \tilde{O}(n^{5/2}\sqrt{m})$}, \smash{$\|\mM_{\alpha_2^{(5)}} \|\le \tilde{O}(nm+n^{2})$}, and \smash{$\|\mM_{\alpha_3^{(5)}} \|\le \tilde{O}(n^2 m+n^3)$}.
            \begin{figure}[htbp]
                \centering
                \begin{tikzpicture}[font=\small, line width=0.7pt,
                    vertex/.style={draw, fill=none, inner sep=0pt, minimum size=4mm},
                    boundary/.style={draw=black!35, line width=0.8pt}]
                    \foreach \panel/\offset in {1/0,2/4.6,3/9.2} {
                        \begin{scope}[xshift=\offset cm]
                            \foreach \xpos/\topindex/\bottomindex in {-1.4/2/4,1.4/3/5} {
                                \draw[boundary] (\xpos,0) ellipse[x radius=0.43cm, y radius=1.12cm];
                                \node[vertex, circle] (u\topindex-\panel) at (\xpos,0.75) {};
                                \node[vertex, circle] (u\bottomindex-\panel) at (\xpos,-0.75) {};
                                \node[above] at (\xpos,1.12) {\diagramlabel{$u_{\topindex}$}};
                                \node[below] at (\xpos,-1.12) {\diagramlabel{$u_{\bottomindex}$}};
                            }
                            \node[vertex, rectangle, label=above:\diagramlabel{$i$}] (i-\panel) at (0,0.75) {};
                            \node[vertex, rectangle, label=below:\diagramlabel{$j$}] (j-\panel) at (0,-0.75) {};
                            \draw (u3-\panel) -- (i-\panel);
                            \draw (u4-\panel) -- (j-\panel) -- (u5-\panel);
                            \node at (0,-1.9) {\diagramlabel{$\alpha_{\panel}^{(5)}$}};
                        \end{scope}
                    }
                    \node[vertex, circle, label=right:\diagramlabel{$u_1$}] (u1-1) at (0,0) {};
                    \draw (i-1) -- (u1-1) -- (j-1) -- (u2-1);

                    \draw (i-2) -- (u2-2);

                    \draw (i-3) -- (u2-3);
                    \node[vertex, circle] (u1-3) at (8.8,0) {};
                    \node[vertex, circle] (w-3) at (9.6,0) {};
                    \node[above=3pt, inner sep=1pt] at (u1-3.north west) {\diagramlabel{$u_1$}};
                    \node[above=3pt, inner sep=1pt] at (w-3.north east) {\diagramlabel{$w$}};
                    \draw (i-3) -- (u1-3) -- (j-3) -- (w-3) -- (i-3);
                \end{tikzpicture}
                \caption{The shapes contributing to \smash{$q^{(5)}$} for the case \smash{$s=5$}.}
                \label{fig:s5-q-shapes}
            \end{figure}
            Combining these bounds with our rewriting of \smash{$q^{(5)}$}, with high probability we have
            \begin{equation*}
                \{x_u^2=1 \,\,\, \forall u \in [n]\} \sststile{4}{\vx} q^{(5)}(\vx)\le \tilde{O}(n^3 m+n^4+n^{7/2}\sqrt{m}) \, .
            \end{equation*}
            Using \Cref{claim:p5}, with high probability we have
            \begin{equation}
                \label{eq:case-s5}
                \{x_u^2=1 \,\,\, \forall u \in [n]\} \sststile{6}{\vx} h_6^{(5)}(\vx)\le \tilde{O}(n^4 m+n^{9/2}\sqrt{m})  \, .
            \end{equation}

        \item For \smash{$s=6$}, we write \smash{$h_6^{(6)}(\vx)=\frac{1}{n}\bigl(6p_{\alpha^{(6)}_1}(\vx)+p_{\alpha^{(6)}_2}(\vx)\bigr)$}, where \smash{$\alpha^{(6)}_1,\alpha^{(6)}_2$} are the shapes in \Cref{fig:s6-shapes}.
            Using the basic lift with \smash{$\ell=3$}, \Cref{lem:kikuchi-lift-quadratic-form} and \Cref{fact:cert-quad-form} give a degree-\smash{$6$} sum-of-squares proof (using the Booleanity constraints to prove \smash{$\|\vx^{\circledcirc 3}\|_{L_2}^2=1$}) that \smash{$p_{\alpha}(\vx) \le n^3 \|\mM_{\alpha}\|$} for each \smash{$\alpha \in \{\alpha_1^{(6)}, \alpha_2^{(6)}\}$}.
            By \Cref{thm:graph-matrix-norm}, with high probability we have  \smash{$\|\mM_{\alpha_1^{(6)}} \|\le \tilde{O}(n^3+n^{5/2}\sqrt{m})$} and \smash{$\|\mM_{\alpha_2^{(6)}} \|\le \tilde{O}(n^{7/2}+n^3\sqrt{m}+n^2m)$}.
            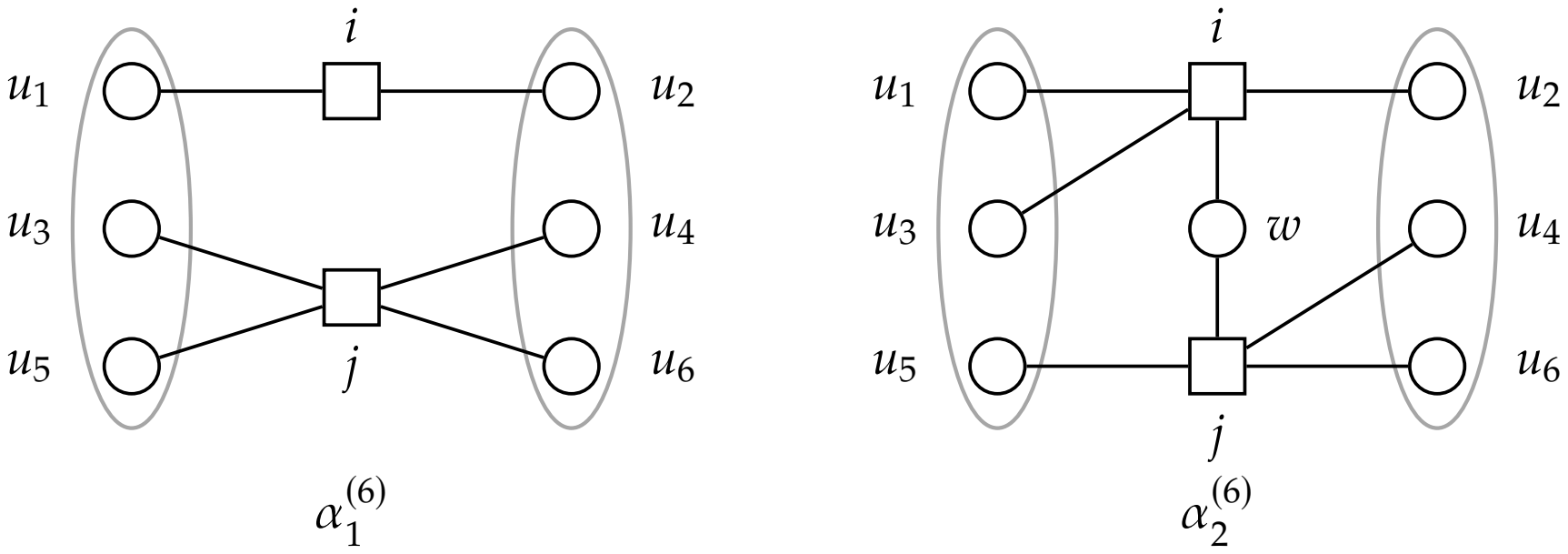
\begin{figure}[htbp]
                \centering
                \begin{tikzpicture}[font=\small, line width=0.7pt,
                    vertex/.style={draw, fill=none, inner sep=0pt, minimum size=4mm},
                    boundary/.style={draw=black!35, line width=0.8pt}]
                    \foreach \panel/\offset/\lowerheight in {1/0/-0.5,2/6.3/-1} {
                        \begin{scope}[xshift=\offset cm]
                            \foreach \xpos in {-1.6,1.6} {
                                \draw[boundary] (\xpos,0) ellipse[x radius=0.43cm, y radius=1.45cm];
                            }
                            \foreach \height/\leftindex/\rightindex in {1/1/2,0/3/4,-1/5/6} {
                                \node[vertex, circle] (u\leftindex-\panel) at (-1.6,\height) {};
                                \node[vertex, circle] (u\rightindex-\panel) at (1.6,\height) {};
                                \node[left] at (-2.03,\height) {\diagramlabel{$u_{\leftindex}$}};
                                \node[right] at (2.03,\height) {\diagramlabel{$u_{\rightindex}$}};
                            }
                            \node[vertex, rectangle, label=above:\diagramlabel{$i$}] (i-\panel) at (0,1) {};
                            \node[vertex, rectangle, label=below:\diagramlabel{$j$}] (j-\panel) at (0,\lowerheight) {};
                            \draw (u1-\panel) -- (i-\panel) -- (u2-\panel);
                            \draw (u5-\panel) -- (j-\panel) -- (u6-\panel);
                            \node at (0,-2.05) {\diagramlabel{$\alpha_{\panel}^{(6)}$}};
                        \end{scope}
                    }
                    \draw (u3-1) -- (j-1) -- (u4-1);

                    \node[vertex, circle, label=right:\diagramlabel{$w$}] (w) at (6.3,0) {};
                    \draw (i-2) -- (w) -- (j-2);
                    \draw (u3-2) -- (i-2);
                    \draw (j-2) -- (u4-2);
                \end{tikzpicture}
                \caption{The two shapes contributing to \smash{$h_6^{(6)}(\vx)$}.}
                \label{fig:s6-shapes}
            \end{figure}
            Combining these bounds with our rewriting of \smash{$h_6^{(6)}$}, with high probability we have
            \begin{equation}
                \label{eq:case-s6}
                \{x_u^2=1 \,\,\, \forall u \in [n]\} \sststile{6}{\vx} h_6^{(6)}(\vx)\le \tilde{O}(n^{11/2}+n^5\sqrt{m}+n^4m)  \, .
            \end{equation}
    \end{itemize}
    Recalling \smash{$h_6 = 1/n^6 \cdot \sum_{s=1}^6 h_6^{(s)}$}, we combine Eqs.~\eqref{eq:case-s1} through \eqref{eq:case-s6}, which gives
    \begin{align*}
        \{x_u^2=1 \,\,\, \forall u \in [n]\} \sststile{6}{\vx} h_6(\vx)\le & \,\,\,\,\,\, \frac{1}{n^6}\Bigl( \tilde{O}(m^2) \\
        & + \tilde{O}(\sqrt{n}m^{3/2}+n^{3/2} \sqrt{m}+m^2n) \\
        & + \tilde{O}(n^{3/2}m^{3/2}+n^2 m^2+n^{5/2} \sqrt{m}) \\
        & + \tilde{O}(n^3 m+n^{7/2}\sqrt{m}+n^{5/2}m^{3/2}) \\
        & + \tilde{O}(n^4 m+n^{9/2}\sqrt{m}) \\
        & + \tilde{O}(n^{11/2}+n^5\sqrt{m}+n^4m) \Bigr)
    \end{align*}
    with high probability.
    Under our assumption that \smash{$m=\otil(n^2)$}, the right-hand side above is at most \smash{$\otil(1)$}.
\end{proof}